\documentclass[11pt,letterpaper]{article}
\usepackage[hmargin=.9in,vmargin=.87in,headheight=14pt]{geometry}
\usepackage[T1]{fontenc}
\usepackage{lmodern,amsmath,amssymb,mathtools,amsthm,booktabs,enumitem}
\usepackage[nopatch=footnote]{microtype}
\usepackage{xcolor,needspace,etoolbox,multicol}
\newenvironment{symbols}{%
  \par\Needspace{8\baselineskip}%
  \begin{multicols}{2}[\noindent\textbf{Notation}]\small\raggedright\setlength{\parskip}{1pt}}%
 {\end{multicols}\par\smallskip}
\newcommand{\sym}[3]{%
  \par\noindent\hangindent=1.3em\hangafter=1%
  \hyperref[#1]{\ensuremath{#2}}\enspace #3\par}
\newcounter{proofstep}
\makeatletter
\newcommand{\saveproofsize}[2]{\expandafter\gdef\csname size@#1\endcsname{#2}}
\newcommand{\proofid}[1]{%
 \def\proofkey{#1}\setcounter{proofstep}{0}\phantomsection\label{#1}}
\newcommand{\proofsize}{%
  \ifcsname size@\proofkey\endcsname\csname size@\proofkey\endcsname\else 0\fi}

\newcommand{\recordproofsize}{%
 \immediate\write\@auxout{\string\saveproofsize{\proofkey}{\arabic{proofstep}}}}
\makeatother
\renewenvironment{proof}[1][\proofname]{%
 \par\addvspace{.5\baselineskip}\Needspace{3.3\baselineskip}%
 \normalfont\pushQED{\qed}\setlength{\parskip}{1.3pt}%
 \setlength{\abovedisplayskip}{4pt plus 2pt minus 1pt}%
 \setlength{\belowdisplayskip}{4pt plus 2pt minus 1pt}%
 \setlength{\abovedisplayshortskip}{1pt plus 1pt}%
 \setlength{\belowdisplayshortskip}{3pt plus 1pt}%
 \setlist[itemize]{label=\textbullet,leftmargin=1.6em,topsep=2pt,itemsep=1pt,parsep=0pt,partopsep=0pt}%
 \setlist[enumerate]{label=\textup{(\alph*)},leftmargin=2em,topsep=2pt,itemsep=1pt,parsep=0pt,partopsep=0pt}%
 \def\stepheading{\textit{#1.}}}%
 {\recordproofsize\popQED\par\addvspace{.5\baselineskip}}
\newcommand{\psetup}{%
 \par\noindent\stepheading\enspace\let\stepheading\relax\ignorespaces}
\newcommand{\pstep}{%
 \par\noindent\stepcounter{proofstep}%
 \ifnum\value{proofstep}=1\relax
  \ifx\stepheading\relax\else
   \stepheading
   \ifnum\proofsize>2\relax\par\nobreak\noindent\else\enspace\fi
  \fi
 \fi
 \hypertarget{step.\proofkey.\arabic{proofstep}}{}%
 \ifnum\proofsize>2\relax{\normalfont\bfseries(S\arabic{proofstep})}\nobreak\enspace\fi
 \ignorespaces}

\AddToHook{cmd/subsection/before}{\par\Needspace{8\baselineskip}}
\AddToHook{cmd/subsubsection/before}{\par\Needspace{6.5\baselineskip}}
\newcommand{\keepstatement}[1]{\BeforeBeginEnvironment{#1}{\Needspace{3.5\baselineskip}}}
\forcsvlist{\keepstatement}{definition,theorem,lemma,proposition,corollary,remark}
\definecolor{linkblue}{HTML}{145079}
\usepackage[colorlinks,allcolors=linkblue]{hyperref}
\usepackage{bookmark}
\hypersetup{pdftitle={Superpolylogarithmic Lower Bound For the Separating Words Problem},
 pdfauthor={Chen Xu and Kenneth Regan},
 pdfsubject={Separating words, permutation identities and finite automata},
 pdflinkmargin=0pt,bookmarksnumbered=true}
\setlist{leftmargin=1.7em,itemsep=2pt,topsep=4pt}
\newcommand{\prooflink}[1]{%
 \mbox{\normalfont\small\hyperref[ps:#1]{[Proof on p.~\pageref*{ps:#1}]}}\enspace\ignorespaces}
\newtheoremstyle{result}{\topsep}{\topsep}{\itshape}{}{\bfseries}{.}{.5em}
  {\thmname{#1}\thmnumber{ #2}\thmnote{ {\normalfont(#3)}}}
\theoremstyle{result}
\newtheorem{theorem}{Theorem}[section]
\newtheorem{proposition}[theorem]{Proposition}
\newtheorem{lemma}[theorem]{Lemma}
\newtheorem{corollary}[theorem]{Corollary}
\newcommand{\term}[2]{\hyperref[#1]{#2}}
\makeatletter
\def\focusname@lem{Lemma}
\def\focusname@l{Lemma}
\def\focusname@th{Theorem}
\def\focusname@thm{Theorem}
\def\focusname@prop{Proposition}
\def\focusname@cor{Corollary}
\def\focusname@ext{Theorem}
\def\focuskind#1:#2\@nil{\csname focusname@#1\endcsname}
\newcommand{\focusresult}[1]{\hyperref[#1]{\textbf{\focuskind#1\@nil~\ref*{#1}}}}
\newcommand{\branchcell}[1]{%
 \hbox to 1.42em{\hskip.42em\color{linkblue!62}%
   \if O#1\else
     \if L#1\smash{\vrule width.52pt height10pt depth-2.75pt}%
     \else\smash{\vrule width.52pt height10pt depth4.5pt}\fi
     \if I#1\else\smash{\raise2.5pt\hbox{\vrule width.68em height.52pt}}\fi
   \fi\hfil}}
\def\branchpage#1:#2\@nil{%
 \ifstrequal{#1}{ext}{\hyperref[#1:#2]{p.~\pageref*{#1:#2}}}%
   {\hyperref[ps:#1:#2]{p.~\pageref*{ps:#1:#2}}}}
\newcommand{\proofbranch}[3]{%
 \hbox to \linewidth{\vrule width0pt height10pt depth4.5pt%
  \@tfor\cell:=#1\do{\expandafter\branchcell\expandafter{\cell}}%
  \hyperref[#2]{\textbf{\focuskind#2\@nil~\ref*{#2}}}\enspace #3%
  \hfil\branchpage#2\@nil}}
\makeatother
\newcommand{\dref}[1]{\hyperref[#1]{Definition~\ref*{#1}}}
\newcommand{\A}{\mathfrak A}
\newcommand{\Sym}{\mathfrak S}
\newcommand{\diam}{\operatorname{diam}}
\newcommand{\Aut}{\operatorname{Aut}}
\newcommand{\Out}{\operatorname{Out}}
\newcommand{\Inn}{\operatorname{Inn}}
\newcommand{\supp}{\operatorname{supp}}
\newcommand{\GL}{\operatorname{GL}}
\newcommand{\F}{\mathbb F}
\newcommand{\lb}{\log_2}
\DeclareRobustCommand{\defcite}[2]{\ifstrempty{#2}{\cite{#1}}{\cite[#2]{#1}}}
\DeclareRobustCommand{\defcompare}[2]{, cf.~\defcite{#1}{#2}}
\theoremstyle{definition}
\newtheorem{definition}{Definition}[section]

\newcounter{localnotation}
\newcommand{\localterm}[2]{\leavevmode\begingroup
  \hypersetup{pdfview=FitH}\refstepcounter{localnotation}\label{#1}\endgroup\ignorespaces}
\theoremstyle{plain}

\newtheorem{externalresult}{Theorem}[section]
\keepstatement{externalresult}
\newcommand{\SL}{\operatorname{SL}}
\newcommand{\Ad}{\operatorname{Ad}}
\newcommand{\Sp}{\operatorname{Sp}}
\newcommand{\SU}{\operatorname{SU}}
\newcommand{\ord}{\operatorname{ord}}
\newcommand{\rank}{\operatorname{rank}}
\newcommand{\Z}{\mathbb Z}
\newcommand{\DD}{\mathcal D}
\newcommand{\separate}{\operatorname{sep}}
\newcommand{\lcm}{\operatorname{lcm}}
\newcommand{\sgn}{\operatorname{sgn}}
\newcommand{\len}{\operatorname{len}}
\title{Superpolylogarithmic Lower Bound\\For the Separating Words Problem}
\author{Chen Xu and Kenneth Regan}
\date{December 26, 2026}
\begin{document}
\maketitle

\begin{abstract}
For every sufficiently large $\term{def:word-length}{n}$, we construct
two distinct binary words of length $n$ with
\term{def:balance}{the same letter counts}.
Any \term{def:dfa}{deterministic finite automaton} that accepts
exactly one of them needs at least $\exp(c\sqrt{\log n})$ states,
where $c>0$ is an absolute constant.
\end{abstract}

\begin{center}
\small\textbf{Lean verification}\quad
\url{https://github.com/chen1088/separating-words-polylog-lower-bound}
\end{center}

\section{Introduction}\label{sec:intro}

Given two distinct words, how few states does a deterministic finite
automaton (\term{def:dfa}{DFA}) need to \term{def:acceptance}{accept} exactly one of them?
The automaton may be chosen after seeing both words. The separating
words problem of Goral\v{c}\'ik and Koubek \cite{GK} asks how large
this minimum can be.

\subsection{Main result}\label{sec:main-result}

Write $\term{def:separation}{\separate(u,v)}$ for the minimum number of
states needed to distinguish $\term{def:word-length}{u}$ and $\term{def:word-length}{v}$. We work over the binary alphabet
$\term{def:word-length}{\{x,y\}}$.

\begin{theorem}[Separation at every sufficiently large length]\label{th:separation}\prooflink{th:separation}
For some absolute $c>0$ and every sufficiently large integer $\term{def:word-length}{n}$ there are distinct words $\term{def:word-length}{u,v\in\{x,y\}^n}$ with \term{def:balance}{the same letter counts} such that
\begin{equation}\label{eq:headline}
       \term{def:separation}{\separate(u,v)}\ge\exp(c\sqrt{\log \term{def:word-length}{n}}).
\end{equation}
\end{theorem}

The bound grows faster than every fixed power of $\log \term{def:word-length}{n}$.
If two words of length $\term{def:word-length}{n}$ contain
different numbers of $\term{def:word-length}{x}$'s, a counter modulo a prime that does
not divide the difference separates them with $O(\log \term{def:word-length}{n})$ states
\cite[Proposition~6]{DESW}. The same holds for $\term{def:word-length}{y}$.

The pair in Theorem~\ref{th:separation} also works for permutation
automata, in which each letter permutes the states. Thus the
$O((\log n)^2/\log\log n)$ upper bound predicted by the numerical
identity conjecture of Karpova and Shur \cite[abstract]{KS} cannot
hold, even for words of equal length.

We prove \focusresult{th:separation} in Section~\ref{sec:from-identity}
by constructing two words that act identically from every start
state on every sufficiently small automaton.

\clearpage
\subsection{Earlier work}\label{sec:earlier-work}

An upper bound lets us design the automaton for the given pair.
For words of length $\term{def:word-length}{n}$, the constructions of Robson
\cite{Robson89} and Chase \cite[Theorem~1]{Chase} use
$n^{2/5}$ and $n^{1/3}$ states, respectively, up to logarithmic factors.
Bathie \cite[Theorem~1]{Bathie} obtains $O(n^{1/4}\log^8 n)$ states.

For a lower bound one pair must defeat \emph{every} small automaton.
Demaine et al.\ \cite[Theorem~1]{DESW} gave a logarithmic lower
bound for equal lengths. For permutation automata, Bulatov,
Karpova, Shur and Startsev \cite[Theorem~16 and Corollary~17]{BKSS}
obtained $(3/2-o(1))\log \term{def:word-length}{n}$. Xu and Regan
\cite[Theorems~A.1 and~A.2]{XR} raised this to
$(1-o(1))\log \term{def:word-length}{n}\log\log \term{def:word-length}{n}$ by covering the possible orders of
permutations by divisors of a short list of integers. Howe, Huffman,
Kohlmeyer and Kruer \cite[Theorem~1.1]{HH} transferred this last
bound to general DFAs.

Xu and Regan \cite[Theorems~1.1 and~1.2]{XRSep} proved a lower bound
of $\exp(\Omega((\log n/\log\log n)^{1/4}))$ states. Their transfer
from permutations to arbitrary maps already meets our length bound.
We shorten the permutation identity. In particular, we arrange that
one sequence of abelian comparisons suffices for the entire construction.

Kozma and Thom \cite[Theorem~1.3]{KT} construct short laws for
$\Sym_k$ using letters and their inverses. A positive identity $u=v$
gives a law $uv^{-1}=1$ with all inverse letters at the end.
A general law need not have this form \cite[Section~8]{DESW}.

For each fixed $k$, Chen \cite[Theorem~2.1]{ChenUnitary}
constructs distinct balanced words whose values on all pairs of
$k\times k$ unitary matrices are arbitrarily close in operator norm.
A distance below $1$ forces equality on permutation matrices, since
distinct permutations send some basis vector to orthogonal vectors.
Chen asks for length bounds even in unitary dimension two \cite[p.~20]{ChenUnitary}.
Here we bound the length of an exact identity for $\Sym_k$ as $k$ grows.

\subsection{Outline of the proof}\label{sec:proof-outline}

Two words are indistinguishable from every start if they always
induce the same map on the states. On two states, for instance,
every map $\term{def:evaluation}{X}$ satisfies $\term{def:evaluation}{X}^3=\term{def:evaluation}{X}$. Thus $\term{def:word-length}{xxxy}$ and $\term{def:word-length}{xyyy}$ both act
as $\term{def:evaluation}{XY}$ for every choice of the two letter maps $\term{def:evaluation}{X},\term{def:evaluation}{Y}$.
Three states suffice to distinguish them by counting $\term{def:word-length}{x}$ modulo three.

Two distinct words that induce the same map for every choice of transitions on $\term{def:points}{k}$ states form an \term{def:identity}{identity}.
Write $\term{def:hT}{h_T(k)}$ for the shortest common length of such a pair.
\phantomsection\label{intro:fixed-length}Let $\separate_{=}(n)$ be the maximum of $\term{def:separation}{\separate(u,v)}$ over distinct words of length $\term{def:word-length}{n}$.
By Lemma~\ref{lem:separator-test}, $\hyperref[intro:fixed-length]{\separate_{=}(n)}>\term{def:points}{k}$ exactly when $\term{def:hT}{h_T(k)}\le \term{def:word-length}{n}$,
since appending a common suffix extends a shorter identity to length $\term{def:word-length}{n}$.

\begin{center}
\refstepcounter{table}\label{tab:length-scales}
\textbf{Table~\thetable.} Identity length and the number of states required\\[5pt]
\small\renewcommand{\arraystretch}{1.12}
\begin{tabular*}{\linewidth}{@{\extracolsep{\fill}}lll@{}}
\toprule
Length scale & Upper bound on $\term{def:hT}{h_T(k)}$ & Lower bound on $\hyperref[intro:fixed-length]{\separate_{=}(n)}$\\
\midrule
Exponential & $\exp(O(\term{def:points}{k}))$ & $\Omega(\log \term{def:word-length}{n})$\\[3pt]
Stretched exponential & $\exp(O(\term{def:points}{k}^{1/C}))$ & $\Omega((\log \term{def:word-length}{n})^C)$\\[3pt]
Via diameter \cite{HS} & $\exp(O((\log \term{def:points}{k})^4\log\log \term{def:points}{k}))$ & $\exp(\Omega((\log \term{def:word-length}{n}/\log\log \term{def:word-length}{n})^{1/4}))$\\[3pt]
Intermediate scale & $\exp(O((\log \term{def:points}{k})^3/\log\log \term{def:points}{k}))$ & $\exp(\Omega((\log \term{def:word-length}{n}\log\log \term{def:word-length}{n})^{1/3}))$\\[3pt]
\textbf{Main result} & $\boldsymbol{\exp(O((\log \term{def:points}{k})^2))}$ & $\boldsymbol{\exp(\Omega(\sqrt{\log \term{def:word-length}{n}}))}$\\[3pt]
Polynomial & $O(\term{def:points}{k}^C)$ & $\Omega(\term{def:word-length}{n}^{1/C})$\\
\bottomrule
\end{tabular*}
\end{center}
Read Table~\ref{tab:length-scales} from left to right with $C>1$ fixed.
The fourth-power row combines Corollary~\ref{cor:unrestricted-diameter} and Lemma~\ref{lem:transfer}
with the diameter bound of Helfgott and Seress \cite[Main Theorem]{HS}.
Helfgott \cite[p.~3 and Proposition~4.15]{HelfgottGrowth} explains why the corrected estimate for transitive groups preserves that bound.
In the highlighted row $(\log k)^2$ is of order $\log n$.
A polynomial bound on $h_T(k)$ remains open.

\paragraph{From arbitrary maps to permutations.}
Lemma~\ref{lem:transfer} constructs a single word $\term{def:return}{W}$
such that $xW$ and $yW$ permute the image of $W$ on every table.
Read $W$ first, then read a permutation identity in these two blocks.

\Needspace{8\baselineskip}
\paragraph{Building the permutation identity.}
One pair of words must work for every assignment of permutations
to $x,y$. We therefore put all assignments side by side and use
the same two letters in every coordinate. At successive levels we
compare the actions on products of nonabelian simple groups.
A change chosen to make two words agree on one set of coordinates
may spoil agreement on another. Three trees of divisibility tests
organize the corrections. Proposition~\ref{prop:orbit-split}
uses a short cycle to combine the answers at each split.
Once the factor actions agree, the remaining difference lies in
a soluble group. Corollary~\ref{cor:allabelian} gives a single
choice of positions for comparing the words in each successive
abelian quotient.

\paragraph{Where the saving comes from.}
In the construction of Xu and Regan \cite[Section~4.4]{XRSep},
the abelian comparisons alone cost $O((\log k)^3)$ in log length
at each stage. Here we first make the two words agree on the
factor actions. We then use only $O(\log k)$ abelian comparisons
in total, each multiplying the length by a polynomial in $k$.
Section~\ref{sec:orbit-reduction} accounts for both costs.

During the recursion we count each auxiliary letter as one step.
A word of $N$ steps costs at most $NB$ binary letters if $B$ bounds
the length of each spelling in $x$ and $y$. Only the estimate for $B$
uses the polynomial diameter theorem for alternating groups of
Buci\'c, He and Ku\v{c}er\'ak \cite[Theorem~1]{BHKpoly}, stated as
Theorem~\ref{ext:bhk}.

\pdfbookmark[3]{How the results fit together}{proof-tree}
\phantomsection\label{reading-guide}
\paragraph{How the results fit together.}
Each indentation shows a dependency, sometimes through intermediate lemmas.
The result number opens the statement. The page number opens the proof
or, for Theorem~\ref{ext:bhk}, the cited result in Appendix~\ref{app:inputs}.
\par\smallskip\noindent\vbox{\small\offinterlineskip
\proofbranch{}{th:separation}{Separation at every sufficiently large length}
\proofbranch{T}{th:bounds}{Short identities for arbitrary maps and permutations}
\proofbranch{IT}{lem:transfer}{Transfer a permutation identity to all maps}
\proofbranch{IT}{ext:bhk}{Use polynomial diameter for alternating groups}
\proofbranch{IL}{cor:unrestricted-diameter}{Express the length bound in terms of alternating diameters}
\proofbranch{IOL}{th:orbit-reduction}{Reduce the permutation problem to alternating groups}
\proofbranch{IOOT}{lem:walk}{Use one sampling law for all generating lists}
\proofbranch{IOOL}{lem:orbit-root-solution}{Construct the comparison at the root}
\proofbranch{IOOOT}{th:tree}{Separate periods with a shallow tree}
\proofbranch{IOOOT}{lem:orbit-record}{Read the data of an orbit from one point}
\proofbranch{IOOOIL}{prop:labels}{Recover canonical labels}
\proofbranch{IOOOL}{prop:orbit-split}{Combine the two branches}
\proofbranch{L}{lem:separator-test}{Convert equality of maps into a state bound}
}\par

\paragraph{Reading the construction.}
Start with Section~\ref{sec:preliminaries} for arbitrary maps, or
Section~\ref{sec:factor-actions} for permutations. The latter uses
the group words, period trees and labels of
Sections~\ref{sec:group-words}--\ref{sec:label-method}.

\paragraph{Formal verification and AI assistance.}
Lean~4 \cite{Lean} with Mathlib \cite{Mathlib} checks the deduction
of Theorem~\ref{th:separation} from the inputs in Appendix~\ref{app:inputs}.
The index in \texttt{lean/README.md} links each result to its Lean
statement and explains differences between the proofs. The authors
used OpenAI's Codex to develop the arguments and prepare the manuscript.
AI assistants also helped write the Lean proofs.

\clearpage
\begingroup
\makeatletter
\renewcommand*\l@section{\@dottedtocline{1}{0em}{1.8em}}
\renewcommand*\l@subsection{\@dottedtocline{2}{1.8em}{2.9em}}
\makeatother
\small\setlength{\parskip}{0pt}
\tableofcontents
\endgroup

\medskip\noindent
Blue symbols and terms link to definitions or proof setups. For a deferred proof,
follow the proof page link. The result number in the proof heading
returns to the statement. The
\hyperref[reading-guide]{proof tree} on page~\pageref{reading-guide}
shows the main dependencies. Appendix~\ref{app:inputs} gives the external theorems.

In a definition, a citation gives a source for the convention
we use. The abbreviation \emph{cf.} points to a related construction
and signals that we have changed the setting or the definition.

\clearpage
\section{Separating words and constructing identities}\label{sec:preliminaries}

Fix the number of states $\term{def:points}{k}$ and ask how long a pair must be before
every choice of the two transitions gives the same result.
\focusresult{th:bounds} bounds this length for arbitrary maps and
for permutations. The key to passing between them is a word $\term{def:return}{W}$
that works for all transition tables at once. After reading $\term{def:return}{W}$,
each block $\term{def:word-length}{x}\term{def:return}{W}$ or $\term{def:word-length}{y}\term{def:return}{W}$ permutes the states that remain.
\focusresult{lem:transfer} uses this observation to turn a permutation
identity into an identity for arbitrary maps. We establish the
connection with separation first, then construct $\term{def:return}{W}$ in
Section~\ref{s:return}.

\phantomsection\label{intro:notation}
\begin{symbols}
\sym{def:word-length}{\Sigma}{binary alphabet}
\sym{def:word-length}{x}{first binary letter}
\sym{def:word-length}{y}{second binary letter}
\sym{def:word-length}{n}{word length}
\sym{def:word-length}{u}{first word}
\sym{def:word-length}{v}{second word}
\sym{def:word-length}{\lvert u\rvert}{length of a word}
\sym{def:word-length}{\lvert u\rvert_a}{number of occurrences of $a$}
\sym{def:acceptance}{\varepsilon}{empty word}
\sym{def:dfa}{E}{state set}
\sym{def:separation}{\separate(u,v)}{separation cost}
\sym{def:points}{k}{number of states}
\sym{def:points}{[k]}{standard state set}
\sym{def:transformation}{\mathcal T_k}{transformation monoid}
\sym{def:symmetric}{\Sym_k}{symmetric group}
\sym{def:alternating}{\A_k}{alternating group}
\sym{def:evaluation}{X}{action of $x$}
\sym{def:evaluation}{Y}{action of $y$}
\sym{def:evaluation}{u(X,Y)}{evaluation of $u$}
\sym{def:hT}{h_T(k)}{shortest map identity}
\sym{def:hS}{h_S(k)}{shortest permutation identity}
\sym{def:signed-diam}{S}{generating list}
\sym{def:support}{\supp(g)}{points moved by $g$}
\sym{def:diam}{\diam(G)}{worst signed diameter}
\sym{def:delta}{\Delta}{alternating diameter bound}
\end{symbols}

\subsection{Separating words}\label{sec:separating-defs}

We write $\log$ and $\ln$ for the natural logarithm and $\lb$
for the binary logarithm.

A binary word records an order as well as two counts.
For example, $\term{def:word-length}{xyyx}$ and $\term{def:word-length}{yxxy}$ each use both letters twice.
No test that reads only the two counts can distinguish this pair.
Such pairs are the ones we need for Theorem~\ref{th:separation}.

\begin{definition}[Word length~\defcite{BKSS}{p.~2}]\label{def:word-length}
For $\Sigma=\{x,y\}$ write $\Sigma^n$ for the words of $n$ letters,
$\Sigma^*=\bigcup_{n\ge0}\Sigma^n$ and $\Sigma^+=\bigcup_{n\ge1}\Sigma^n$.
The length of $w=a_1\cdots a_n$ is $|w|=n$.
We write $|w|_a=|\{i:1\le i\le n,\ a_i=a\}|$ for its count of $a$.
\end{definition}

\begin{definition}[Balance~\defcite{BKSS}{p.~6}]\label{def:balance}
Words $\term{def:word-length}{u},\term{def:word-length}{v}\in\term{def:word-length}{\Sigma}^*$ form a balanced pair if
$(\term{def:word-length}{|u|_x},\term{def:word-length}{|u|_y})=(\term{def:word-length}{|v|_x},\term{def:word-length}{|v|_y})$.
\end{definition}

\begin{definition}[Deterministic finite automaton~\defcite{DESW}{p.~1}]\label{def:dfa}
A DFA $M=(E,\term{def:word-length}{\Sigma},\delta,p,A)$ has a finite nonempty state set $E$,
a transition function $\delta:E\times\term{def:word-length}{\Sigma}\to E$ defined on every pair,
a start state $p\in E$ and a set $A\subseteq E$ of accepting states.
\end{definition}

\begin{definition}[Acceptance~\defcite{DESW}{p.~1}]\label{def:acceptance}
Extend the transitions of a \term{def:dfa}{DFA} by $s\varepsilon=s$
and $s(\term{def:word-length}{w}\term{def:word-length}{a})=\term{def:dfa}{\delta}(s\term{def:word-length}{w},\term{def:word-length}{a})$, where $\varepsilon$ is the empty word.
Acceptance means $\term{def:dfa}{p}\term{def:word-length}{w}\in \term{def:dfa}{A}$, so the accepted language is $L(\term{def:dfa}{M})=\{\term{def:word-length}{w}\in\term{def:word-length}{\Sigma}^*:\term{def:dfa}{p}\term{def:word-length}{w}\in \term{def:dfa}{A}\}$.
\end{definition}

For fixed transitions and start state, only the two endpoints $\term{def:acceptance}{pu},\term{def:acceptance}{pv}$
matter. If they differ, the accepting set $\{\term{def:acceptance}{pu}\}$ distinguishes the
words. If they agree, no choice of accepting states distinguishes them.
This explains the equivalent formulation in terms of endpoints
in \cite[p.~2]{BKSS}.

\begin{definition}[Separation~\defcite{GK}{}, \defcite{DESW}{p.~1}]\label{def:separator}
For $\term{def:word-length}{u}\ne \term{def:word-length}{v}$, a \term{def:dfa}{DFA} $\term{def:dfa}{M}$
separates $\term{def:word-length}{u},\term{def:word-length}{v}$ if $|\{\term{def:word-length}{u},\term{def:word-length}{v}\}\cap \term{def:acceptance}{L(M)}|=1$.
\end{definition}

Complementing $\term{def:dfa}{A}$ interchanges the two outcomes without changing
the number of states. Hence it makes no difference to the minimum
whether one specifies which word to accept \cite[p.~1]{DESW}.

This symmetry uses determinism. For nondeterministic automata
the ratio of the two minima can be arbitrarily large, even for
equal-length words \cite[Theorem~6]{Nicol}.

\begin{definition}[Separation cost~\defcite{DESW}{p.~1}]\label{def:separation}
For $\term{def:word-length}{u}\ne \term{def:word-length}{v}$ the separation cost is
\[
 \separate(\term{def:word-length}{u},\term{def:word-length}{v})=\min\{|\term{def:dfa}{E}|:\term{def:dfa}{M=(E,\Sigma,\delta,p,A)}
 \text{ \term{def:separator}{separates} }\term{def:word-length}{u},\term{def:word-length}{v}\}.
\]
\end{definition}

The minimum exists. Take the prefixes of $\term{def:word-length}{u}$ and $\term{def:word-length}{v}$, including
$\term{def:acceptance}{\varepsilon}$, as states and add a sink. From a prefix $s$ the
letter $\term{def:word-length}{a}$ leads to $s\term{def:word-length}{a}$ if it is a prefix and to the sink otherwise.
Both letters fix the sink. Starting at $\term{def:acceptance}{\varepsilon}$ and accepting
only $\term{def:word-length}{u}$ distinguishes the two words.

\Needspace{10\baselineskip}
\subsection{Maps and permutations}\label{sec:map-defs}

A change of state names leaves the accepted language unchanged.
On one standard state set we can therefore compare every automaton
by varying just two maps and the start and accepting states.
A map may identify two states. A permutation must keep them distinct.

\begin{definition}[State labels]\label{def:points}
For $k\ge1$ the standard $k$-element state set is $[k]=\{1,\ldots,k\}$.
\end{definition}

\begin{definition}[Full transformation monoid~\defcite{BKSS}{p.~2}]\label{def:transformation}
Under composition the full transformation monoid on $\term{def:points}{[k]}$ is
$\mathcal T_{\term{def:points}{k}}=\{f:\term{def:points}{[k]}\to\term{def:points}{[k]}\}$. We compose letter maps in reading
order, so $p(\term{def:evaluation}{XY})=(p\term{def:evaluation}{X})\term{def:evaluation}{Y}$.
\end{definition}

\begin{definition}[Symmetric group~\defcite{DM}{Chapter~1}]\label{def:symmetric}
For a finite set $S$ put $\Sym(S)=\{f:S\to S:f\text{ is bijective}\}$
under composition, and write $\Sym_k=\Sym(\term{def:points}{[k]})$.
\end{definition}

The invertible elements of $\term{def:transformation}{\mathcal T_k}$
are precisely the elements of $\term{def:symmetric}{\Sym_k}$.
Inversion identifies reading order with right-to-left composition
since $(\term{def:evaluation}{Y}\circ \term{def:evaluation}{X})^{-1}=\term{def:evaluation}{X}^{-1}\circ \term{def:evaluation}{Y}^{-1}$. Thus a permutation
identity for all assignments holds in either convention.

\begin{definition}[Alternating group~\defcite{DM}{Chapter~1}]\label{def:alternating}
The even permutations of $S$ form the group
$\A(S)=\ker(\sgn:\term{def:symmetric}{\Sym(S)}\to\{1,-1\})$.
Write $\A_k=\A(\term{def:points}{[k]})$.
\end{definition}

For example, reading $\term{def:word-length}{xyx}$ from $\term{def:dfa}{p}$ ends at $((\term{def:dfa}{p}\term{def:evaluation}{X})\term{def:evaluation}{Y})\term{def:evaluation}{X}$.
The same substitution makes sense in any monoid, even when no
underlying state set is specified. We allow the empty word when
testing general identities. For the positive identities in the
length bounds both sides are nonempty and contain no inverse letters.

\begin{definition}[Word evaluation~\defcite{BKSS}{p.~2}]\label{def:evaluation}
For $X,Y$ in a monoid $M$, the evaluation $u(X,Y)$ is the image of
$\term{def:word-length}{u}$ under the unique homomorphism $\term{def:word-length}{\Sigma}^*\to M$ sending
$\term{def:word-length}{x}\mapsto X$ and $\term{def:word-length}{y}\mapsto Y$.
\end{definition}

\begin{definition}[Binary identity~\defcite{BKSS}{p.~2}, \defcite{XR}{p.~1}]\label{def:identity}
A pair $\term{def:word-length}{u},\term{def:word-length}{v}\in\term{def:word-length}{\Sigma}^*$ with $\term{def:word-length}{u}\ne \term{def:word-length}{v}$ gives an identity $\term{def:word-length}{u}=\term{def:word-length}{v}$ in $M$ if
\[
 \term{def:evaluation}{u(X,Y)}=\term{def:evaluation}{v(X,Y)}\qquad ((\term{def:evaluation}{X,Y})\in M^2).
\]
\end{definition}

\localterm{def:hT}{Transformation identity length}For a finite monoid $M$ restrict the length convention of
\cite[p.~2]{BKSS} to pairs of equal length and put
\[
 h(M)=\min\{\term{def:word-length}{m}\ge1:\exists\,\term{def:word-length}{u}\ne \term{def:word-length}{v}\in\term{def:word-length}{\Sigma}^{\term{def:word-length}{m}},\
                    \term{def:identity}{u=v\ \text{in }M}\}.
\]
Write $h_T(k)=h(\term{def:transformation}{\mathcal T_k})$.
\localterm{def:hS}{Permutation identity length}The permutation identity length
\cite[Section~8]{DESW} is $h_S(k)=\term{def:hT}{h}(\term{def:symmetric}{\Sym_k})$,
denoted by $\term{def:hS}{\ell_{+,2}(k)}$ in \cite{XR}.

For example, $\term{def:identity}{x^3y=xy^3}$ from Section~\ref{sec:proof-outline}
has length four on two states. Lemma~\ref{lem:balance-code}
turns it into a balanced identity of length eight.

\subsection{From identity length to separation}\label{sec:from-identity}

\begin{theorem}[Identity lengths]\label{th:bounds}\prooflink{th:bounds}
For $\term{def:points}{k}\ge2$,
\begin{equation}\label{eq:length}
 \max\{\log \term{def:hS}{h_S(k)},\log \term{def:hT}{h_T(k)}\}
        =O((\log \term{def:points}{k})^2).
\end{equation}
\end{theorem}

\begin{lemma}[Transfer to arbitrary maps]\label{lem:transfer}\prooflink{lem:transfer}
For $\term{def:points}{k}\ge2$,
\begin{equation}\label{eq:transfer}
 \term{def:hT}{h_T(k)}\le\exp\!\big(O((\log \term{def:points}{k})^2)\big)\,\term{def:hS}{h_S(k)}.
\end{equation}
\end{lemma}

We prove \eqref{eq:transfer} in Section~\ref{s:return} and deduce
\eqref{eq:length} in Section~\ref{sec:diameter-input}. To understand
the exponent $1/2$, read the length bound in reverse. A word budget
of $\term{def:word-length}{n}$ permits $\log \term{def:points}{k}$ of order $\sqrt{\log \term{def:word-length}{n}}$.

\Needspace{10\baselineskip}
\begin{lemma}[Evaluation test]\label{lem:separator-test}
For $\term{def:points}{k}\ge1$, distinct words $\term{def:word-length}{u},\term{def:word-length}{v}$ form an \term{def:identity}{identity} in
$\term{def:transformation}{\mathcal T_k}$ if and only if
$\term{def:separation}{\separate(u,v)}>\term{def:points}{k}$.
\end{lemma}

\begin{proof}
\proofid{ps:lem:separator-test}
\pstep Relabel any $\term{def:points}{j}\le \term{def:points}{k}$ states by $\term{def:points}{[j]}$ and extend both maps to $\term{def:points}{[k]}$ by fixing each extra point, preserving every run from $\term{def:points}{[j]}$.
\begin{itemize}
\item If $\term{def:identity}{u=v}$ in $\term{def:transformation}{\mathcal T_k}$, every start $\term{def:dfa}{p}$ and \term{def:dfa}{accepting set} $\term{def:dfa}{A}$
satisfy
\[
\term{def:dfa}{p}\term{def:evaluation}{u(X,Y)}=\term{def:dfa}{p} \term{def:evaluation}{v(X,Y)}\quad\Longrightarrow\quad \big(\term{def:acceptance}{pu\in A}\iff \term{def:acceptance}{pv\in A}\big).
\]
\item If $\term{def:identity}{u=v}$ fails, choose $\term{def:evaluation}{X,Y},\term{def:dfa}{p}$ with $\term{def:acceptance}{pu}\ne \term{def:acceptance}{pv}$ and take
$\term{def:dfa}{A}=\{\term{def:dfa}{p}\term{def:evaluation}{u(X,Y)}\}$ to \term{def:separator}{separate} the words \cite[Fact~1]{BKSS}.\qedhere
\end{itemize}
\end{proof}

For permutation automata the same proof applies with $\Sym_k$
in place of $\mathcal T_k$, since extending a permutation by fixed
points preserves bijectivity. In Robson's setting \cite{Robson},
a pair therefore defeats all permutation automata with at most
$k$ states exactly when it is an identity in $\Sym_k$
\cite[Section~8]{DESW}. Appending a common suffix preserves the
identity, so a pair of length $n$ with this property exists
exactly when $h_S(k)\le n$.

\begin{lemma}[Balancing by exchanging blocks]\label{lem:balance-code}
For any equal-length \term{def:identity}{identity} $\term{def:word-length}{u}=\term{def:word-length}{v}$ and
any suffix $\term{def:word-length}{z}\in\term{def:word-length}{\Sigma^*}$, the pair $\term{def:identity}{uvz=vuz}$ is a \term{def:balance}{balanced identity}
in the same monoid.
\end{lemma}

\begin{proof}
\proofid{ps:lem:balance-code}
\psetup Fix an assignment $(\term{def:evaluation}{X,Y})$ and write
$g=\term{def:evaluation}{u(X,Y)}=\term{def:evaluation}{v(X,Y)}$.
\pstep Since $\term{def:word-length}{|u|}=\term{def:word-length}{|v|}$ and $\term{def:word-length}{u}\ne \term{def:word-length}{v}$, the first $\term{def:word-length}{|u|}$ letters
distinguish $\term{def:word-length}{uvz}$ and $\term{def:word-length}{vuz}$.
\pstep Counting each $\term{def:word-length}{a}\in\term{def:word-length}{\{x,y\}}$ and evaluating both orders give
\[
\begin{aligned}
  \term{def:balance}{|uvz|_a}&=\term{def:word-length}{|u|_a}+\term{def:word-length}{|v|_a}+\term{def:word-length}{|z|_a}=\term{def:word-length}{|vuz|_a},\\
  \term{def:evaluation}{(uvz)(X,Y)}&=\term{ps:lem:balance-code}{g}^2 \term{def:evaluation}{z(X,Y)}=\term{def:evaluation}{(vuz)(X,Y)}.
\end{aligned}\qedhere
\]
\end{proof}

\begin{lemma}[Existence of equal-length identities]\label{lem:identity-minima}
For every finite monoid $M$ the minimum $\term{def:hT}{h(M)}$ is finite.
\end{lemma}
\begin{proof}
\proofid{ps:lem:identity-minima}
\pstep The $2^{\term{def:word-length}{m}}$ words of length $\term{def:word-length}{m}$ induce at most $|M|^{|M|^2}$ different functions $\term{def:evaluation}{(X,Y)\mapsto u(X,Y)}$ on $M^2$.
\pstep For $2^{\term{def:word-length}{m}}>|M|^{|M|^2}$ two distinct words induce the same function, hence $\term{def:hT}{h(M)}\le \term{def:word-length}{m}$.
\end{proof}

\phantomsection\label{proof:separation}
\begin{proof}[Deduction of Theorem~\ref{th:separation}]
\proofid{ps:th:separation}
\psetup By Theorem~\ref{th:bounds} fix an absolute $C>0$ and an integer $k_0\ge2$ with
$\log\term{def:hT}{h_T(k)}\le C(\log \term{def:points}{k})^2$ for every integer $\term{def:points}{k}\ge k_0$.
Put $c=1/\sqrt{2C}$. For any integer
$\term{def:word-length}{n}\ge\max\{4,\exp(2C(\log k_0)^2)\}$ set $\term{def:points}{k}=\lfloor\exp(c\sqrt{\log \term{def:word-length}{n}})\rfloor$.
\pstep Since $\term{def:points}{k}\ge \term{ps:th:separation}{k_0}$, Lemma~\ref{lem:identity-minima}
supplies a shortest \term{def:identity}{identity} $\term{def:identity}{a=b}$ in $\term{def:transformation}{\mathcal T_k}$ whose length satisfies
\[
 \term{def:hT}{m}=\term{def:hT}{h_T(k)}\le\exp(\term{ps:th:separation}{C}(\log \term{def:points}{k})^2)\le \term{def:word-length}{n}^{\term{ps:th:separation}{C}\term{ps:th:separation}{c}^2}=\sqrt {\term{def:word-length}{n}}\le \term{def:word-length}{n}/2.
\]
\pstep By Lemma~\ref{lem:balance-code} the words
\[
 \term{def:word-length}{u}=\term{def:identity}{ab}\term{def:word-length}{x}^{\term{def:word-length}{n}-2\term{def:hT}{m}},\qquad \term{def:word-length}{v}=\term{def:identity}{ba}\term{def:word-length}{x}^{\term{def:word-length}{n}-2\term{def:hT}{m}}
\]
form a \term{def:balance}{balanced} identity in $\term{def:transformation}{\mathcal T_k}$ of length $\term{def:word-length}{n}$, with distinct first blocks $\term{def:identity}{a,b}$.
\pstep By Lemma~\ref{lem:separator-test} and integrality,
\[
 \term{def:separation}{\separate(u,v)}\ge \term{def:points}{k}+1
 =\lfloor\exp(\term{ps:th:separation}{c}\sqrt{\log \term{def:word-length}{n}})\rfloor+1>\exp(\term{ps:th:separation}{c}\sqrt{\log \term{def:word-length}{n}}).\qedhere
\]
\end{proof}

\subsection{The diameter estimate used in the reduction}\label{sec:diameter-input}

We measure the cost of spelling permutations in the given generators.

\begin{definition}[Permutation assignment\defcompare{XR}{p.~1}]\label{def:actions}
A permutation assignment on $\Omega$ is a map
$\varphi:\Gamma\to\term{def:symmetric}{\Sym(\Omega)}$ from the alphabet.
\end{definition}

\localterm{def:transition-group}{Transition group}Its transition group \cite{DM,Robson} is
$G=\langle\term{def:actions}{\varphi(a)}:a\in\term{def:actions}{\Gamma}\rangle$.
\localterm{def:degree-action}{Degree}The degree \cite[Chapter~1]{DM} of this action is $|\Omega|$.

A square's rotations act transitively on its vertices but preserve
the partition into opposite pairs. Primitivity excludes such partitions.

\begin{definition}[Transitivity~\defcite{DM}{Chapter~1}]\label{def:transitive}
A group $G\le\term{def:symmetric}{\Sym(\Omega)}$ is transitive if
$\omega^G=\{\omega^g:g\in G\}=\Omega$ for each $\omega\in\Omega$.
\end{definition}

\begin{definition}[Primitivity~\defcite{DM}{Section~1.5}]\label{def:primitive}
A \term{def:transitive}{transitive} group $\term{def:transitive}{G}$ on $\term{def:transitive}{\Omega}$ is primitive
if its only invariant partitions are $\{\term{def:transitive}{\Omega}\}$ and
$\{\{\term{def:transitive}{\omega}\}:\term{def:transitive}{\omega}\in\term{def:transitive}{\Omega}\}$.
\end{definition}

\begin{definition}[Support~\defcite{DM}{Chapter~1}]\label{def:support}
For $g\in\term{def:symmetric}{\Sym(\Omega)}$ the support is
$\supp(g)=\{\omega\in\term{def:transitive}{\Omega}:\term{def:transitive}{\omega^g}\ne\omega\}$.
\end{definition}

Count a generator or its inverse as one step. We need a bound that
works for every generating list.

\begin{definition}[Cayley graph diameter~\defcite{HS}{Section~1}]\label{def:signed-diam}
For a generating list $S$ of a finite group $G$, the signed diameter
is the diameter of the undirected Cayley graph,
\[
 \diam(G,S)=\min\{r\ge0:G=(S\cup S^{-1}\cup\{1\})^r\}.
\]
\end{definition}

\begin{definition}[Worst signed diameter~\defcite{HS}{Section~1}]\label{def:diam}
For a finite group $G$ put
$\diam(G)=\max_{\langle \term{def:signed-diam}{S}\rangle=G}\term{def:signed-diam}{\diam(G,S)}$.
\end{definition}

Alternating factors of degree below ten have bounded order. The floor
of two keeps $\log\term{def:delta}{\Delta}$ positive even if no larger factor occurs.

\begin{definition}[Alternating diameter parameter]\label{def:delta}
For a family of \term{def:actions}{assignments} of bounded finite \term{def:degree-action}{degree} with
\term{def:transition-group}{transition groups} $\mathcal G$, put
\[
 \Delta=\max\bigl(\{2\}\cup
 \{\term{def:diam}{\diam}(\term{def:alternating}{\A_d}):\term{def:degree-action}{d}\ge10,\
     \term{def:alternating}{\A_d}\text{ is a composition factor of some }\term{def:transition-group}{G}\in\term{def:transition-group}{\mathcal G}\}\bigr).
\]
\end{definition}

For separation we apply Theorem~\ref{th:orbit-reduction} to all pairs
of permutations at once.

\begin{corollary}[Diameter input for all assignments]\label{cor:unrestricted-diameter}
For $\term{def:points}{k}\ge2$, with an empty maximum interpreted as zero,
\begin{equation}\label{eq:intro-reduction}
 \log \term{def:hS}{h_S(k)}
 =O\Big((\lb \term{def:points}{k})^2+\max_{10\le \term{def:degree-action}{d}\le \term{def:points}{k}}\log\term{def:diam}{\diam}(\term{def:alternating}{\A_d})\Big).
\end{equation}
\end{corollary}
\begin{proof}
\proofid{ps:cor:unrestricted-diameter}
\pstep Apply Theorem~\ref{th:orbit-reduction} once to all $(\term{def:actions}{X,Y})\in\term{def:symmetric}{\Sym_k^2}$, obtaining one distinct equal-length pair and hence
$\log\term{def:hS}{h_S(k)}=O((\lb \term{def:points}{k})^2+\log\term{def:delta}{\Delta})$.
\pstep Each factor $\term{def:alternating}{\A_d}$ with $\term{def:degree-action}{d}\ge10$ has $\term{def:degree-action}{d}!/2\le|\term{def:transition-group}{G}|\le \term{def:points}{k}!$, forcing $\term{def:degree-action}{d}\le \term{def:points}{k}$ since $(\term{def:points}{k}+1)!/2>\term{def:points}{k}!$, so
\[
 \log\term{def:delta}{\Delta}\le\log 2+\max_{10\le \term{def:degree-action}{d}\le \term{def:points}{k}}\log\term{def:diam}{\diam}(\term{def:alternating}{\A_d}).
\]
\pstep The constant $\log 2$ is absorbed by $(\lb\term{def:points}{k})^2\ge1$, giving \eqref{eq:intro-reduction}.
\end{proof}

\begin{proof}[Proof of Theorem~\ref{th:bounds}]
\proofid{ps:th:bounds}
\pstep By Theorem~\ref{ext:bhk}, for $10\le\term{def:degree-action}{d}\le\term{def:points}{k}$
we have $\log\term{def:diam}{\diam}(\term{def:alternating}{\A_d})\le C\log d\le C\log k$.
The same upper bound holds for the empty maximum in \eqref{eq:intro-reduction}.
\pstep Corollary~\ref{cor:unrestricted-diameter} gives
$\log \term{def:hS}{h_S(k)}=O((\lb k)^2+\log k)=O((\log k)^2)$.
Lemma~\ref{lem:transfer} adds at most $O((\log k)^2)$ to this
bound for $\log \term{def:hT}{h_T(k)}$.
\end{proof}

\subsection{A common return for all transition tables}\label{s:return}

Two states merge precisely when their ordered pair reaches the diagonal.
A closed strongly connected component containing a distinct pair misses
the diagonal, since a merged pair can never split. This observation
will give the injectivity needed for Lemma~\ref{lem:transfer}.
\begin{symbols}
\sym{def:transition-table}{\Gamma}{input alphabet}
\sym{def:transition-table}{q}{number of states}
\sym{def:transition-table}{E}{state set}
\sym{def:empty-word}{\varepsilon}{empty word}
\sym{def:image-set}{EW}{image of $E$ under $W$}
\sym{def:return}{W}{common return}
\sym{def:stage}{\mathcal A}{current alphabet}
\sym{def:stage}{R}{current return prefix}
\sym{def:reach}{B_j(s)}{states reachable in at most $j$ moves}
\sym{def:stopped}{K,D}{alphabet size and $1/\rho$}
\sym{def:stopped}{\rho,\ell}{stopping probability and cutoff}
\sym{def:walk-law}{G_j(s,t)}{probability of stopping at $t$ by time $j$}
\sym{def:heavy}{H}{states with frequent returns}
\sym{def:move-list}{v_i}{word realizing a move}
\sym{def:move-list}{M}{length of the list of moves}
\sym{def:sweep}{F}{product of the list}
\sym{def:prefix-sweep}{U_i}{prefix through move $i$}
\sym{def:suffix-sweep}{V_i}{suffix after move $i$}
\sym{def:interleave}{C_W(u)}{interleaving of $u$ with $W$}
\sym{def:sweep-images}{S}{separated set in the successor graph}
\sym{def:sweep-images}{\widehat s}{point after the sweep prefix}
\end{symbols}

We write state maps in reading order, $\term{def:transformation}{p(uv)}=\term{def:transformation}{(pu)v}$.
\localterm{def:transition-table}{Transition table}Fix a $q$-element set $E$ and a finite alphabet $\Gamma$.
A transition table \cite{MPV} $\Gamma\to E^E$ extends to a homomorphism
$\Gamma^*\to E^E$ by composition in reading order.
\localterm{def:empty-word}{Empty word}Thus $p\varepsilon=p$ for the empty word.
\localterm{def:image-set}{Image of a word}Write $\term{def:transition-table}{E}W=\{pW:p\in \term{def:transition-table}{E}\}$ for the image of $W$.

\localterm{def:return}{Common return}A word $W\in\term{def:transition-table}{\Gamma}^+$ is a common return on $\term{def:transition-table}{q}$ states if, for
every \term{def:transition-table}{table} on $\term{def:transition-table}{q}$ states,
\[
 (\term{def:image-set}{EW})gW=\term{def:image-set}{EW}\qquad
 (g\in\term{def:transition-table}{\Gamma}\cup\{\term{def:empty-word}{\varepsilon}\}).
\]

Thus $gW$ permutes $EW$. To see how this condition arises, fix
a table and call $|EW|$ the \emph{rank} of $W$. Sauer and Stone
\cite{SauerStone} ask for one word attaining minimum rank on every
table. Such words enter the construction of identities by
P\"oschel et al.\ \cite{PSSSV,MPV}. If $W$ has minimum rank,
then $E(WgW)\subseteq EW$ and minimality forces equality.
For the substitution in Lemma~\ref{lem:transfer}, equality for these
particular extensions is all we need.

Howe et al.\ \cite[Proposition~4.5 and (4.3)]{HH} reach the same
permutation property on a modified pair of generators by minimizing
rank on each closed component. Here we work with the given letters
and pass to ordered pairs. We only have to prevent a pair of distinct
points in $EW$ from reaching the diagonal under $gW$.
This is the return-word approach of \cite[Section~2]{XRSep}.

For $q\ge2$ and $1\le|\Gamma|\le q^a$ with $a>0$ fixed we construct
a \term{def:return}{common return} of length $\exp(O_a((\log q)^2))$.
We work on all $(q^2)^{|\Gamma|q^2}$ tables $\Gamma\to V^V$ on a fixed
set $V$ of $q^2$ vertices. Eventually we take $V=E^2$.

Call a component closed if no move leaves it. We change the alphabet
in stages until any two distinct vertices of a strongly connected
component can reach one another in one move.

\localterm{def:stage}{Stage}A stage consists of a word
$R\in\term{def:transition-table}{\Gamma}^*$ and a finite alphabet $\mathcal A$
whose letters are labeled by words in $\Gamma^*$. Each $gR$ for
$g\in\Gamma\cup\{\term{def:empty-word}{\varepsilon}\}$ must occur as a label.
We start with $R=\varepsilon$ and one letter for each $g\in\Gamma\cup\{\varepsilon\}$.
The stage is the same for every table. We write letters by their labels,
allowing repetitions. The length $|v|_{\mathcal A}$ counts letters before
expansion into $\Gamma$, so even a letter labeled $\varepsilon$ costs one move.
\localterm{def:reach}{Reachable set}For the directed graph with edges $s\to sa$, $a\in\term{def:stage}{\mathcal A}$,
the ball \cite{BGDigraphs} reachable from $s$ in at most $j$ steps is
$B_j(s)=\{sv:v\in\term{def:stage}{\mathcal A}^{\le j}\}$.

In a periodic component, walks of one fixed length can miss a
vertex altogether. We sample several lengths, with a common finite
cutoff on every table. The cutoff will also enter the definition of
a frequent return.

\localterm{def:stopped}{Stopped walk}Write $K=|\term{def:stage}{\mathcal A}|$ and put
\[
 D=32768\term{def:transition-table}{q}^8 K^3,\qquad
 \rho=1/D,\qquad \ell=D^2.
\]
At each time $0,\ldots,\ell$ stop with probability $\rho$.
On continuing at a time $j<\ell$, take a uniform letter of
$\term{def:stage}{\mathcal A}$. All choices are independent.
Continuing at time $\ell$ gives no word. Thus a particular word of
$r\le\ell$ moves has probability $\rho((1-\rho)/K)^r$.
In the notation of Peres and Sousi \cite[p.~3 and \S5]{PSMix},
the number of moves is $Z_D-1$ with $Z_D$ geometric of mean $D$.
The shift allows the empty word. We discard draws with $Z_D-1>\ell$
without renormalizing the remaining probabilities.

We use the walk and width argument of \cite[Lemmas~2.4--2.6]{XRSep}
on the table of ordered pairs. We want one word to send every
starting vertex into a set of frequent returns. Other words in
the same list must connect nearby vertices of that set.

\localterm{def:walk-law}{Stopping probabilities}For $0\le j\le\term{def:stopped}{\ell}$
let $G_j(s,t)$ be the probability, starting at $s$, of stopping
at $t$ by time $j$. A draw giving no word contributes zero.
\localterm{def:heavy}{Frequent returns}On each table put
\[
 G=G_{\term{def:stopped}{\ell}},\qquad
 H=\{t:G(t,t)\ge 1/(8\term{def:transition-table}{q}^4)\}.
\]
\localterm{def:nearby}{Nearby points}Call an ordered pair $(s,t)\in \term{def:heavy}{H}^2$ nearby if
$\term{def:reach}{B_3(s)}\cap \term{def:reach}{B_3(t)}\ne\varnothing$.
\localterm{def:move-list}{Covering list}A list $(v_i)_{i=1}^M$ of words over
$\term{def:stage}{\mathcal A}$ covers a table if one $v_i$ sends
all of $V$ into $\term{def:heavy}{H}$ and for each \term{def:nearby}{nearby}
pair $(s,t)$ some $v_j$ sends $s$ to $t$.

\localterm{def:finite-cover}{Covering estimate}\emph{A covering estimate.}
We use the method of conditional expectations
\cite[Section~3.4]{Vadhan}. The quantity to decrease is the
number of requirements still unmet across \emph{all} tables.
Start with $J$ requirements. Once met, a requirement stays met.
After any choices so far, suppose we have a distribution on the next
choice that meets each outstanding requirement with probability at
least $\eta>0$. If $R$ remain, the expected number left after one
more choice is at most $(1-\eta)R$. Fix an outcome achieving this
bound or better. Repeating gives a list of $m$ choices with
\[
 \text{number of unmet requirements}\le J(1-\eta)^m\le Je^{-\eta m}.
\]
As soon as either bound is below one the list works. Different
requirements may use different positions. In particular, $J<2^b$
and $m\ge b/\eta$ suffice. The order of choices is the same as
in a universal traversal sequence \cite{OrbitAKLLR},
\cite[Example~3.8]{Vadhan}. Here we choose a list of words for
directed graphs, and a requirement may use any one word in the list.

\begin{lemma}[A common list of moves]\label{lem:common-list}
At each fixed \term{def:stage}{stage} one \term{def:move-list}{list} covers
all tables with
\[
 \term{def:move-list}{M}=16\term{def:transition-table}{q}^4
 \big((|\term{def:transition-table}{\Gamma}|+1)\term{def:transition-table}{q}^4+2\big),
 \qquad \max_i|\term{def:move-list}{v_i}|_{\term{def:stage}{\mathcal A}}
 \le\term{def:stopped}{\ell}.
\]
On each table, every $z\in\term{def:reach}{B_2(t)}$ with
$t\in\term{def:heavy}{H}$ has a path back to $t$.
\end{lemma}

\begin{proof}
\proofid{ps:lem:common-list}
\psetup Write $T_s$ for the event of reaching $s$ by time
$\term{def:stopped}{\ell}$ without having stopped earlier.
A visit at time zero counts. We first work on a single table,
using the same random word from all starting vertices.

\pstep At a first visit to $s$ at time $i$, the chance of
subsequently stopping at $t$, including a stop at the visit itself,
is $\term{def:walk-law}{G_{\ell-i}(s,t)}\le \term{def:walk-law}{G(s,t)}$. Splitting according to the time
of the first visit gives
\begin{equation}\label{eq:finite-hit}
\begin{aligned}
 \term{def:walk-law}{G(z,s)}&\le \Pr_z(T_s)\term{def:walk-law}{G(s,s)}\le \term{def:walk-law}{G(s,s)},\\
 \term{def:walk-law}{G(z,t)}&\le \Pr_z(T_s)\term{def:walk-law}{G(s,t)}+1-\Pr_z(T_s).
\end{aligned}
\end{equation}
For the first inequality a stop at $s$ requires a visit to $s$.
For the second we bound the contribution of paths missing $s$
by their entire probability.

\pstep A draw fails to produce a word with probability
$(1-\rho)^{\ell+1}\le e^{-D}<1/8$. By \eqref{eq:finite-hit},
the probability of producing a word $v$ that sends some starting
vertex outside $\term{def:heavy}{H}$ is at most
\[
 \sum_{s\in V}\sum_{t\notin H}\term{def:walk-law}{G(s,t)}
 \le |V|^2/(8q^4)=1/8.
\]
Thus a single word sends all of $V$ into $H$ with probability at least $3/4$.

\pstep Fix a path of $r\le3$ moves from $t$ to $z$. The probability
of taking at least $r$ moves is $p=(1-\rho)^r$. Given survival,
the prescribed prefix occurs with probability $K^{-r}$.
From its endpoint the remaining probability of stopping at $t$ is
$G_{\ell-r}(z,t)\le \term{def:walk-law}{G(z,t)}$. For every other prefix it is at most
$G(t,t)$ by \eqref{eq:finite-hit}. Hence
\[
 G(t,t)\le 1-p+p\big[G(t,t)-K^{-r}(G(t,t)-\term{def:walk-law}{G(z,t)})\big].
\]
Since $1-p\le3\rho$ and $p\ge1/2$, this gives
\begin{equation}\label{eq:def}
 0\le G(t,t)-\term{def:walk-law}{G(z,t)}\le K^r(1-p)/p
 \le 6K^3\rho\le 1/(512q^8).
\end{equation}
If $t\in H$, then $\term{def:walk-law}{G(z,t)}>0$. A word of positive probability
therefore gives the asserted return path, even for $z\in B_3(t)$.

\pstep For a \term{def:nearby}{nearby pair} $(s,t)$, take
$z\in B_3(s)\cap B_3(t)$. At the target $s$,
\eqref{eq:finite-hit} and \eqref{eq:def} give
\[
 1-\Pr_z(T_s)\le
 \frac{\term{def:walk-law}{G(s,s)}-\term{def:walk-law}{G(z,s)}}{\term{def:walk-law}{G(s,s)}}\le\frac1{64q^4}.
\]
At the target $t$ the same two estimates give
\[
 \term{def:walk-law}{G(s,t)}\ge \term{def:walk-law}{G(z,t)}-(1-\Pr_z(T_s))
 \ge\frac1{8q^4}-\frac1{512q^8}-\frac1{64q^4}
 \ge\frac1{16q^4}.
\]

\pstep Condition each draw on producing a word. All successes above
require a word, so their probabilities can only increase. The law on
words is common to all tables since the conditioning uses only the
stopping coins. Keep the sets $H$ defined before conditioning.
\pstep Count one inclusion requirement and at most $q^4$ transfer
requirements per table. Their total number $J$ satisfies
\[
 J\le(q^2)^{|\Gamma|q^2}(1+q^4)<2^b,\qquad
 b=(|\Gamma|+1)q^4+2.
\]
Each draw meets each fixed requirement with probability at least
$1/(16q^4)$. The \term{def:finite-cover}{covering estimate} gives
one list of $M=16q^4b$ words meeting them all. Only the cutoff
$\ell$ depends on the current alphabet size $K$.
\end{proof}

The sweep keeps track of pairs of vertices that cannot yet reach
one another in both directions in one move. At width one every
two distinct vertices of a component already have both edges.

\localterm{def:separated-set}{Separated set}In each strongly connected component $C$ form the undirected graph
on $C$ in which $s\ne t$ are adjacent when both $s\to t$ and $t\to s$
are edges. Call an independent set \cite{BGDigraphs} in this graph
\emph{separated}.
\localterm{def:width}{Width}The width is $\max_C\max\{|S|:S\subseteq C\text{ is separated}\}$.

\localterm{def:sweep}{Sweep}\localterm{def:prefix-sweep}{Sweep prefix}\localterm{def:suffix-sweep}{Sweep suffix}Split the product of the list in Lemma~\ref{lem:common-list}
after its $i$th factor, with empty products equal to $\term{def:empty-word}{\varepsilon}$.
\[
 F=\term{def:move-list}{v_1}\cdots \term{def:move-list}{v_M}=U_iV_i,\qquad
 U_i=\term{def:move-list}{v_1}\cdots \term{def:move-list}{v_i},\qquad V_i=\term{def:move-list}{v_{i+1}}\cdots \term{def:move-list}{v_M}\quad(0\le i\le \term{def:move-list}{M}).
\]
\localterm{def:update}{Next stage}To pass from $(\term{def:stage}{R},\term{def:stage}{\mathcal A})$ to $(\term{def:stage}{R}',\term{def:stage}{\mathcal A}')$, take
$R'=\term{def:stage}{R}\term{def:sweep}{F}^{\term{def:transition-table}{q}^2}$ and
\[
 \mathcal A'=\{gR':g\in\term{def:transition-table}{\Gamma}\cup\{\term{def:empty-word}{\varepsilon}\}\}\cup
 \{\term{def:prefix-sweep}{U_i}\term{def:move-list}{v_j}\term{def:suffix-sweep}{V_i}\term{def:sweep}{F}^b:
 0\le i\le \term{def:move-list}{M},\ 1\le j\le \term{def:move-list}{M},\ \term{def:transition-table}{q}^2\le b<2\term{def:transition-table}{q}^2\}.
\]

\begin{lemma}[Halving the width]\label{lem:width}
On each table, if the new \term{def:width}{width} is at least two, it is at most
half the \term{def:width}{old width}.
\end{lemma}
\begin{proof}
\proofid{ps:lem:width}
\psetup \localterm{def:sweep-images}{Images in the sweep}For a \term{def:separated-set}{separated set} $\term{def:sweep-images}{S}$ attaining the new width $|\term{def:sweep-images}{S}|\ge2$,
use the \term{def:move-list}{covering list} of Lemma~\ref{lem:common-list} to choose $i$ with $V\term{def:move-list}{v_i}\subseteq \term{def:heavy}{H}$ and put $\term{def:sweep-images}{\widehat s}=s\term{def:prefix-sweep}{U_i}$ for $s\in \term{def:sweep-images}{S}$.
\pstep Each $s\in\term{def:sweep-images}{S}$ has an incoming edge in its nonsingleton new component, and every edge ends in $\term{def:sweep}{F}^{\term{def:transition-table}{q}^2}$, so $s$ lies on an $\term{def:sweep}{F}$-cycle of length at most $|V|=\term{def:transition-table}{q}^2$.
\pstep New edges are old paths, and
\[
 s\xrightarrow{\term{def:prefix-sweep}{U_i}}\term{def:sweep-images}{\widehat s}=(s\term{def:prefix-sweep}{U_{i-1}})\term{def:move-list}{v_i}\in \term{def:heavy}{H},
 \qquad \term{def:sweep-images}{\widehat s}\xrightarrow{\term{def:suffix-sweep}{V_i}}s\term{def:sweep}{F}\xrightarrow{\text{power of }\term{def:sweep}{F}}s,
\]
so all images lie in the same old component.
\pstep Suppose $\term{def:reach}{B_3(\widehat s)}\cap \term{def:reach}{B_3(\widehat t)}\ne\varnothing$ for distinct
$s,t\in \term{def:sweep-images}{S}$.
\begin{enumerate}
\item Choose $\term{def:move-list}{v_j}$ with $\term{def:sweep-images}{\widehat s} \term{def:move-list}{v_j}=\term{def:sweep-images}{\widehat t}$ from the \term{def:move-list}{covering list} and $\term{def:transition-table}{q}^2\le b<2\term{def:transition-table}{q}^2$
with $t\term{def:sweep}{F}^{b+1}=t$, possible since $\term{def:transition-table}{q}^2$ consecutive integers include a multiple of the period of $t$.
\item The successor edge from $s$ then satisfies
\[
\begin{aligned}
  s(\term{def:prefix-sweep}{U_i}\term{def:move-list}{v_j}\term{def:suffix-sweep}{V_i} \term{def:sweep}{F}^b)&=\term{def:sweep-images}{\widehat s} \term{def:move-list}{v_j}\term{def:suffix-sweep}{V_i} \term{def:sweep}{F}^b\\
  &=\term{def:sweep-images}{\widehat t} \term{def:suffix-sweep}{V_i} \term{def:sweep}{F}^b=t\term{def:sweep}{F}^{b+1}=t.
\end{aligned}
\]
\item Choosing $j,b$ anew with $s,t$ exchanged gives the reverse edge, contradicting separation.
\end{enumerate}
\pstep For each $s\in\term{def:sweep-images}{S}$ take a shortest old path from $\term{def:sweep-images}{\widehat s}$ to another image $\term{def:sweep-images}{\widehat t}$, of length at least four by disjointness, so its second move ends at $z_s\in \term{def:reach}{B_2(\widehat s)}\setminus \term{def:reach}{B_1(\widehat s)}$ in the same component.
\pstep The set $\bigcup_{s\in \term{def:sweep-images}{S}}\{\term{def:sweep-images}{\widehat s},z_s\}$ has $2|\term{def:sweep-images}{S}|$ points and
is \term{def:separated-set}{separated} in the old component.
\begin{itemize}
\item Within a pair, $z_s\notin \term{def:reach}{B_1(\widehat s)}$ rules out $\term{def:sweep-images}{\widehat s}\to z_s$.
\item Between different pairs an edge would end in $\term{def:reach}{B_3(\widehat s)}\cap \term{def:reach}{B_3(\widehat
t)}=\varnothing$.\qedhere
\end{itemize}
\end{proof}

\begin{lemma}[Complete components after the sweeps]\label{lem:complete-components}
There is one sequence of $\lceil2\lb \term{def:transition-table}{q}\rceil$
\term{def:update}{updates} after which, on every table, each ordered pair
of distinct vertices in a common strongly connected component is joined
by an edge.
\end{lemma}
\begin{proof}
\proofid{ps:lem:complete-components}
\pstep Every new letter expands over $\term{def:stage}{\mathcal A}$ since $g\term{def:update}{R^\prime}=(g\term{def:stage}{R})\term{def:sweep}{F}^{\term{def:transition-table}{q}^2}$ and the other letters are products of pieces of the sweep.
\pstep Lemma~\ref{lem:common-list} supplies the next sweep with $\term{def:move-list}{M}$ polynomial in $\term{def:transition-table}{q},|\term{def:transition-table}{\Gamma}|$, so
\[
 |\term{def:update}{\mathcal A^\prime}|\le|\term{def:transition-table}{\Gamma}|+1+(\term{def:move-list}{M}+1)\term{def:move-list}{M} \term{def:transition-table}{q}^2
\]
independently of the previous alphabet size. In particular the
cutoff $\term{def:stopped}{\ell}$ stays polynomial in $q,|\Gamma|$.
Choose each new list using the current alphabet, before fixing a table.
\pstep Fix any table. If two distinct vertices of a final component
lack an edge in one direction, they form a \term{def:separated-set}{separated pair}.
Applying Lemma~\ref{lem:width} backwards, the initial width is at least
$2\cdot 2^{\lceil2\lb q\rceil}>q^2$, which exceeds the number of vertices.
\end{proof}

\localterm{def:interleave}{Interleaving code}For $\term{def:word-length}{u}=a_1\cdots a_j$ insert the fixed word $\term{def:return}{W}$ at every boundary,
including both ends, to obtain $C_{\term{def:return}{W}}(\term{def:word-length}{u})=\term{def:return}{W} a_1 \term{def:return}{W}\cdots a_j \term{def:return}{W}$.

\begin{proof}[Proof of Lemma~\ref{lem:transfer}]
\proofid{ps:lem:transfer}
\psetup For the final pair $(\term{def:stage}{R},\term{def:stage}{\mathcal A})$ of
Lemma~\ref{lem:complete-components}, use the diagonal action $(s,t)g=(sg,tg)$
on $\term{def:transition-table}{E}^2$. Take one more \term{def:move-list}{covering list} from
Lemma~\ref{lem:common-list}, with \term{def:sweep}{sweep} $\term{def:sweep}{F}=\term{def:move-list}{v_1}\cdots \term{def:move-list}{v_M}$.
Fix $a_0\in\term{def:transition-table}{\Gamma}$ and put $B=\term{def:sweep}{F}(a_0\term{def:stage}{R})$, $\term{def:return}{W}=\term{def:stage}{R}B$.
At each stage put $L=\max_{a\in\term{def:stage}{\mathcal A}}|a|$ in
$\term{def:transition-table}{\Gamma}$ letters and use that stage's cutoff
$\term{def:stopped}{\ell}$.
For $\term{def:transition-table}{q}=\term{def:points}{k}$, $\term{def:transition-table}{\Gamma}=\{\term{def:word-length}{x},\term{def:word-length}{y}\}$, choose an identity $\term{def:identity}{u=v}$ in $\term{def:symmetric}{\Sym_k}$
of length $\term{def:hS}{m}=\term{def:hS}{h_S(k)}$ by Lemma~\ref{lem:identity-minima}.
\pstep Every component meeting $\term{def:heavy}{H}$ is closed.
Indeed, suppose an edge leaves the component of $t\in H$.
By Lemma~\ref{lem:complete-components}, its tail is either $t$ or
one move from $t$. Its head is therefore in $\term{def:reach}{B_2(t)}$.
The path back to $t$ given by Lemma~\ref{lem:common-list}
contradicts the choice of the edge.

\pstep On each table some $\term{def:move-list}{v_i}$ sends every
vertex into $H$. The rest of the sweep and the last move $a_0R$
stay in those closed components. This argument works after any
prefix, in particular after $R$.

\pstep The sweep has length at most $M\ell L$. A new letter
$gR'$ uses the old letter $gR$ and $q^2$ sweeps. A letter
$U_i v_j V_i F^b$ uses $M+1+bM\le 2q^2M+1$ list entries.
Hence the \term{def:update}{update rule} gives
\[
 L'\le [1+(2q^2M+1)\ell]L\le(q+|\Gamma|)^{O(1)}L .
\]
Here the polynomial is the same at every stage by
Lemmas~\ref{lem:common-list} and~\ref{lem:complete-components}.
Starting with $L=1$ and using $|R|,|a_0R|\le L$ at the final stage gives
\[
 1\le|\term{def:return}{W}|\le (2+M\ell)L_{\rm final}
 \le(q+|\Gamma|)^{O(1+\lceil2\lb q\rceil)}
 =\exp(O_a((\log q)^2)).
\]
\pstep For each table on $\term{def:transition-table}{E}$, every pair in $(\term{def:image-set}{EW})^2=(\term{def:transition-table}{E}^2)\term{def:stage}{R}\term{ps:lem:transfer}{B}$ ends in a closed component, so $g\term{def:return}{W}$ permutes $\term{def:image-set}{EW}$ for all $g\in\term{def:transition-table}{\Gamma}\cup\{\term{def:empty-word}{\varepsilon}\}$.
\begin{itemize}
\item The diagonal is forward invariant, so no closed component containing an off-diagonal pair can meet it.
\item The word $g\term{def:return}{W}=(g\term{def:stage}{R})\term{ps:lem:transfer}{B}$ is a path over $\term{def:stage}{\mathcal A}$, hence injective on $\term{def:image-set}{EW}$, and its suffix $\term{def:return}{W}$ sends all outputs into $\term{def:image-set}{EW}$.
\end{itemize}
\pstep In the binary case the permutations $\term{def:word-length}{x}\term{def:return}{W},\term{def:word-length}{y}\term{def:return}{W}$ of $\term{def:image-set}{EW}$ extend by fixed points to $\term{def:points}{k}$
points, whence for every $p\in \term{def:transition-table}{E}$
\[
\begin{aligned}
  p\term{def:interleave}{C_W(u)}&=(p\term{def:return}{W})\term{def:word-length}{u}(\term{def:word-length}{x}\term{def:return}{W},\term{def:word-length}{y}\term{def:return}{W})\\
  &=(p\term{def:return}{W})\term{def:word-length}{v}(\term{def:word-length}{x}\term{def:return}{W},\term{def:word-length}{y}\term{def:return}{W})=p \term{def:interleave}{C_W(v)}.
\end{aligned}
\]
\pstep Reading positions $j(|\term{def:return}{W}|+1)$, $1\le j\le \term{def:hS}{m}$, recovers $\term{def:word-length}{u}$ from
$\term{def:interleave}{C_W(u)}$, so $\term{def:interleave}{C_W(u)}\ne \term{def:interleave}{C_W(v)}$.
\pstep Counting the inserted copies of $\term{def:return}{W}$ proves \eqref{eq:transfer} since
\[
\begin{aligned}
  \term{def:hT}{h_T(k)}&\le \term{def:hS}{m}+(\term{def:hS}{m}+1)|\term{def:return}{W}|\\
  &\le \term{def:hS}{h_S(k)}(2|\term{def:return}{W}|+1)\le \term{def:hS}{h_S(k)}\exp(O((\log \term{def:points}{k})^2)).
\end{aligned}\qedhere
\]
\end{proof}

\clearpage
\section{Constructing words in finite groups}\label{sec:group-words}

We need a single word that works for many assignments of its letters.
There are two difficulties. A change that produces the desired value in
one simple group can also affect another. \focusresult{lem:direct}
uses commutators to isolate one coordinate of a direct product at a
time. The resulting words may contain inverses. To remove these,
\focusresult{lem:merge-inv} combines proposed positive spellings
even when different proposals work on different inputs.

\Needspace{12\baselineskip}
\subsection{Sampling and prescribing group elements}\label{sec:chain}

A random word can be useful even before its distribution is close
to uniform. For example, to generate a normal subgroup we need
conjugates outside the subgroup generated so far.
Lemma~\ref{lem:escape} bounds the probability of finding one using
only the effect of prefixing a single letter on the distribution.
When a diameter bound is available, Corollary~\ref{cor:walk-uniform}
turns the same estimate into approximate uniformity.

\begin{symbols}
\sym{def:points}{k}{degree bound}
\sym{def:aut}{\Aut(G)}{automorphism group}
\sym{def:inner}{\Inn(G)}{inner automorphism group}
\sym{def:outer-auto}{\Out(G)}{outer automorphism group}
\sym{def:derived-subgroup}{G'}{derived subgroup}
\sym{def:conjugation}{\Ad_x}{conjugation by $x$}
\sym{def:commutator}{[x,y]}{commutator}
\sym{def:escape-data}{P}{random word in the escape experiment}
\sym{def:escape-data}{Z}{fixed left multiplier}
\sym{def:escape-data}{U}{subgroup in the escape experiment}
\sym{def:escape-data}{w}{element to be conjugated}
\sym{def:walk-size}{a}{size of the generating list in the walk}
\sym{def:walk-size}{B}{log order bound in the walk}
\sym{def:near-invariance}{\delta}{translation tolerance}
\sym{def:law}{\|p-q\|_{\rm TV}}{total variation distance}
\sym{def:walk-energy}{E(p)}{sum of the quadratic penalties at all scales}
\sym{def:ord}{\ord(x)}{order of an element}
\sym{def:product-list}{T_i}{simple group at coordinate $i$}
\sym{def:product-list}{X}{ordered list in a direct product}
\sym{def:product-list}{b}{number of coordinates in a product}
\sym{def:signed-diam}{d}{bound on the projected signed diameters}
\sym{def:bit}{u}{cost of realizing an input bit}
\sym{def:circuit-depth}{a}{depth in the circuit bound}
\sym{def:window-generation}{\ell}{length of a generating window}
\sym{def:window-generation}{D}{diameter bound within a window}
\sym{def:slot-product}{S_i}{allowed elements at position $i$}
\end{symbols}

\subsubsection{Group notation and random words}

For $\term{def:points}{k}\ge2$ we seek distinct words agreeing under all
\term{def:actions}{permutation assignments} of the two original letters
on at most $\term{def:points}{k}$ points. After relabeling and adjoining fixed points,
there are at most $(\term{def:points}{k}!)^2$ assignments to test, also for any alphabet
of fixed binary words. We may round $\term{def:points}{k}$ up to a power of two and
use $\term{def:points}{k}!\le2^{\term{def:points}{k}^2}$.

\localterm{def:ord}{Element order}For $x$ in a finite group $G$, the order of $x$ is $\ord(x)=\min\{n\ge1:x^n=1\}$.
\localterm{def:exponent}{Group exponent}The exponent \cite[Chapters~1--2]{MilneGT} of $G$ is $\operatorname{lcm}_{x\in G}\term{def:ord}{\ord(x)}$, the least $m\ge1$ with $x^m=1$ for all $x\in G$.

\localterm{def:aut}{Automorphism group}The automorphism group $\Aut(G)$ consists of the bijective homomorphisms $G\to G$ under composition.
\localterm{def:conjugation}{Conjugation}We compose from right to left and write $\Ad_x(y)=xyx^{-1}$ for conjugation by $x$.
\localterm{def:inner}{Inner automorphisms}These automorphisms form the normal subgroup $\Inn(G)=\{\term{def:conjugation}{\Ad_x}:x\in G\}$ of inner automorphisms.
\localterm{def:outer-auto}{Outer automorphism group}The outer automorphism group \cite[Chapter~3]{MilneGT} is $\Out(G)=\term{def:aut}{\Aut(G)}/\term{def:inner}{\Inn(G)}$.

\begin{definition}[Group section~\defcite{HallSection}{p.~449}]\label{def:groups}
A group $T$ is a section of $G$ if $T\cong U/N$ for some $N\trianglelefteq U\le G$.
\end{definition}

\begin{definition}[Subnormal subgroup~\defcite{DM}{Section~4.4}]\label{def:epoch-subnormal}
A subgroup $K\le U$ is subnormal in $U$ if $K=K_0\trianglelefteq K_1\trianglelefteq\cdots\trianglelefteq K_m=U$ for some $m\ge0$.
\end{definition}

\begin{definition}[Commutator~\defcite{MilneGT}{p.~91}]\label{def:commutator}
We take $[x,y]=xyx^{-1}y^{-1}$, so $[x,y]=1$ precisely when $xy=yx$.
\end{definition}

\localterm{def:derived-subgroup}{Derived subgroup}The derived subgroup of $G$ is $G'=\langle \term{def:commutator}{[x,y]}:x,y\in G\rangle$.
\localterm{def:soluble}{Soluble group}The \term{def:derived-subgroup}{derived series} \cite[Chapter~6]{MilneGT} is $G^{(0)}=G$, $G^{(i+1)}=(G^{(i)})'$. A group is soluble if $G^{(i)}=1$ for some $i$.
\localterm{def:radical}{Soluble radical}The soluble radical \cite[Section~5]{EMST} of a finite group is its largest \term{def:soluble}{soluble} normal subgroup.

\begin{definition}[Signed word\defcompare{ST}{Section~1}]\label{def:word}
A signed word on an alphabet $X$ is a string in
$(X\sqcup X^{-1})^*$, where $X^{-1}$ is a formal copy of $X$.
Under an assignment $x\mapsto g_x$ the symbol $x^{-1}$ has value $g_x^{-1}$.
We count all occurrences before cancellation, so $xx^{-1}$ has length two.
\end{definition}

\localterm{def:positive-word}{Positive word}A positive word \cite{XR} belongs to $\term{def:word}{X}^*$, so it has no inverse letters. Unless specified otherwise, we allow the empty word in both conventions.

The random words below are lists of positions in an ordered generating
list. We choose the distribution before we know which group elements
occupy those positions.

\localterm{def:law}{Total variation}For probability laws $p,q$ on a finite set, the total variation distance \cite[p.~1]{CanonneTV} is $\|p-q\|_{\rm TV}=\tfrac12\sum_i|p_i-q_i|$.
\begin{definition}[Translation tolerance]\label{def:near-invariance}
For a random word with value distribution $\mu$, write $(s\mu)(g)=\mu(s^{-1}g)$. The word has tolerance $\delta$ on a generating list $S$ if $\max_{s\in S}\term{def:law}{\|s\mu-\mu\|_{\rm TV}}\le\delta$.
\end{definition}

\localterm{def:walk-size}{Bounded generating list}For $a\ge1$ and $B\ge0$, call a generating list $(a,B)$-bounded if it has $a$ entries and generates a group of order at most $2^B$.

How much can the endpoint of a walk tell us about its first
step? Benjamini et al.\ \cite[Lemma~7 and Theorem~8]{BDKY}
compare conditional endpoint laws by means of entropy. Here the
laws conditional on the first index are the translates $s_i\mu_t$.
Allowing the identity as a step puts $\mu_t$ itself among them.
We bound their separation by the decrease of a sum of convex
functions, one at each dyadic scale. Averaging over the stopping
time then gives one distribution of words for every list of the
prescribed size.

\begin{lemma}[Short random positive words]\label{lem:walk}
For $0<\term{def:near-invariance}{\delta}<1$ there is one distribution
on \term{def:positive-word}{positive words} of length less than
$8(\term{def:walk-size}{a}+1)(\term{def:walk-size}{B}+1)\delta^{-2}$
with \term{def:near-invariance}{tolerance $\delta$} on every
\term{def:walk-size}{$(a,B)$-bounded generating list}.
\end{lemma}
\begin{proof}
\proofid{ps:lem:walk}
\psetup Put $N=\lceil6(a+1)(B+1)\delta^{-2}\rceil$. Draw $t$ uniformly
from $0,\ldots,N-1$, then draw $t$ independent uniform indices from
$\{0,\ldots,a\}$ and delete the zeros. This gives a distribution on
words of length at most $N-1$ before any group is chosen.
Now fix an $(a,B)$-bounded list $s_1,\ldots,s_a$ generating $G$ and put $s_0=1$. Let $\mu_t$ be the
value law after $t$ draws. Conditioning on the first index gives
\[
 \mu_{t+1}=\frac{1}{a+1}\sum_{i=0}^a s_i\mu_t,\qquad
 \mu=\frac1N\sum_{t<N}\mu_t
\]
where $\mu$ is the value law of our random word.

\pstep \localterm{def:walk-energy}{Quadratic penalties}For
$\mathcal H=\{2^{-j}:0\le j\le\lfloor B\rfloor,\ j\in\mathbb Z\}$ put
\[
 \phi_h(x)=
 \begin{cases}
    x^2/h & 0\le x\le h,\\
    2x-h & x\ge h,
 \end{cases}
 \qquad E(p)=\sum_{g\in G}\sum_{h\in\mathcal H}\phi_h(p(g)).
\]
Each $\phi_h$ is convex since the linear part continues the quadratic
along its tangent. As $0\le\phi_h(x)\le2x$, we have $0\le \term{def:walk-energy}{E(p)}\le2(B+1)$
for every probability law $p$. Translation permutes the summands.

\pstep Fix a generator $s=s_i$ with $i>0$. At $g\in G$ put
$x_g=\mu_t(g)$ and $y_g=(s\mu_t)(g)$. Let $h_g$ be the smallest
scale in $\mathcal H$ at least $\max(x_g,y_g)$. Either it is the bottom
scale or $h_g/2<\max(x_g,y_g)$. Thus
\[
 \sum_g h_g\le |G|2^{-\lfloor B\rfloor}+2\sum_g(x_g+y_g)\le6.
\]
\pstep At each $g$ first average slots $0$ and $i$ with each other,
then average all $a+1$ slots. Both operations decrease or preserve the
sum of the penalties over the slots. At scale $h_g$ the first operation
decreases it by exactly
\[
 \phi_{h_g}(x_g)+\phi_{h_g}(y_g)-2\phi_{h_g}((x_g+y_g)/2)
 =\frac{(x_g-y_g)^2}{2h_g}.
\]
The slots are distinct even if $s_i=1$. Summing over $g$ and applying
Cauchy--Schwarz gives
\[
 \begin{aligned}
  \sum_g\frac{(x_g-y_g)^2}{2h_g}
    &\le(a+1)\big(\term{def:walk-energy}{E(\mu_t)}-\term{def:walk-energy}{E(\mu_{t+1})}\big),\\
  4\term{def:law}{\|s\mu_t-\mu_t\|_{\rm TV}^2}
    &\le\Big(\sum_g h_g\Big)\sum_g\frac{(x_g-y_g)^2}{h_g}
     \le12(a+1)\big(\term{def:walk-energy}{E(\mu_t)}-\term{def:walk-energy}{E(\mu_{t+1})}\big).
 \end{aligned}
\]
\pstep Averaging over time and telescoping now give, for every generator $s$,
\[
 \term{def:law}{\|s\mu-\mu\|_{\rm TV}^2}
 \le\frac1N\sum_{t<N}\|s\mu_t-\mu_t\|_{\rm TV}^2
 \le\frac{3(a+1)\term{def:walk-energy}{E(\mu_0)}}{N}
 \le\delta^2.\qedhere
\]
\end{proof}

A diameter estimate upgrades the preceding conclusion to
approximate uniformity by the translation argument in
\cite[Lemma~5.3]{XRSep}. When we only need to escape a subgroup,
we can avoid paying for the diameter.

\begin{corollary}[Approximation to uniform measure]\label{cor:walk-uniform}
A law of \term{def:near-invariance}{tolerance $\delta$} for a list
of \term{def:signed-diam}{signed diameter $d$} is within $\term{def:signed-diam}{d}\term{def:near-invariance}{\delta}$
of uniform in \term{def:law}{total variation}.
\end{corollary}
\begin{proof}
\proofid{ps:cor:walk-uniform}
\psetup Let $\term{def:near-invariance}{\mu}$ have \term{def:near-invariance}{tolerance} $\term{def:near-invariance}{\delta}$ on the generating list and let $\lambda$ be the uniform law on $G$.
\pstep Since $\term{def:law}{\|s^{-1}\mu-\mu\|_{\rm TV}}=\term{def:law}{\|s\mu-\mu\|_{\rm TV}}$, the triangle inequality along any \term{def:word}{signed word} of length $\le \term{def:signed-diam}{d}$ gives $\term{def:law}{\|g\mu-\mu\|_{\rm TV}}\le \term{def:signed-diam}{d}\term{def:near-invariance}{\delta}$.
\pstep Averaging the translates $g\term{def:near-invariance}{\mu}$ gives $\lambda$, so
\[
  \term{def:law}{\|\mu-\lambda\|_{\rm TV}}\le |G|^{-1}\sum_{g\in G}\term{def:law}{\|g\mu-\mu\|_{\rm TV}}\le \term{def:signed-diam}{d}\term{def:near-invariance}{\delta}.\qedhere
\]
\end{proof}

\localterm{def:escape-data}{Escape experiment}Let $\Gamma$ be any finite group of order at most $2^{\term{def:walk-size}{B}}$ for an integer $\term{def:walk-size}{B}\ge1$.
Fix a generating list of $\Gamma$, elements $w,Z\in\Gamma$ and a subgroup
$U\le\Gamma$ with $gwg^{-1}\notin U$ for some $g\in\Gamma$.
Use a random word $P$ of \term{def:near-invariance}{tolerance}
$\term{def:near-invariance}{\delta}=1/(4(\term{def:walk-size}{B}+1)^2)$ on the list, as supplied by Lemma~\ref{lem:walk}.

\begin{lemma}[Escaping a proper subgroup]\label{lem:escape}
In the \term{def:escape-data}{escape experiment},
\[
 \Pr\big((\term{def:escape-data}{Z}\term{def:escape-data}{P})\term{def:escape-data}{w}
       (\term{def:escape-data}{Z}\term{def:escape-data}{P})^{-1}\notin \term{def:escape-data}{U}\big)\ge \frac1{2(\term{def:walk-size}{B}+1)}.
\]
\end{lemma}
\begin{proof}
\proofid{ps:lem:escape}
\psetup For a list $\mathcal L$ of words containing the empty word, write $I=\bigcap_{b\in\mathcal L}b^{-1}\term{def:escape-data}{U} b$. Initially $\mathcal L=\{1\}$.
\pstep Replace $\term{def:escape-data}{U}$ by $\term{def:escape-data}{Z}^{-1}\term{def:escape-data}{U}\term{def:escape-data}{Z}$ since $(\term{def:escape-data}{Z}^{-1}g)\term{def:escape-data}{w}(\term{def:escape-data}{Z}^{-1}g)^{-1}\notin \term{def:escape-data}{Z}^{-1}\term{def:escape-data}{U}\term{def:escape-data}{Z}$ for the original witness $g$, reducing to $\term{def:escape-data}{Z}=1$.
\pstep Construct a normal intersection $I$ of conjugates of $\term{def:escape-data}{U}$ by repeating the following rule.
\begin{enumerate}
\item Unless $I$ is normal, finiteness gives a generator $s$ and $b\in\mathcal L$ with $sIs^{-1}\nsubseteq b^{-1}\term{def:escape-data}{U}b$.
\item Adjoining $bs$ replaces $I$ by
\[
  I'=I\cap(bs)^{-1}\term{def:escape-data}{U}(bs)\lneq I,\qquad |I'|\le |I|/2.
\]
\end{enumerate}
\pstep Since $|\term{def:escape-data}{\Gamma}|\le2^{\term{def:walk-size}{B}}$, at most $\term{def:walk-size}{B}$ cuts give a normal $I\le \term{def:escape-data}{U}$ with $|\mathcal L|\le \term{def:walk-size}{B}+1$ and $|b|\le \term{def:walk-size}{B}$ for all $b\in\mathcal L$.
\pstep Normality excludes every conjugate of $\term{def:escape-data}{w}$ from $I$, so for each $\term{def:escape-data}{P}$ some $b\in\mathcal L$ satisfies $(b\term{def:escape-data}{P})\term{def:escape-data}{w}(b\term{def:escape-data}{P})^{-1}\notin \term{def:escape-data}{U}$.
\pstep Averaging over $\mathcal L$ and using the triangle inequality for the \term{def:near-invariance}{tolerance} gives
\[
 \begin{aligned}
  \Pr(\term{def:escape-data}{P}\term{def:escape-data}{w}\term{def:escape-data}{P}^{-1}\notin \term{def:escape-data}{U})
  &\ge\frac1{|\mathcal L|}\sum_{b\in\mathcal L}
     \Pr((b\term{def:escape-data}{P})\term{def:escape-data}{w}(b\term{def:escape-data}{P})^{-1}\notin \term{def:escape-data}{U})-\term{def:walk-size}{B}\term{def:near-invariance}{\delta}\\
  &\ge\frac1{\term{def:walk-size}{B}+1}-\frac{\term{def:walk-size}{B}}{4(\term{def:walk-size}{B}+1)^2}\ge\frac1{2(\term{def:walk-size}{B}+1)}.
 \end{aligned}\qedhere
\]
\end{proof}

\Needspace{11\baselineskip}
\subsubsection{Words in simple groups}\label{sec:tools}

All size estimates have absolute constants. All choices of
words are existential and may depend on the stated bounds.
The groups and lists here are finite.

For finite nonabelian simple groups we use
Theorems~\ref{ext:two}--\ref{ext:schreier} of Appendix~\ref{app:inputs}.
The first length estimate uses products of a single conjugacy class.
\begin{lemma}[Width of a conjugacy class]\label{lem:class-width}
For every nonidentity class $C=\{\term{def:conjugation}{\Ad_g}(x):g\in T\}$ of a nonabelian finite simple group $T$ there is an integer $m$ with
\begin{equation}\label{eq:normal-width}
 T=C^m,\qquad m\le C_0\log |T|
\end{equation}
for an absolute constant $C_0$.
\end{lemma}
\begin{proof}
\proofid{ps:lem:class-width}
\pstep The identity $\term{def:conjugation}{\Ad_h}(C)=C$ makes $C$ a normal subset, with $|C|\ge2$ since $Z(T)=1$.
\pstep Theorem~\ref{ext:width} gives $\term{ext:width}{C^m}=T$ for
$m=\lceil c\log|T|/\log|C|\rceil\le(c+1)\log|T|/\log 2$.
\end{proof}

\localterm{def:product-list}{Independent generating lists}Let $X$ be an ordered list in $\prod_{i=1}^b T_i$ with $b\ge1$ and all $T_i$ nonabelian simple. Call the projected lists independent if each generates its factor and no isomorphism $T_i\to T_j$ for $i\ne j$ carries the $i$th list to the $j$th entry by entry. For copies of one simple group this is Hall's condition of distinct automorphism orbits \cite{HallEuler}.

The length problem is to act in one coordinate while fixing
all the others. We use the commutator construction of Babai and
Seress \cite[Lemma~5.4]{BSdiam}, as in Helfgott
\cite[Lemmas~4.9 and~4.13]{HelfgottGrowth}. Two costs enter separately.
A Schreier generator separates two coordinates, and conjugacy-class
width lets us prescribe the surviving value. This keeps the cost
linear in the largest individual diameter.

\begin{lemma}[Short words in a direct product]\label{lem:direct}
If the projections of an \term{def:product-list}{independent list}
have \term{def:signed-diam}{signed diameter} at most $\term{def:signed-diam}{d}$,
every tuple has a \term{def:word}{signed spelling} of length
\[
        O\!\left(\term{def:product-list}{b}^3(\term{def:signed-diam}{d}+1)\max_i\lb|\term{def:product-list}{T_i}|\right).
\]
\end{lemma}
\begin{proof}
\proofid{ps:lem:direct}
\psetup Fix a coordinate $i$ and write $a(j)$ for the projection of a word $a$ to $\term{def:product-list}{T_j}$. For each $j\ne i$ and $t\in \term{def:product-list}{T_j}$, choose by the diameter hypothesis a word $w_t$ of length at most $\term{def:signed-diam}{d}$ projecting to $t$, with $w_1$ empty. In a tree of separating words let $u_m$ bound the word length at height $m$ above the leaves.
\pstep To isolate $i$, first separate $\term{def:product-list}{T_i}$ from each $\term{def:product-list}{T_j}$ with $j\ne i$.
\begin{enumerate}
\item The Schreier generators \cite[Lemma~3.8]{HS} $w_t a w_{t a(j)}^{-1}$ for $a\in \term{def:product-list}{X}^{\pm1}$ vanish at $j$ and have length $\le2\term{def:signed-diam}{d}+1$.
\item If all vanished at $i$ then $w_{t a(j)}(i)=w_t(i)a(i)$ for every $t,a$.
\end{enumerate}
\pstep Iteration along any signed word $v$ would give $w_{t v(j)}(i)=w_t(i)v(i)$, making $t\mapsto w_t(i)$ an epimorphism $\term{def:product-list}{T_j}\to \term{def:product-list}{T_i}$ since both lists generate, hence an isomorphism by simplicity, contradicting \term{def:product-list}{independence}.
\pstep Construct a word nontrivial only at $i$.
\begin{itemize}
\item For $\term{def:product-list}{b}=1$ use
a nontrivial letter.
\item For $\term{def:product-list}{b}>1$ use a balanced \term{def:commutator}{commutator} tree on the $\term{def:product-list}{b}-1$ separating words, repeating leaves to complete the tree.
\end{itemize}
\pstep Combine child values $x,y\ne1$ at $i$ while preserving zeros elsewhere.
\begin{enumerate}
\item Since the conjugates of $y$ generate $\term{def:product-list}{T_i}$ and $Z(\term{def:product-list}{T_i})=1$, choose $g\in \term{def:product-list}{T_i}$ with $\term{def:commutator}{[x,gyg^{-1}]}\ne1$ and spell $g$ at cost $\le \term{def:signed-diam}{d}$.
\item Replace the two child words by the corresponding \term{def:commutator}{commutator}, which vanishes wherever either child does because $\term{def:commutator}{[x,1]}=\term{def:commutator}{[1,x]}=1$.
\end{enumerate}
\pstep The depth bound and length recurrence give
\[
  u_{m+1}\le4u_m+4\term{def:signed-diam}{d},\quad u_0\le2\term{def:signed-diam}{d}+1,\quad u_{\lceil\lb(\term{def:product-list}{b}-1)\rceil}=O(\term{def:product-list}{b}^2(\term{def:signed-diam}{d}+1))\quad(\term{def:product-list}{b}>1).
\]
\pstep By \eqref{eq:normal-width}, $O(\log|\term{def:product-list}{T_i}|)$ conjugates realize each coordinate separately, for total cost $O(\term{def:product-list}{b}^3(\term{def:signed-diam}{d}+1)\max_i\lb|\term{def:product-list}{T_i}|)$.
\end{proof}

\begin{corollary}[Diameter after identifying equal kernels]\label{cor:kernel-diameter}
For a finite group $H=\langle \term{def:word}{X}\rangle$ with epimorphisms $\pi_i:H\to \term{def:product-list}{T_i}$ onto nonabelian simple groups of \term{def:signed-diam}{signed diameter} at most $\term{def:signed-diam}{d}$ in $\pi_i(\term{def:word}{X})$ and $b\ge1$ distinct kernels, the image of $H$ under $(\pi_i)_i$ has \term{def:signed-diam}{signed diameter} $O(b^3(\term{def:signed-diam}{d}+1)\max_i\lb|\term{def:product-list}{T_i}|)$ in the image of $\term{def:word}{X}$.
\end{corollary}
\begin{proof}
\proofid{ps:cor:kernel-diameter}
\pstep Retain one map per kernel, preserving the kernel of the combined map and hence all equalities of \term{def:word}{signed words} on $\term{def:word}{X}$, since
\[
  \ker((\pi_i)_i)=\bigcap_i\ker\pi_i.
\]
\pstep An isomorphism carrying one retained list to another entry by entry would intertwine the two epimorphisms on $\langle\term{def:word}{X}\rangle=H$, contradicting distinctness of the kernels.
\pstep Apply Lemma~\ref{lem:direct} to the \term{def:product-list}{independent} projections onto the $\term{def:product-list}{b}$ remaining factors.
\end{proof}

Maurer and Rhodes \cite{MR} proved that on a finite nonabelian
simple group every function of one variable can be expressed by a
word with constants. For length bounds see Horv\'ath and Nehaniv
\cite{HorvathNehaniv}. We will often know that a tuple of inputs
can take only a few values. The length bound below depends on
the number of possible tuples, even if the tuple has many entries.

\localterm{def:lookup-input}{Lookup input}An $(a,u)$ lookup input
in a nonabelian simple group $T$ is a tuple of
\term{def:word}{signed words}, each of length at most $u$, whose
joint values form a set of size at most $a$. A constant in $T$
costs one letter.

\begin{corollary}[Lookup]\label{cor:lookup}
Every $\term{def:lookup-input}{T}$-valued function of an \term{def:lookup-input}{$(a,u)$ lookup input}
has a signed spelling of length $O(\term{def:lookup-input}{a}^3(1+\log|\term{def:lookup-input}{T}|)(\term{def:lookup-input}{u}+1))$.
\end{corollary}
\begin{proof}
\proofid{ps:cor:lookup}
\psetup In $\term{def:lookup-input}{T}^m$ indexed by the $m\le \term{def:lookup-input}{a}$ distinct tuples, take the input words and every diagonal constant $\term{def:constant-cost}{(t,\ldots,t)}$ as generators.
\pstep The diagonal constants give both hypotheses for the direct product bound.
\begin{itemize}
\item An isomorphism between matched coordinates would fix each $t\in \term{def:lookup-input}{T}$ and identify two distinct tuples.
\item Each projection onto $\term{def:lookup-input}{T}$ has diameter at most one since all constants occur.
\end{itemize}
\pstep For $m=0$ take the empty word, and for $m>0$ apply Lemma~\ref{lem:direct} and substitute the input words, giving length $O(\term{def:lookup-input}{a}^3(1+\log|\term{def:lookup-input}{T}|)(\term{def:lookup-input}{u}+1))$.
\end{proof}

\begin{definition}[Circuit depth\defcompare{Barrington}{}]\label{def:circuit-depth}
For a circuit $C$ with binary AND and unary NOT gates put
$\operatorname{depth}(C)=\max_P|\{g:g\text{ is a gate on }P\}|$,
over all input-to-output paths $P$.
\end{definition}

\localterm{def:constant-cost}{Cost of a constant}A constant has cost at most $u$ if one fixed \term{def:word}{signed word} of length at most $u$ evaluates to it on every allowed input.

\begin{definition}[Realizing a bit\defcompare{Barrington}{}]\label{def:bit}
A Boolean function $B$ is realizable in $N$ at cost $u$ if for each
$z\in N$ there is a \term{def:word}{signed word} $w_z$ with
$|w_z|\le u$ and $w_z(\xi)=z^{B(\xi)}$ for all inputs $\xi$.
In particular, a false input must give the identity for every choice of target.
\end{definition}

The choice of target is what makes the gates composable.
For an AND gate with target $z=\term{def:commutator}{[a,b]}$, we ask the two inputs to
represent their bits using $a$ and $b$. A false input then leaves
a commutator with the identity. The cost of copying the two inputs
and their inverses explains the dependence on depth in
Lemma~\ref{lem:bits}.

\localterm{def:priced-bits}{Input cost}For a circuit over a product of nonabelian simple groups, input cost at most $u$ requires that each input \term{def:bit}{bit} and every \term{def:constant-cost}{constant} in the product have cost at most $u$.

\begin{lemma}[Boolean tests with constants]\label{lem:bits}
A bit computed at \term{def:circuit-depth}{depth $a$} with
\term{def:priced-bits}{input cost at most $u$} costs at most $4^{\term{def:circuit-depth}{a}} \term{def:priced-bits}{u}$.
\end{lemma}
\begin{proof}
\proofid{ps:lem:bits}
\psetup Fix a target $\term{def:bit}{z}$. Write $\term{def:bit}{B_z}$ for a word realizing a child bit at target $\term{def:bit}{z}$ and $u_j$ for the maximum of $\term{def:priced-bits}{u}$ and all spelling lengths through depth $j$ over all targets.
\pstep Implement gates for target $\term{def:bit}{z}$ by adapting Barrington's construction \cite[proof of Theorem~1]{Barrington}.
\begin{itemize}
\item For AND write $\term{def:bit}{z}=\term{def:commutator}{[x,y]}$ by Theorem~\ref{ext:ore} in each factor and take the \term{def:commutator}{commutator} of child words targeting $x,y$.
\item For NOT and target $\term{def:bit}{z}$, use the word $\term{def:bit}{z}\term{def:bit}{B_z^{-1}}$.
\end{itemize}
\pstep The input cost $\term{def:priced-bits}{u}$ and the gate constructions give
\[
  u_0=\term{def:priced-bits}{u},\qquad u_{j+1}\le\max\{4u_j,\term{def:priced-bits}{u}+u_j\}=4u_j,\qquad u_{\term{def:circuit-depth}{a}}\le4^{\term{def:circuit-depth}{a}} \term{def:priced-bits}{u}.\qedhere
\]
\end{proof}

\localterm{def:slot-product}{Ordered product of sets}For $1\in S_i\subseteq H$ the ordered product on $[p,q]$ is $\prod_{i=p}^q S_i=\{s_p\cdots s_q:s_i\in S_i\}$.
\localterm{def:window-generation}{Generation in consecutive positions}For positive integers $\ell,D$ we say these sets have $(\ell,D)$ generation if for every $\ell$ consecutive positions their union generates the finite group $H$ with \term{def:signed-diam}{signed diameter} at most $D\ge1$.

\begin{lemma}[Consecutive positions]\label{lem:slots}
Under \term{def:window-generation}{$(\ell,D)$ generation}, the
\term{def:slot-product}{ordered product} of any $4\term{def:window-generation}{D}\term{def:window-generation}{\ell}(1+\lceil\lb|\term{def:window-generation}{H}|\rceil)$
consecutive sets equals $\term{def:window-generation}{H}$.
\end{lemma}
\begin{proof}
\proofid{ps:lem:slots}
\psetup Split the interval into two halves with product sets $A,B$. In each half start from $\{1\}$ and process blocks of $\term{def:window-generation}{\ell}$ sets. Write $U,V$ for the attainable products before and after a block and $\partial(y)=|Uy\setminus U|$ for $y\in \term{def:window-generation}{H}$.
\pstep Since $1\in \term{def:slot-product}{S_i}$ at every position, $U\cup Ux\subseteq V$ whenever $x$ belongs to one of the $\term{def:window-generation}{\ell}$ sets of the block.
\pstep The triangle inequality for symmetric difference, the diameter bound and averaging give
\[
  \begin{aligned}
    \partial(x^{-1})&=\partial(x),\qquad \partial(xy)\le\partial(x)+\partial(y), \\
    \partial(y)&\le \term{def:window-generation}{D}(|V|-|U|)\qquad(y\in \term{def:window-generation}{H}), \\
    \term{def:window-generation}{D}(|V|-|U|)&\ge |\term{def:window-generation}{H}|^{-1}\sum_{y\in \term{def:window-generation}{H}}\partial(y)=|U|(1-|U|/|\term{def:window-generation}{H}|).
  \end{aligned}
\]
\pstep Apply the growth bound separately to each half of the interval.
\begin{enumerate}
\item For $|U|\le|\term{def:window-generation}{H}|/2$ we obtain $|V|\ge(1+1/(2\term{def:window-generation}{D}))|U|$.
\item Since $(1+1/(2\term{def:window-generation}{D}))^{2\term{def:window-generation}{D}}\ge2$, each $2\term{def:window-generation}{D}$ blocks double the size or pass $|\term{def:window-generation}{H}|/2$.
\item Thus $2\term{def:window-generation}{D}(1+\lceil\lb|\term{def:window-generation}{H}|\rceil)$ blocks in each half yield more than $|\term{def:window-generation}{H}|/2$ products.
\end{enumerate}
\pstep For every $g\in \term{def:window-generation}{H}$, the intersection $A\cap gB^{-1}$ is nonempty, so $AB=\term{def:window-generation}{H}$.
\end{proof}

\Needspace{12\baselineskip}
\subsection{Recovering conjugators in simple groups}\label{sec:mixedtools}

How can a word recover $x$ when its inputs reveal only conjugation by $x$?
For a permutation, the conjugate of $(i\,j\,l)$ is
$(x(i)\,x(j)\,x(l))$. The overlap of several such triples reveals
the image of one point. The difficulty is to express the recovery by
one group word valid for every $x$. In Lemma~\ref{lem:reader-mixed}
we apply that word to a power of $x$ to obtain a \term{def:mixed}{mixed identity}.

\begin{symbols}
\sym{def:reader-list}{\DD}{list of available constants}
\sym{def:reader}{\Phi}{word recovering a conjugator}
\sym{def:mixed}{C_i}{coefficient of a mixed identity}
\sym{def:reader-data}{A}{bound for the reader data}
\sym{def:interval}{B_i(a)}{tuple of conjugates at time $i$}
\sym{def:conjugate-diam}{D}{diameter on the generating interval}
\sym{def:interval-subgroup}{H_i}{subgroup of simultaneous conjugates}
\sym{def:interval-group}{H}{group generated by all $H_i$}
\sym{def:alternating}{\A_d}{alternating group on $d$ points}
\sym{def:alt-rank}{r_i}{rank of the current image}
\sym{def:alt-insertion}{T_i}{insertion at the current rank}
\sym{def:alt-parity}{e_i}{parity of the insertion prefix}
\sym{def:alt-factor}{z_i(x)}{factor at position $i$}
\end{symbols}

\subsubsection{Recovering a conjugator}

\localterm{def:reader-list}{List of constants}Fix a finite nonabelian simple group $T$ and a set $\DD\subseteq T$ containing $1$, closed under inversion and conjugation by $T$. A single ordering of $\DD$ indexes both lists below.

\begin{definition}[Reader\defcompare{XRSep}{Lemma~6.2}]\label{def:reader}
A reader for $\term{def:reader-list}{\DD}$ is one \term{def:word}{signed word}
$\Phi$ in two ordered lists of $|\term{def:reader-list}{\DD}|$ variables satisfying
\begin{equation}\label{eq:reader}
 \Phi\big((z)_{z\in\term{def:reader-list}{\DD}},(xzx^{-1})_{z\in\term{def:reader-list}{\DD}}\big)=x\qquad(x\in \term{def:reader-list}{T}).
\end{equation}
\end{definition}

\begin{definition}[Mixed identity\defcompare{ST}{Section~1}]\label{def:mixed}
Our mixed identities of length $b\ge1$ are laws with constants
$C_1,\ldots,C_b\in \term{def:reader-list}{T}$ of the following form, with $C_b=1$.
\begin{equation}\label{eq:mixed}
 (x C_1)\cdots(x C_b)=1\qquad(x\in \term{def:reader-list}{T}).
\end{equation}
\end{definition}
Length in \eqref{eq:mixed} counts occurrences of $x$.
Deleting constants leaves a positive power of $x$, so these are
strong \term{def:mixed}{mixed identities} in the sense of \cite{ST}.

The two lists in \eqref{eq:reader} play different roles.
The first supplies constants, while the second carries the information
about $x$. In \eqref{eq:mixed}, moving all occurrences of $x$ to the
right leaves a final $x^{\term{def:mixed}{b}}$. We will use the reader to supply its
inverse from the conjugated constants that precede it.

For example, in $\A_d$ the two lists can record every three-cycle
and its image under conjugation. The supports of the cycles through
a point determine that point by intersection. A reader must do more
than determine $x$ uniquely. It must output $x$ by the same group
word for every possible conjugator. This is the problem treated for
even permutations in \cite[Lemma~6.2]{XRSep}.

\begin{definition}[Reader data]\label{def:reader-data}
A list $\term{def:reader-list}{\DD}$ has \term{def:reader}{reader} data with parameter $A\ge2$ if the following conditions hold.
\begin{enumerate}[label=\textup{(\roman*)}]
\item We have $\max\{\lb |\term{def:reader-list}{T}|,|\term{def:reader-list}{\DD}|\}\le A$, every element of $\term{def:reader-list}{T}$ is a product of at most $A$ members of $\term{def:reader-list}{\DD}$, and every member of $\term{def:reader-list}{\DD}$ is a \term{def:commutator}{commutator} of two members of $\term{def:reader-list}{\DD}$.
\item Some \term{def:reader}{reader} for $\term{def:reader-list}{\DD}$ has length at most $A$.
\item A \term{def:mixed}{mixed identity} exists at every integer length $\term{def:mixed}{b}\ge A$, and some integer $\term{def:mixed}{b}\in[A,2A]$ satisfies $z^{\term{def:mixed}{b}}=z$ for all $z\in\term{def:reader-list}{\DD}$.
\end{enumerate}
\end{definition}

The next interval argument works with any finite group in place
of $T$. The same argument applies when a shift permutes several
copies of a group while acting by automorphisms on them.

\localterm{def:interval}{Simultaneous conjugate}At position $i\in\Z$ use the homomorphism $B_i:T\to T^T$ given by $B_i(a)=(x^iax^{-i})_{x\in T}$.
\localterm{def:interval-subgroup}{Subgroup at one position}For $C\le T$, the subgroup available at position $i$ is $H_i=\term{def:interval}{B_i}(C)$.
\localterm{def:interval-group}{Group of simultaneous conjugates}Together these subgroups generate $H=\langle \term{def:interval-subgroup}{H_i}:i\in\Z\rangle\le T^T$.

\begin{lemma}[Generation on an interval]\label{lem:interval-generation}
If a finite group $H=\langle H_i:i\in\Z\rangle$ has an automorphism $\sigma\in\term{def:aut}{\Aut}(H)$ with $\sigma(H_i)=H_{i+1}$, every $1+\lceil\lb |H|\rceil$ consecutive subgroups generate $H$.
\end{lemma}
\begin{proof}
\proofid{ps:lem:interval-generation}
\psetup For an interval starting at $i$, put $U_t=\langle \term{lem:interval-generation}{H_i},\ldots,\term{lem:interval-generation}{H_{i+t-1}}\rangle$ with $U_0=1$.
\pstep Each strict inclusion $U_t<U_{t+1}$ doubles the order at least, so one of the first $1+\lceil\lb|\term{lem:interval-generation}{H}|\rceil$ adjunctions of $\term{lem:interval-generation}{H_{i+t}}$ preserves order.
\pstep At a step with $U_{t+1}=U_t$, finiteness gives
\[
  \begin{aligned}
    \term{lem:interval-generation}{H_{i+t}}\le U_t&\ \Longrightarrow\ \sigma(U_t)\subseteq U_t\ \Longrightarrow\ \sigma(U_t)=U_t, \\
    \term{lem:interval-generation}{H_j}\le U_t\ \text{for all }j&\ \Longrightarrow\ U_t=\term{lem:interval-generation}{H}.
  \end{aligned}\qedhere
\]
\end{proof}

\localterm{def:conjugate-diam}{Diameter on a conjugate interval}For a positive integer $D$, the diameter bound on a conjugate interval means that $\bigcup_{i=1}^{1+\lceil\lb|\term{def:interval-group}{H}|\rceil}\term{def:interval-subgroup}{H_i}$ has \term{def:signed-diam}{signed diameter} at most $D$ in $\term{def:interval-group}{H}$.

\begin{lemma}[Conjugates in a prescribed interval]\label{lem:orbit}
Under this \term{def:conjugate-diam}{diameter bound}, the product of the
$\term{def:interval-subgroup}{H_i}$ over any $4\term{def:conjugate-diam}{D}(1+\lceil\lb |\term{def:interval-group}{H}|\rceil)^2$ consecutive positions contains every
$\term{def:interval}{B_j(z)}$ with $z\in \term{def:interval-subgroup}{C}$ and $j\in\Z$.
\end{lemma}
\begin{proof}
\proofid{ps:lem:orbit}
\pstep Conjugation by $(x)_{x\in \term{def:interval}{T}}$ shifts $\term{def:interval-subgroup}{H_i}$ to $\term{def:interval-subgroup}{H_{i+1}}$ and transports the same diameter bound to every interval of length $1+\lceil\lb|\term{def:interval-group}{H}|\rceil$, so Lemma~\ref{lem:slots} gives the entire group $\term{def:interval-group}{H}$, including $\term{def:interval}{B_j(z)}$.
\end{proof}

\localterm{def:position-reader}{Reader with prescribed positions}Call a \term{def:reader}{reader} of length $u$ an $(u,a)$ reader if for every $j\in\Z$, $z\in\term{def:reader-list}{\DD}$ and interval $I$ of $a$ consecutive integers there exist $c_i\in \term{def:reader-list}{T}$ with $\term{def:interval}{B_j(z)}=\prod_{i\in I}\term{def:interval}{B_i(c_i)}$ in increasing order.

\begin{lemma}[From readers to mixed identities]\label{lem:reader-mixed}
An \term{def:position-reader}{$(u,a)$ reader} gives a
\term{def:mixed}{mixed identity} of every length $\term{def:mixed}{b}>\term{def:position-reader}{u}\term{def:position-reader}{a}$.
\end{lemma}
\begin{proof}
\proofid{ps:lem:reader-mixed}
\pstep Move all $\term{def:mixed}{b}$ copies of $x$ to the right to express \eqref{eq:mixed} as a prescription for the conjugates,
\[
  \begin{aligned}
    (x\term{def:mixed}{C_1})\cdots(x\term{def:mixed}{C_b})&=\left(\prod_{i=1}^{\term{def:mixed}{b}} x^i\term{def:mixed}{C_i}x^{-i}\right)x^{\term{def:mixed}{b}}, \\
    (x\term{def:mixed}{C_1})\cdots(x\term{def:mixed}{C_b})=1&\iff \prod_{i=1}^{\term{def:mixed}{b}} x^i\term{def:mixed}{C_i}x^{-i}=x^{-\term{def:mixed}{b}}.
  \end{aligned}
\]
\pstep Fill the coefficient positions in \term{def:reader}{reader} order.
\begin{enumerate}
\item Feed $(z)$ and $(x^{-\term{def:mixed}{b}}zx^{\term{def:mixed}{b}})$ to $\term{def:reader}{\Phi}$ to recover $x^{-\term{def:mixed}{b}}$.
\item Give each of the $\term{def:position-reader}{u}$ letters an interval of length $\term{def:position-reader}{a}$ for $\term{def:interval}{B_0(z)}$ or $\term{def:interval}{B}_{-\term{def:mixed}{b}}(z)$, using $z^{-1}$ for inverse letters.
\item Since $\term{def:position-reader}{u}\term{def:position-reader}{a}<\term{def:mixed}{b}$, set all spare coefficients to $1$, including $\term{def:mixed}{C_b}=1$.\qedhere
\end{enumerate}
\end{proof}

\begin{proposition}[Reader data for all simple groups]\label{prop:mixed}
For any nonabelian finite simple group $\term{def:reader-list}{T}$, the list $\term{def:reader-list}{\DD}=\term{def:reader-list}{T}$
has \term{def:reader-data}{reader data} with $\term{def:reader-data}{A}=|\term{def:reader-list}{T}|^{O(1)}$.
\end{proposition}
\begin{proof}
\proofid{ps:prop:mixed}
\psetup Take $\term{def:interval-subgroup}{C}=\term{def:reader-list}{\DD}=\term{def:reader-list}{T}$ in the interval construction.
\pstep These intervals and the full list supply the \term{def:reader}{reader}.
\begin{enumerate}
\item For $z\in \term{def:reader-list}{T}$ \term{def:position-reader}{realize} $\term{def:interval}{B_j(z)}$ by choosing a position $i\equiv j\bmod |\term{def:reader-list}{T}|$ in any interval of length $|\term{def:reader-list}{T}|$ and using $1$ elsewhere.
\item The conjugator is uniquely determined because
\[
  (xzx^{-1})_{z\in \term{def:reader-list}{T}}=(yzy^{-1})_{z\in \term{def:reader-list}{T}}\ \Longrightarrow\ y^{-1}x\in Z(\term{def:reader-list}{T})=1.
\]
\item Corollary~\ref{cor:lookup} therefore recovers $x$ in length $|\term{def:reader-list}{T}|^{O(1)}$ using the first list for constants.
\end{enumerate}
\pstep Verify the remaining bounds with $\term{def:reader-data}{A}=|\term{def:reader-list}{T}|^{O(1)}$.
\begin{itemize}
\item Each $z\in \term{def:reader-list}{T}$ has the form $\term{def:commutator}{[a,b]}$ with $a,b\in \term{def:reader-list}{T}$ by Theorem~\ref{ext:ore}.
\item Lemma~\ref{lem:reader-mixed} gives all sufficiently long \term{def:mixed}{mixed identities} with polynomial threshold in $|\term{def:reader-list}{T}|$.
\item Enlarge $\term{def:reader-data}{A}$ to at least $|\term{def:reader-list}{T}|$ and choose $\term{def:mixed}{b}\in[\term{def:reader-data}{A},2\term{def:reader-data}{A}]$ with $\term{def:mixed}{b}\equiv1\bmod|\term{def:reader-list}{T}|$, so $z^{\term{def:mixed}{b}}=z$ for all $z\in \term{def:reader-list}{T}$.\qedhere
\end{itemize}
\end{proof}

\subsubsection{Alternating groups}\label{sec:mixedalt}

\begin{definition}[Alternating list]\label{def:alt-list}
For $d\ge10$ the alternating list $\DD$ consists of $1$ and every three-cycle in $\term{def:alternating}{\A_d}$.
\end{definition}

\begin{lemma}[Three-cycle length]\label{lem:three-cycle-width}
Every element of $\term{def:alternating}{\A_d}$ is a product of at most $\term{def:alt-list}{d}$ three-cycles.
\end{lemma}
\begin{proof}
\proofid{ps:lem:three-cycle-width}
\pstep Splitting the disjoint cycles of $x\in\term{def:alternating}{\A_d}$ into transpositions gives an even number of transpositions, at most $\term{def:alt-list}{d}-1$.
\pstep Pair consecutive transpositions and use at most two three-cycles per pair, according to the intersection of their supports $\term{def:support}{\supp}(u)\cap\term{def:support}{\supp}(v)$ for a pair $u,v$.
\begin{itemize}
\item Equal transpositions cancel.
\item For one common point, $(a\,b)(b\,c)=(a\,b\,c)$.
\item For disjoint supports, $(a\,b)(c\,d)=(a\,c\,b)(a\,c\,d)$.\qedhere
\end{itemize}
\end{proof}

\localterm{def:alt-rank}{Insertion rank}For $x\in\term{def:alternating}{\A_d}$ and $1\le i\le \term{def:alt-list}{d}$, the rank of $x(i)$ among its first $i$ values is $r_i=1+\#\{j<i:x(j)<x(i)\}$.

\localterm{def:alt-insertion}{Rank insertion}The insertion $T_i=(\term{def:alt-rank}{r_i}\ \ \term{def:alt-rank}{r_i}+1\ \ \cdots\ \ i)$ sends $i$ to $\term{def:alt-rank}{r_i}$ and shifts the earlier positions $\term{def:alt-rank}{r_i},\ldots,i-1$ one place right. Take $T_i=1$ if $\term{def:alt-rank}{r_i}=i$.
\localterm{def:alt-parity}{Prefix parity}Define the prefix parity $e_i\in\{0,1\}$ by $(-1)^{e_i}=\operatorname{sgn}(\term{def:alt-insertion}{T_i}\cdots \term{def:alt-insertion}{T_1})$ and set $e_0=0$.

\begin{lemma}[Reading a permutation]\label{lem:alt-reader}
The \term{def:alt-list}{alternating list} \term{def:reader}{admits a
reader} of length $\term{def:alt-list}{d}^{O(1)}$.
\end{lemma}
\begin{proof}
\proofid{ps:lem:alt-reader}
\psetup For each point $i$ choose three-cycles $u,v$ meeting only at $i$. Fix an odd $m\in\{\term{def:alt-list}{d}-1,\term{def:alt-list}{d}\}$, an $m$-cycle $c$, a double transposition $t$ and a transposition $\tau$. For the \term{def:alt-rank}{rank} at $i$ put $\epsilon_j=\mathbf1_{x(j)<x(i)}$ for $j<i$.
\pstep First recover single images and pairs of images of $x$.
\begin{enumerate}
\item For the chosen pair at $i$,
\[
  \term{def:support}{\supp}(xux^{-1})\cap\term{def:support}{\supp}(xvx^{-1})=x(\term{def:support}{\supp}(u)\cap\term{def:support}{\supp}(v))=\{x(i)\}.
\]
\item The pair of conjugates has at most $\term{def:alt-list}{d}^6$ values and two pairs have at most $\term{def:alt-list}{d}^{12}$, so Corollary~\ref{cor:lookup} recovers any function of one or two images at polynomial cost.
\end{enumerate}
\pstep Next encode the \term{def:alt-rank}{insertion rank} $\term{def:alt-rank}{r_i}$.
\begin{enumerate}
\item For $j<i$ use lookup to give $(c^{\epsilon_j},t^{\epsilon_j})$ in $\term{def:alternating}{\A_d}\times\term{def:alternating}{\A_d}$.
\item Since $m$ is odd and $2m\ge \term{def:alt-list}{d}$, we recover $\term{def:alt-rank}{r_i}$ uniquely via
\[
  \prod_{j<i}(c^{\epsilon_j},t^{\epsilon_j})=(c^{\term{def:alt-rank}{r_i}-1},t^{\term{def:alt-rank}{r_i}-1}).
\]
\item Another lookup gives any function of $\term{def:alt-rank}{r_i}$ at polynomial cost.
\end{enumerate}
\pstep Insertion at rank $\term{def:alt-rank}{r_i}$ preserves the relative order of the earlier images, and the parity corrections telescope since $\term{def:alt-parity}{e_0}=\term{def:alt-parity}{e_d}=0$, giving
\[
  \begin{aligned}
    \term{def:alt-insertion}{T_i}\cdots \term{def:alt-insertion}{T_1}(j)&=1+\#\{s\le i:x(s)<x(j)\}\quad(j\le i), \\
    \operatorname{sgn}(\tau^{\term{def:alt-parity}{e_i}}\term{def:alt-insertion}{T_i}\tau^{\term{def:alt-parity}{e_{i-1}}})&=(-1)^{\term{def:alt-parity}{e_i}+(i-\term{def:alt-rank}{r_i})+\term{def:alt-parity}{e_{i-1}}}=1, \\
    \prod_{i=\term{def:alt-list}{d},\ldots,1}\tau^{\term{def:alt-parity}{e_i}}\term{def:alt-insertion}{T_i}\tau^{\term{def:alt-parity}{e_{i-1}}}&=\term{def:alt-insertion}{T_d}\cdots \term{def:alt-insertion}{T_1}=x.
  \end{aligned}
\]
\pstep Compute the two lookup inputs for each corrected insertion.
\begin{enumerate}
\item For the double transposition $t$ use the rank lookup to obtain $t^{j-\term{def:alt-rank}{r_j}}$, since $j-\term{def:alt-rank}{r_j}$ determines the parity of $\term{def:alt-insertion}{T_j}$.
\item The product $\prod_{j<i}t^{j-\term{def:alt-rank}{r_j}}=t^{\term{def:alt-parity}{e_{i-1}}}$ records the preceding parity.
\item Encode $\term{def:alt-rank}{r_i}$ as one of $\term{def:alt-list}{d}$ distinct even permutations by the same rank lookup.
\item A final lookup on $(\term{def:alt-rank}{r_i},t^{\term{def:alt-parity}{e_{i-1}}})$ gives $\tau^{\term{def:alt-parity}{e_i}}\term{def:alt-insertion}{T_i}\tau^{\term{def:alt-parity}{e_{i-1}}}$ by Corollary~\ref{cor:lookup}.
\end{enumerate}
\pstep Use Lemma~\ref{lem:three-cycle-width} to expand all constants in $\term{def:alt-list}{\DD}$ and the bounded number of nested lookups at total cost $\term{def:alt-list}{d}^{O(1)}$.
\end{proof}

\localterm{def:alt-factor}{Alternating factor position}For each label of an even insertion in Lemma~\ref{lem:alt-reader}, fix a spelling by $\term{def:alt-list}{d}$ members of the \term{def:alt-list}{alternating list}, padding with $1$. Write $z_i(x)$ for the factor in position $i$ of the resulting product $x=z_1(x)\cdots z_{\term{def:alt-list}{d}^2}(x)$.

\begin{corollary}[Reading a single factor]\label{cor:slots}
For every $f\colon\term{def:alt-list}{\DD}\to\term{def:alternating}{\A_d}$
and \term{def:alt-factor}{factor position} $i$, one \term{def:word}{signed word} of length $\term{def:alt-list}{d}^{O(1)}$
in $x$ and constants gives $f(\term{def:alt-factor}{z_i(x)})$ for all $x\in\term{def:alternating}{\A_d}$.
\end{corollary}
\begin{proof}
\proofid{ps:cor:slots}
\psetup Let $j$ index the insertion containing \term{def:alt-factor}{factor position} $i$.
\pstep Use the final lookup in Lemma~\ref{lem:alt-reader} on $(\term{def:alt-rank}{r_j},\term{def:alt-parity}{e_{j-1}})$ with each conjugated input spelled as $xzx^{-1}$ to give $f(\term{def:alt-factor}{z_i(x)})$ at cost $\term{def:alt-list}{d}^{O(1)}$.
\end{proof}

\begin{corollary}[Reading integer powers]\label{cor:powers}
Given a \term{def:reader}{reader} $\term{def:reader}{\Phi}$ for $\term{def:reader-list}{\DD}\subseteq \term{def:reader-list}{T}$,
each $a\in\Z$ admits one \term{def:word}{signed word} in $x$ and constants
of length $(|\term{def:reader}{\Phi}|+|\term{def:reader-list}{\DD}|+\log|\term{def:reader-list}{T}|)^{O(1)}$ giving $x^a$ for all $x\in \term{def:reader-list}{T}$.
\end{corollary}
\begin{proof}
\proofid{ps:cor:powers}
\psetup Put $m=|\term{def:reader-list}{\DD}|$. For $z\in\term{def:reader-list}{\DD}$ write
$Z_j=x^jzx^{-j}$ and let $B_j$ test $Z_j=z$.
\pstep Since $\term{def:conjugation}{\Ad_x}$ permutes $\term{def:reader-list}{\DD}$,
the first positive return $h\le m$ exists and $Z_a=Z_{a\bmod h}$.
\pstep Recover $Z_a$ by testing all $1\le j\le m$ and $y\in\term{def:reader-list}{\DD}$.
\begin{enumerate}
\item Each $Z_i$ for $0\le i\le m$ has length at most $2m+1$
and at most $m$ values, so Corollary~\ref{cor:lookup} gives equality
bits with any target in $\term{def:reader-list}{T}$ at cost $(m+\log|\term{def:reader-list}{T}|)^{O(1)}$.
\item Lemma~\ref{lem:bits} at depth $O(\log(2m))$ gives $y$ on the
condition
\[
 \term{def:bit}{B_j}\wedge\bigwedge_{1\le i<j}\neg \term{def:bit}{B_i}
 \wedge (Z_{a\bmod j}=y)
\]
and $1$ otherwise.
\item Only $(h,Z_a)$ passes, so the product gives $Z_a$ at cost $(m+\log|\term{def:reader-list}{T}|)^{O(1)}$.
\end{enumerate}
\pstep Substitute for all $z\in\term{def:reader-list}{\DD}$ in \eqref{eq:reader} to get
\[
  \term{def:reader}{\Phi}\big((z)_{z\in\term{def:reader-list}{\DD}},(x^azx^{-a})_{z\in\term{def:reader-list}{\DD}}\big)=x^a
\]
at cost at most $|\term{def:reader}{\Phi}|(m+\log|\term{def:reader-list}{T}|)^{O(1)}$, independently of $a$.
\end{proof}

\begin{proposition}[Reader data for alternating groups]\label{prop:mixed-alt}
The \term{def:alt-list}{alternating list} has
\term{def:reader-data}{reader data} with $\term{def:reader-data}{A}=\term{def:alt-list}{d}^{O(1)}$.
\end{proposition}
\begin{proof}
\proofid{ps:prop:mixed-alt}
\psetup For each three-cycle $z\in\term{def:alt-list}{\DD}$ take a five-point set $S\supseteq\term{def:support}{\supp}(z)$ and use $\term{def:interval-subgroup}{C}=\term{def:alternating}{\A(S)}$ for the simultaneous conjugates. For $x\in\term{def:alternating}{\A_d}$ record the five cycle lengths on $S$ and, for each $(a,b)\in S^2$, the least $j\ge0$ with $x^j(a)=b$, using $\infty$ if no such $j$ exists. On the $\term{def:alt-list}{d}$ points form the graph with cliques $x^i(S)$ for all $i$. For two elements $x,x'$ with equal records consider the rule $f:x^i(s)\mapsto(x')^i(s)$ for $s\in S$.
\pstep Each of the $30$ entries has at most $\term{def:alt-list}{d}+1$ possibilities, giving at most $(\term{def:alt-list}{d}+1)^{30}$ records.
\pstep Equal records preserve all coincidences of the points $x^i(s)$, so $f$ is a bijection of the cycle unions fixing $S$ pointwise and satisfying
\[
  f(x^iax^{-i})f^{-1}=(x')^ia(x')^{-i}\quad(a\in \term{def:interval-subgroup}{C}).
\]
\pstep Since every $x^iax^{-i}$ fixes the complementary points, vanishing in $\term{def:interval-group}{H}$ at one coordinate per record implies vanishing everywhere.
\pstep Retaining one coordinate per record therefore gives $\log|\term{def:interval-group}{H}|\le(\term{def:alt-list}{d}+1)^{30}\log(\term{def:alt-list}{d}!)$.
\pstep For each retained $x$ and nonsingleton component of its graph, start with one clique $U$ and enlarge its group $\term{def:alternating}{\A(U)}$ along each intersecting clique $V$.
\begin{itemize}
\item For distinct $a,b\in U\cap V$ and $u\in V\setminus U$, conjugating $(a\,b\,u)\in\term{def:alternating}{\A(V)}$ by the doubly transitive $\term{def:alternating}{\A(U)}$ gives every $(c\,d\,u)$ with $c,d\in U$ distinct, adjoining $u$.
\item For $U\cap V=\{a\}$ choose $(a\,b\,c)\in\term{def:alternating}{\A(U)}$ and $(a\,u\,v)\in\term{def:alternating}{\A(V)}$, so $\term{def:commutator}{[(a\,b\,c),(a\,u\,v)]}=(a\,b\,u)$ adjoins $u$ and reduces to the previous case.
\end{itemize}
\pstep Iterating $\langle\term{def:alternating}{\A(U)},\term{def:alternating}{\A(V)}\rangle=\term{def:alternating}{\A(U\cup V)}$ exhausts the component by connectedness.
\pstep Bound the projected diameters on the polynomially many components separating $\term{def:interval-group}{H}$.
\begin{enumerate}
\item By Lemma~\ref{lem:interval-generation} an interval of $1+\lceil\lb|\term{def:interval-group}{H}|\rceil$ successive subgroups generates $\term{def:interval-group}{H}$, so some subgroup supplies a three-cycle on each component.
\item Paths of length $<\term{def:alt-list}{d}^3$ on ordered triples give all conjugate three-cycles at cost $\le2\term{def:alt-list}{d}^3+1$ each.
\item By Lemma~\ref{lem:three-cycle-width} each even permutation uses at most $\term{def:alt-list}{d}$ three-cycles, so each projected diameter is at most $\term{def:alt-list}{d}(2\term{def:alt-list}{d}^3+1)$.
\end{enumerate}
\pstep Corollary~\ref{cor:kernel-diameter} and Lemma~\ref{lem:orbit} give
\[
  \begin{aligned}
    \term{def:conjugate-diam}{D}&=\term{def:alt-list}{d}^{O(1)}, \\
    4\term{def:conjugate-diam}{D}(1+\lceil\lb|\term{def:interval-group}{H}|\rceil)^2&=\term{def:alt-list}{d}^{O(1)}.
  \end{aligned}
\]
\pstep The alternating list \term{def:reader-data}{satisfies each reader requirement}.
\begin{itemize}
\item Lemma~\ref{lem:three-cycle-width} gives at most $\term{def:alt-list}{d}$ factors, and $\term{def:commutator}{[(a\,b\,c),(a\,u\,v)]}=(a\,b\,u)$ for five distinct points gives each nonidentity \term{def:commutator}{target}, while $\term{def:commutator}{[1,1]}=1$.
\item Lemma~\ref{lem:alt-reader} and the interval bound just proved give $\term{def:position-reader}{u},\term{def:position-reader}{a}\le \term{def:alt-list}{d}^{O(1)}$, so Lemma~\ref{lem:reader-mixed} applies above $\term{def:position-reader}{u}\term{def:position-reader}{a}=\term{def:alt-list}{d}^{O(1)}$.
\item Take $\term{def:mixed}{b}\equiv1\bmod3$ in $[\term{def:reader-data}{A},2\term{def:reader-data}{A}]$, giving $z^{\term{def:mixed}{b}}=z$ for every $z\in\term{def:alt-list}{\DD}$.\qedhere
\end{itemize}
\end{proof}

\Needspace{11\baselineskip}
\subsection{Small rank changes in classical groups}\label{sec:classical}

A table indexed by all matrices in dimension $\term{def:classical-space}{r}$ over $\term{def:classical-space}{\F_q}$ would
have $\term{def:classical-space}{q}^{\term{def:classical-space}{r}^2}$ entries. For the classical factors in
Section~\ref{sec:orbit-classical} we can afford only $\term{def:classical-space}{q}^{O(\term{def:classical-space}{r})}$.
A matrix that differs from the identity by bounded rank can be
specified by a bounded number of vectors and linear forms.
This gives small tables for individual factors. We also need to
control all the conjugates of a small subgroup at once.
Lemma~\ref{lem:section-diameter} gives the required length bound
for simultaneous copies of that subgroup.

\begin{symbols}
\sym{def:classical-space}{V}{natural module}
\sym{def:classical-space}{r}{natural dimension}
\sym{def:classical-space}{q}{size of the field of entries}
\sym{def:classical-space}{\F_q}{field of matrix entries}
\sym{def:classical-space}{p}{field characteristic}
\sym{def:classical-group}{K}{linear group covering the simple group}
\sym{def:full-classical}{J}{full linear or isometry group}
\sym{def:classical-quotient}{T}{simple projective quotient}
\sym{def:classical-copy}{C}{embedded special linear group}
\sym{def:classical}{\DD_0}{one conjugacy class and the identity}
\sym{def:rank-change}{\rank(u-I)}{rank change}
\sym{def:constituent-group}{U}{subgroup generated by copies of $C$}
\sym{def:constituent}{W}{nontrivial irreducible constituent}
\sym{def:constituent}{n}{dimension of $W$}
\sym{def:linear-constituent}{P}{linear image on $W$}
\sym{def:projective-constituent}{\bar P}{image modulo scalars}
\sym{def:abelian-lift-series}{s}{number of linear coordinates}
\sym{def:abelian-lift-series}{H}{group generated in the product}
\sym{def:orbit-projective-readings}{R}{kernel of the projective actions}
\sym{def:orbit-projection-bound}{D}{diameter on the projective image}
\end{symbols}

\subsubsection{An embedded special linear group}

\begin{definition}[Classical space~\defcite{OrbitCameron}{Chs.~3--6}]\label{def:classical-space}
A classical space here is $V=\F_q^r$ of characteristic $p$ with no form in the linear case, a nondegenerate alternating form in the symplectic case, a nondegenerate Hermitian form in the unitary case, or a quadratic form with nondegenerate polar form in the orthogonal case. In the unitary case $q=q_0^2$ and the involution is $x\mapsto x^{q_0}$. In odd dimension in characteristic two use the symplectic realization.
\end{definition}

\begin{definition}[Classical group~\defcite{OrbitCameron}{Chs.~2--6}]\label{def:classical-group}
On $\term{def:classical-space}{V}$ let $K$ be the natural matrix group $\SL(\term{def:classical-space}{V})$, $\Sp(\term{def:classical-space}{V})$, $\SU(\term{def:classical-space}{V})$ or $\Omega(\term{def:classical-space}{V})=\operatorname{O}(\term{def:classical-space}{V})'$, respectively.
\end{definition}

\localterm{def:full-classical}{Full group}Write $J=\GL_{\term{def:classical-space}{r}}(\term{def:classical-space}{q})$ for the invertible matrices in the linear case, and $J$ for the full isometry group otherwise.
\localterm{def:classical-quotient}{Projective quotient}In the dimensions below the projective image is $T=\term{def:classical-group}{K}/Z(\term{def:classical-group}{K})$.

\begin{definition}[Rank change\defcompare{RankLength}{p.~1}]\label{def:rank-change}
For $u\in\term{def:full-classical}{\GL}(\term{def:classical-space}{V})$ we measure the change from the identity by
\[
 \rank(u-I)=\dim \term{def:classical-space}{V}-\dim\{v\in \term{def:classical-space}{V}:u(v)=v\}.
\]
\end{definition}

For example, a transvection fixes a hyperplane pointwise, so
its rank change is one. We measure the change of a chosen matrix on
$\term{def:classical-space}{V}$ before passing to the projective quotient. A nonidentity scalar
matrix has rank change $\dim \term{def:classical-space}{V}$ even though its projective image is
trivial.

We assume $64$ hyperbolic pairs are available, or $\term{def:classical-space}{r}\ge128$
in the linear case. Order estimates cover smaller dimensions.
In these dimensions $\term{def:classical-group}{K}$ is absolutely irreducible with scalar
center and $\term{def:classical-quotient}{T}=\term{def:classical-group}{K}/Z(\term{def:classical-group}{K})$ is nonabelian simple
by Theorem~\ref{ext:classical-matrices} and the \hyperref[ext:matrix-units]{matrix-unit argument} in
Appendix~\ref{ext:classical}. By Theorem~\ref{ext:classical-indices},
$\term{def:classical-group}{K}\trianglelefteq \term{def:full-classical}{J}$ with
soluble quotient of order at most $4(\term{def:classical-space}{q}+1)$. Indeed, the determinant
gives orders $\term{def:classical-space}{q}-1$ and $\sqrt {\term{def:classical-space}{q}}+1$ in the linear and unitary cases,
$\term{def:full-classical}{J}=\term{def:classical-group}{K}$ in the symplectic case, and $[\term{def:full-classical}{J}:\term{def:classical-group}{K}]\le4$ in the orthogonal case.

For the paired subspaces below, write $v^*$ for the transpose
in the bilinear case and the conjugate transpose in the Hermitian
case. The pairing in dual bases is $v^*w$. A matrix $a$ over the
prime field has $a^*=a^{\mathsf T}$ in either case, so
$(av)^*a^{-\mathsf T}w=v^*w$.

\begin{definition}[Embedded special linear group\defcompare{Garrett}{p.~120}]\label{def:classical-copy}
On $64$ hyperbolic pairs take $C$ to be the image of $\term{def:classical-group}{\SL_{64}}(\F_{\term{def:classical-space}{p}})$ under $a\mapsto\operatorname{diag}(a,a^{-\mathsf T},I)$, with the first two blocks on the paired totally singular subspaces. In the linear case use two coordinate blocks of dimension $64$.
\end{definition}

\begin{lemma}[The embedded subgroup]\label{lem:classical-embedding}
The \term{def:classical-copy}{embedded copy} $\term{def:classical-copy}{C}$ is a perfect subgroup of $\term{def:classical-group}{K}$.
\end{lemma}
\begin{proof}
\proofid{ps:lem:classical-embedding}
\pstep The blocks $a,a^{-\mathsf T}$ preserve the pairing of the two summands and fix the remaining summand, so $\term{def:classical-copy}{C}\le\term{def:full-classical}{J}$ in every case.
\begin{itemize}
\item For alternating and Hermitian pairings, $a^{\mathsf T}a^{-\mathsf T}=I$ suffices since the field involution fixes $\F_{\term{def:classical-space}{p}}$.
\item In the orthogonal case the quadratic form on the paired summands is $(x,y)\mapsto x^{\mathsf T}y$.
\item In the linear case $\term{def:full-classical}{J}=\term{def:full-classical}{\GL}_{\term{def:classical-space}{r}}(\term{def:classical-space}{q})$ imposes no form condition.
\end{itemize}
\pstep Elementary matrices generate $\term{def:classical-copy}{\SL_{64}}(\F_{\term{def:classical-space}{p}})$ by row reduction, and each is a commutator by
\[
 \term{def:commutator}{[I+sE_{ij},I+E_{j\ell}]}=I+sE_{i\ell}
 \qquad(i,j,\ell\text{ distinct}).
\]
\pstep Thus $\term{def:classical-copy}{C}=\term{def:derived-subgroup}{C'}$ has perfect image in the \hyperref[ext:classical-indices]{soluble quotient} $\term{def:full-classical}{J}/\term{def:classical-group}{K}$, whose only perfect subgroup is trivial.
\end{proof}

\begin{definition}[The classical list]\label{def:classical}
Let $z_*$ be the image in $\term{def:classical-quotient}{T}$ of the
element of $\term{def:classical-copy}{C}$ corresponding to $I+E_{12}$.
Set $\DD_0=\{1\}\cup\{xz_*x^{-1}:x\in T\}$.
\end{definition}

Every $I+tE_{ij}$ with $i\ne j$ and $t\in\F_p^\times$ is conjugate
to $I+E_{12}$ in $\SL_{64}(\F_p)$. Permute the coordinate axes and
rescale one of the two to obtain $t$, then rescale a third axis to
make the determinant one. In particular $\DD_0$ contains the inverses
of all its elements.

\subsubsection{The group generated by the small subgroups}

\localterm{def:constituent-group}{Group generated by copies}Let $U\le\term{def:full-classical}{\GL}_{\term{def:classical-space}{r}}(\term{def:classical-space}{q})$ be generated by a collection of $\term{def:full-classical}{\GL}_{\term{def:classical-space}{r}}(\term{def:classical-space}{q})$-conjugates of $\term{def:classical-copy}{C}$.
\localterm{def:constituent}{Nontrivial constituent}After scalar extension to $\overline{\F}_{\term{def:classical-space}{p}}$, let $W$ be a nontrivial irreducible subquotient of the natural $\term{def:constituent-group}{U}$-module, and put $n=\dim W$.
\localterm{def:linear-constituent}{Linear constituent image}The linear image of $\term{def:constituent-group}{U}$ on $\term{def:constituent}{W}$ is denoted by $P$.
\localterm{def:projective-constituent}{Projective constituent image}Its projective image is $\bar P=\term{def:linear-constituent}{P}/(\term{def:linear-constituent}{P}\cap\overline{\F}_{\term{def:classical-space}{p}}^\times I)$.

\begin{lemma}[Ranks on subquotients]\label{lem:constituent-rank}
On any invariant subquotient of the natural module, a conjugate $g$ of the \term{def:classical-copy}{element corresponding to $a$} has \term{def:rank-change}{rank change} at most $2\term{def:rank-change}{\rank(a-I)}$.
\end{lemma}
\begin{proof}
\proofid{ps:lem:constituent-rank}
\pstep Conjugation preserves rank, and the two moving blocks of $\term{def:classical-copy}{C}$ give
\[
  \term{def:rank-change}{\rank(g-I)}=\term{def:rank-change}{\rank(a-I)}+\term{def:rank-change}{\rank(a^{-\mathsf T}-I)}=2\term{def:rank-change}{\rank(a-I)}.
\]
\pstep For invariant subspaces $B\le A$ the image of $g-I$ on $A/B$ is $((g-I)A+B)/B$, of dimension at most $\term{def:rank-change}{\rank(g-I)}$.
\end{proof}

\begin{lemma}[Dimension of a constituent]\label{lem:constituent-size}
Every \term{def:constituent}{constituent $W$} under consideration
has dimension at least $64$.
\end{lemma}
\begin{proof}
\proofid{ps:lem:constituent-size}
\pstep Some generating copy of $\term{def:classical-copy}{C}$ acts
nontrivially on $\term{def:constituent}{W}$, so it has a nontrivial composition factor there
since otherwise its image is unitriangular and hence soluble,
contradicting perfectness by Lemma~\ref{lem:classical-embedding}.
\pstep On restriction to this copy of $\term{def:classical-copy}{C}$ the ambient module over $\overline{\F}_{\term{def:classical-space}{p}}$
is a sum of the natural $64$-space, its dual and trivial lines, with
both $64$-spaces simple since the elementary generators minus $I$
give all off-diagonal matrix units up to sign.
\pstep Restriction preserves subquotients, so every nontrivial factor of
$\term{def:constituent}{W}$ for this copy has dimension $64$ and $\term{def:constituent}{n}\ge64$.
\end{proof}

There are two ways the restriction to a normal subgroup can split.
By Clifford theory \cite{Clifford} the simple summands can fall
into several isomorphism classes permuted by $P$, or one type
can occur with multiplicity. We exclude the first possibility by
counting the summands a low-rank perturbation can move. For the
second we use the action on the multiplicity space.

\begin{lemma}[Restriction to a normal subgroup]\label{lem:constituent-normal}
Every nonscalar normal subgroup $A$ of $\term{def:linear-constituent}{P}$
acts irreducibly on $\term{def:constituent}{W}$.
\end{lemma}
\begin{proof}
\proofid{ps:lem:constituent-normal}
\psetup Fix a nonscalar normal subgroup $A$ of $\term{def:linear-constituent}{P}$ and a simple $A$-submodule $V$ of $\term{def:constituent}{W}$. To rule out a nontrivial direct sum decomposition permuted by $\term{def:linear-constituent}{P}$, denote by $d$ the size of an orbit of a generating copy of $\term{def:classical-copy}{C}$ on the summands. If $\term{def:constituent}{W}$ is isotypic over $A$, write $W_1=V$ and $W_2=\operatorname{Hom}_A(V,\term{def:constituent}{W})$ for the simple factor and multiplicity space.
\pstep In an orbit of size $d>1$, a $j$-cycle of summands for $g\in \term{def:classical-copy}{C}$ contributes at least $j-1\ge j/2$ to $\term{def:rank-change}{\rank(g-I)}$ when $j>1$, so orbit counting and Lemma~\ref{lem:constituent-rank} give
\[
  \begin{aligned}
    d-1&=\frac1{|\term{def:classical-copy}{C}|}\sum_{g\in \term{def:classical-copy}{C}}\#\{\text{summands moved in the orbit by }g\}, \\
    &\le2\max_{g\in \term{def:classical-copy}{C}}\term{def:rank-change}{\rank(g-I)}\le256.
  \end{aligned}
\]
\pstep By Lemma~\ref{lem:classical-embedding} and Theorem~\ref{ext:classical-matrices},
a nontrivial action of $\term{def:classical-copy}{C}$ has central kernel, so the elementary abelian group of upper right $32\times32$ blocks embeds in $\term{def:symmetric}{\Sym_d}$, contradicting
\[
  1024\le v_{\term{def:classical-space}{p}}(d!)\le d/(\term{def:classical-space}{p}-1)\le257.
\]
\pstep Every \term{def:classical-copy}{generating copy} of $\term{def:classical-copy}{C}$ must fix each summand, so irreducibility excludes any such nontrivial decomposition.
\pstep The $A$-simple translates of $V$ span $\term{def:constituent}{W}$ by normality and irreducibility, so the restriction is semisimple with a single isotypic component since $\term{def:linear-constituent}{P}$ permutes the components.
\pstep Recover the tensor factors from the multiplicity space.
\begin{enumerate}
\item Evaluation identifies $\term{def:constituent}{W}$ with $W_1\otimes W_2$, with $A$ acting trivially on $W_2$.
\item For $g\in \term{def:linear-constituent}{P}$, homogeneity gives an intertwiner $S$ on $W_1$ between the given $A$-action and the conjugated one.
\item By \hyperref[ext:span]{Schur's lemma} $(S^{-1}\otimes I)g\in C_{\term{def:full-classical}{\GL}(\term{def:constituent}{W})}(A)=I\otimes\term{def:full-classical}{\GL}(W_2)$, hence $g=S\otimes T$.
\end{enumerate}
\pstep In $\term{def:constituent}{W}=W_1\otimes W_2$, a nonscalar tensor factor forces a rank bound.
\begin{itemize}
\item For $g=S\otimes T$ with $S$ nonscalar, choose $w,Sw$ independent, so
\[
  (w\otimes W_2)\cap g(w\otimes W_2)=0,\qquad \term{def:rank-change}{\rank(g-I)}\ge\dim W_2.
\]
\item Similarly $\term{def:rank-change}{\rank(g-I)}\ge\dim W_1$ for $T$ nonscalar.
\end{itemize}
\pstep Suppose both dimensions exceed one.
\begin{enumerate}
\item Lemma~\ref{lem:constituent-size} gives $\dim W_1\dim W_2\ge64$, so choose $i$ with $\dim W_i>2$.
\item For every elementary generator $g$, the bound $\term{def:rank-change}{\rank(g-I)}\le2$ of Lemma~\ref{lem:constituent-rank} forces the factor on $W_{3-i}$ to be scalar.
\item Replacing $W_{3-i}$ by a line in the tensor product gives a proper invariant subspace of $\term{def:constituent}{W}$, contradicting irreducibility.
\end{enumerate}
\pstep Since $A$ is nonscalar, $\dim W_1>1$, forcing $\dim W_2=1$ and irreducibility on $\term{def:constituent}{W}$.
\end{proof}

\begin{lemma}[Nonabelian minimal normal subgroups]\label{lem:constituent-nonabelian}
Every minimal nontrivial normal subgroup of
$\term{def:projective-constituent}{\bar P}$ is nonabelian.
\end{lemma}
\begin{proof}
\proofid{ps:lem:constituent-nonabelian}
\psetup Suppose a minimal nontrivial normal subgroup $M$ of $\term{def:projective-constituent}{\bar P}$ is abelian and let $A$ be its inverse image in $\term{def:linear-constituent}{P}$.
\pstep The nonscalar normal subgroup $A$ acts irreducibly on $\term{def:constituent}{W}$ by Lemma~\ref{lem:constituent-normal}.
\pstep For nonscalar $a\in A$, projective commutativity and \hyperref[ext:span]{Schur's lemma} give $bab^{-1}=\lambda a$ for some $b\in A$, $\lambda\ne1$, so
\[
  \begin{aligned}
    \dim\ker(a-I)&=\dim\ker(a-\lambda I)\le \term{def:constituent}{n}/2, \\
    \term{def:rank-change}{\rank(a-I)}&\ge \term{def:constituent}{n}/2.
  \end{aligned}
\]
\pstep For every $a\in A$ and every elementary generator $u$,
Lemmas~\ref{lem:constituent-size} and~\ref{lem:constituent-rank} give
\[
 \term{def:commutator}{[a,u]}\in A,\qquad
 \term{def:rank-change}{\rank}(\term{def:commutator}{[a,u]}-I)\le 2\term{def:rank-change}{\rank(u-I)}\le4<\term{def:constituent}{n}/2 .
\]
\pstep Thus $\term{def:commutator}{[a,u]}=I$ since a nonidentity scalar has rank change $\term{def:constituent}{n}$,
so $\term{def:linear-constituent}{P}$ centralizes $A$ and acts by scalars
by \hyperref[ext:span]{Schur's lemma}, contradicting $\term{def:constituent}{n}>1$ and irreducibility.
\end{proof}

\begin{lemma}[Simple projective images]\label{lem:irr}
The \term{def:projective-constituent}{projective image $\bar P$} is a
nonabelian simple group.
\end{lemma}
\begin{proof}
\proofid{ps:lem:irr}
\psetup For $M$ minimal nontrivial normal in $\term{def:projective-constituent}{\bar P}$, denote its inverse image in $\term{def:linear-constituent}{P}$ by $A$.
Write $M_i$ for the $\term{def:projective-constituent}{\bar P}$-conjugates of a minimal nontrivial normal
subgroup of $M$, and $A_i$ for their inverse images.
\pstep Since $\term{def:constituent}{n}\ge64$ by Lemma~\ref{lem:constituent-size},
irreducibility gives $\term{def:projective-constituent}{\bar P}\ne1$, so such an $M$ exists.
\pstep Lemma~\ref{lem:constituent-nonabelian} gives a nonabelian $M$,
and Lemma~\ref{lem:constituent-normal} gives irreducibility of $A$ on $\term{def:constituent}{W}$.
\pstep The $M_i$ form a direct product of simple groups.
\begin{itemize}
\item Distinct $M_i$ commute by minimality in $M$, and their product is
$M$ by minimality in $\term{def:projective-constituent}{\bar P}$.
\item Each $M_i$ is therefore nonabelian, and each of its normal subgroups
is normal in $M$, giving simplicity and trivial intersection with the product of the other factors.
\end{itemize}
\pstep If $g\in \term{def:linear-constituent}{P}$ centralizes $M_i$ projectively, then $g$ centralizes $A_i$
since $a\mapsto\term{def:commutator}{[g,a]}$ induces a homomorphism
from the perfect group $M_i$ to the scalars.
\pstep Suppose an elementary generator $g$ sends $M_i$ to $M_j$ with $j\ne i$.
\begin{enumerate}
\item Since $A=A_i\prod_{l\ne i} A_l$ with commuting factors,
the $A$-translates of a simple $A_i$-submodule $V\le\term{def:constituent}{W}$
are isomorphic as $A_i$-modules and span $\term{def:constituent}{W}$ by irreducibility under $A$.
\item Evaluation gives $\term{def:constituent}{W}=V\otimes L$ with $L=\operatorname{Hom}_{A_i}(V,\term{def:constituent}{W})$.
\item For nonscalar $a\in A_i$ we have $a=S\otimes I$ and
$gag^{-1}=I\otimes T$ by \hyperref[ext:span]{Schur's lemma}, with $S,T$ nonscalar.
\end{enumerate}
\pstep On $v\otimes L$ for $v,Sv$ independent and on $V\otimes w$
for $w,Tw$ independent, $gag^{-1}-a$ is injective,
contradicting Lemmas~\ref{lem:constituent-size} and~\ref{lem:constituent-rank} since
\[
 \sqrt {\term{def:constituent}{n}}\le\max\{\dim V,\dim L\}\le\term{def:rank-change}{\rank}(gag^{-1}-a)
 \le 2\term{def:rank-change}{\rank(g-I)}\le4 .
\]
\pstep Every elementary generator fixes every $M_i$, so transitivity gives
one factor $M$, and its centralizer in $\term{def:projective-constituent}{\bar P}$
is trivial since lifts centralize $A$ and hence are scalar.
\pstep The generating copies are perfect by Lemma~\ref{lem:classical-embedding},
so $\term{def:projective-constituent}{\bar P}/M\le\term{def:outer-auto}{\Out(M)}$ is both perfect and soluble
by Theorem~\ref{ext:schreier}, giving $\term{def:projective-constituent}{\bar P}=M$.
\end{proof}

\subsubsection{Lifting simultaneous projective actions}

For the shifted readings in Section~\ref{sec:orbit-classical} we
first control the projective action on each irreducible constituent.
We then lift through the scalar part once. In the remaining triangular
group short commutators correct one central factor at a time.

\localterm{def:abelian-lift-series}{Simultaneous linear copies}%
For $s\ge1$ let $H\le\term{def:full-classical}{\GL}_{\term{def:classical-space}{r}}(\term{def:classical-space}{q})^s$ be generated by a union $X$ of
subgroups, each projecting in every coordinate either trivially
or onto a $\term{def:full-classical}{\GL}_{\term{def:classical-space}{r}}(\term{def:classical-space}{q})$-conjugate of $\term{def:classical-copy}{C}$.
\localterm{def:orbit-projective-readings}{Projective image of a lift}%
Take a composition series of the natural module over $\overline{\F}_{\term{def:classical-space}{p}}$
in each coordinate of $\term{def:abelian-lift-series}{H}$.
The combined projective action on all constituents $W$ has kernel
$R=\ker(\term{def:abelian-lift-series}{H}\to\prod_W\operatorname{PGL}(W))$.
\localterm{def:orbit-projection-bound}{Projective diameter bound}%
Write $D$ for the signed diameter of
$\term{def:orbit-projective-readings}{H/R}$ in the image of $\term{def:abelian-lift-series}{X}$.

\begin{lemma}[Diameter of simultaneous linear copies]\label{lem:section-diameter}
For \term{def:abelian-lift-series}{simultaneous linear copies} the
\term{def:signed-diam}{signed diameter} of $\term{def:abelian-lift-series}{H}$ in $\term{def:abelian-lift-series}{X}$ is
$(\term{def:abelian-lift-series}{s}\term{def:classical-space}{q}^{\term{def:classical-space}{r}})^{O(1)}$.
\end{lemma}
\begin{proof}
\proofid{ps:lem:section-diameter}
\psetup Let $N$ be the kernel of the combined linear action on the
constituents. Write $U_i$ for the upper unitriangular matrices
vanishing on superdiagonals $1,\ldots,i-1$. Put
$\gamma_1=N$, $\gamma_{i+1}=[\gamma_i,N]$ and $e=\lceil\log_{\term{def:classical-space}{p}} \term{def:classical-space}{r}\rceil$.
\pstep Each nontrivial constituent has simple projective image by
Lemma~\ref{lem:irr} and some elementary generator with nontrivial
projective action, since the projected copies of
$\term{def:classical-copy}{C}$ are generated by their elementary matrices.
\pstep Bound the signed diameter on each such constituent.
\begin{enumerate}
\item The original matrix $y$ of this generator has
$\term{def:rank-change}{\operatorname{rank}(y-I)}\le2$ by the paired action of
$\term{def:classical-copy}{C}$, so all its conjugates have the form
$I+AB$ with $A,B^{\mathsf T}$ of size $\term{def:classical-space}{r}\times2$ over $\term{def:classical-space}{\F_q}$.
\item The projected class thus has size $\le \term{def:classical-space}{q}^{4\term{def:classical-space}{r}}$, and a shortest
path in the class spells each conjugate in length $\le2\term{def:classical-space}{q}^{4\term{def:classical-space}{r}}+1$.
\item Equation~\eqref{eq:normal-width} and the order bound $\term{def:classical-space}{q}^{\term{def:classical-space}{r}^2}$
give diameter $\term{def:classical-space}{q}^{O(\term{def:classical-space}{r})}$.
\end{enumerate}
\pstep With at most $\term{def:classical-space}{r}\term{def:abelian-lift-series}{s}$ projections, Corollary~\ref{cor:kernel-diameter}
gives $\term{def:orbit-projection-bound}{D}=(\term{def:abelian-lift-series}{s}\term{def:classical-space}{q}^{\term{def:classical-space}{r}})^{O(1)}$,
including $\term{def:orbit-projection-bound}{D}=0$ for the empty product.
\pstep Each coordinate image is generated by perfect copies by
Lemma~\ref{lem:classical-embedding}, so the determinant on each constituent
is one and $\term{def:orbit-projective-readings}{R}/N$ embeds in a
product of scalar groups with
\[
 \lambda^{\dim \term{def:orbit-projective-readings}{W}}=1,\qquad
 \term{def:exponent}{\operatorname{exp}(R/N)}\mid\lcm(1,\ldots,\term{def:classical-space}{r})=\exp(O(\term{def:classical-space}{r}))
\]
by the \hyperref[ext:primes]{binomial coefficient estimate} in Appendix~\ref{ext:elementary}.
\pstep In adapted bases $N\le U_1^{\term{def:abelian-lift-series}{s}}$, so superdiagonal multiplication
and the characteristic-$\term{def:classical-space}{p}$ power formula give
\[
 [U_i,U_j]\le U_{i+j},\quad \gamma_{\term{def:classical-space}{r}}\le U_{\term{def:classical-space}{r}}^{\term{def:abelian-lift-series}{s}}=1,\qquad
 (I+Z)^{\term{def:classical-space}{p}^e}=I+Z^{\term{def:classical-space}{p}^e}=I\quad(I+Z\in U_1),\quad \term{def:classical-space}{p}^e\le \term{def:classical-space}{p}\term{def:classical-space}{r}.
\]
\pstep Obtain short generators for $N$ using two sets of coset representatives.
\begin{enumerate}
\item Representatives $w_t$ of $\term{def:abelian-lift-series}{H}/\term{def:orbit-projective-readings}{R}$ of length $\le \term{def:orbit-projection-bound}{D}$, with $w_1=1$,
give generators $w_t x w_{t(x\term{def:orbit-projective-readings}{R})}^{-1}$ of $\term{def:orbit-projective-readings}{R}$
for $x\in \term{def:abelian-lift-series}{X}^{\pm1}$, since for $t_i=x_1\cdots x_i \term{def:orbit-projective-readings}{R}$ and $t_0=t_m=1$,
\[
 \prod_{i=1}^m (w_{t_{i-1}}x_iw_{t_i}^{-1})=x_1\cdots x_m.
\]
\item In $\term{def:orbit-projective-readings}{R}/N$ retain at most $\lb|\term{def:abelian-lift-series}{H}|$ subgroup-enlarging generators
by doubling and reduce powers modulo their orders.
\item Since $\lb|\term{def:abelian-lift-series}{H}|\le \term{def:abelian-lift-series}{s}\term{def:classical-space}{r}^2\lb \term{def:classical-space}{q}$, the resulting representatives for $\term{def:abelian-lift-series}{H}/N$
have length $u\le \term{def:orbit-projection-bound}{D}+(2\term{def:orbit-projection-bound}{D}+1)\exp(O(\term{def:classical-space}{r}))\lb|\term{def:abelian-lift-series}{H}|=(\term{def:abelian-lift-series}{s}\term{def:classical-space}{q}^{\term{def:classical-space}{r}})^{O(1)}$,
so the same telescoping gives generators $Y$ of $N$ of length $\le2u+1$.
\end{enumerate}
\pstep The left-nested $\term{def:commutator}{[y_1,\ldots,y_i]}$
with $y_j\in Y$ generate $\gamma_i/\gamma_{i+1}$ by induction.
\begin{itemize}
\item For $i=1$ use the images of $Y$.
\item Modulo $\gamma_{i+2}$ the values of
$[\gamma_i,N]$ are central in $N$, so the commutator is multiplicative
in each entry and replacing the first modulo $\gamma_{i+1}$ has no effect.
\end{itemize}
\pstep At level $i$ the $\term{def:commutator}{[y_1,\ldots,y_i]}$ have length
$\le3\cdot2^{i-1}-2$ in $Y$ by the recurrence $l_{i+1}=2l_i+2$,
$l_1=1$, and at most $\lb|\gamma_i/\gamma_{i+1}|$ of them generate
the \term{def:groups}{section} by doubling.
\pstep Correcting the representative successively modulo
$\gamma_2,\ldots,\gamma_{\term{def:classical-space}{r}}$ with powers below $\term{def:classical-space}{p}\term{def:classical-space}{r}$ gives
\[
 \begin{aligned}
 \term{def:signed-diam}{\operatorname{diam}_{\rm signed}}(\term{def:abelian-lift-series}{H},\term{def:abelian-lift-series}{X})
 &\le u+(2u+1)\term{def:classical-space}{p}\term{def:classical-space}{r}\,2^{\term{def:classical-space}{r}+1}\sum_{i<\term{def:classical-space}{r}}\lb|\gamma_i/\gamma_{i+1}|\\
 &\le u+(2u+1)\term{def:classical-space}{p}\term{def:classical-space}{r}\,2^{\term{def:classical-space}{r}+1}\lb|\term{def:abelian-lift-series}{H}|=(\term{def:abelian-lift-series}{s}\term{def:classical-space}{q}^{\term{def:classical-space}{r}})^{O(1)}.
 \end{aligned}\qedhere
\]
\end{proof}

\subsubsection{Reading a projective matrix}

The \term{def:reader}{reader} will first recover a matrix up to scalars. To avoid
a search through the whole group it then works with factors of
bounded \term{def:rank-change}{rank change}. We measure \term{def:circuit-depth}{circuit depth}
from the bits of the matrix entries.

\begin{definition}[Factorization by small changes]\label{def:classical-factors}
A factorization by small changes of $g\in \term{def:full-classical}{J}$ has the form $g=f_1\cdots f_m$ with $m=O(\term{def:classical-space}{r})$, $f_i\in \term{def:full-classical}{J}$ and $\term{def:rank-change}{\rank(f_i-I)}\le4$ for every $i$.
\end{definition}

\begin{lemma}[Reading the quotient]\label{lem:coset-prefix}
From a \term{def:classical-factors}{factorization by small changes}
one can compute all prefix products modulo
$\term{def:classical-group}{K}$ in depth $O(\term{def:classical-space}{r}\log \term{def:classical-space}{q})$.
\end{lemma}
\begin{proof}
\proofid{ps:lem:coset-prefix}
\pstep Compute the prefix images of $\term{def:classical-factors}{f_1}\cdots \term{def:classical-factors}{f_m}$ in two stages.
\begin{enumerate}
\item Write $\term{def:classical-factors}{f_i}-I=AB$ through a four-space, padding by zeros, so a table on the at most $\term{def:classical-space}{q}^{8\term{def:classical-space}{r}}$ distinct matrices $I+AB\in \term{def:full-classical}{J}$ gives each $\term{def:classical-factors}{f_i}\term{def:classical-group}{K}$ by parallel equality tests and a balanced OR per output bit in depth $O(\term{def:classical-space}{r}\log \term{def:classical-space}{q})$.
\item By Theorem~\ref{ext:classical-indices}, $\term{def:classical-group}{K}\trianglelefteq \term{def:full-classical}{J}$ and $[\term{def:full-classical}{J}:\term{def:classical-group}{K}]\le4(\term{def:classical-space}{q}+1)$, so balanced multiplication in $\term{def:full-classical}{J}/\term{def:classical-group}{K}$ gives all prefix products in further depth $O(\log(2\term{def:classical-space}{r})\log \term{def:classical-space}{q})$.\qedhere
\end{enumerate}
\end{proof}

\begin{lemma}[Correcting cosets]\label{lem:cosets}
For a product lying in $\term{def:classical-group}{K}$, a
\term{def:classical-factors}{factorization by small changes}
can be converted in depth $O(\term{def:classical-space}{r}\log \term{def:classical-space}{q})$ into a factorization in $\term{def:classical-group}{K}$
with $\term{def:classical-space}{q}^{O(\term{def:classical-space}{r})}$ choices per position.
\end{lemma}
\begin{proof}
\proofid{ps:lem:cosets}
\psetup Fix one section $s:\term{def:full-classical}{J}/\term{def:classical-group}{K}\to \term{def:full-classical}{J}$ with $s(\term{def:classical-group}{K})=1$, independently of the input. Set $t_0=1$, $t_i=s(\term{def:classical-factors}{f_1}\cdots \term{def:classical-factors}{f_i}\term{def:classical-group}{K})$ and $a_i=t_{i-1}\term{def:classical-factors}{f_i} t_i^{-1}$.
\pstep Lemma~\ref{lem:coset-prefix} computes the cosets, and $t_0=t_m=1$ makes the corrected factors telescope
\[
  \begin{aligned}
    t_{i-1}\term{def:classical-factors}{f_i}\term{def:classical-group}{K}&=t_i\term{def:classical-group}{K} \quad\Longrightarrow\quad a_i\in \term{def:classical-group}{K}, \\
    a_1\cdots a_m&=t_0 \term{def:classical-factors}{f_1}\cdots \term{def:classical-factors}{f_m} t_m^{-1}=\term{def:classical-factors}{f_1}\cdots \term{def:classical-factors}{f_m}.
  \end{aligned}
\]
\pstep By Theorem~\ref{ext:classical-indices}, the choices of $\term{def:classical-factors}{f_i}$ and its two adjacent prefix cosets give at most $\term{def:classical-space}{q}^{8\term{def:classical-space}{r}}[\term{def:full-classical}{J}:\term{def:classical-group}{K}]^2\le16\term{def:classical-space}{q}^{8\term{def:classical-space}{r}}(\term{def:classical-space}{q}+1)^2=\term{def:classical-space}{q}^{O(\term{def:classical-space}{r})}$ possibilities for $a_i$ and hence for its image in $\term{def:classical-quotient}{T}$, allowing the final lookups in depth $O(\term{def:classical-space}{r}\log \term{def:classical-space}{q})$.
\end{proof}

Conjugation cannot detect a scalar factor of $g$. To see how to
recover all the columns with the \emph{same} scalar factor, suppose
we can conjugate the matrix units. Any nonzero column of
$gE_{11}g^{-1}$ is a multiple of $ge_1$. Applying $gE_{i1}g^{-1}$
to it gives that same multiple of $ge_i$. The remaining task is
to obtain the conjugated matrix units at small depth.

\begin{lemma}[Recovering a matrix up to scalar]\label{lem:scalar-recovery}
For a fixed list generating an absolutely irreducible subgroup of $\term{def:full-classical}{\GL}_{\term{def:classical-space}{r}}(\term{def:classical-space}{q})$, the entries of its conjugates by $g\in\term{def:full-classical}{\GL}_{\term{def:classical-space}{r}}(\term{def:classical-space}{q})$ determine a nonzero scalar multiple of $g$ in \term{def:circuit-depth}{depth} $O(\log^2(2\term{def:classical-space}{r})\log \term{def:classical-space}{q})$.
\end{lemma}
\begin{proof}
\proofid{ps:lem:scalar-recovery}
\psetup Denote the span of products of at most $i$ list elements by $U_i$, including the empty product. For a product basis $(P_\nu)$ of the matrix algebra write $E_{ij}=\sum_\nu c_{ij\nu}P_\nu$ for the matrix units. Write $w$ for the first nonzero column of $gE_{11}g^{-1}$ and $e_i$ for the standard basis vectors. Encode each field element in $\lceil\lb \term{def:classical-space}{q}\rceil$ bits.
\pstep Obtain a basis of short products.
\begin{enumerate}
\item The monoid generated by the list is a finite group, and absolute irreducibility and the \hyperref[ext:span]{matrix span argument} give the full matrix algebra after scalar extension, hence span of dimension $\term{def:classical-space}{r}^2$ over $\term{def:classical-space}{\F_q}$ by invariance of dimension.
\item If $U_i=U_{i+1}$, then $U_i a\subseteq U_i$ for each list element $a$, so all products belong to $U_i$.
\item The spans thus grow strictly until full and products of length $\le \term{def:classical-space}{r}^2$ suffice.
\end{enumerate}
\pstep Compute the conjugated matrix units in parallel.
\begin{enumerate}
\item Fixed tables give field addition and multiplication in depth $O(\log \term{def:classical-space}{q})$.
\item Matrix multiplication has depth $O(\log(2\term{def:classical-space}{r})\log \term{def:classical-space}{q})$ by balanced summation.
\item Balanced products and sums take depth $O(\log^2(2\term{def:classical-space}{r})\log \term{def:classical-space}{q})$ to compute
\[
  gE_{ij}g^{-1}=\sum_\nu c_{ij\nu}gP_\nu g^{-1}.
\]
\end{enumerate}
\pstep The image of $gE_{11}g^{-1}$ is $\langle ge_1\rangle$, so $w=\lambda ge_1$ with $\lambda\in\term{def:classical-space}{\F_q^\times}$, giving $(gE_{i1}g^{-1})w=\lambda ge_i$ for $1\le i\le\term{def:classical-space}{r}$.
\pstep Testing columns for zero and selecting the first nonzero column in parallel, followed by these matrix-vector products, adds \term{def:circuit-depth}{depth} $O(\log(2\term{def:classical-space}{r})\log \term{def:classical-space}{q})$.
\end{proof}

\Needspace{12\baselineskip}
\subsection{Positive inverses and exact lengths}\label{sec:inverse}

For a permutation of order three, $y^2$ spells $y^{-1}$.
For one of order five, $y^4$ works. Our word must be fixed before we
know the assignment, so we cannot choose a spelling by inspecting the
order. The merge in Lemma~\ref{lem:merge-inv} combines two proposed
spellings and works wherever either proposal \term{def:candidate-success}{succeeds}.
To place the result in a prescribed number of positions,
Lemma~\ref{lem:exactlength} supplies two ways to fill unused positions
without changing the value.

\begin{symbols}
\sym{def:candidate}{Y}{input alphabet}
\sym{def:mixed}{C_i}{mixed identity coefficient}
\sym{def:mixed}{b}{length of the mixed identity}
\sym{def:merge-template}{A(z)}{inverse template for a candidate}
\sym{def:weighted-letters}{\len(z)}{total weight of a word}
\sym{def:padding-data}{V}{degree-zero inverse}
\sym{def:padding-data}{B_0}{letter inverted by $V$}
\sym{def:padding-data}{u}{common inverse length}
\sym{def:expansion}{W^+}{positive expansion of $W$}
\end{symbols}

\begin{definition}[Inverse candidate\defcompare{XRSep}{\S5.2}]\label{def:candidate}
An inverse candidate on an alphabet $Y$ is a map $y\mapsto P_y\in Y^*$ assigning a \term{def:positive-word}{positive word} to each letter.
\end{definition}

\begin{definition}[Success on an input\defcompare{XRSep}{\S5.2}]\label{def:candidate-success}
For an assignment $\xi:\term{def:candidate}{Y}\to G$ extended multiplicatively to $\term{def:candidate}{Y}^*$,
a \term{def:candidate}{candidate} $\term{def:candidate}{P}$ succeeds if
\[
 \xi(y\term{def:candidate}{P_y})=1\qquad(y\in \term{def:candidate}{Y}).
\]
The input group $G$ may vary and may be a direct power.
\end{definition}

For example, if all letter orders divide $d$, then $P_y=y^{d-1}$
succeeds. This is the $d$-inverse construction of
\cite[Definition~3.3]{XR}. To combine two candidates we need the
inverse of a product such as $B(z)z$, even when we do not know
which candidate succeeds. We use the substitution of
\cite[Section~5.2]{XRSep}. In \eqref{eq:mixed} the first $x$ is
the element to invert. The remaining $b-1$ copies become slots
into which we can put the whole product.

\begin{definition}[Inverse template]\label{def:merge-template}
Fix signed words on $\term{def:candidate}{Y}$ of length at most $s$ whose values on each assignment under consideration are the coefficients of a \term{def:mixed}{mixed identity} of common length $\term{def:mixed}{b}$. For a \term{def:candidate}{candidate} $\term{def:candidate}{P}$ let $C_i^+$ be the spelling obtained by replacing each $y^{-1}$ by the \term{def:positive-word}{positive word} $\term{def:candidate}{P_y}$. Its inverse template is $A(z)=C_1^+zC_2^+\cdots zC_{\term{def:mixed}{b}}^+$.
\end{definition}

\localterm{def:weighted-letters}{Word weight}Give each letter a nonnegative weight. For $z=z_1\cdots z_m$ put $\len(z)=\sum_{i=1}^m\len(z_i)$, counting repetitions.

\begin{definition}[Merge of two candidates~\defcite{XRSep}{Lemma~5.4}]\label{def:merge-candidates}
For \term{def:merge-template}{templates} $\term{def:merge-template}{A},\term{def:merge-template}{B}$ the merged candidate assigns to each letter $z$ the \term{def:positive-word}{positive word}
\[
 \term{def:merge-template}{A}(\term{def:merge-template}{B}(z)z)\,\term{def:merge-template}{B}(z\term{def:merge-template}{A}(1)),
\]
where $1$ denotes the empty word.
\end{definition}

\begin{lemma}[Merging inverse candidates]\label{lem:merge-inv}
The \term{def:merge-candidates}{merged candidate} \term{def:candidate-success}{succeeds} wherever
either \term{def:candidate}{input candidate} \term{def:candidate-success}{succeeds}.
\end{lemma}
\begin{proof}
\proofid{ps:lem:merge-inv}
\pstep By \eqref{eq:mixed}, each \term{def:candidate-success}{successful} \term{def:merge-template}{template} inverts any group element substituted in its argument slots, giving two ways to evaluate the merge.
\begin{itemize}
\item If $\term{def:merge-template}{A}$ \term{def:candidate-success}{succeeds}, then $\term{def:merge-template}{A}(1)=1$ and
\[
  \term{def:merge-template}{A}(\term{def:merge-template}{B}(z)z)\term{def:merge-template}{B}(z\term{def:merge-template}{A}(1))=(\term{def:merge-template}{B}(z)z)^{-1}\term{def:merge-template}{B}(z)=z^{-1}.
\]
\item If $\term{def:merge-template}{B}$ \term{def:candidate-success}{succeeds}, then $\term{def:merge-template}{B}(z)z=1$ and
\[
  \term{def:merge-template}{A}(\term{def:merge-template}{B}(z)z)\term{def:merge-template}{B}(z\term{def:merge-template}{A}(1))=\term{def:merge-template}{A}(1)(z\term{def:merge-template}{A}(1))^{-1}=z^{-1}.\qedhere
\]
\end{itemize}
\end{proof}

\begin{lemma}[Weight of a merge]\label{lem:merge-weight}
If the substituted coefficient words in the two \term{def:merge-template}{templates} have
\term{def:weighted-letters}{total weights} $\alpha,\beta$, the \term{def:merge-candidates}{merged word}
has \term{def:weighted-letters}{weight}
$\term{def:mixed}{b}(\alpha+\beta)+(\term{def:mixed}{b}^2-1)\term{def:weighted-letters}{\len(z)}$.
\end{lemma}
\begin{proof}
\proofid{ps:lem:merge-weight}
\pstep Count the occurrences of the substituted argument in each \term{def:merge-template}{template} and add their \term{def:weighted-letters}{weights},
\[
  \begin{aligned}
    \term{def:weighted-letters}{\len}(\term{def:merge-template}{A}(\term{def:merge-template}{B}(z)z))&=\alpha+(\term{def:mixed}{b}-1)(\beta+\term{def:mixed}{b}\term{def:weighted-letters}{\len(z)}), \\
    \term{def:weighted-letters}{\len}(\term{def:merge-template}{B}(z\term{def:merge-template}{A}(1)))&=\beta+(\term{def:mixed}{b}-1)(\term{def:weighted-letters}{\len(z)}+\alpha), \\
    \term{def:weighted-letters}{\len}(\term{def:merge-template}{A}(\term{def:merge-template}{B}(z)z)\term{def:merge-template}{B}(z\term{def:merge-template}{A}(1)))&=\term{def:mixed}{b}(\alpha+\beta)+(\term{def:mixed}{b}^2-1)\term{def:weighted-letters}{\len(z)}.
  \end{aligned}\qedhere
\]
\end{proof}

\begin{corollary}[Length of a merge]\label{cor:merge-length}
For \term{def:candidate}{candidates} of length at most $u$, the
\term{def:merge-candidates}{merged inverse} of each letter has length $O(\term{def:mixed}{b}^2(\term{def:merge-template}{s}+1)(u+1))$.
\end{corollary}
\begin{proof}
\proofid{ps:cor:merge-length}
\pstep At unit letter \term{def:weighted-letters}{weight} each coefficient total is $\le \term{def:mixed}{b}\term{def:merge-template}{s}(u+1)$, so Lemma~\ref{lem:merge-weight} bounds the length by
\[
  \term{def:mixed}{b}\cdot2\term{def:mixed}{b}\term{def:merge-template}{s}(u+1)+\term{def:mixed}{b}^2-1=O(\term{def:mixed}{b}^2(\term{def:merge-template}{s}+1)(u+1)).\qedhere
\]
\end{proof}

\begin{definition}[Degree zero~\defcite{XRSep}{\S5.3}]\label{def:zero-degree}
A \term{def:word}{signed word} $W=y_1^{\varepsilon_1}\cdots y_m^{\varepsilon_m}$
has degree zero if it belongs to the kernel of the homomorphism
sending every generator to $1\in\mathbb Z$, that is,
$\deg W=\sum_{i=1}^m\varepsilon_i=0$.
\end{definition}

For example, $xy^{-1}$ has degree zero even though the two letters
are different. If each inverse is replaced by $\term{def:padding-data}{u}$ positive letters,
each forward and inverse pair contributes $1+\term{def:padding-data}{u}$ letters.
This divisibility is what makes exact padding possible.

\localterm{def:expansion}{Positive expansion}Given positive spellings of all letter inverses of common length $\term{def:padding-data}{u}$, let $W^+$ be the positive expansion obtained by substituting these spellings for all inverse occurrences in $W$.
\localterm{def:padding-data}{Padding data}Fix one positive inverse spelling per letter, all of the same length $u$ and valid on the whole family of assignments, together with a \term{def:zero-degree}{degree-zero word} $V$ representing $B_0^{-1}$ for a fixed letter $B_0$.

The padding argument of \cite[Lemma~5.5]{XRSep} uses two words
representing the identity. The shorter construction adds $u+1$
letters at a time. The other adds one letter modulo $u+1$, so at
most $u$ copies suffice to correct the residue.

\begin{lemma}[Exact length]\label{lem:exactlength}
With these \term{def:padding-data}{padding data}, every
\term{def:word}{signed word} $W$ has a positive spelling at every exact length
$n\ge|\term{def:expansion}{W^+}|+\term{def:padding-data}{u}(1+|\term{def:expansion}{V^+}|)$.
\end{lemma}
\begin{proof}
\proofid{ps:lem:exactlength}
\psetup Let $t\in\{0,\ldots,\term{def:padding-data}{u}\}$ be the residue of $n-|\term{def:expansion}{W^+}|$ modulo $\term{def:padding-data}{u}+1$.
\pstep The padding data supply two neutral words.
\begin{itemize}
\item A letter followed by a positive inverse gives $1$ in length $\term{def:padding-data}{u}+1$.
\item Degree zero gives $(\term{def:padding-data}{u}+1)\mid|\term{def:expansion}{V^+}|$, so $\term{def:padding-data}{B_0}\term{def:expansion}{V^+}$ represents $1$ in length $1+|\term{def:expansion}{V^+}|\equiv1\bmod(\term{def:padding-data}{u}+1)$.
\end{itemize}
\pstep After appending $t$ copies of $\term{def:padding-data}{B_0}\term{def:expansion}{V^+}$ to $\term{def:expansion}{W^+}$, fill with the first neutral word since
\[
 n-|\term{def:expansion}{W^+}|-t(1+|\term{def:expansion}{V^+}|)\in(\term{def:padding-data}{u}+1)\Z_{\ge0}.\qedhere
\]
\end{proof}

\clearpage
\section{Period trees and abelian comparisons}\label{sec:period-method}

When a word acts repeatedly, different inputs can return to their
starting points at different times. We need to choose positions
in the word before we know the input. \focusresult{th:tree} groups
periods by divisibility tests until each group has a small common
multiple. In an abelian quotient we can compare sums instead of
waiting for a return. \focusresult{cor:allabelian} gives two disjoint
sets of positions whose sums agree for every abelian image considered below.

\Needspace{12\baselineskip}
\subsection{Grouping periods by divisibility}\label{sec:tree}

For a fixed set of periods, Xu and Regan
\cite[Lemmas~10.1 and~10.2]{XRSep} use frequent prime divisors to
obtain a small common multiple at each leaf. Here a period can
decrease when we pass to a quotient. We test prime \emph{powers}
and keep track of how many times the period may still change.

The period of a point can decrease when we pass to a quotient.
A divisibility test already made may then give the wrong answer for
the smaller period. The tree allows a bounded number of these changes.
Its depth determines how many times we must pay for a split in
Section~\ref{sec:orbit-routing}.

\begin{symbols}
\sym{def:period-range}{R}{upper bound on periods}
\sym{def:period-range}{h}{current odd period}
\sym{def:tree}{\mathcal B}{selected odd primes}
\sym{def:tree}{S}{no threshold divides the period}
\sym{def:tree}{T}{at least one threshold divides the period}
\sym{def:exception}{E}{number of permitted exceptions}
\sym{def:remaining-pair}{j}{exceptions still available}
\sym{def:weights}{W_{\rm tot}}{total weight at a node}
\sym{def:frequent}{a_\ell}{largest frequent exponent for $\ell$}
\sym{def:frequent-product}{D}{product of frequent prime powers}
\end{symbols}

\begin{definition}[Period range]\label{def:period-range}
For a power of two $R\ge1$, call $h$ admissible if $1\le h\le R$ and $h$ is odd.
\end{definition}

\begin{definition}[Period test]\label{def:tree}
A period test specifies odd primes $\ell\in\mathcal B$ and integers $a_\ell\ge0$ with $\ell^{a_\ell+1}\le \term{def:period-range}{R}$. On an \term{def:period-range}{admissible period} $\term{def:period-range}{h}$ it returns
\[
 \begin{cases}
 S & \text{if }\ell^{a_\ell+1}\nmid \term{def:period-range}{h}\text{ for every }\ell\in\mathcal B,\\
 T & \text{if }\ell^{a_\ell+1}\mid \term{def:period-range}{h}\text{ for some }\ell\in\mathcal B.
 \end{cases}
\]
\end{definition}

\begin{definition}[Exceptional step]\label{def:exception}
For an integer $E\ge0$, starting at $(\term{def:period-range}{h},E)$ with $\term{def:period-range}{h}$ an \term{def:period-range}{admissible period},
a path at $(\term{def:period-range}{h},\term{def:remaining-pair}{j})$ follows one of two rules at a \term{def:tree}{test}.
\[
 (\term{def:period-range}{h},\term{def:remaining-pair}{j})\longmapsto
 \begin{cases}
 (\term{def:period-range}{h},\term{def:remaining-pair}{j}) & \text{on the indicated branch (ordinary step)},\\
 (d,\term{def:remaining-pair}{j}-1),\quad d\mid \term{def:period-range}{h},\ d>0 & \text{on either branch if }\term{def:remaining-pair}{j}>0\text{ (exceptional step)}.
 \end{cases}
\]
\end{definition}

For instance, test divisibility by $9$ with $\term{def:period-range}{R}=32$. Period $15$
takes branch $\term{def:tree}{S}$ and period $27$ takes branch $\term{def:tree}{T}$. If we later
pass to a quotient where $27$ drops to $3$, the original choice of
$\term{def:tree}{T}$ is no longer the answer for the smaller period. An exception
lets the path retain this earlier choice. The leaf multiple must
cover every period that can still occur on that path.

\begin{definition}[Period tree]\label{def:period-tree}
A period tree for $(\term{def:period-range}{R},\term{def:exception}{E})$ is a binary tree of \term{def:tree}{period tests}. Each leaf carries a positive integer $D\le \term{def:period-range}{R}^8$ divisible by every final period of a path reaching it with at most $\term{def:exception}{E}$ \term{def:exception}{exceptions}.
\end{definition}

\begin{theorem}[Period tree]\label{th:tree}\prooflink{th:tree}
There exists a \term{def:period-tree}{period tree} for $(\term{def:period-range}{R},\term{def:exception}{E})$
of depth $O(\log(2\term{def:period-range}{R})+\term{def:exception}{E})$.
\end{theorem}

\localterm{def:remaining-pair}{Period with remaining exceptions}At a node retain each distinct pair $(\term{def:period-range}{h},j)$ of current period and number of \term{def:exception}{exceptions} left. Start with $(\term{def:period-range}{h},\term{def:exception}{E})$ for every admissible $\term{def:period-range}{h}$.
\localterm{def:pair-weight}{Weight of a pair}Give \term{def:remaining-pair}{pair $(h,j)$} weight $\term{def:period-range}{h}^2\,256^{\term{def:remaining-pair}{j}}$.
\localterm{def:weights}{Total weight at a node}The total weight is $W_{\rm tot}=\sum_{(\term{def:period-range}{h},\term{def:remaining-pair}{j})}\term{def:pair-weight}{h^2\,256^j}$. The weight of a set of periods sums the same terms over all pairs with $\term{def:period-range}{h}$ in that set.

The weight balances two costs. A large period has many possible
divisors, so we charge it quadratically. A remaining exception
can send those divisors to either child, so we reserve a factor
$256$ that is released when the exception is spent.

\begin{lemma}[Cost of exceptions]\label{lem:exceptions}
In either child, exceptional transitions add at most $\term{def:weights}{W_{\rm tot}}/128$
to the \term{def:weights}{weight}.
\end{lemma}
\begin{proof}
\proofid{ps:lem:exceptions}
\pstep Track the contribution of a pair $(\term{def:period-range}{h},\term{def:remaining-pair}{j})$ to either child.
\begin{itemize}
\item An ordinary transition sends each pair $(\term{def:period-range}{h},\term{def:remaining-pair}{j})$ with its unchanged \term{def:weights}{weight} $\term{def:pair-weight}{h^2 256^j}$ only to the indicated child.
\item Each \term{def:exception}{exception} costs a factor $256$, so summing over pairs adds at most $\term{def:weights}{W_{\rm tot}}/128$ per child by
\[
  \sum_{d\mid \term{def:period-range}{h}}d^2\,256^{\term{def:remaining-pair}{j}-1}\le \term{def:period-range}{h}^2\,256^{\term{def:remaining-pair}{j}-1}\sum_{m\ge1}m^{-2}<\term{def:period-range}{h}^2\,256^{\term{def:remaining-pair}{j}}/128.\qedhere
\]
\end{itemize}
\end{proof}

\localterm{def:frequent}{Frequent prime powers}When $\term{def:weights}{W_{\rm tot}}>0$ call a prime power frequent if its multiples carry \term{def:weights}{weight} at least $\term{def:weights}{W_{\rm tot}}/8$. For each prime $\ell$ put $a_\ell=\max(\{0\}\cup\{a\in\Z_{>0}:\ell^a\text{ is frequent}\})$.
\localterm{def:frequent-product}{Product of frequent powers}Put $D=\prod_\ell\ell^{\term{def:frequent}{a_\ell}}$ at such a node and $D=1$ at an empty node.

\begin{lemma}[Size of the common multiple]\label{lem:freq}
The \term{def:frequent-product}{product $D$} is at most $\term{def:period-range}{R}^8$.
\end{lemma}
\begin{proof}
\proofid{ps:lem:freq}
\psetup At a nonempty node sample a pair $(\term{def:period-range}{h},\term{def:remaining-pair}{j})$ with probability $\term{def:pair-weight}{h^2\,256^j}/\term{def:weights}{W_{\rm tot}}$.
\pstep The estimate follows from the frequency threshold when the \term{def:weights}{weight} is positive.
\begin{itemize}
\item For $\term{def:weights}{W_{\rm tot}}>0$, the probability of each frequent divisibility is at least $1/8$, so
\[
  \log \term{def:period-range}{R}\ge\mathbb E[\log \term{def:period-range}{h}]\ge \sum_\ell \term{def:frequent}{a_\ell}\log\ell\cdot\Pr(\ell^{\term{def:frequent}{a_\ell}}\mid \term{def:period-range}{h})\ge\tfrac18\log \term{def:frequent-product}{D}.
\]
\item At an empty node $\term{def:frequent-product}{D}=1\le \term{def:period-range}{R}^8$ by definition.\qedhere
\end{itemize}
\end{proof}

If the divisors of $\term{def:frequent-product}{D}$ already carry half the weight,
testing whether $\term{def:period-range}{h}\mid \term{def:frequent-product}{D}$ may send nearly
everything to one child. Repeat the test until either enough ordinary
answers force a common multiple or enough exceptions reduce the weight.
\begin{lemma}[Repeating a test]\label{lem:repeated-test}
At a nonempty node where divisors of $\term{def:frequent-product}{D}$ carry at least half the \term{def:weights}{weight},
one can repeat the same \term{def:tree}{test} until, after $1\le m\le2\term{def:exception}{E}+1$ tests,
the branch ends at a leaf or retains at most $(9/10)^m$ of its initial weight.
\end{lemma}
\begin{proof}
\proofid{ps:lem:repeated-test}
\psetup Fix the initial $\term{def:frequent-product}{D}$ and use one \term{def:tree}{test} with $\term{def:tree}{\mathcal B}=\{\ell\text{ odd prime}:\ell^{\term{def:frequent}{a_\ell}+1}\le\term{def:period-range}{R}\}$. Write $\term{def:weights}{W'}$ for the stopping weight and $i$ for the number of answers of each kind at a first tie.
\pstep By the factorization of $\term{def:frequent-product}{D}$, an admissible $\term{def:period-range}{h}$ fails to divide $\term{def:frequent-product}{D}$ precisely when one of the chosen prime powers divides $\term{def:period-range}{h}$.
\pstep Repeat the \term{def:tree}{test} with the original $\term{def:frequent-product}{D}$ fixed.
\begin{itemize}
\item On an initial $\term{def:tree}{T}$, restart with a fresh split since Lemma~\ref{lem:exceptions} gives
\[
  \term{def:weights}{W'}\le(1/2+1/128)\term{def:weights}{W_{\rm tot}}.
\]
\item After an initial $\term{def:tree}{S}$, stop at the first tie in counts or when the number of $\term{def:tree}{S}$ \term{def:tree}{answers} reaches $\term{def:exception}{E}+1$.
\end{itemize}
\pstep Before the first tie after an initial $\term{def:tree}{S}$, the $\term{def:tree}{S}$ count leads, so we can match each $\term{def:tree}{T}$ through the tie to a distinct earlier $\term{def:tree}{S}$.
\pstep Each pair costs at least one \term{def:exception}{exception} since an ordinary $\term{def:tree}{S}$ forces all later periods to divide $\term{def:frequent-product}{D}$, making the paired $\term{def:tree}{T}$ exceptional.
\pstep For each exact set of exceptional positions ordinary steps preserve the weight of surviving pairs, so summing the bound of Lemma~\ref{lem:exceptions} over at most $2^{2\term{ps:lem:repeated-test}{i}}$ sets gives
\[
  \term{def:weights}{W'}\le 2^{2i}(1/128)^i\,\term{def:weights}{W_{\rm tot}}=32^{-i}\term{def:weights}{W_{\rm tot}}.
\]
\pstep After an initial $\term{def:tree}{S}$ the two stopping rules give the stated bounds.
\begin{itemize}
\item At a tie $m=2i\le 2\term{def:exception}{E}$ and $\term{def:weights}{W'}\le32^{-i}\term{def:weights}{W_{\rm tot}}\le(9/10)^m\term{def:weights}{W_{\rm tot}}$.
\item The $(\term{def:exception}{E}+1)$st $\term{def:tree}{S}$ occurs by test $2\term{def:exception}{E}+1$ if no tie intervenes. At least one $\term{def:tree}{S}$ was ordinary on each surviving path, so all final periods divide the fixed $\term{def:frequent-product}{D}\le\term{def:period-range}{R}^8$ by Lemma~\ref{lem:freq}.\qedhere
\end{itemize}
\end{proof}

\begin{proof}[Proof of Theorem~\ref{th:tree}]
\proofid{ps:th:tree}
\psetup At a nonempty node let $A_\ell$ be the set of current periods divisible by
$\ell^{\term{def:frequent}{a_\ell}+1}$, for odd primes $\ell$ with
$\ell^{\term{def:frequent}{a_\ell}+1}\le \term{def:period-range}{R}$. Write $w(A)$ for the \term{def:weights}{weight} of a set of periods.
\pstep At each restart compute $\term{def:frequent-product}{D}\le\term{def:period-range}{R}^8$ by Lemma~\ref{lem:freq}, taking $\term{def:frequent-product}{D}=1$ at an empty node.
\begin{itemize}
\item Stop with leaf label $\term{def:frequent-product}{D}$ if every current period divides it.
\item If divisors of $\term{def:frequent-product}{D}$ carry at least $\term{def:weights}{W_{\rm tot}}/2$ and the node is nonterminal, use Lemma~\ref{lem:repeated-test}.
\item Otherwise use the single \term{def:tree}{test} constructed below and restart in each child.
\end{itemize}
\pstep In the remaining case prime factorization and maximality of each \term{def:frequent}{frequent exponent} give
\[
 \bigcup_\ell \term{ps:th:tree}{A_\ell}
   =\{\term{def:period-range}{h}\text{ current}:\term{def:period-range}{h}\nmid\term{def:frequent-product}{D}\},
 \qquad w\Big(\bigcup_\ell \term{ps:th:tree}{A_\ell}\Big)>\tfrac12\term{def:weights}{W_{\rm tot}},
 \qquad w(\term{ps:th:tree}{A_\ell})<\tfrac18\term{def:weights}{W_{\rm tot}}.
\]
\pstep Add primes to $\term{def:tree}{\mathcal B}$ in any order until the union first reaches one eighth of the weight, so the last increment of less than one eighth leaves the \term{def:tree}{$T$ branch} with ordinary weight
\[
 \tfrac18\term{def:weights}{W_{\rm tot}}
 \le w\Big(\bigcup_{\ell\in\term{def:tree}{\mathcal B}}\term{ps:th:tree}{A_\ell}\Big)
 <\tfrac14\term{def:weights}{W_{\rm tot}}.
\]
\pstep By Lemma~\ref{lem:exceptions} either child has weight at most $(7/8+1/128)\term{def:weights}{W_{\rm tot}}<(9/10)\term{def:weights}{W_{\rm tot}}$.
\pstep Each segment of $m$ tests ending at a nonempty restart multiplies the \term{def:weights}{weight} by at most $(9/10)^m$, so the minimum positive weight $1$ and at most $2\term{def:exception}{E}+1$ final tests give
\[
  \begin{aligned}
    \term{def:weights}{W_{\rm tot}}(\text{root})&=256^{\term{def:exception}{E}}\sum_{\substack{\term{def:period-range}{h}\le \term{def:period-range}{R}\\\term{def:period-range}{h}\ {\rm odd}}}\term{def:period-range}{h}^2\le256^{\term{def:exception}{E}} \term{def:period-range}{R}^3, \\
    \text{depth}&\le \frac{\log(256^{\term{def:exception}{E}}\term{def:period-range}{R}^3)}{\log(10/9)}+2\term{def:exception}{E}+1.
  \end{aligned}\qedhere
\]
\end{proof}

\Needspace{12\baselineskip}
\subsection{Equal sums in abelian images}\label{sec:post}

Consider a word in which we may replace $\term{def:abelian-sequence}{x}$ by $\term{def:abelian-sequence}{z}\term{def:abelian-sequence}{x}$ at selected
positions, numbered from zero. Moving every copy of $\term{def:abelian-sequence}{x}$ to the
right leaves the factors $\term{def:abelian-sequence}{x}^i \term{def:abelian-sequence}{z} \term{def:abelian-sequence}{x}^{-i}$ at the selected positions
$i$. In an abelian image their product becomes a sum.
Although the order of $\term{def:abelian-sequence}{x}$ can be large, the lengths of its individual
cycles give a short recurrence for these summands. We use the
recurrence to choose two sets of positions of the same size with
equal sums. Lemma~\ref{lem:orbit-collision} applies the same sets
to repetitions at any stride.

For example, suppose $x^2=1$ and put $a=zx$, $b=x$.
Choose $a$ at positions $\{0,3\}$ or at positions $\{1,2\}$,
and $b$ elsewhere. The two words are $abba$ and $baab$.
After moving the four copies of $x$ to the right we get
$z(xzx^{-1})$ and $(xzx^{-1})z$, respectively. The products
have the same abelian image because each uses one even and one
odd position. Our actual choice of positions must work without
any restriction on the order of $x$.

We use the finite-difference argument of
\cite[Lemma~3.7]{XRSep}. There is a subtlety in applying a
recurrence to the abelian image. Conjugation by $x$ preserves
the subgroup but need not preserve the kernel of the map to
the image. We therefore take differences in the sequence of
images and realize each difference by a new element of the
subgroup.

\begin{symbols}
\sym{def:points}{k}{degree bound}
\sym{def:abelian-sequence}{x}{permutation normalizing the subgroup}
\sym{def:abelian-sequence}{K}{subgroup of $\Sym_k$}
\sym{def:abelian-sequence}{\psi}{homomorphism into an abelian group}
\sym{def:abelian-sequence}{z}{element whose conjugates are compared}
\sym{def:abelian-sequence}{u(t)}{sequence in an abelian image}
\sym{def:finite-difference}{\Delta_i}{difference with step $i$}
\sym{def:recurrence-basis}{P_k}{common annihilating polynomial}
\sym{def:recurrence-basis}{c_j(t)}{coefficients of the remainder of $X^t$}
\sym{def:recurrence-basis}{M}{order of the recurrence}
\sym{def:orbit-collision-code}{\rho(S)}{cardinality and coefficient sums of $S$}
\end{symbols}

\localterm{def:abelian-sequence}{Abelian sequence}Suppose $x\in\term{def:symmetric}{\Sym_k}$ normalizes $K\le\term{def:symmetric}{\Sym_k}$ and $\psi:K\to A$ is a homomorphism into an additive abelian group. For $z\in K$ call $u(t)=\psi(x^t z x^{-t})$ the associated abelian sequence.
\localterm{def:finite-difference}{Finite difference}For such an \term{def:abelian-sequence}{abelian sequence} we extend the usual forward difference \cite{DLMF} from step $1$ to step $i$ by setting $\Delta_i \term{def:abelian-sequence}{u(t)}=\term{def:abelian-sequence}{u(t+i)}-\term{def:abelian-sequence}{u(t)}$.

\localterm{def:recurrence-basis}{Recurrence coefficients}For a fixed degree bound $k\ge2$ put
\[
 P_k(X)=\left(\prod_{i=1}^{k^2}(X^i-1)\right)^k,\qquad
 M=\deg P_k=k\sum_{i=1}^{k^2}i\le k^5.
\]
Since $P_k$ is monic, division in $\mathbb Z[X]$ gives integers $c_j(t)$ defined by
\[
 X^t=Q_t(X)P_k(X)+\sum_{j=1}^M c_j(t)X^{j-1}\qquad(t\ge0).
\]
Thus the entire list of coefficients can be fixed before choosing the
permutations, the subgroup, or the abelian image.

\begin{corollary}[Universal integer coefficients]\label{cor:abel-coeff}
Every \term{def:abelian-sequence}{abelian sequence} on $k\ge2$ points is annihilated by
$\term{def:recurrence-basis}{P_k}$ in the forward shift and satisfies
\[
 \term{def:abelian-sequence}{u(t)}=\sum_{j=1}^{\term{def:recurrence-basis}{M}} \term{def:recurrence-basis}{c_j(t)}\term{def:abelian-sequence}{u(j-1)}\qquad(t\ge0).
\]
\end{corollary}
\begin{proof}
\proofid{ps:cor:abel-coeff}
\psetup Write $S$ for the forward shift, $(S\term{def:abelian-sequence}{u})(t)=\term{def:abelian-sequence}{u(t+1)}$, and order points by increasing $\term{def:abelian-sequence}{x}$-cycle length, breaking ties arbitrarily. At each stage with $\term{def:abelian-sequence}{z}\ne1$ take the first moved point $a$ and set $i=|\langle \term{def:abelian-sequence}{x}\rangle a|\cdot|\langle \term{def:abelian-sequence}{x}\rangle \term{def:abelian-sequence}{z}(a)|$.
\pstep A \term{def:finite-difference}{difference} amounts to replacing $\term{def:abelian-sequence}{z}$ by $\term{def:abelian-sequence}{z}^{-1}\term{def:abelian-sequence}{x}^i\term{def:abelian-sequence}{z}\term{def:abelian-sequence}{x}^{-i}$ since
\[
  \term{def:finite-difference}{\Delta_i} \term{def:abelian-sequence}{u(t)}=\term{def:abelian-sequence}{\psi}\big(\term{def:abelian-sequence}{x}^t(\term{def:abelian-sequence}{z}^{-1}\term{def:abelian-sequence}{x}^i\term{def:abelian-sequence}{z}\term{def:abelian-sequence}{x}^{-i})\term{def:abelian-sequence}{x}^{-t}\big).
\]
\pstep Since $i\le \term{def:points}{k}^2$ and $\term{def:abelian-sequence}{x}^i$ fixes both $a$ and $\term{def:abelian-sequence}{z}(a)$, the replacement fixes $a$,
\[
 \term{def:abelian-sequence}{z}^{-1}\term{def:abelian-sequence}{x}^i\term{def:abelian-sequence}{z}\term{def:abelian-sequence}{x}^{-i}(a)=\term{def:abelian-sequence}{z}^{-1}\term{def:abelian-sequence}{x}^i \term{def:abelian-sequence}{z}(a)=a.
\]
\pstep No earlier fixed point in the ordering by cycle length is lost.
\begin{itemize}
\item All points on shorter cycles remain fixed because their union is $\term{def:abelian-sequence}{x}$-invariant and fixed pointwise by $\term{def:abelian-sequence}{z}$.
\item Any $\term{def:abelian-sequence}{z}$-fixed point $b$ on a cycle of the same length stays fixed since $\term{def:abelian-sequence}{x}^i(b)=b$.
\end{itemize}
\pstep Thus the first moved point advances strictly at every replacement.
After at most $k$ steps we have the identity, whose sequence is zero.
The chosen steps $i_1,\ldots,i_r$ may depend on $x,z$, but
\[
 \prod_{\nu=1}^{r}(X^{i_\nu}-1)\ \mid\ \term{def:recurrence-basis}{P_k}(X)
 \qquad\text{in }\mathbb Z[X],
\]
since $r\le k$ and $1\le i_\nu\le k^2$, even if a step repeats.
All the differences are polynomials in $S$, so $P_k(S)u=0$.
\pstep Substitute $S$ for $X$ in the division formula and apply it to $u$
at time zero. The multiple of $P_k$ vanishes and the remainder gives
\[
 u(t)=(S^tu)(0)=\sum_{j=1}^M \term{def:recurrence-basis}{c_j(t)}(S^{j-1}u)(0)
 =\sum_{j=1}^M c_j(t)u(j-1).
\]
Only integer multiples are taken in the abelian group.
\end{proof}

\Needspace{22\baselineskip}
\localterm{def:orbit-collision-code}{Subset record}%
For $S\subseteq\{0,\ldots,l-1\}$ use the \term{def:recurrence-basis}{coefficients} above to put
\[
 \rho(S)=\left(|S|,\left(\sum_{i\in S}\term{def:recurrence-basis}{c_j(i)}\bmod \term{def:points}{k}!\right)_{j=1}^{\term{def:recurrence-basis}{M}}\right).
\]

The first coordinate forces equal cardinalities. The other
coordinates need only record residues, since every element in
an abelian image of a subgroup of $\Sym_k$ has order dividing
$k!$. Thus two subsets with the same record work for all the
sequences at once.

\begin{corollary}[All abelian images]\label{cor:allabelian}
For each $k\ge2$ there are disjoint $I,J\subseteq\{0,\ldots,4\term{def:recurrence-basis}{M}\term{def:points}{k}^2-1\}$ with
$0\in I$ and $|I|=|J|$ satisfying
\[
  \sum_{i\in I}\term{def:abelian-sequence}{u(i)}=\sum_{i\in J}\term{def:abelian-sequence}{u(i)}
  \qquad\text{for every \term{def:abelian-sequence}{abelian sequence} $\term{def:abelian-sequence}{u}$.}
\]
\end{corollary}
\begin{proof}
\proofid{ps:cor:allabelian}
\psetup Take $l=4\term{def:recurrence-basis}{M}\term{def:points}{k}^2$ for the order $\term{def:recurrence-basis}{M}$ in Corollary~\ref{cor:abel-coeff}.
\pstep Since $k!\le k^k\le 2^{k^2}$ and $l+1\le 2^{l/2}$ for even $l\ge6$,
the number of \term{def:orbit-collision-code}{records} is at most
\[
 (l+1)(k!)^M\le 2^{l/2+l/4}<2^l.
\]
Choose two distinct subsets with the same record and delete their
intersection. The resulting sets $U,V$ still have equal records.
They are disjoint and nonempty because they have equal size and differ.
\pstep Every element of $K\le\Sym_k$ has order dividing $k!$, so $k!$ kills
$\psi(K)$. By Corollary~\ref{cor:abel-coeff},
\[
 \sum_{i\in U}u(i)-\sum_{i\in V}u(i)
 =\sum_{j=1}^M\left(\sum_{i\in U}c_j(i)-\sum_{i\in V}c_j(i)\right)u(j-1)=0
\]
for every choice of $x,K,\psi,z$, since each parenthesis is a multiple of $k!$.
\pstep Let $a=\min(U\cup V)$, exchanging the sets so that $a\in U$.
Apply this universal equality with $x^{-a}zx^a\in K$ in place of $z$.
For every index $i$ used above, the new summand is $u(i-a)$.
Hence $I=U-a$ and $J=V-a$ have the required properties.
\end{proof}

To see why the sets must be chosen uniformly, consider the Klein four group
\[
 K=\{1,(1\,2)(3\,4),(1\,3)(2\,4),(1\,4)(2\,3)\}\le\Sym_4.
\]
Take $z=(1\,2)(3\,4)$ and let $\psi$ be the identity map to $K$ written
additively. Conjugation by $x=(1\,2\,3)$ cycles the three nonidentity
elements, so $u(0)=u(3)$. With $x=(1\,3)$ the sequence instead alternates
between two elements and $u(0)\ne u(3)$. The pair $\{0\},\{3\}$ chosen
for the first action therefore fails for the second.

The sets in Corollary~\ref{cor:allabelian} work simultaneously even when
the target groups vary. In the proof of Theorem~\ref{th:orbit-reduction}
their equal sizes preserve the letter counts of two block words. The
condition $0\in I\setminus J$ makes their first blocks different.
\clearpage
\section{Recognizing simple groups and generating kernels}\label{sec:label-method}

How can a word prescribe a group element when the generators
are its only letters? \focusresult{prop:labels} recovers the simple
group and labels its elements by testing equalities between words.
This lets us use the same name for an element under every isomorphism
matching the ordered inputs. As we pass to successive quotients,
we also need to keep the generating lists short.
\focusresult{lem:pair-compression} reduces a list of normal generators
simultaneously across many evaluations.

\Needspace{12\baselineskip}
\subsection{Model constants and simple images}\label{sec:names}

A word in the generators must work even when the model of the simple
image is unknown. For instance, how can a word use the constant
$(1\,2\,3)$ if the input gives no names to the points? In the alternating
case Proposition~\ref{prop:labels} recovers the points from intersections
of three-cycle supports and numbers them using the order of the input.
An isomorphism matching the lists then preserves all the labels.

The restriction on names is intrinsic. Applying a group
automorphism to the input applies it to the value of every word.
For a fixed finite nonabelian simple group, Lubotzky
\cite[Remark~1]{Lubotzky} showed that every equivariant function
on generating pairs is a word map if we extend it by the identity
on other pairs. Here we need short words, with one choice working
over a whole family of groups.

\begin{symbols}
\sym{def:points}{k}{upper bound on the permutation degree}
\sym{def:power-sample}{\sigma}{uniform alternating permutation}
\sym{def:power-sample}{\nu}{independent random exponent}
\sym{def:models}{G}{simple group, identified with its model}
\sym{def:models}{X}{ordered generating list}
\sym{def:natural-model}{g}{scale for the alternating degree}
\sym{def:natural-model}{d}{alternating degree}
\sym{def:alternating}{\A_d}{alternating group}
\sym{def:model-bound}{Q}{size parameter}
\sym{def:support}{\supp}{support of a permutation}
\sym{def:covering-list}{Y}{covering list}
\sym{def:list-cost}{M_0}{maximum entry length}
\sym{def:ord}{\ord(u)}{order of a group element}
\sym{def:table}{F}{group used for the table}
\sym{def:table}{T_f}{proposed image of a group element}
\sym{def:table-test}{t}{bound on operand and entry lengths}
\sym{def:circuit-depth}{a}{circuit depth}
\sym{def:common-inverse}{u}{common inverse length}
\end{symbols}

\subsubsection{Replacing model constants by words}

\begin{definition}[Model input]\label{def:models}
An input is an ordered list $X=(x_1,\ldots,x_m)$ generating an unknown finite nonabelian simple group $G$, with $m\le \term{def:points}{k}^{C_0}$ for a fixed $C_0\ge20$.
\end{definition}

Fix $\term{def:models}{C_0}$ before choosing the words. Constants in polynomial
bounds may depend on $\term{def:models}{C_0}$.
For each list size the words and circuits are fixed before the input
group and the entries of the list are known.

The cost of naming elements depends on how much of the model we
enumerate. In $\term{def:alternating}{\A_d}$ there are $\term{def:natural-model}{d}!/2$ elements,
but only $2\binom {\term{def:natural-model}{d}}3$ three-cycles. Listing the latter suffices to
recover the natural action. In the other setting we allow the cost to
depend on the full group order and can use multiplication tables.

These are the two ways of measuring cost used in
\cite[Sections~7 and~8]{XRSep}. We use a common table test
for the two settings. In the natural setting we can afford to
test a copy of $\A_5$ even when a table for $\A_d$ would be
too large.

\begin{definition}[Natural setting]\label{def:natural-model}
At scale $g\ge1$ allow \term{def:models}{inputs} with $\term{def:models}{G}\cong\term{def:alternating}{\A_d}$ and $10\le d\le\min(\term{def:points}{k},2^g)$. Use the natural action of $\term{def:alternating}{\A_d}$ on $\{1,\ldots,d\}$ as the model of degree $d$.
\end{definition}

\begin{definition}[Order setting]\label{def:order-model}
Fix a nonempty list of pairwise nonisomorphic finite nonabelian simple groups as models. An \term{def:models}{input} is allowed if $\term{def:models}{G}$ is isomorphic to one of these models.
\end{definition}

\localterm{def:model-bound}{Size parameter}Set $Q=\term{def:points}{k}$ in the \term{def:natural-model}{natural setting}. In the \term{def:order-model}{order setting} choose $Q\ge \term{def:points}{k}$ bounding both the number of models and the order of each.

In the \term{def:natural-model}{natural setting} we need a short power
that sometimes sends a random element to the identity and always fixes
three-cycles. An exponent congruent to $1$ modulo $6$ fixes every
three-cycle and is odd, so a cycle of that length is even.

\begin{definition}[Random power]\label{def:power-sample}
In the \term{def:natural-model}{natural setting} take $\sigma$ uniform in $\term{def:alternating}{\A_d}$ and independently $\nu$ uniform in $\{6i+1:0\le i\le \term{def:points}{k}\}$. The random power is $\sigma^\nu$.
\end{definition}

\begin{lemma}[Hitting the identity by a power]\label{lem:powerhit}
For a \term{def:power-sample}{random power},
\begin{equation}\label{eq:powerhit}
 \Pr(\term{def:power-sample}{\sigma}^{\term{def:power-sample}{\nu}}=1)
 \ge \frac1{60\term{def:points}{k}(\term{def:points}{k}+1)}.
\end{equation}
\end{lemma}
\begin{proof}
\proofid{ps:lem:powerhit}
\psetup Let $j$ be the largest possible value of $\term{def:power-sample}{\nu}$ at most $\term{def:natural-model}{d}$.
\pstep Since $\term{def:natural-model}{d}\ge10$, we have $j\ge7$ and $\term{def:natural-model}{d}-j\le5$, so the number of $j$-cycles in $\term{def:alternating}{\A_d}$ is
\[
 \binom{\term{def:natural-model}{d}}{j}(j-1)!
 =\frac{\term{def:natural-model}{d}!}{j(\term{def:natural-model}{d}-j)!}
 \ge\frac{\term{def:natural-model}{d}!}{120\term{def:points}{k}}.
\]
\pstep Each such cycle has $j$th power $1$, hence independence gives
\[
 \Pr(\term{def:power-sample}{\sigma}^{\term{def:power-sample}{\nu}}=1)
 \ge \frac{1}{\term{def:points}{k}+1}\,
      \frac{\term{def:natural-model}{d}!}{120\term{def:points}{k}|\term{def:alternating}{\A_d}|}
 =\frac1{60\term{def:points}{k}(\term{def:points}{k}+1)}.\qedhere
\]
\end{proof}

\begin{definition}[Covering list]\label{def:covering-list}
A covering list $Y$ in $\term{def:models}{G}$ has $\term{def:model-bound}{Q}^{O(1)}$ entries. It contains every three-cycle in the \term{def:natural-model}{natural setting} and every group element in the \term{def:order-model}{order setting}.
\end{definition}

\localterm{def:enlargement}{List enlargement}Enlarge $\term{def:models}{X}$ by appending evaluations of fixed \term{def:positive-word}{positive words} in its positions, retaining every original entry.
\localterm{def:list-cost}{Cost of an enlargement}The cost $M_0$ of this \term{def:enlargement}{enlargement} is the maximum length of an entry in $\term{def:models}{X}$-letters, counting each original entry once.

\begin{lemma}[Enlarging the list]\label{lem:dict}
In the \term{def:order-model}{order setting}, for each $2\le\term{def:models}{m}\le\term{def:points}{k}^{\term{def:models}{C_0}}$ one \term{def:enlargement}{enlargement}
of cost $\term{def:list-cost}{M_0}=\term{def:model-bound}{Q}^{O(1)}$
gives a \term{def:covering-list}{covering list} on every
\term{def:models}{input} of size $\term{def:models}{m}$.
\end{lemma}
\begin{proof}
\proofid{ps:lem:dict}
\psetup For lists of size $\term{def:models}{m}$ set the sample count to
$s=\lceil 2\term{def:model-bound}{Q}((\term{def:models}{m}+2)\log\term{def:model-bound}{Q}+1)\rceil$.
\pstep Since $|\term{def:models}{G}|\le\term{def:model-bound}{Q}$ and
$2\le \term{def:models}{m}\le\term{def:points}{k}^{\term{def:models}{C_0}}$,
Lemma~\ref{lem:walk} with \term{def:walk-size}{order parameter}
$\term{def:model-bound}{Q}$ and tolerance $1/(2\term{def:model-bound}{Q}^2)$
gives a common distribution on positive words of length $\term{def:model-bound}{Q}^{O(1)}$.
\pstep The \term{def:signed-diam}{signed diameter} is at most $|\term{def:models}{G}|-1$
by shortest paths, so Corollary~\ref{cor:walk-uniform} gives each target probability at least
$1/|\term{def:models}{G}|-1/(2\term{def:model-bound}{Q})\ge1/(2\term{def:model-bound}{Q})$.
\pstep We require one word for each choice of model, generating
list and target. There are at most $Q\cdot Q^m\cdot Q$ such choices.
Since $Q^{m+2}e^{-s/(2Q)}\le e^{-1}$, the
\term{def:finite-cover}{covering estimate} gives a single list of $s$
words meeting every requirement. Appending it to
$\term{def:models}{X}$ gives the required \term{def:covering-list}{covering list}.
\end{proof}

\subsubsection{Selecting an element on a condition}

Count each entry of a \term{def:covering-list}{covering list} $\term{def:covering-list}{Y}$ as one letter.

A proposed table can contain errors. For instance, the entry for
$ff'$ might differ from the product of the entries for $f$ and $f'$.
The word $\term{def:table}{T_f}\term{def:table}{T_{f'}}\term{def:table}{T_{ff'}^{-1}}$ detects this failure by taking a
nonidentity value. We will use such words to make a false table
contribute the identity, so that many proposed tables can be tried
in the same word.

\begin{definition}[Proposed table]\label{def:table}
A proposed table for $F$ is a family $(T_f)_{f\in F}$ of \term{def:word}{signed words} in $\term{def:covering-list}{Y}$ and any extra input letters. Use $F=\term{def:alternating}{\A_5}$ in the \term{def:natural-model}{natural setting} and any allowed model in the \term{def:order-model}{order setting}.
\end{definition}

\localterm{def:faithful-table}{Faithful table}On a fixed input, call the \term{def:table}{table} faithful if $f\mapsto \term{def:table}{T_f}$ evaluates to an injective homomorphism $\term{def:table}{F}\to \term{def:models}{G}$.
\localterm{def:table-target}{Table target}In the \term{def:natural-model}{natural setting} the allowed targets are $1$ and the three-cycles of $\term{def:alternating}{\A_5}$. In the \term{def:order-model}{order setting} every $z\in \term{def:table}{F}$ is allowed.

\begin{definition}[Table test]\label{def:table-test}
A table test with parameters $(\term{def:circuit-depth}{a},t)$ is a depth-$\term{def:circuit-depth}{a}$ \term{def:circuit-depth}{Boolean circuit} on equalities of \term{def:word}{signed words} in $\term{def:covering-list}{Y}$ and the extra letters. Each operand and each \term{def:table}{proposed table entry} has length at most $t\ge1$.
\end{definition}

\localterm{def:conditional-entry}{Conditional table entry}For an \term{def:table-target}{allowed target} $\term{def:table-target}{z}$ the conditional entry is $\term{def:table}{T_z}$ if the table is \term{def:faithful-table}{faithful} and the \term{def:table-test}{test} is true. It is $1$ in every other case.
\localterm{def:table-errors}{Error list}The errors for an \term{def:table-test}{elementary test} $u=v$ are the word $uv^{-1}$ and the multiplication defects $\term{def:table}{T_f} \term{def:table}{T_{f'}} \term{def:table}{T_{ff'}^{-1}}$ for $f,f'\in \term{def:table}{F}$. The \term{def:table-test}{constant true test} uses only the multiplication defects.

\begin{lemma}[Conjugates of an error]\label{lem:error-conjugates}
If an \term{def:table-errors}{error} is nontrivial, the list of
\term{def:table-errors}{all errors} conjugated by words of length at most five in
$\term{def:covering-list}{Y}^{\pm1}$ has
\term{def:signed-diam}{signed diameter} $\term{def:model-bound}{Q}^{O(1)}$ in $\term{def:models}{G}$.
\end{lemma}
\begin{proof}
\proofid{ps:lem:error-conjugates}
\psetup Fix a nontrivial \term{def:table-errors}{error} $\term{def:table-errors}{e}$. In the natural setting write $u=\term{def:commutator}{[e,t]}$ for a three-cycle $t$.
\pstep The two settings give different products of conjugates.
\begin{itemize}
\item In the \term{def:order-model}{order setting} the list contains $\term{def:table-errors}{e}^{\term{def:models}{G}}$, which generates $\term{def:models}{G}$ by simplicity and gives diameter $\le|\term{def:models}{G}|\le \term{def:model-bound}{Q}$.
\item In the \term{def:natural-model}{natural setting} three-cycles generate the centerless $\term{def:alternating}{\A_d}$, so some three-cycle $t$ gives $u\ne1$, and $|\term{def:support}{\supp}(u)|\le|\term{def:table-errors}{e}(\term{def:support}{\supp}(t))\cup\term{def:support}{\supp}(t)|\le6$.
\end{itemize}
\pstep In the latter case choose $s=(a\,b\,c)$ meeting $\term{def:support}{\supp}(u)$ only at $a$, possible since $\term{def:natural-model}{d}\ge10$, and expand
\[
  \begin{aligned}
    {}\term{def:commutator}{[u,s]}&=(u(a)\,b\,c)(a\,c\,b)=(a\,u(a)\,b), \\
    {}\term{def:commutator}{[u,s]}&=\term{def:table-errors}{e}(t\term{def:table-errors}{e}^{-1}t^{-1})(st\term{def:table-errors}{e} t^{-1}s^{-1})(s\term{def:table-errors}{e}^{-1}s^{-1}).
  \end{aligned}
\]
\pstep Correcting one point at a time with a spare point sends the triple to any ordered triple in $\le3$ further three-cycles, so the four conjugators have length $\le2+3=5$ and the diameter of $\term{def:alternating}{\A_d}$ is $\le4\term{def:natural-model}{d}$ by Lemma~\ref{lem:three-cycle-width}.
\end{proof}

\localterm{def:corrected-entry}{Random correction of a table entry}For the \term{def:table-errors}{errors} of an \term{def:table-errors}{elementary equality} or the \term{def:table-errors}{true test}, a random correction for an \term{def:table-target}{allowed target} $\term{def:table-target}{f}$ is a distribution on \term{def:word}{signed words} with value $\term{def:table}{T_f}$ almost surely if \term{def:table-errors}{all errors} are $1$, and with value $1$ with probability at least $\term{def:model-bound}{Q}^{-O(1)}$ otherwise.

\begin{lemma}[Conditional table entry]\label{lem:table}
For a \term{def:table-test}{table test} of depth $\term{def:circuit-depth}{a}$ and length
bound $\term{def:table-test}{t}$, each \term{def:conditional-entry}{conditional entry}
has a \term{def:word}{signed word} of length $\term{def:table-test}{t}\term{def:model-bound}{Q^{O(1)}}2^{O(\term{def:circuit-depth}{a})}$.
\end{lemma}
\begin{proof}
\proofid{ps:lem:table}
\psetup Denote the word to be constructed for the \term{def:conditional-entry}{conditional entry} of target $\term{def:table-target}{z}$ and test $B$ by $V_B(\term{def:table-target}{z})$. For elementary equalities and the true test use a complete binary tree with $m$ leaves, a power of two to be chosen, and root target $\term{def:table-target}{z}$. At a leaf let $\rho$ be the walk product on the conjugated errors with tolerance $\term{def:model-bound}{Q}^{-10}/\term{def:signed-diam}{D}$, using a uniform polynomial $\term{def:signed-diam}{D}$ bounding the diameter in all nontrivial error cases by Lemma~\ref{lem:error-conjugates}.
\pstep Recursively decompose the target $\term{def:table-target}{z}$ into \term{def:commutator}{commutators} of \term{def:table-target}{allowed children}.
\begin{itemize}
\item In the \term{def:order-model}{order setting} each $f\in \term{def:table}{F}$ is $\term{def:commutator}{[a,b]}$ for some $a,b\in \term{def:table}{F}$ by Theorem~\ref{ext:ore}.
\item In $\term{def:table}{F}=\term{def:alternating}{\A_5}$ conjugates of $\term{def:commutator}{[(1\,2\,3),(1\,4\,5)]}=(1\,2\,4)$ cover all three-cycles.
\item For $\term{def:table-target}{z}=1$ choose the decomposition $\term{def:table-target}{z}=\term{def:commutator}{[1,1]}$.
\end{itemize}
\pstep Construct a \term{def:corrected-entry}{random correction} for every \term{def:table-target}{allowed leaf target} $\term{def:table-target}{f}$.
\begin{enumerate}
\item Since $|\term{def:models}{G}|\le2^{\term{def:model-bound}{Q}^2}$, Lemma~\ref{lem:walk} with \term{def:walk-size}{order parameter} $\term{def:model-bound}{Q}^2$ gives a common law on the $\term{def:model-bound}{Q}^{O(1)}$ conjugated errors.
\item By Corollary~\ref{cor:walk-uniform}, $\term{def:model-bound}{Q}^{O(1)}$ factors yield $\rho$ with $\term{def:law}{\|\mathcal L(\rho)-{\rm Unif}(G)\|_{\rm TV}}\le \term{def:model-bound}{Q}^{-10}$ whenever some error $\term{def:table-errors}{e}\ne1$.
\item Use $\term{def:table}{T_f}\rho$ for \term{def:order-model}{order models} and $(\term{def:table}{T_f}\rho)^{\term{def:power-sample}{\nu}}$ for \term{def:natural-model}{natural models}, independently sampling $\term{def:power-sample}{\nu}$ by \dref{def:power-sample}.
\end{enumerate}
\pstep The correction works in both error regimes.
\begin{itemize}
\item With \term{def:table-errors}{all errors} equal to $1$, $\rho=1$ and $f\mapsto \term{def:table}{T_f}$ is a homomorphism, so even in the natural case $(\term{def:table}{T_f}\rho)^{\term{def:power-sample}{\nu}}=\term{def:table}{T_{f^\nu}}=\term{def:table}{T_f}$ since each allowed natural target satisfies $\term{def:table-target}{f}^3=1$ and $\term{def:power-sample}{\nu}\equiv1\bmod3$.
\item Otherwise translation preserves the error $\term{def:model-bound}{Q}^{-10}$ from uniform, giving identity probability $\ge1/\term{def:model-bound}{Q}-\term{def:model-bound}{Q}^{-10}$ in the \term{def:order-model}{order setting} and $\ge1/(60\term{def:points}{k}(\term{def:points}{k}+1))-\term{def:points}{k}^{-10}$ in the \term{def:natural-model}{natural setting} by \eqref{eq:powerhit}.
\end{itemize}
\pstep Each \term{def:table-errors}{conjugated error} costs $O(\term{def:table-test}{t})$ and the power is at most $6\term{def:points}{k}+1$, giving length $\term{def:table-test}{t}\term{def:model-bound}{Q}^{O(1)}$.
\pstep Sample leaf corrections independently and evaluate the tree.
\begin{itemize}
\item With \term{def:table-errors}{all errors} equal to $1$ the root gives $\term{def:table}{T_z}$ by multiplicativity, and simplicity forces $\term{def:table}{T_z}=1$ for any noninjective homomorphism from $\term{def:table}{F}$.
\item With a \term{def:table-errors}{nonidentity error}, $\Pr(\text{leaf}=1)\ge \term{def:model-bound}{Q}^{-O(1)}$ and $\term{def:commutator}{[1,a]}=\term{def:commutator}{[a,1]}=1$ forces a trivial root from any such leaf.
\end{itemize}
\pstep For each elementary test the corrections depend only on the values of $\term{def:covering-list}{Y}$, the table and at most one error $uv^{-1}$ beyond the multiplication defects, so irrespective of the number of extra letters, $|\term{def:models}{G}|\le2^{\term{def:model-bound}{Q}^2}$ permits $m=\term{def:model-bound}{Q}^{O(1)}$ leaves with
\[
  \begin{aligned}
    \Pr(\text{some bad assignment survives})&\le \term{def:model-bound}{Q}\,2^{\term{def:model-bound}{Q}^2(|\term{def:covering-list}{Y}|+|\term{def:table}{F}|+1)}(1-\term{def:model-bound}{Q}^{-O(1)})^m<1, \\
    \text{expanded length}&\le m^2\term{def:table-test}{t} \term{def:model-bound}{Q}^{O(1)}=\term{def:table-test}{t} \term{def:model-bound}{Q}^{O(1)}.
  \end{aligned}
\]
\pstep Following Lemma~\ref{lem:bits} with \term{def:table-target}{allowed operands} $\term{def:table-target}{z}=\term{def:commutator}{[a,b]}$ as above, use
\[
  \begin{aligned}
    V_{\neg B}(\term{def:table-target}{z})&=V_{\rm true}(\term{def:table-target}{z})V_B(\term{def:table-target}{z})^{-1}, \\
    V_{B\wedge C}(\term{def:table-target}{z})&=\term{def:commutator}{[V_B(a),V_C(b)]}.
  \end{aligned}
\]
\pstep Both formulas preserve triviality on \term{def:faithful-table}{unfaithful tables} and cost at most a factor $4$ per layer, hence a factor $4^{\term{def:circuit-depth}{a}}$ in all.
\end{proof}

\subsubsection{Determining the model and its labels}

\localterm{def:model-labels}{Model labeling}A labeling is an isomorphism $\lambda:\term{def:models}{G}\to F$ to a fixed model $F$. Encode $\lambda(s)$ by its permutation matrix in the \term{def:natural-model}{natural setting} and by its index in the \term{def:order-model}{order setting}.
\localterm{def:canonical-model}{Canonical labeling}A labeling rule is canonical if any isomorphism $\phi:\term{def:models}{G}\to \term{def:models}{G'}$ matching the ordered \term{def:covering-list}{covering lists} entry by entry gives the same model and labels satisfying $\term{def:model-labels}{\lambda'}\circ\phi=\term{def:model-labels}{\lambda}$.

\begin{definition}[Label circuit]\label{def:label-circuit}
For a \term{def:covering-list}{covering list} $\term{def:covering-list}{Y}$ and a specified entry
or extra letter $a$, a label circuit computes the model $\term{def:model-labels}{F}$ and the
\term{def:model-labels}{label $\lambda(a)$} from bits
$\mathbf1_{u(\term{def:covering-list}{Y},a)=v(\term{def:covering-list}{Y},a)}$ for \term{def:word}{signed words} $u,v$.
In the \term{def:natural-model}{natural setting} the degree identifies $\term{def:model-labels}{F}$.
\end{definition}

Order alone cannot identify the three-cycles in $\term{def:covering-list}{Y}$. For example,
$(1\,2\,3)$ and $(1\,2\,3)(4\,5\,6)$ both have order three.
The next test also examines products of the candidate with its
conjugates, which reveal how many points it moves.

\localterm{def:cycle-criterion}{Order test for a three-cycle}For $u$ in a \term{def:covering-list}{covering list $Y$}, the order test passes precisely when
\[
 \term{def:ord}{\ord}(u)=3,\qquad \term{def:ord}{\ord}(usu s^{-1})\in\{1,2,3,5\}\quad\text{for all }s\in \term{def:covering-list}{Y}.
\]

\begin{lemma}[Recognizing a three-cycle]\label{lem:cycle-test}
In the \term{def:natural-model}{natural setting}, a list entry
is a three-cycle exactly when it \term{def:cycle-criterion}{passes} the \term{def:cycle-criterion}{order test}.
\end{lemma}
\begin{proof}
\proofid{ps:lem:cycle-test}
\psetup In the case of at least two disjoint three-cycles, relabel the first two as $(1\,2\,3)$ and $(4\,5\,6)$ and write $u_0$ for the product of the remaining cycles of $\term{def:cycle-criterion}{u}$.
\pstep For a three-cycle $\term{def:cycle-criterion}{u}$ the product $\term{def:cycle-criterion}{u}s\term{def:cycle-criterion}{u} s^{-1}$ has order $3$ on disjoint supports, $5$ for one common point and order $1,2$ or $3$ otherwise since the union then has size $\le4$.
\pstep Conversely, decomposing $\term{def:cycle-criterion}{u}$ of order $3$ into disjoint three-cycles excludes both alternatives to a single cycle.
\begin{itemize}
\item For $u_0=1$ and $s=(3\,7\,8)$ the cycles of $\term{def:cycle-criterion}{u}s\term{def:cycle-criterion}{u} s^{-1}$ have lengths $2,2,3$, so its order is $6$.
\item For $u_0\ne1$,
$s=(3\,4\,5)$ gives $\term{def:cycle-criterion}{u}s\term{def:cycle-criterion}{u} s^{-1}=(1\,3\,4\,2\,5)u_0^2$ in left action notation, hence
\[
  \term{def:ord}{\ord}(\term{def:cycle-criterion}{u}s\term{def:cycle-criterion}{u} s^{-1})=\operatorname{lcm}(5,3)=15.\qedhere
\]
\end{itemize}
\end{proof}

The order test comes from \cite[Lemma~7.6]{XRSep}. Once the
three-cycles are known, points can be specified by their supports.
For example, the support of $(1\,2\,3)$ minus the support of
$(2\,3\,4)$ singles out point $1$. We must recognize such
singletons using only word equalities, as in
\cite[Lemma~7.7]{XRSep}. A related use of intersecting supports
in black-box recognition appears in Jambor et al.\
\cite[Algorithm~4.17 and Lemma~4.18]{JLNP}.

\localterm{def:point-witness}{Point witness}For three-cycles $u,v\in \term{def:covering-list}{Y}$ put $U=\term{def:support}{\supp}(u)\setminus\term{def:support}{\supp}(v)$. A witness for this difference is a three-cycle in $\term{def:covering-list}{Y}$ whose support meets $\term{def:support}{\supp}(u)$ and avoids $\term{def:support}{\supp}(v)$. Define witnesses for a second difference $V$ in the same way.

\begin{lemma}[Finding points from three-cycles]\label{lem:find-points}
In the \term{def:natural-model}{natural setting} there is a
\term{def:label-circuit}{label circuit} for a
\term{def:canonical-model}{canonical labeling} of depth $O(\log \term{def:points}{k})$
with bounded-length operands.
\end{lemma}
\begin{proof}
\proofid{ps:lem:find-points}
\psetup For two \term{def:point-witness}{support differences} $\term{def:point-witness}{U},\term{def:point-witness}{V}$ let $a,b$ range over their respective witnesses and $s$ over permutations. Order candidate point names lexicographically by the positions of the two defining three-cycles in $\term{def:covering-list}{Y}$. In any resulting numbering let $P_s$ be the permutation matrix of $s$.
\pstep Each \term{def:point-witness}{witness} for $\term{def:point-witness}{U}$ meets $\term{def:point-witness}{U}$, and likewise for $\term{def:point-witness}{V}$, so $s(i)=j$ for all $i\in \term{def:point-witness}{U},j\in \term{def:point-witness}{V}$ forces $s(\term{def:support}{\supp}(a))\cap\term{def:support}{\supp}(b)\ne\varnothing$ for every \term{def:point-witness}{witness} pair $a,b$.
\pstep Conversely, suppose $i\in \term{def:point-witness}{U}$ and $j\in \term{def:point-witness}{V}$ have $s(i)\ne j$.
\begin{enumerate}
\item A \term{def:point-witness}{witness} through $i$ can avoid three prescribed other points since $\term{def:natural-model}{d}\ge10$ leaves two spare points outside $\term{def:support}{\supp}(v)$, the forbidden points and $i$.
\item Choose $a$ through $i$ avoiding $s^{-1}(j)$, then $b$ through $j$ avoiding the transported triple.
\item The resulting \term{def:point-witness}{witnesses} $a,b$ satisfy $s(\term{def:support}{\supp}(a))\cap\term{def:support}{\supp}(b)=\varnothing$.
\end{enumerate}
\pstep \term{def:point-witness}{Recognize} the singleton support differences in $\term{def:covering-list}{Y}$.
\begin{enumerate}
\item \term{def:cycle-criterion}{Recognize} each three-cycle $u\in \term{def:covering-list}{Y}$ by the \term{def:cycle-criterion}{order tests} in Lemma~\ref{lem:cycle-test}.
\item For three-cycles $u,v$,
\[
  \term{def:support}{\supp}(u)\cap\term{def:support}{\supp}(v)=\varnothing\iff uv=vu\ \text{and}\ u\notin\{v,v^{-1}\}.
\]
\item Apply the same criterion to $sus^{-1},v$ to \term{def:point-witness}{test} the \term{def:point-witness}{transported witness intersections}.
\item With $s=1,\term{def:point-witness}{V}=\term{def:point-witness}{U}$, pairwise intersection of all \term{def:point-witness}{witnesses} characterizes $|\term{def:point-witness}{U}|\le1$, and existence of a \term{def:point-witness}{witness} excludes $\term{def:point-witness}{U}=\varnothing$.
\end{enumerate}
\pstep Balanced conjunctions and disjunctions over $\term{def:covering-list}{Y}$ cost $O(\log|\term{def:covering-list}{Y}|)=O(\log \term{def:points}{k})$ depth.
\pstep Order the points by first appearance and \term{def:label-circuit}{read} each permutation matrix.
\begin{enumerate}
\item For distinct $i,a,b,c$, the supports of two entries in $\term{def:covering-list}{Y}$ give $\{i,a,b\}\setminus\{a,b,c\}=\{i\}$.
\item For $s=1$ the \term{def:point-witness}{witness criterion} \term{def:point-witness}{tests} $\term{def:point-witness}{U}=\term{def:point-witness}{V}$ for singletons, so keep each first name.
\item The retained list has size $\term{def:natural-model}{d}$ and \term{def:model-labels}{labels} the points $1,\ldots,\term{def:natural-model}{d}$ in order.
\item Transport by each letter $s$ gives its permutation matrix by \term{def:label-circuit}{testing} $(P_s)_{ji}=\mathbf 1_{s(i)=j}$ for the retained names.
\end{enumerate}
\pstep Compute each position rank from the prefix of retained bits.
\begin{enumerate}
\item Balanced conjunctions and disjunctions over $\term{def:points}{k}^{O(1)}$ positions require depth $O(\log \term{def:points}{k})$ in a bounded number of rounds.
\item Each round on $|\term{def:covering-list}{Y}|^{O(1)}$ summands replaces triples by bitwise parity and shifted majority via
\[
  x+y+z=(x\oplus y\oplus z)+2\operatorname{maj}(x,y,z)\quad(x,y,z\in\{0,1\}).
\]
\item After $O(\log \term{def:points}{k})$ constant-depth rounds, sequentially add the last two $O(\log \term{def:points}{k})$-bit summands.
\end{enumerate}
\pstep Since the retained names depend only on word equalities and the order on $\term{def:covering-list}{Y}$, each matching isomorphism preserves the computed matrices and hence the \term{def:canonical-model}{labeling} on the group generated by $\term{def:covering-list}{Y}$.
\end{proof}

\begin{proposition}[Reading canonical labels]\label{prop:labels}
For either model setting a \term{def:covering-list}{covering list}
\term{def:label-circuit}{admits a label circuit} for a
\term{def:canonical-model}{canonical labeling} of depth
$O(\log\term{def:model-bound}{Q})$ with operands of length $\term{def:model-bound}{Q}^{O(1)}$.
\end{proposition}
\begin{proof}
\proofid{ps:prop:labels}
\psetup For each \term{def:order-model}{order model} $\term{def:model-labels}{F}$ choose generators $a,b$ by Theorem~\ref{ext:two}. Order the trials $(\term{def:model-labels}{F},i,j)$ in advance and let $b_m$ indicate that trial $m$ gives a \term{def:faithful-table}{faithful table} containing $\term{def:covering-list}{Y}$.
\pstep In the \term{def:natural-model}{natural setting} Lemma~\ref{lem:find-points} gives the required depth since $\term{def:model-bound}{Q}=\term{def:points}{k}$.
\pstep In the \term{def:order-model}{order setting} enumerate the isomorphisms.
\begin{enumerate}
\item Shortest paths in the Cayley graph express every $f\in \term{def:model-labels}{F}$ by a word of length $\le |\term{def:model-labels}{F}|\le \term{def:model-bound}{Q}$ in $a,b$.
\item Try all $|\term{def:covering-list}{Y}|^2$ substitutions $(a,b)\mapsto(\term{def:covering-list}{Y_i},\term{def:covering-list}{Y_j})$.
\item Require $\{\term{def:table}{T_f}:f\in \term{def:model-labels}{F}\}\supseteq \term{def:covering-list}{Y}$ together with
\[
  \term{def:table}{T_f}\term{def:table}{T_g}=\term{def:table}{T_{fg}}\quad(f,g\in \term{def:model-labels}{F}),\qquad \term{def:table}{T_f}\ne \term{def:table}{T_g}\quad(f\ne g).
\]
\item Since the \term{def:covering-list}{covering list} contains $\term{def:models}{G}$, an isomorphism occurs, and every \term{def:faithful-table}{faithful table} containing $\term{def:covering-list}{Y}$ gives $\term{def:table}{F}\cong \term{def:models}{G}$.
\end{enumerate}
\pstep \term{def:label-circuit}{Read} the \term{def:canonical-model}{canonical label} of each extra letter $s$.
\begin{enumerate}
\item Identify the first \term{def:faithful-table}{faithful table} containing $\term{def:covering-list}{Y}$ by \term{def:table-test}{balanced tests} $b_m\wedge\bigwedge_{l<m}\neg b_l$ on the trial bits in depth $O(\log \term{def:model-bound}{Q})$.
\item In the \term{def:faithful-table}{first such table} the \term{def:model-labels}{label} of any extra letter $s$ is the unique $f$ with $\term{def:table}{T_f}=s$.
\item Fixed trial order and word equalities in $\term{def:covering-list}{Y}$ make the labeling \term{def:canonical-model}{canonical}.\qedhere
\end{enumerate}
\end{proof}

\begin{definition}[Conditional name]\label{def:model-name}
Choose a constant $z_{\term{def:model-labels}{F}}$ in each model and an \term{def:table-test}{enabling test} on word equalities. A conditional name is a \term{def:word}{signed word} with value $\term{def:model-labels}{\lambda}^{-1}(z_{\term{def:model-labels}{F}})$ when the \term{def:table-test}{test} holds and $1$ otherwise, for the \term{def:canonical-model}{canonical labeling} $\term{def:model-labels}{\lambda}:\term{def:models}{G}\to \term{def:model-labels}{F}$.
\end{definition}

\begin{corollary}[Naming a model constant]\label{cor:model-name}
For a \term{def:table-test}{test} of \term{def:circuit-depth}{depth $a$} with operands of length at most $t\ge1$, every choice of constants has a
\term{def:model-name}{conditional name} of length $t\term{def:model-bound}{Q}^{O(1)}2^{O(\term{def:circuit-depth}{a})}$.
\end{corollary}
\begin{proof}
\proofid{ps:cor:model-name}
\psetup Write $e$ for the \term{def:model-name}{enabling bit}. For the natural setting order the trial tables in advance. For a required three-cycle $z$ let $b_i$ indicate that trial $i$ gives a faithful table with $\term{def:table}{T_{(1\,2\,3)}}$ having the target matrix.
\pstep For the order-model tables from Proposition~\ref{prop:labels}, multiply the conditional entries of Lemma~\ref{lem:table} with test $\mathrm{first}\wedge\term{def:model-name}{e}$, since only the first \term{def:faithful-table}{faithful table} containing $\term{def:covering-list}{Y}$ can contribute.
\pstep In $\term{def:alternating}{\A_d}$, Lemma~\ref{lem:three-cycle-width} with identity padding gives the prescribed constant as $z_1\cdots z_{\term{def:points}{k}}$ with each $z_i$ a three-cycle or $1$.
\pstep For the \term{def:natural-model}{natural setting} obtain a table for each required three-cycle $z$.
\begin{enumerate}
\item Use Lemma~\ref{lem:find-points} to \term{def:label-circuit}{read} $\term{def:natural-model}{d}$ and order the points.
\item Try tables of $\term{def:alternating}{\A_5}$ with entry lengths $\le5$ in $\term{def:covering-list}{Y}$, giving $\term{def:points}{k}^{O(1)}$ trials since $|\term{def:alternating}{\A_5}|=60$ and $|\term{def:covering-list}{Y}|=\term{def:points}{k}^{O(1)}$.
\item For a prescribed three-cycle $z$, embed $\term{def:alternating}{\A_5}$ on five letters containing
$\term{def:support}{\supp}(z)$ with $(1\,2\,3)$ mapping to $z$ and each image a product of at most five
three-cycles.
\end{enumerate}
\pstep Construct the \term{def:model-name}{conditional name} using a \term{def:faithful-table}{faithful table}.
\begin{enumerate}
\item \term{def:table-test}{Test} $\term{def:table}{T_f}\term{def:table}{T_g}=\term{def:table}{T_{fg}}$ for all $f,g$ and $\term{def:table}{T_f}\ne \term{def:table}{T_g}$ for $f\ne g$, and \term{def:label-circuit}{read} the
target matrix with the \term{def:label-circuit}{point circuit}.
\item For $z\ne1$ take the first \term{def:faithful-table}{faithful table} where $\term{def:table}{T_{(1\,2\,3)}}$ has the desired permutation matrix, taking none for $z=1$.
\item Use the \term{def:table-test}{test} $\term{def:model-name}{e}\wedge b_i\wedge\bigwedge_{j<i}\neg b_j$, selecting the target for the detected degree in parallel.
\item Multiply the $\term{def:points}{k}^{O(1)}$ trial words from Lemma~\ref{lem:table}, of which $\le1$ returns a nonidentity.
\end{enumerate}
\pstep In either setting the $\term{def:model-bound}{Q}^{O(1)}$ calls to Lemma~\ref{lem:table} have depth $\le \term{def:circuit-depth}{a}+O(\log \term{def:model-bound}{Q})$ and operand and table lengths $\le \term{cor:model-name}{t}+\term{def:model-bound}{Q}^{O(1)}$, so the total length is
\[
 \term{def:model-bound}{Q}^{O(1)}(\term{cor:model-name}{t}+\term{def:model-bound}{Q}^{O(1)})2^{O(\term{def:circuit-depth}{a}+\log \term{def:model-bound}{Q})}=\term{cor:model-name}{t}\term{def:model-bound}{Q}^{O(1)}2^{O(\term{def:circuit-depth}{a})}.\qedhere
\]
\end{proof}

For tests of depth $O(\log \term{def:model-bound}{Q})$ with operands of length $\term{def:model-bound}{Q}^{O(1)}$,
Corollary~\ref{cor:model-name} gives length $\term{def:model-bound}{Q}^{O(1)}$. In particular,
the test can require the model to equal one specified group.

\localterm{def:common-inverse}{Common inverse length}Fix any family of \term{def:models}{inputs} of one list size. A common inverse length $u$ means that each position $i$ has a fixed \term{def:positive-word}{positive word} of length $u$ in the positions of $\term{def:models}{X}$ evaluating to $\term{def:models}{X_i^{-1}}$ on every input in the family.

In the natural setting we use the rotation argument of
\cite[Lemma~7.8]{XRSep}. If a word $IY_iJ$ takes the value $1$,
then $JI$ takes the value $Y_i^{-1}$. A single word containing
every letter can therefore supply all the candidates at once.

\begin{corollary}[Uniform positive inverses]\label{cor:invert}
For any family of \term{def:models}{inputs} of a fixed size in the
\term{def:order-model}{order setting} or of \term{def:covering-list}{covering inputs}
of a fixed size in the \term{def:natural-model}{natural setting}, there is a
\term{def:common-inverse}{common inverse length} with
$\log(\term{def:common-inverse}{u}+1)=O((\log\term{def:model-bound}{Q})^2)$.
\end{corollary}
\begin{proof}
\proofid{ps:cor:invert}
\psetup For an empty family take $\term{def:common-inverse}{u}=0$ with empty words. Otherwise let $s=|\term{def:covering-list}{Y}|$ for the enlarged list. For a natural-model sample $V$ take an independent exponent $\term{def:power-sample}{\nu}$ from \dref{def:power-sample} and write
\[
 Z=(\term{def:covering-list}{Y_1}\cdots \term{def:covering-list}{Y_s}V)^{\term{def:power-sample}{\nu}}=I_i\term{def:covering-list}{Y_i}J_i
\]
at the first designated occurrence of each $\term{def:covering-list}{Y_i}$. For $r$ candidates take $\ell=\lceil\lb\max(2,r)\rceil$. Give $\term{def:covering-list}{Y}$ the \term{def:weighted-letters}{weights} of its spellings in $\term{def:models}{X}$ and denote the mixed identity length by $\term{def:mixed}{m}$ and the final \term{def:merge-template}{template weights} by $\alpha,\beta$.
\pstep Choose a common \term{def:covering-list}{covering list} $\term{def:covering-list}{Y}$ for the family.
\begin{itemize}
\item In the \term{def:natural-model}{natural setting} take $\term{def:covering-list}{Y}=\term{def:models}{X}$ with $\term{def:list-cost}{M_0}=1$.
\item In the \term{def:order-model}{order setting} use Lemma~\ref{lem:dict} with cost $\term{def:list-cost}{M_0}=\term{def:model-bound}{Q}^{O(1)}$.
\end{itemize}
\pstep For each order-model size $j$ take the \term{def:candidate}{candidate} $\term{def:covering-list}{Y}_i^{j-1}$, which \term{def:candidate-success}{succeeds} on every group of order $j$.
\pstep For \term{def:natural-model}{natural models} sample a power containing every letter.
\begin{enumerate}
\item Since $\term{def:covering-list}{Y}$ contains all three-cycles, its \term{def:signed-diam}{signed diameter} is $\le \term{def:natural-model}{d}\le \term{def:points}{k}$ by Lemma~\ref{lem:three-cycle-width}, so Lemma~\ref{lem:walk} with order parameter $\term{def:points}{k}^2$ and tolerance $\term{def:points}{k}^{-11}$ gives a positive sample $V$ within $\term{def:points}{k}^{-10}$ of uniform by Corollary~\ref{cor:walk-uniform}.
\item By translation invariance and Lemma~\ref{lem:powerhit},
\[
  \Pr(Z=1)\ge\frac1{60\term{def:points}{k}(\term{def:points}{k}+1)}-\term{def:points}{k}^{-10}\ge \term{def:points}{k}^{-O(1)}.
\]
\end{enumerate}
\pstep When $Z=1$, cyclic rotation gives $J_iI_i=\term{def:covering-list}{Y_i^{-1}}$
for every designated occurrence at once. There are at most
$k(k!)^{|Y|}$ natural inputs for $Y$. The logarithm of this number and
the reciprocal success probability are polynomial in $k$, so the
\term{def:finite-cover}{covering estimate} gives $k^{O(1)}$ fixed
\term{def:candidate}{candidates} with at least one
\term{def:candidate-success}{success} on each input.
\pstep Thus the number of \term{def:candidate}{candidates} is $r\le\term{def:model-bound}{Q}$ for \term{def:order-model}{order models} and $r=\term{def:points}{k}^{O(1)}$ for \term{def:natural-model}{natural models}.
\pstep Choose one $\term{def:mixed}{m}=\term{def:model-bound}{Q}^{O(1)}$ above every \term{def:mixed}{mixed identity} threshold in Propositions~\ref{prop:mixed} and~\ref{prop:mixed-alt}, then use Corollary~\ref{cor:model-name} with the true test to spell each coefficient in $\term{def:covering-list}{Y}$ at signed cost $\term{def:model-bound}{Q}^{O(1)}$.
\pstep Combine the $r$ \term{def:candidate}{candidates} by repeated \term{def:merge-candidates}{pairwise merging}.
\begin{enumerate}
\item Repeat \term{def:candidate}{candidates} to fill $2^\ell$ leaves, ensuring a final merge even for $r=1$.
\item At each level apply Lemma~\ref{lem:merge-inv} to each pair of siblings, obtaining at the root length
$(\term{def:model-bound}{Q}^{O(1)})^{1+\ell}=\term{def:model-bound}{Q}^{O(\log(2r))}$ by Corollary~\ref{cor:merge-length}.
\end{enumerate}
\pstep Since the final coefficient spellings are fixed independently of $i$, one expansion into $\term{def:models}{X}$ at the end gives by Lemma~\ref{lem:merge-weight}
\[
  \begin{aligned}
    \term{def:common-inverse}{u}&=\term{def:mixed}{m}(\alpha+\beta)+(\term{def:mixed}{m}^2-1)\term{def:weighted-letters}{\len}(\term{def:models}{X_i}),\qquad\term{def:weighted-letters}{\len}(\term{def:models}{X_i})=1, \\
    \log(\term{def:common-inverse}{u}+1)&\le\log \term{def:list-cost}{M_0}+O(\log \term{def:model-bound}{Q}\log(2r))=O((\log\term{def:model-bound}{Q})^2).
  \end{aligned}\qedhere
\]
\end{proof}

\Needspace{12\baselineskip}
\subsection{Bounding size by permutation degree}\label{sec:calendar}

A simple section $T=L/N$ of $\term{def:symmetric}{\Sym_n}$ comes with an action of $L$ on
$n$ points. The action need not descend to $T$. Yet $T$ has a faithful
action on at most $n$ points by Lemma~\ref{lem:simple-section-degree}.
For groups of Lie type this
bounds the rank and the field size together. We use these bounds to
count the possible models in Section~\ref{sec:factor-actions}.

\begin{symbols}
\sym{def:points}{k}{upper bound on the degree}
\sym{def:degree}{\mu(T)}{least faithful permutation degree}
\sym{def:symmetric}{\Sym_n}{symmetric group}
\sym{def:visit-scale}{g}{dyadic degree scale}
\sym{def:lie-rank}{r}{absolute rank}
\sym{def:lie-field}{q}{field parameter}
\end{symbols}

\begin{definition}[Least permutation degree~\defcite{EMST}{Section~4}]\label{def:degree}
For a nontrivial simple group $T$ put $\mu(T)=\min_{V<T}[T:V]$.
\end{definition}

\begin{lemma}[Least faithful degree]\label{lem:simple-action-degree}
For a nontrivial simple group $T$, the least degree of a faithful \term{def:degree-action}{permutation action} is $\term{def:degree}{\mu(T)}$.
\end{lemma}
\begin{proof}
\proofid{ps:lem:simple-action-degree}
\pstep For $V<T$ of index $\term{def:degree}{\mu(T)}$, simplicity makes the kernel $\bigcap_{g\in T}gVg^{-1}$ of the coset action trivial.
\pstep Conversely, a moved point $x$ of any faithful action gives $\term{def:degree}{\mu(T)}\le[T:T_x]=|Tx|$ at most the degree.
\end{proof}

\begin{lemma}[Degree of a simple section]\label{lem:simple-section-degree}
Every nontrivial simple \term{def:groups}{section} $T$ of $\term{def:symmetric}{\Sym_n}$ satisfies $\term{def:degree}{\mu(T)}\le n$.
\end{lemma}
\begin{proof}
\proofid{ps:lem:simple-section-degree}
\psetup As in \cite[Lemma~7.2]{EMST}, realize $T=L/N$ with $L\le\term{def:symmetric}{\Sym_m}$ and $m\le n$ minimal. Fix a point $x$ and let $L_x$ be its stabilizer.
\pstep If $L_xN=L$, then $L_x/(L_x\cap N)\cong T$ would exhibit $T$ as a section of $\term{def:symmetric}{\Sym_{m-1}}$, contrary to minimality.
\pstep The proper subgroup $L_xN/N<T$ therefore gives
\[
 \term{def:degree}{\mu(T)}\le[T:L_xN/N]=[L:L_xN]\le[L:L_x]=|Lx|\le m\le n.\qedhere
\]
\end{proof}

\begin{definition}[Degree scale]\label{def:visit-scale}
A scale $g$ is a power of two with $g\ge1$. It includes precisely the nonabelian simple \term{def:groups}{sections} $T$ of $\term{def:symmetric}{\Sym_k}$ satisfying $\term{def:degree}{\mu(T)}\le2^g$.
\end{definition}

\localterm{def:lie-rank}{Absolute rank}For a simple group of Lie type the rank $r$ is the rank of the root system before twisting \cite{Wilson}, as in \cite[Section~1]{EMST}.
\localterm{def:lie-field}{Field parameter}Write $q$ for the defining field parameter \cite[Tables~1--4]{Byott}. For a classical group the matrix field has size $q$, or $q^2$ in the unitary case. Either choice gives the same bounds below up to absolute constants.
\begin{lemma}[Rank and field size]\label{lem:scale-rank}
For a simple group of Lie type with $\term{def:degree}{\mu(T)}\le2^{\term{def:visit-scale}{g}}$,
\begin{equation}\label{eq:rank}
             \term{def:lie-rank}{r}\log\term{def:lie-field}{q}=O(\term{def:visit-scale}{g}).
\end{equation}
\end{lemma}
\begin{proof}
\proofid{ps:lem:scale-rank}
\pstep Lemma~\ref{lem:simple-action-degree} and Theorem~\ref{ext:lie-degree}
give $c\term{def:lie-rank}{r}\log\term{def:lie-field}{q}\le\log\term{def:degree}{\mu(T)}\le \term{def:visit-scale}{g}\log 2$,
which proves \eqref{eq:rank}.
\end{proof}

\begin{corollary}[Order at a scale]\label{cor:scale-order}
Every simple group of Lie type at \term{def:visit-scale}{scale $g$}
has $\log |T|=O(\term{def:lie-rank}{r}\term{def:visit-scale}{g})$.
\end{corollary}
\begin{proof}
\proofid{ps:cor:scale-order}
\pstep Theorem~\ref{ext:lie-order} and \eqref{eq:rank} give
\begin{equation}\label{eq:rank-order}
 \log|T|\le C_1\term{def:lie-rank}{r}^2\log \term{def:lie-field}{q}
 =O(\term{def:lie-rank}{r}\term{def:visit-scale}{g}).\qedhere
\end{equation}
\end{proof}
\Needspace{13\baselineskip}
\subsection{Simple quotients and simultaneous generators}\label{sec:quotient-tools}

To compare two words on every assignment, we work down a series
of subgroups. At a given step two assignments can identify different
generators or present the same simple quotient in different ways.
We first describe the joint image of several simple quotients and
its normal subgroups. We then distinguish small sets of quotient
maps and construct a short list of words that generates the next
subgroup in every projection at once.

\begin{symbols}
\sym{def:points}{k}{degree bound}
\sym{def:steps}{\pi_i}{projection onto a simple quotient}
\sym{def:steps}{T_i}{nonabelian simple quotient}
\sym{def:steps}{K_i}{kernel of the map to $T_i$}
\sym{def:signature-family}{m}{input bit length}
\sym{def:signature-family}{d}{output bit length}
\sym{def:signature-family}{\mathcal H}{family of linear maps}
\sym{def:pair-trial}{N}{number of evaluations}
\sym{def:pair-trial}{K}{group in one evaluation}
\sym{def:pair-trial}{Y}{generating list}
\sym{def:pair-trial}{r_\nu}{element to conjugate}
\sym{def:pair-trial}{P}{random conjugating word}
\sym{def:pair-trial}{\epsilon_\nu}{independent selection bit}
\end{symbols}

\subsubsection{Products of simple quotients}

\begin{definition}[Simple projections]\label{def:steps}
For a finite group $F$, a simple projection $\pi_i:F\twoheadrightarrow T_i$
is a surjective homomorphism onto a nonabelian simple group $T_i$.
Write $K_i=\ker\pi_i$.
\end{definition}

This is the setting of Scott's description of subdirect products
of nonabelian simple groups \cite{Scott}. Two projections with the
same kernel give the same coordinate up to isomorphism. With
distinct kernels the coordinates can be prescribed independently.
We give the short commutator proof of the latter fact.

\begin{lemma}[Independent simple quotients]\label{lem:residualproduct}
For any family of \term{def:steps}{simple projections} $\term{def:steps}{\pi_i}:F\twoheadrightarrow \term{def:steps}{T_i}$ with distinct
kernels $\term{def:steps}{K_i}$, the joint map induces
\[
 F/\bigcap_i\term{def:steps}{K_i}\ \simeq\ \prod_i \term{def:steps}{T_i}.
\]
\end{lemma}
\begin{proof}
\proofid{ps:lem:residualproduct}
\psetup Use the conventions $\prod_{i\in\varnothing} \term{def:steps}{T_i}=1$ and $\bigcap_{i\in\varnothing} \term{def:steps}{K_i}=F$.
\pstep Distinct maximal
normal kernels satisfy
\[
\begin{aligned}
  j\ne i&\implies \term{def:steps}{K_j}\not\subseteq \term{def:steps}{K_i}\\
  &\implies 1\ne\term{def:steps}{\pi_i}(\term{def:steps}{K_j})\trianglelefteq \term{def:steps}{T_i}\implies\term{def:steps}{\pi_i}(\term{def:steps}{K_j})=\term{def:steps}{T_i}.
\end{aligned}
\]
\pstep The intersection of two normal subgroups mapping onto $\term{def:steps}{T_i}$ still maps onto $\term{def:steps}{T_i}$ since
\[
 [L,M]\le L\cap M,\qquad
 \term{def:steps}{\pi_i}([L,M])=[\term{def:steps}{T_i},\term{def:steps}{T_i}]=\term{def:steps}{T_i}.
\]
\pstep Induction gives $\term{def:steps}{\pi_i}(\bigcap_{j\ne i}\term{def:steps}{K_j})=\term{def:steps}{T_i}$, so the image contains each single factor and the joint kernel is $\bigcap_i\term{def:steps}{K_i}$.
\end{proof}

\begin{lemma}[Normal subgroups of a product]\label{lem:residualrounds}
Every normal subgroup of a finite product $\prod_i\term{def:steps}{T_i}$
of nonabelian simple groups is the product of the factors on which
it projects nontrivially.
\end{lemma}
\begin{proof}
\proofid{ps:lem:residualrounds}
\psetup Let $D\trianglelefteq F=\prod_i\term{def:steps}{T_i}$, write
$\term{def:steps}{\pi_i}$ for the coordinate projections and identify
each $\term{def:steps}{T_i}$ with its copy in $F$.
\pstep If $\term{def:steps}{\pi_i}(\term{ps:lem:residualrounds}{D})\ne1$, normality and simplicity give $\term{def:steps}{\pi_i}(D)=\term{def:steps}{T_i}$.
\pstep The \term{def:commutator}{commutators} with that factor lie in $D$ and generate the whole factor since
\[
 [D,\term{def:steps}{T_i}]=[\term{def:steps}{\pi_i}(D),\term{def:steps}{T_i}]=\term{def:steps}{T_i}.
\]
\pstep All other \term{def:steps}{projections} vanish, so
$D=\prod_{\term{def:steps}{\pi_i}(D)\ne1}\term{def:steps}{T_i}$.
\end{proof}

\subsubsection{Distinguishing simple quotients}

Two \term{def:actions}{permutation assignments} on at most $\term{def:points}{k}$ points
give a joint image of order at most $(\term{def:points}{k}!)^2\le 2^{2\term{def:points}{k}^2}$. By Lemma~\ref{lem:residualproduct},
at most $2\term{def:points}{k}^2$ distinct kernels of nonabelian simple quotients can
occur in that image. In Section~\ref{sec:factor-tests} we encode the
kernels by binary strings. Different joint images may use different
maps from a single family to distinguish their strings.

We use universal hashing in the sense of Carter and Wegman
\cite{OrbitCW}. The random map has a small collision probability
for each pair. A list of maps must meet the stronger requirement
that for each small set, some one map separates all its pairs.

\begin{definition}[Linear perfect hash family\defcompare{NSS}{}]\label{def:signature-family}
For $\term{def:points}{k}\ge2$ and $X\subseteq\F_2^m$, a linear perfect hash
family $\mathcal H$ consists of linear maps $f:\F_2^m\to\F_2^d$
with $d=O(\log \term{def:points}{k})$, each computable in circuit depth $O(\log \term{def:points}{k})$,
such that
\[
 \forall S\subseteq X,\quad |S|\le 2\term{def:points}{k}^2\ \Longrightarrow\
 \exists f\in\mathcal H,\quad |f(S)|=|S|.
\]
\end{definition}

\begin{lemma}[Separating small sets of signatures]\label{lem:signature-maps}
For $\term{def:points}{k}\ge2$ and $1\le \term{def:signature-family}{m}\le \term{def:points}{k}^{O(1)}$, every $\term{def:signature-family}{X}\subseteq\F_2^{\term{def:signature-family}{m}}$ admits a
\term{def:signature-family}{linear perfect hash family} of polynomial size.
\end{lemma}
\begin{proof}
\proofid{ps:lem:signature-maps}
\psetup Choose
$40\term{def:points}{k}^4\le2^{\term{def:signature-family}{d}}<80\term{def:points}{k}^4$.
Let $\term{def:signature-family}{f}:\F_2^{\term{def:signature-family}{m}}\to\F_2^{\term{def:signature-family}{d}}$ be a uniform linear map and let $S$ contain at most $2\term{def:points}{k}^2$ strings.
\pstep For $\term{def:signature-family}{f}$ the union bound over pairs in $S$ gives
\[
\begin{aligned}
  \Pr(\term{def:signature-family}{f}(x)=\term{def:signature-family}{f}(y))&=\Pr(\term{def:signature-family}{f}(x-y)=0)=2^{-\term{def:signature-family}{d}}\qquad(x\ne y),\\
  \Pr(\term{def:signature-family}{f}|_S\text{ fails to be injective})&\le\binom{2\term{def:points}{k}^2}{2}2^{-\term{def:signature-family}{d}}<1/2.
\end{aligned}
\]
\pstep Encode a set as a list of $2k^2$ strings padded with blanks.
There are at most $(2^m+1)^{2k^2}\le2^{2k^2(m+1)}$ such lists.
By the \term{def:finite-cover}{covering estimate} each new map can
halve the number of sets still needing an injective map. Thus
$2k^2(m+1)+1$ maps suffice.
\pstep A balanced binary tree of XOR gates computes each output parity in depth $O(1+\log \term{def:signature-family}{m})=O(\log \term{def:points}{k})$.
\end{proof}

\subsubsection{Generating a normal closure simultaneously}

A list of relations may be long even when the resulting subgroup
needs few generators. We can select short lists without knowing
which evaluation will be used. Randomly conjugating a subproduct of
the relations gives a uniform chance of enlarging each unfinished
subgroup.

\localterm{def:pair-trial}{Trial word}For $\term{def:points}{k}\ge2$ consider $N\ge1$
evaluations of the same lists $Y$ and $r_1,\ldots,r_f$.
The finite group $K$ may vary with the evaluation. In each group require
$|Y|\le \term{def:points}{k}^{O(1)}$, $\langle Y\rangle=K$ and $|K|\le 2^{2\term{def:points}{k}^2}$.
The normal closure is $\langle gr_\nu g^{-1}:g\in K,\,1\le\nu\le f\rangle$.
A trial word is the same random expression in all evaluations,
\[
 P\left(\prod_{\nu=1}^f r_\nu^{\epsilon_\nu}\right)P^{-1}.
\]
Use independent fair bits $\epsilon_\nu$ for the random subproduct
\cite[Definition~5.12]{BLS} and sample $P$ independently in $Y$
by Lemma~\ref{lem:walk} with $\term{def:walk-size}{B}=2\term{def:points}{k}^2$ and
\term{def:near-invariance}{tolerance} $1/(4(2\term{def:points}{k}^2+1)^2)$.
If $Y$ is empty, every $K$ is trivial and we take $P$ empty.

\begin{lemma}[Growth in one trial]\label{lem:pair-growth}
In any \term{def:pair-trial}{evaluation}, a \term{def:pair-trial}{trial word}
lies outside $A\le \term{def:pair-trial}{K}$ with probability at least $1/(4(2\term{def:points}{k}^2+1))$
if $A$ omits a conjugate of some $\term{def:pair-trial}{r_\nu}$.
\end{lemma}
\begin{proof}
\proofid{ps:lem:pair-growth}
\psetup For the conjugator $\term{def:pair-trial}{P}$ of the \term{def:pair-trial}{trial word},
let $j$ be the last index with $\term{def:pair-trial}{P}\term{def:pair-trial}{r_j}\term{def:pair-trial}{P}^{-1}\notin A$ if one exists.
\pstep For the specified $\term{def:pair-trial}{r_\nu}$, Lemma~\ref{lem:escape} with $\term{def:escape-data}{Z}=1$ and
$|\term{def:pair-trial}{K}|\le 2^{2\term{def:points}{k}^2}$ gives
\[
 \Pr(j\text{ exists})\ge\Pr(\term{def:pair-trial}{P}\term{def:pair-trial}{r_\nu} \term{def:pair-trial}{P}^{-1}\notin A)
 \ge\frac1{2(2\term{def:points}{k}^2+1)}.
\]
\pstep With such $\term{def:pair-trial}{P}$ and the other bits fixed, the two outcomes are
$LS$ and $L(\term{def:pair-trial}{P}\term{def:pair-trial}{r_j}\term{def:pair-trial}{P}^{-1})S$ with $S\in A$, so membership of both in
$A$ would imply $L,\term{def:pair-trial}{Pr_jP^{-1}}\in A$.
\pstep The fair bit $\term{def:pair-trial}{\epsilon_j}$ therefore gives
\[
 \Pr(\term{def:pair-trial}{P}(\prod_\nu \term{def:pair-trial}{r}_{\term{def:pair-trial}{\nu}}^{\term{def:pair-trial}{\epsilon_\nu}})\term{def:pair-trial}{P}^{-1}\notin A)
 \ge\tfrac12\Pr(j\text{ exists})\ge\frac1{4(2\term{def:points}{k}^2+1)}.\qedhere
\]
\end{proof}

\begin{lemma}[Compression]\label{lem:pair-compression}
At most $8\term{def:points}{k}^2(2\term{def:points}{k}^2+1)(1+\lceil\lb \term{def:pair-trial}{N}\rceil)$
\term{def:pair-trial}{trial words} with $|\term{def:pair-trial}{P}|\le \term{def:points}{k}^{O(1)}$ generate the
\term{def:pair-trial}{normal closure} of the $\term{def:pair-trial}{r_\nu}$ simultaneously in all $\term{def:pair-trial}{N}$ evaluations.
\end{lemma}
\begin{proof}
\proofid{ps:lem:pair-compression}
\psetup Put $D=4(2k^2+1)$ and $b=1+\lceil\lb N\rceil$.
Start with an empty list. At the beginning of each round let $A$ in
each evaluation be the subgroup generated there by the list so far.
\pstep Each \term{def:pair-trial}{trial word} belongs to the normal closure.
Its length is at most $2|P|+\sum_\nu |r_\nu|$, where Lemma~\ref{lem:walk}
bounds $|P|$ by $k^{O(1)}$ independently of the lengths of the $r_\nu$.
\pstep In each unfinished evaluation we require a trial word outside
its current $A$. Since $A$ is a proper subgroup of the normal closure,
it omits a conjugate of some $r_\nu$. By Lemma~\ref{lem:pair-growth}
one trial meets this requirement with probability at least $1/D$.
Keep all these subgroups fixed while
choosing the batch. Since $N<2^b$, the
\term{def:finite-cover}{covering estimate} gives $Db$ words meeting
every requirement.
\pstep Append this batch. In every unfinished evaluation the new subgroup
strictly contains $A$, so its order has at least doubled. A finished
evaluation stays finished. After $2k^2$ rounds the order bound
$|K|\le2^{2k^2}$ forces completion everywhere. The list has at most
$2k^2Db$ entries.
\end{proof}

\clearpage
\section{From permutation identities to actions on factors}\label{sec:factor-actions}

To prove Theorem~\ref{th:bounds} we need one pair of words that
works for all assignments, with a length bound uniform over the
groups they generate.
\focusresult{th:orbit-reduction} isolates the contribution of
alternating group diameters to this length. We build an alphabet of
words for the actions on simple factors. \focusresult{prop:orbit-inverse}
then supplies positive words that undo its letters on the relevant
actions.

\Needspace{12\baselineskip}
\subsection{The reduction and the factor actions}\label{sec:orbit-reduction}

We follow the two letters in the product of all
\term{def:transition-group}{transition groups}. A simple quotient of a normal subgroup may
move to a different quotient when we conjugate by a letter.
We keep the entire \term{def:orbit-node}{orbit} of such quotients
and record both the permutation of the factors and the change
of labels within each factor.

The series in Lemma~\ref{lem:orbit-end} reaches the trivial
group on every assignment. This lets us separate the work in
Theorem~\ref{th:orbit-reduction} into two parts. We first make
the two words agree on all \term{def:orbit-action}{factor actions}.
The remaining difference lies in a soluble group, where we can
apply the earlier abelian comparisons successively.

\begin{symbols}
\sym{def:points}{k}{upper bound on assignment degree}
\sym{def:hS}{h_S(k)}{minimum identity length for permutations}
\sym{def:hT}{h_T(k)}{minimum identity length for arbitrary maps}
\sym{def:alternating}{\A_d}{alternating group of degree $d$}
\sym{def:delta}{\Delta}{diameter parameter for the collection}
\sym{def:orbit-cycle-candidate}{K}{word used to select a cycle}
\sym{def:orbit-cycle-candidate}{p}{candidate prime}
\sym{def:orbit-reference-block}{C}{block in a simultaneous return}
\sym{def:orbit-companion}{C^*}{companion to a block $C$}
\sym{def:conjugation}{\Ad_x}{conjugation by $x$}
\sym{def:orbit-group}{U}{group generated by the two simultaneous letters}
\sym{def:orbit-series}{U_i}{group at level $i$}
\sym{def:orbit-series}{q}{number of steps}
\sym{def:orbit-model}{T}{simple model}
\sym{def:degree}{\mu(T)}{least faithful permutation degree}
\sym{def:dia-valuation}{v_2(t)}{exponent of two in a round number}
\sym{def:orbit-scale}{g(t)}{degree scale in round $t$}
\sym{def:scheduled-subgroup}{P_i}{scheduled subgroup of $P$}
\sym{def:orbit-exponent}{c(P)}{common exponent for soluble sections}
\sym{def:orbit-coordinate}{\pi}{simple coordinate}
\sym{def:orbit-node}{O}{orbit of coordinate kernels}
\sym{def:orbit-product}{N_O}{direct power on the orbit}
\sym{def:orbit-action}{\psi_O}{conjugation action}
\sym{def:orbit-action}{A_O}{image of the conjugation action}
\sym{def:orbit-point}{P_O}{permutation group on the orbit}
\sym{def:orbit-frame}{\lambda}{frame at an orbit point}
\sym{def:orbit-frame-motion}{\lambda^a}{transport of the frame by $a$}
\sym{def:orbit-singleton}{I_u(z)}{tuple supported at $u$}
\sym{def:orbit-image}{F_j}{image of $U_j$ in the action}
\end{symbols}

\subsubsection{From alternating diameter to positive identities}

\begin{theorem}[Reduction to alternating groups]\label{th:orbit-reduction}\prooflink{th:orbit-reduction}
For $\term{def:points}{k}\ge2$, every collection of
\term{def:actions}{permutation assignments} of \term{def:degree-action}{degree}
at most $\term{def:points}{k}$ on the binary alphabet $\term{def:word-length}{\{x,y\}}$
admits a \term{def:balance}{balanced} pair of distinct
\term{def:positive-word}{positive words} $\term{def:positive-word}{u},\term{def:positive-word}{v}$ with
$\term{def:actions}{\rho}(\term{def:positive-word}{u})=\term{def:actions}{\rho}(\term{def:positive-word}{v})$ for every assignment $\term{def:actions}{\rho}$ in the collection and
\begin{equation}\label{eq:orbit-bound}
             \log \term{def:word-length}{|u|}=O((\lb \term{def:points}{k})^2+\log\term{def:delta}{\Delta}).
\end{equation}
\end{theorem}

The implied constant is absolute. We prove the theorem at the
end of Section~\ref{sec:orbit-merge}. Corollary~\ref{cor:unrestricted-diameter}
uses it for the collection of all assignments on $k$ points.

To see where the two terms in \eqref{eq:orbit-bound} come from,
write $B_{\max}$ for the largest binary length of a letter of
the enlarged alphabet $\mathcal X$. Its letters are $x,y$,
the \term{def:orbit-raw}{local action list} and short words that
move points. Count each letter at unit cost, and let $A$ be the
common length of the reference and its variant from
Lemma~\ref{lem:orbit-root-solution}.
After expanding to binary words we make $t=\lceil10\lb k\rceil$
abelian comparisons, each replacing a pair by a pair of $L$
blocks. Thus the final length satisfies
\[
 \log |u|\le \log B_{\max}+\log A+t\log L.
\]
Lemma~\ref{lem:orbit-raw} uses the alternating diameters to bound
$B_{\max}$. The other two terms are independent of these diameters.
A leaf has log length $O((\lb k)^2)$, and each of the $O(\log k)$
splits on a path multiplies its length by at most a polynomial in $k$.
This bounds $\log A$. For the last term, Corollary~\ref{cor:allabelian}
gives $L=O(k^7)$ and hence $t\log L=O((\lb k)^2)$.
Thus even $\log\diam(\A_d)=O((\log d)^2)$ would suffice for
Theorem~\ref{th:bounds}.

Suppose two child comparisons can change an entry on their own
side of a test, while leaving an unknown value on the other side.
Lemma~\ref{lem:orbit-cycles} distinguishes the sides using a prime
$\term{def:orbit-cycle-candidate}{p}$ and a word $\term{def:orbit-cycle-candidate}{K}$. On one side $\term{def:orbit-cycle-candidate}{K}$ has a $\term{def:orbit-cycle-candidate}{p}$-cycle. On the other,
some power of $\term{def:orbit-cycle-candidate}{K^p}$ agrees with $\term{def:orbit-cycle-candidate}{K}$ at any specified point by
Corollary~\ref{cor:orbit-destination}.
To compare entries at different times, a repeated reference must
return all $\term{def:orbit-cycle-candidate}{p}$ points at once. Multiplying the individual return
times would give only the bound $|\term{def:orbit-node}{O}|^{\term{def:orbit-cycle-candidate}{p}}$.

In the final tree, keep a fixed set of earlier actions. Give
each block $\term{def:orbit-reference-block}{C}$ a \term{def:orbit-companion}{positive companion}
$\term{def:orbit-companion}{C^*}$ acting as its \term{def:orbit-companion}{inverse} on these
actions. The reference $\term{def:orbit-reference-block}{C}^m(\term{def:orbit-companion}{C^*})^{2m}\term{def:orbit-reference-block}{C}^m$ acts trivially there.
By Lemma~\ref{lem:orbit-radical} its point image belongs to the
soluble radical, whose exponent returns the whole cycle in
Lemma~\ref{lem:orbit-return}. Both ends remain available for changes.

Section~\ref{sec:factor-actions} constructs
the actions, alphabet and \term{def:orbit-inverse}{positive inverses}.
Section~\ref{sec:factor-tests} organizes
the tests and proves the return property.
Section~\ref{sec:orbit-merge} proves the assertion at a split,
constructs the leaves and finishes the length calculation.
Section~\ref{sec:orbit-classical} supplies the classical group
estimates used in the construction. We use the
\term{def:conjugation}{conjugation convention} $\term{def:conjugation}{\Ad_x}(z)=xzx^{-1}$.
\Needspace{11\baselineskip}
\subsubsection{Simple actions and their earlier tests}\label{sec:orbit-actions}

\localterm{def:orbit-group}{Simultaneous group}%
Relabel the points of each assignment in Theorem~\ref{th:orbit-reduction}
and add fixed points to reach degree $\term{def:points}{k}$. This preserves the
\term{def:transition-group}{transition group} up to isomorphism and
all word equalities. Let $\term{def:actions}{\rho}$ run over the resulting distinct
pairs in $\term{def:symmetric}{\Sym_k^2}$, with transition groups $G_\rho$.
The simultaneous group is the subdirect product
\[
 U=\langle (\term{def:actions}{\rho}(x))_\rho,(\term{def:actions}{\rho}(y))_\rho\rangle\le\prod_\rho G_\rho.
\]
We denote the two generating tuples by $x,y$.

For example, let $s$ be a transposition and take the assignments
$(s,1)$, $(1,s)$ and $(s,s)$. Every word evaluates to
$(s^i,s^j,s^{i+j})$, where $i,j$ count its two letters.
Each projection is onto $\langle s\rangle$, yet the first two
values determine the third. This is why choosing a spelling
separately for each assignment would not suffice.

A projection onto $G_\rho$ remembers the action in one automaton.
Equality in $U$ means equality on every assignment.
Lemma~\ref{lem:orbit-quotient-schedule} will let us analyze each
round of a single construction in $U$ by projecting to one
assignment at a time.

\begin{definition}[Simple models]\label{def:orbit-model}
A model $T$ represents an isomorphism class of nonabelian simple
composition factors of the groups $\term{def:orbit-group}{G_\rho}$. Fix one representative
per class.
\end{definition}

\localterm{def:orbit-families}{Model families}%
We treat the \term{def:orbit-model}{models} in two families, first $\term{def:alternating}{\A_d}$ for $d\ge10$
and then all remaining types.
\localterm{def:orbit-step}{Restricted simple step}%
For a list $\mathcal L$ of \term{def:orbit-model}{models}, the restricted simple step is
\[
 G\longmapsto\bigcap_{\term{def:orbit-model}{T}\in\mathcal L}\ \bigcap_{\pi:G\twoheadrightarrow \term{def:orbit-model}{T}}\ker\pi,
\]
where an empty intersection denotes $G$.

The timing follows the divisibility rule of
\cite[Section~4.1]{XRSep}. Since the degree cutoffs are nested,
one visit at the largest scale dividing $t$ includes all the
smaller eligible models. The rule below caps that scale once
every model is eligible.
\localterm{def:dia-valuation}{Prime valuation}For $t\ge1$,
write $v_2(t)$ for the exponent of $2$ in $t$.

\begin{definition}[Round scale]\label{def:orbit-scale}
Round $t\ge1$ has scale
\[
 g(t)=\min\{2^{\term{def:dia-valuation}{v_2(t)}},2^{\lceil\lb(\lb \term{def:points}{k})\rceil}\}.
\]
\end{definition}

\localterm{def:orbit-schedule}{Schedule}%
In round $t$ apply $G\mapsto G'$ and then a \term{def:orbit-step}{simple step}
for each of the \term{def:orbit-families}{two families}, in order. In either family the
eligible models are those with $\term{def:degree}{\mu(T)}\le 2^{\term{def:orbit-scale}{g(t)}}$.
\localterm{def:scheduled-subgroup}{Scheduled subgroup}%
For a starting group $P$ write $P_0=P$ and let $P_i$ denote its image
after $i$ steps of this \term{def:orbit-schedule}{schedule}.

\begin{definition}[Scheduled series]\label{def:orbit-series}
For $P=\term{def:orbit-group}{U}$ use $\lceil10\lb \term{def:points}{k}\rceil$ rounds of the \term{def:orbit-schedule}{schedule},
giving
\[
 \term{def:orbit-group}{U}=U_0\ge U_1\ge\cdots\ge U_q,\qquad q=3\lceil10\lb \term{def:points}{k}\rceil.
\]
Level $i$ means the step $U_i\mapsto U_{i+1}$, for $0\le i<q$.
\end{definition}

For example, when $\term{def:points}{k}\ge256$ the first eight values of
$\term{def:orbit-scale}{g(t)}$ are
\[
 1,\ 2,\ 1,\ 4,\ 1,\ 2,\ 1,\ 8 .
\]
The degree cutoff is $2^{\term{def:orbit-scale}{g(t)}}$. Thus a model of degree $5$
first becomes eligible in round $4$ and is eligible again in
round $8$. Small degrees recur often, while large degrees
incur the more expensive steps less frequently.
Lemmas~\ref{lem:orbit-end} and~\ref{lem:orbit-calendar} bound
the waiting time and the sum of the squared scales, respectively.

\begin{lemma}[Scheduled terms in a quotient]\label{lem:orbit-quotient-schedule}
For a surjection $f:P\twoheadrightarrow Q$ of finite groups with the same
\term{def:orbit-schedule}{schedule} on both groups,
$f(\term{def:scheduled-subgroup}{P_i})=\term{def:scheduled-subgroup}{Q_i}$ for every $i$.
\end{lemma}
\begin{proof}
\proofid{ps:lem:orbit-quotient-schedule}
\psetup For the \term{def:orbit-step}{restricted simple step} at a given level
let $J(G)$ denote its output on $G$ and $\mathcal L$ its list of models.
\pstep At a derived step $f(P')=Q'$ since every
$\term{def:commutator}{[x,y]}$ in $Q$ lifts to a commutator in $P$.
\pstep At a simple step each eligible projection of $Q$ pulls back along $f$,
so $f(J(P))\le\term{def:orbit-step}{J(Q)}$.
\pstep As in Lemma~\ref{lem:residualproduct}, one projection per distinct
kernel identifies $P/\term{def:orbit-step}{J(P)}$ with a product
of simple groups in $\mathcal L$.
\pstep By Lemma~\ref{lem:residualrounds},
the quotient $Q/f(\term{def:orbit-step}{J(P)})$ retains a subproduct,
so its factor projections give $J(Q)\le f(J(P))$.
\pstep Iterating the one-step equality along the restrictions
$f|_{\term{def:scheduled-subgroup}{P_i}}$ proves the claim.
\end{proof}

\subsubsection{The cost of an action on the factors}

A type repeated within a layer is counted once. If it occurs
at two levels, both occurrences contribute.

\localterm{def:orbit-product-chain}{Induced chain on a subdirect product}%
For a composition series $H=H_0\ge\cdots\ge H_s=1$ and a subdirect
subgroup $D\le H^m$ with projections $\pi_c$, intersect $D$ with
the coordinatewise series to obtain $D_j=D\cap H_j^m$.

\localterm{def:orbit-block-series}{Kernels of a chain of block systems}%
For a transitive permutation group $P$ of degree $r$, fix a maximal
chain of block systems \cite[Section~1.5]{DM} from the one-part
partition to the singleton partition. Let $K_a$ be the kernel of
the action on the parts after $a$ refinements.
\localterm{def:orbit-block-action}{Action on the next refinement}%
For each part $c$ at depth $a$, let $H_c$ be the group induced
by $\term{def:orbit-block-series}{K_a}$ on the $n_a$ parts of the next refinement inside $c$.

\begin{lemma}[A short list of simple factors]\label{lem:orbit-series}
For a \term{def:transitive}{transitive group} $P$ of degree $\term{def:orbit-block-series}{r}$ there is a \term{def:epoch-subnormal}{subnormal}
series whose sections are direct powers of simple groups $S_j$
with $\prod_j\term{def:degree}{\mu(S_j)}\le \term{def:orbit-block-series}{r}^5$.
\end{lemma}
\begin{proof}
\proofid{ps:lem:orbit-series}
\psetup Write $P=\term{def:orbit-block-series}{K_0}\ge\cdots\ge \term{def:orbit-block-series}{K_e}=1$ for the \term{def:orbit-block-series}{successive block
kernels}. At depth $a<e$ let $m$ count the parts $c$ and $P_c$ denote the stabilizer of $c$. Fix
one group $H=\term{def:orbit-block-action}{H_c}$ and write $(\term{def:orbit-product-chain}{H_j})$ for a composition series of
$H$ with factors $S_j=\term{def:orbit-product-chain}{H_j}/\term{def:orbit-product-chain}{H_{j+1}}$. Denote the image of $\term{def:orbit-block-series}{K_a}$ on all the subparts by $D$.
\pstep For $\term{def:orbit-block-series}{r}=1$ the empty series suffices, so assume $\term{def:orbit-block-series}{r}>1$.
\pstep The action of $\term{def:orbit-block-action}{P_c}$ on the
$\term{def:orbit-block-action}{n_a}$ subparts of $c$ is primitive, since an
intermediate partition would transport to all parts by transitivity.
\pstep The common kernel on the subparts gives $\term{def:orbit-block-series}{K_a}/\term{def:orbit-block-series}{K_{a+1}}\hookrightarrow\prod_c
\term{def:orbit-block-action}{H_c}$ subdirectly, with the $\term{def:orbit-block-action}{H_c}$ conjugate and normal
in their local primitive groups since $\term{def:orbit-block-series}{K_a}\trianglelefteq P$.
\pstep Identifying conjugate factors gives $D\le H^m$, so coordinatewise intersection yields
\[
\begin{aligned}
\term{def:orbit-product-chain}{D_{j+1}}&=D\cap \term{def:orbit-product-chain}{H_{j+1}^m}\trianglelefteq D\cap
\term{def:orbit-product-chain}{H_j^m}=\term{def:orbit-product-chain}{D_j}, \\
\term{def:orbit-product-chain}{D_j}/\term{def:orbit-product-chain}{D_{j+1}}&\le S_j^m.
\end{aligned}
\]
\pstep Intersecting the projected chain
$H=\term{def:orbit-product-chain}{\pi_c}(\term{def:orbit-product-chain}{D_0})\trianglerighteq\cdots\trianglerighteq\term{def:orbit-product-chain}{\pi_c}(\term{def:orbit-product-chain}{D_j})$
with $\term{def:orbit-product-chain}{H_j}$ makes $\term{def:orbit-product-chain}{\pi_c}(\term{def:orbit-product-chain}{D_j})$ \term{def:epoch-subnormal}{subnormal} in $\term{def:orbit-product-chain}{H_j}$, so its image in $S_j$
is trivial or onto.
\begin{itemize}
\item For nonabelian $S_j$, Lemma~\ref{lem:residualproduct} on the nontrivial projections with distinct kernels gives
$\term{def:orbit-product-chain}{D_j}/\term{def:orbit-product-chain}{D_{j+1}}\cong S_j^b$ for some $b\le m$.
\item For $S_j=C_p$, the section is a subspace of $\F_p^m$.
\end{itemize}
\pstep Lift and concatenate these series, listing every composition factor of one
$\term{def:orbit-block-action}{H_c}$ with multiplicity at each refinement,
including $S_j^0=1$ for a trivial section.
\pstep Since each $\term{def:orbit-block-action}{H_c}$ is normal in its local primitive group,
its factors occur there with multiplicity, so applying
Theorem~\ref{ext:primitive-product} to the induced group on the
$\term{def:orbit-block-action}{n_a}\ge2$ subparts, once per refinement, gives
\begin{equation}
\label{eq:orbit-list} \prod_j \term{def:degree}{\mu(S_j)}\le \prod_{a<e}\term{def:orbit-block-action}{n_a^5}=\term{def:orbit-block-series}{r}^5.
\qedhere
\end{equation}
\end{proof}

\localterm{def:orbit-exponent}{Common exponent for soluble sections}%
We need one \term{def:exponent}{exponent} for all soluble normal sections of $P$.
For transitive $P$ put
\[
 c(P)=\lcm\{\operatorname{exp}(N/M): M,N\trianglelefteq P,\ M\le N,\
                       N/M\text{ soluble}\}.
\]
For comparison, the parameter in \cite[Theorem~1.1]{EMST} is
$\max_{N\trianglelefteq P}\operatorname{exp}(N/N')$.

\localterm{def:orbit-subdirect-projection}{Projected quotient}%
To compare a section with its factor quotients, take
$D\trianglelefteq B\le\prod_c \term{def:orbit-block-action}{H_c}$, with projections $\pi_c$, and set
\[
 D_c=\ker(\pi_c|_B),\qquad
 \pi_c(B)/\pi_c(D)\cong B/(D_cD).
\]

\begin{lemma}[Cost of repeated types]\label{lem:orbit-budget}
For a \term{def:transitive}{transitive group} $P$ of degree $\term{def:orbit-block-series}{r}$, the
\term{def:orbit-schedule}{scheduled steps} satisfy
\begin{equation}\label{eq:orbit-charge}
                 \sum_{(i,\term{def:orbit-model}{T})}\log\term{def:degree}{\mu(T)}\le 5\log \term{def:orbit-block-series}{r},
\end{equation}
counting each nonabelian type $\term{def:orbit-model}{T}$ once per layer $\term{def:scheduled-subgroup}{P_i}/\term{def:scheduled-subgroup}{P_{i+1}}$
in which it occurs.
\end{lemma}
\begin{proof}
\proofid{ps:lem:orbit-budget}
\psetup Fix a simple level $i$, since a derived level contributes
nothing. For each block layer from Lemma~\ref{lem:orbit-series}, put
$B_i=(\term{def:scheduled-subgroup}{P_i}\cap \term{def:orbit-block-series}{K_a})\term{def:orbit-block-series}{K_{a+1}}/\term{def:orbit-block-series}{K_{a+1}}\le\prod_c \term{def:orbit-block-action}{H_c}$. For the
\term{def:orbit-subdirect-projection}{projected quotients} take $B=B_i$,
$D=B_{i+1}$ and let $m$ count the coordinates. For $m=1$ use
$[\term{def:orbit-subdirect-projection}{D_1}]=\term{def:orbit-subdirect-projection}{D_1}$ in a left-nested commutator.
\pstep Refining $\term{def:scheduled-subgroup}{P_i}/\term{def:scheduled-subgroup}{P_{i+1}}$ by the images of $\term{def:scheduled-subgroup}{P_i}\cap \term{def:orbit-block-series}{K_a}$
gives
\[
\begin{aligned}
\frac{(\term{def:scheduled-subgroup}{P_i}\cap \term{def:orbit-block-series}{K_a})\term{def:scheduled-subgroup}{P_{i+1}}}{(\term{def:scheduled-subgroup}{P_i}\cap \term{def:orbit-block-series}{K_{a+1}})\term{def:scheduled-subgroup}{P_{i+1}}} &\cong \frac{\term{def:scheduled-subgroup}{P_i}\cap
\term{def:orbit-block-series}{K_a}}{(\term{def:scheduled-subgroup}{P_{i+1}}\cap \term{def:orbit-block-series}{K_a})(\term{def:scheduled-subgroup}{P_i}\cap \term{def:orbit-block-series}{K_{a+1}})} \\
&\cong B_i/B_{i+1}.
\end{aligned}
\]
\pstep By Lemmas~\ref{lem:residualproduct} and~\ref{lem:residualrounds}, the simple step gives a direct product
of nonabelian simple groups, so each normal section
$\term{def:orbit-subdirect-projection}{B/D}$ above is a subproduct and each
type it contributes admits a projection $\tau:B\twoheadrightarrow \term{def:orbit-model}{T}$ killing $D$.
\pstep Some $\term{def:orbit-subdirect-projection}{D_c}$ lies in $\ker\tau$,
since otherwise normality gives $\tau(\term{def:orbit-subdirect-projection}{D_c})=\term{def:orbit-model}{T}$ for every $c$ and perfectness gives
\[
  \term{def:orbit-model}{T}=\tau([\term{def:orbit-subdirect-projection}{D_1},\ldots,\term{def:orbit-subdirect-projection}{D_m}])\le\tau\Bigl(\bigcap_c\term{def:orbit-subdirect-projection}{D_c}\Bigr)=1.
\]
\pstep Thus $\tau$ factors through
$\term{def:orbit-subdirect-projection}{\pi_c(B_i)/\pi_c(B_{i+1})}$
since $\term{def:orbit-subdirect-projection}{D_c} D\le\ker\tau$.
\pstep Lemma~\ref{lem:orbit-quotient-schedule} applied to automorphisms
makes $\term{def:scheduled-subgroup}{P_i}$ characteristic in $P$, so
the projected chains $(\term{def:orbit-subdirect-projection}{\pi_c}(B_i))_i$ are conjugate by transitivity.
\pstep A composition series of one $\term{def:orbit-block-action}{H_c}$
refining its chain counts each type at least once per level of occurrence,
with the same multiplicities as in Lemma~\ref{lem:orbit-series} by
Jordan--H\"older.
\pstep Taking logarithms in \eqref{eq:orbit-list} gives \eqref{eq:orbit-charge} via
\[
\sum_{(i,\term{def:orbit-model}{T})}\log\term{def:degree}{\mu}(\term{def:orbit-model}{T})\le\sum_j\log\term{def:degree}{\mu(S_j)}\le5\log
\term{def:orbit-block-series}{r}.\qedhere
\]
\end{proof}

\begin{lemma}[Termination on all assignments]\label{lem:orbit-end}
The \term{def:orbit-series}{scheduled series} of the simultaneous
group ends at $\term{def:orbit-series}{U_q}=1$.
\end{lemma}
\begin{proof}
\proofid{ps:lem:orbit-end}
\psetup For each assignment orbit of size $r\le \term{def:points}{k}$ write $\rho$ for the orbit
projection and $P=\rho(\term{def:orbit-group}{U})$. Denote the nontrivial sections in Lemma~\ref{lem:orbit-series} by $S_j^{a_j}$, omitting repeated terms of the series.
\pstep Every nonabelian composition factor $\term{def:orbit-model}{T}$ of $P$ is a model
with $\term{def:degree}{\mu(T)}\le \term{def:points}{k}$ by Lemma~\ref{lem:simple-section-degree},
since $P$ is a quotient of a transition group.
\pstep Once $\term{def:scheduled-subgroup}{P_i}$ lies in a term of the
series, its normality in $P$ gives a normal image in the section $S_j^{a_j}$.
\begin{itemize}
\item For $S_j=C_p$ the next derived step kills the abelian image in one round.
\item For nonabelian $S_j$, the nontrivial projections onto $S_j$ have trivial common kernel on the image, so the
next eligible simple step kills it.
\end{itemize}
\pstep For nonabelian $\term{def:orbit-model}{T}$, each multiple of $2^{\lceil\lb(\lb\term{def:degree}{\mu}(\term{def:orbit-model}{T}))\rceil}$
has $\term{def:orbit-scale}{g(t)}\ge\lb\term{def:degree}{\mu}(\term{def:orbit-model}{T})$ even after capping,
so \eqref{eq:orbit-list} bounds the waiting times from round boundaries by
\[
\begin{aligned}
\text{rounds for }\term{def:orbit-model}{T}&\le2^{\lceil\lb(\lb\term{def:degree}{\mu}(\term{def:orbit-model}{T}))\rceil}\le2\lb\term{def:degree}{\mu}(\term{def:orbit-model}{T}), \\
\text{total rounds}&\le2\sum_j\lb \term{def:degree}{\mu(S_j)}\le10\lb r.
\end{aligned}
\]
\pstep By Lemma~\ref{lem:orbit-quotient-schedule} each orbit projection satisfies $\rho(\term{def:orbit-series}{U_i})=\rho(\term{def:orbit-group}{U})_i$, so after $\lceil10\lb
\term{def:points}{k}\rceil$ rounds we have $\term{def:orbit-series}{U_q}\le\bigcap_\rho\ker\rho=1$.
\end{proof}

\begin{lemma}[Sum of squared scales]\label{lem:orbit-calendar}
For the \term{def:orbit-series}{chosen number of rounds},
\begin{equation}\label{eq:orbit-calendar}
             \sum_{t=1}^{\lceil10\lb \term{def:points}{k}\rceil}\term{def:orbit-scale}{g(t)}^2
                     =O((\lb \term{def:points}{k})^2).
\end{equation}
\end{lemma}
\begin{proof}
\proofid{ps:lem:orbit-calendar}
\psetup Fix a dyadic scale $\term{def:orbit-scale}{g}$ in the range of $\term{def:orbit-scale}{g(t)}$.
\pstep The condition $\term{def:orbit-scale}{g(t)}=\term{def:orbit-scale}{g}$ implies $\term{def:orbit-scale}{g}\mid t$ and
$\term{def:orbit-scale}{g}\le2^{\lceil\lb(\lb \term{def:points}{k})\rceil}\le2\lb \term{def:points}{k}$.
\pstep Summing by scale gives
\[
\begin{aligned}
\sum_{t\le\lceil10\lb \term{def:points}{k}\rceil}\term{def:orbit-scale}{g(t)}^2 &\le
\sum_{\substack{\term{def:orbit-scale}{g}\le2\lb \term{def:points}{k} \\
\term{def:orbit-scale}{g}\ \mathrm{dyadic}}} \term{def:orbit-scale}{g}^2\frac{\lceil10\lb \term{def:points}{k}\rceil}{\term{def:orbit-scale}{g}} \\
&=O((\lb \term{def:points}{k})^2).
\end{aligned}\qedhere
\]
\end{proof}

\subsubsection{Orbits of simple coordinates}

\localterm{def:orbit-coordinate}{Simple coordinate}%
At a simple level $i$ a coordinate is an epimorphism
$\pi:\term{def:orbit-series}{U_i}\twoheadrightarrow \term{def:orbit-model}{T}$ onto an eligible model, up to
postcomposition by $\term{def:aut}{\Aut}(\term{def:orbit-model}{T})$. By the first isomorphism theorem two
such maps represent the same coordinate exactly when their kernels agree.

For example, take $\term{def:orbit-model}{T}\times \term{def:orbit-model}{T}$
as a normal subgroup of $(T\times T)\rtimes C_2$, where the
involution swaps the two factors. The two projections have the
same target but different kernels. Conjugation by the involution
exchanges these kernels, whereas composing a projection with an
automorphism of $T$ leaves its kernel fixed. Thus a kernel marks
a position independently of the labels used there.

\begin{definition}[Orbit of simple coordinates]\label{def:orbit-node}
At a simple level $i$ the node of $\term{def:orbit-coordinate}{\pi}:\term{def:orbit-series}{U_i}\twoheadrightarrow \term{def:orbit-model}{T}$ is
the orbit of its \term{def:orbit-coordinate}{coordinate kernel},
\[
 O=\{a^{-1}(\ker\term{def:orbit-coordinate}{\pi})a:a\in\term{def:orbit-group}{U}\}.
\]
\end{definition}

\begin{definition}[Product on an orbit~\defcite{OrbitBPS}{Lemma~2.2}]\label{def:orbit-product}
Choose $\term{def:orbit-coordinate}{\pi_u}:\term{def:orbit-series}{U_i}\twoheadrightarrow \term{def:orbit-model}{T}$ with kernel $u$ for each $u\in \term{def:orbit-node}{O}$.
Then
\[
 N_O=\term{def:orbit-series}{U_i}\Big/\bigcap_{u\in \term{def:orbit-node}{O}}\ker\term{def:orbit-coordinate}{\pi_u}
 \ \cong\ \term{def:orbit-model}{T}^{\term{def:orbit-node}{O}}
\]
via $(\term{def:orbit-coordinate}{\pi_u})_{u\in \term{def:orbit-node}{O}}$ by Lemma~\ref{lem:residualproduct}, since the
projections are onto a nonabelian simple group and the kernels are distinct.
\end{definition}

\begin{definition}[Conjugation on the factors\defcompare{OrbitBPS}{Example~6.1}]\label{def:orbit-action}
Conjugation permutes the kernels in $\term{def:orbit-node}{O}$, so it induces
\begin{equation}\label{eq:orbit-action}
 \psi_O\colon \term{def:orbit-group}{U}\longrightarrow A_O=\psi_O(\term{def:orbit-group}{U})
       \le\term{def:aut}{\Aut}(\term{def:orbit-product}{N_O}).
\end{equation}
Identify $\term{def:orbit-product}{N_O}$ with $\term{def:inner}{\Inn}(\term{def:orbit-product}{N_O})$ via conjugation, since $Z(\term{def:orbit-model}{T}^{\term{def:orbit-node}{O}})=1$.
\end{definition}

\begin{lemma}[Action on the simple factors]\label{lem:orbit-factor-action}
In the coordinates of $\term{def:orbit-product}{N_O}$, the action satisfies $\term{def:orbit-action}{A_O}\le\term{def:aut}{\Aut}(\term{def:orbit-model}{T})^{\term{def:orbit-node}{O}}\rtimes\term{def:symmetric}{\Sym}(\term{def:orbit-node}{O})$.
\end{lemma}
\begin{proof}
\proofid{ps:lem:orbit-factor-action}
\pstep If $1\ne L\trianglelefteq\term{def:orbit-product}{T^O}$ projects nontrivially to the factor $T_u$, then $1\ne[L,T_u]\le L\cap T_u$ since $Z(T_u)=1$.
\pstep Simplicity gives $T_u\le L$, so the minimal nontrivial normal subgroups of $\term{def:orbit-product}{N_O}$ are exactly the coordinate factors.
\pstep Every automorphism therefore permutes those factors, and removing that permutation leaves one automorphism of $\term{def:orbit-model}{T}$ in each coordinate.
\end{proof}

\begin{definition}[Induced permutation group\defcompare{OrbitBPS}{Example~6.1}]\label{def:orbit-point}
The point group $P_O$ is the image of $\term{def:orbit-action}{A_O}$ under the projection
to $\term{def:symmetric}{\Sym}(\term{def:orbit-node}{O})$ in Lemma~\ref{lem:orbit-factor-action}. It is transitive by the
definition of $\term{def:orbit-node}{O}$.
\end{definition}

\begin{lemma}[Factorization through one assignment]\label{lem:orbit-factor}
Each \term{def:orbit-action}{action} $\term{def:orbit-action}{\psi_O}$ factors through one
transition group.
\end{lemma}
\begin{proof}
\proofid{ps:lem:orbit-factor}
\psetup Fix a coordinate $\term{def:orbit-coordinate}{\pi}:\term{def:orbit-series}{U_i}\twoheadrightarrow \term{def:orbit-model}{T}$
in $\term{def:orbit-node}{O}$. Write $L_j$ for the kernel of assignment $j$ on $\term{def:orbit-group}{U}$ and
$D_j=L_j\cap \term{def:orbit-series}{U_i}$ for $1\le j\le m$.
\pstep As in Lemma~\ref{lem:orbit-budget}, if no $D_j$ lies in $\ker\term{def:orbit-coordinate}{\pi}$,
normality gives $\term{def:orbit-coordinate}{\pi}(D_j)=\term{def:orbit-model}{T}$ for all $j$, contradicting
\[
\term{def:orbit-model}{T}=\term{def:orbit-coordinate}{\pi}([D_1,\ldots,D_m])\le\term{def:orbit-coordinate}{\pi}\Bigl(\bigcap_jD_j\Bigr)=1.
\]
\pstep For $j$ with $D_j\le\ker\term{def:orbit-coordinate}{\pi}$, normality of $D_j$ in
$\term{def:orbit-group}{U}$ puts $D_j$ in every kernel in $\term{def:orbit-node}{O}$.
\pstep Since $[L_j,\term{def:orbit-series}{U_i}]\le D_j$, the
assignment kernel $L_j$ centralizes $\term{def:orbit-product}{N_O}$ and the action factors
through $\term{def:orbit-group}{U}/L_j$.
\end{proof}

\begin{lemma}[Number of simple coordinates in an orbit]\label{lem:orbit-factor-size}
Each \term{def:orbit-node}{orbit} satisfies $|\term{def:orbit-node}{O}|\le\lb(\term{def:points}{k}!)\le\term{def:points}{k}^2$.
\end{lemma}
\begin{proof}
\proofid{ps:lem:orbit-factor-size}
\pstep Lemma~\ref{lem:orbit-factor} makes $\term{def:orbit-action}{A_O}$
a quotient of a subgroup of $\term{def:symmetric}{\Sym_k}$, so $|\term{def:orbit-action}{A_O}|\le \term{def:points}{k}!$.
\pstep The surjection $\term{def:orbit-series}{U_i}\twoheadrightarrow \term{def:orbit-product}{N_O}$ gives all inner
automorphisms in $\term{def:orbit-action}{\psi_O}(\term{def:orbit-series}{U_i})$, whence
\[
 2^{|\term{def:orbit-node}{O}|}\le |\term{def:orbit-model}{T}|^{|\term{def:orbit-node}{O}|}=|\term{def:orbit-product}{N_O}|\le |\term{def:orbit-action}{A_O}|\le \term{def:points}{k}!\le 2^{\term{def:points}{k}^2}.\qedhere
\]
\end{proof}

For an element of $\term{def:orbit-action}{A_O}$ there
are two questions. Where does a point go? How do we compare
the labels before and after that move? The permutation in
$\term{def:orbit-point}{P_O}$ answers the first question.
A frame supplies the choice of labels needed for the second.

\localterm{def:orbit-frame}{Frame}%
At $u\in \term{def:orbit-node}{O}$ a frame is a projection with a choice of labels,
$\lambda=\theta\circ\operatorname{pr}_u:\term{def:orbit-product}{N_O}\to \term{def:orbit-model}{T}$ with $\theta\in\term{def:aut}{\Aut}(\term{def:orbit-model}{T})$.
\localterm{def:orbit-frame-motion}{Right motion of frames}%
We act on \term{def:orbit-frame}{frames} on the right by $\lambda^a=\term{def:orbit-frame}{\lambda}\circ\term{def:conjugation}{\Ad_a}$
for $a$ acting through $\term{def:orbit-action}{A_O}$. Write $u^a$ for the point of $\lambda^a$,
so $(\lambda^a)^b=\lambda^{ab}$. If $\sigma_a\in\term{def:orbit-point}{P_O}$
is the permutation of factors induced by $\term{def:conjugation}{\Ad_a}$, then
$u^a=\sigma_a^{-1}(u)$.
\localterm{def:orbit-singleton}{Singleton}%
For $z\in \term{def:orbit-model}{T}$ write $I_u(z)\in \term{def:orbit-product}{N_O}$ for the singleton with value $z$
at $u$ and $1$ elsewhere.
Conjugation by $a$ carries a singleton at $u^a$ back to $u$.

\subsubsection{Prerequisites and the soluble radical}

A useful comparison is the Babai--Beals filtration
\cite{BB}, \cite[Section~8.2]{GQ}. After factoring out the
soluble radical, one considers the conjugation action on the
simple factors of the socle, the subgroup generated by the
minimal normal subgroups. Here we have a whole series of
products of simple groups. For each product we need to know
which earlier actions must be trivial before a word can be
treated as an element of that product.

\localterm{def:orbit-image}{Image at a level}%
Fix $\term{def:orbit-node}{O}$ at level $i$ and write $F_j=\term{def:orbit-action}{\psi_O}(\term{def:orbit-series}{U_j})$.
Thus $F_i=\term{def:orbit-product}{N_O}$ by the proof of Lemma~\ref{lem:orbit-factor-size},
and $F_{i+1}=1$ since $\term{def:orbit-series}{U_{i+1}}$ lies in every kernel in $\term{def:orbit-node}{O}$.
\localterm{def:test-pass}{Passing a test}An element $w$ passes a test $\psi$ precisely when
$w\in\operatorname{dom}\psi$ and $\psi(w)=1$.
\localterm{def:orbit-simple-test}{Simple test}%
The simple test at $\term{def:orbit-node}{O}$ is $\term{def:orbit-action}{\psi_O}$ on $\term{def:orbit-group}{U}$, so $w$
\term{def:test-pass}{passes} exactly when $\term{def:orbit-action}{\psi_O}(w)=1$.

\begin{definition}[Auxiliary test\defcompare{MilneGT}{Proposition~6.9}]\label{def:orbit-tests-action}
For a derived level $j<i$ the auxiliary test for $\term{def:orbit-node}{O}$ is the map
\[
 \chi:\term{def:orbit-action}{\psi_O^{-1}}(\term{def:orbit-image}{F_j})\longrightarrow \term{def:orbit-image}{F_j}/\term{def:orbit-image}{F_j'},
 \qquad w\longmapsto\term{def:orbit-action}{\psi_O}(w)\term{def:orbit-image}{F_j'}.
\]
To \term{def:test-pass}{pass}, $w$ must belong to the domain and have
trivial image.
\end{definition}

The domain matters. At level $j$ the previous tests have
to put the difference in $\term{def:orbit-image}{F_j}$ before
we can ask whether it vanishes in the abelian quotient.
Passing the test puts it in $\term{def:orbit-image}{F_j'}=\term{def:orbit-image}{F_{j+1}}$.
Lemma~\ref{lem:orbit-descent} implements this sequence of
questions for both kinds of level.

\localterm{def:orbit-prereq}{Prerequisite tests}%
The direct prerequisites of $\term{def:orbit-node}{O}$ come from the levels $j<i$.
At a derived level use the \term{def:orbit-tests-action}{auxiliary test} for $\term{def:orbit-node}{O}$.
At a simple level pull each eligible coordinate of $\term{def:orbit-image}{F_j}$ back along
$\term{def:orbit-series}{U_j}\twoheadrightarrow \term{def:orbit-image}{F_j}$ and include the \term{def:orbit-simple-test}{simple test} for
its whole orbit. For an auxiliary test at $j$ use only levels $<j$.
The prerequisite relation is the transitive closure of these dependencies.
Every edge strictly decreases the level.

\begin{lemma}[Normality of the test subgroups]\label{lem:orbit-test-normal}
For each \term{def:orbit-simple-test}{simple} or
\term{def:orbit-tests-action}{auxiliary} test $\term{def:orbit-tests-action}{\chi}$, both terms
of $\ker\term{def:orbit-tests-action}{\chi}\le\operatorname{dom}\term{def:orbit-tests-action}{\chi}$ are normal in
$\term{def:orbit-group}{U}$.
\end{lemma}
\begin{proof}
\proofid{ps:lem:orbit-test-normal}
\pstep For a simple test $\term{def:orbit-action}{\psi_O}$ the domain
is $\term{def:orbit-group}{U}$ and the kernel is normal by definition.
\pstep For an auxiliary test at $j$, Lemma~\ref{lem:orbit-quotient-schedule}
applied to conjugations gives $\term{def:orbit-series}{U_j}\trianglelefteq \term{def:orbit-group}{U}$, hence
$\term{def:orbit-image}{F_j}\trianglelefteq \term{def:orbit-action}{A_O}$.
\pstep Since $\term{def:orbit-image}{F_j'}$ is characteristic in $\term{def:orbit-image}{F_j}$, the required subgroups
are inverse images of normal subgroups under $\term{def:orbit-action}{\psi_O}$,
\[
 \ker\term{def:orbit-tests-action}{\chi}=\term{def:orbit-action}{\psi_O^{-1}}(\term{def:orbit-image}{F_j'}),\qquad
 \operatorname{dom}\term{def:orbit-tests-action}{\chi}=\term{def:orbit-action}{\psi_O^{-1}}(\term{def:orbit-image}{F_j}).\qedhere
\]
\end{proof}

\begin{lemma}[Pullback of earlier tests]\label{lem:orbit-prereq}
The \term{def:orbit-prereq}{strict simple prerequisites} of $\term{def:orbit-node}{O}$
are precisely the simple actions of the same \term{def:orbit-schedule}{schedule} pulled back along
$\term{def:orbit-group}{U}\to\term{def:orbit-point}{P_O}$.
\end{lemma}
\begin{proof}
\proofid{ps:lem:orbit-prereq}
\psetup Write $i,\term{def:orbit-model}{T}$ for the level and model of $\term{def:orbit-node}{O}$, $\theta:\term{def:orbit-group}{U}\twoheadrightarrow \term{def:orbit-point}{P_O}$
for the point action and $L=\ker\theta$.
\pstep Lemmas~\ref{lem:orbit-quotient-schedule} and~\ref{lem:orbit-factor-size} give
$\term{def:orbit-image}{F_j}=(\term{def:orbit-action}{A_O})_j$ and $\theta(\term{def:orbit-series}{U_j})=(\term{def:orbit-point}{P_O})_j$,
with $\term{def:orbit-image}{F_i}=\term{def:orbit-product}{N_O}$ and $(\term{def:orbit-point}{P_O})_i=1$.
\pstep For each simple level $j<i$, the eligible coordinates of $\term{def:orbit-image}{F_j}$
are precisely the pullbacks of those of $\term{def:orbit-point}{(P_O)_j}$.
\begin{itemize}
\item An eligible $\term{def:orbit-image}{F_j}\twoheadrightarrow \term{def:orbit-model}{T'}$ kills $\term{def:orbit-product}{N_O}=\term{def:orbit-image}{F_i}\le \term{def:orbit-image}{F_{j+1}}$, and Lemma~\ref{lem:orbit-factor-action} gives
\[
 \ker\big(\term{def:orbit-image}{F_j}/\term{def:orbit-product}{N_O}\to(\term{def:orbit-point}{P_O})_j\big)
 = (\term{def:orbit-image}{F_j}\cap\term{def:aut}{\Aut}(\term{def:orbit-model}{T})^{\term{def:orbit-node}{O}})/\term{def:orbit-product}{N_O}\le\term{def:outer-auto}{\Out(T)}^{\term{def:orbit-node}{O}} .
\]
\item By Theorem~\ref{ext:schreier} this kernel is soluble, so its image is a soluble normal subgroup of the nonabelian simple group $\term{def:orbit-model}{T'}$ and hence trivial.
\item Conversely a coordinate of $(\term{def:orbit-point}{P_O})_j$ pulls back to an eligible
coordinate of $\term{def:orbit-image}{F_j}$ at the same level and with the same model.
\end{itemize}
\pstep Pullback commutes with conjugation, so every kernel of a direct
simple prerequisite $\term{def:orbit-node}{O'}$ contains $L\cap \term{def:orbit-series}{U_j}$ and
\[
  [L,\term{def:orbit-series}{U_j}]\le L\cap \term{def:orbit-series}{U_j}\le\bigcap_{u\in \term{def:orbit-node}{O'}}u
  \quad\Longrightarrow\quad
  L\le\ker\term{def:orbit-action}{\psi_{O'}} .
\]
\pstep Thus $\term{def:orbit-point}{P_O}\twoheadrightarrow \term{def:orbit-action}{A_{O'}}$ and Lemma~\ref{lem:orbit-quotient-schedule} gives $(\term{def:orbit-point}{P_O})_h\twoheadrightarrow(\term{def:orbit-action}{A_{O'}})_h$ for every $h<j$.
\pstep Each earlier eligible map on $(\term{def:orbit-action}{A_{O'}})_h$ therefore pulls back to an eligible map on $\term{def:orbit-point}{(P_O)_h}$, so iteration adds no new simple tests since an \term{def:orbit-tests-action}{auxiliary test} uses only earlier levels of its associated orbit.
\end{proof}

Passing the simple tests still permits motion on the points.
For instance, the swap in $(T\times T)\rtimes C_2$ acts on
two positions, and the point group $C_2$ has no nonabelian
simple quotient. In general we can confine the remaining
motion to a soluble normal subgroup.

\begin{lemma}[Point image after simple tests]\label{lem:orbit-radical}
An element \term{def:orbit-simple-test}{passing} the \term{def:orbit-prereq}{strict simple prerequisites}
of $\term{def:orbit-node}{O}$ maps to the \term{def:radical}{soluble radical} of
$\term{def:orbit-point}{P_O}$.
\end{lemma}
\begin{proof}
\proofid{ps:lem:orbit-radical}
\psetup For $\term{def:orbit-node}{O'}$ ranging over the strict simple prerequisites of $\term{def:orbit-node}{O}$, put $D=\bigcap_{\term{def:orbit-node}{O'}}\ker(\term{def:orbit-point}{P_O}\to \term{def:orbit-action}{A_{O'}})$.
\pstep By Lemma~\ref{lem:orbit-prereq}, every element \term{def:test-pass}{passing} those
prerequisites has image in $D\le \term{def:orbit-point}{P_O}$.
\pstep At every simple step an element of $D\cap(\term{def:orbit-point}{P_O})_j$ induces $\term{def:conjugation}{\Ad_z}=1$ on each simple
factor $\term{def:orbit-model}{T}$, so
\[
z\in Z(\term{def:orbit-model}{T})=1,\qquad D\cap(\term{def:orbit-point}{P_O})_j=D\cap(\term{def:orbit-point}{P_O})_{j+1}.
\]
\pstep Since $(\term{def:orbit-point}{P_O})_i=1$ at the level $i$ of $\term{def:orbit-node}{O}$ by Lemma~\ref{lem:orbit-prereq},
the remaining layers of $D$ are abelian and $D$ is normal, giving
$D\le\operatorname{Rad}(\term{def:orbit-point}{P_O})$.
\end{proof}

\localterm{def:orbit-before}{Prerequisites before a level}%
For $\term{def:orbit-node}{O}$ at level $i$ and $0\le j\le i$, its prerequisites before $j$
are the \term{def:orbit-prereq}{prerequisite tests} at levels strictly less than $j$.

\begin{lemma}[Descent to a level]\label{lem:orbit-descent}
Every element \term{def:test-pass}{passing} the \term{def:orbit-before}{prerequisites before $j$}
has image in $\term{def:orbit-image}{F_j}$.
\end{lemma}
\begin{proof}
\proofid{ps:lem:orbit-descent}
\psetup Fix $w\in \term{def:orbit-group}{U}$ \term{def:test-pass}{passing} the
\term{def:orbit-before}{prerequisites} of $\term{def:orbit-node}{O}$ before level $j$.
\pstep Starting from $\term{def:orbit-action}{\psi_O}(w)\in \term{def:orbit-image}{F_0}$, pass from $\term{def:orbit-image}{F_l}$ to
$\term{def:orbit-image}{F_{l+1}}$ for $l<j$ according to the step.
\begin{itemize}
\item At a simple step, for each eligible $\term{def:orbit-coordinate}{\pi}:\term{def:orbit-image}{F_l}\twoheadrightarrow \term{def:orbit-model}{T}$
the orbit test on the pullback $\term{def:orbit-coordinate}{\pi}\circ\term{def:orbit-action}{\psi_O}|_{\term{def:orbit-series}{U_l}}$ from
Lemma~\ref{lem:orbit-prereq} gives, for every $y\in \term{def:orbit-series}{U_l}$,
\[
  \term{def:conjugation}{\Ad}_{\term{def:orbit-coordinate}{\pi}(\term{def:orbit-action}{\psi_O}(w))}\bigl(\term{def:orbit-coordinate}{\pi}(\term{def:orbit-action}{\psi_O}(y))\bigr)
    =\term{def:orbit-coordinate}{\pi}(\term{def:orbit-action}{\psi_O}(wyw^{-1}))=\term{def:orbit-coordinate}{\pi}(\term{def:orbit-action}{\psi_O}(y)),
\]
so $\term{def:orbit-coordinate}{\pi}(\term{def:orbit-action}{\psi_O}(w))\in Z(\term{def:orbit-model}{T})=1$ by surjectivity and
$\term{def:orbit-action}{\psi_O}(w)\in\bigcap_\pi\ker\term{def:orbit-coordinate}{\pi}=\term{def:orbit-image}{F_{l+1}}$
by Lemma~\ref{lem:orbit-quotient-schedule}.
\item At a derived step $l<j$ the auxiliary test gives
\[
\term{def:orbit-action}{\psi_O}(w)\in \term{def:orbit-image}{F_l'}=\term{def:orbit-image}{F_{l+1}}.
\]
\end{itemize}
\pstep Iteration gives $\term{def:orbit-action}{\psi_O}(w)\in \term{def:orbit-image}{F_j}$, with the following two specializations.
\begin{itemize}
\item At $j=i$ we have $\term{def:orbit-image}{F_i}=\term{def:orbit-product}{N_O}$.
\item At a derived $j<i$, the condition $\term{def:orbit-action}{\psi_O}(w)\in \term{def:orbit-image}{F_j}$ puts $w$ in the domain of the auxiliary test at $j$.
\end{itemize}
\end{proof}

\Needspace{12\baselineskip}
\subsection{A fixed alphabet and its positive inverses}\label{sec:orbit-alphabet}

The factor actions let us specify an operation at one point.
Our eventual words must use only $x$ and $y$, so the cost of
implementing the operation matters. We first choose a fixed list
of binary words in Lemma~\ref{lem:orbit-raw}. Treating each as
one letter defers the diameter cost to a single substitution at
the end of the proof.

To undo a letter simultaneously on several actions, start with a
candidate inverse and study the residual product of the letter
and the candidate. The update in Proposition~\ref{prop:orbit-inverse}
corrects that product on one more level while preserving the
actions on which the candidate already works.

\begin{symbols}
\sym{def:points}{k}{upper bound on the assignment degree}
\sym{def:orbit-model}{T}{simple model}
\sym{def:degree}{\mu(T)}{least faithful permutation degree}
\sym{def:outer-auto}{\Out(T)}{outer automorphism group}
\sym{def:orbit-node}{O}{orbit of simple coordinates}
\sym{def:orbit-action}{A_O}{conjugation image on the product}
\sym{def:orbit-product}{N_O}{product of the simple factors}
\sym{def:orbit-singleton}{I_u(z)}{singleton at $u$}
\sym{def:orbit-probes}{\DD}{probe list}
\sym{def:orbit-offered}{C_z}{subgroup offered for the probe $z$}
\sym{def:classical-space}{r}{natural dimension in the classical bounds}
\sym{def:classical-space}{q}{field size in the classical bounds}
\sym{def:orbit-classical-bounds}{n}{number of factors allowed in a shift}
\sym{def:orbit-hit}{j_T}{power used for sampling}
\sym{def:orbit-moving}{J}{interval of allowed positions}
\sym{def:orbit-moving}{B}{initial automorphism}
\sym{def:orbit-moving}{C}{automorphism applied at each position}
\sym{def:orbit-moving}{a_i}{choice at position $i$}
\sym{def:orbit-raw}{\mathcal W}{binary words prescribing local actions}
\sym{def:orbit-alphabet}{\mathcal X}{enlarged alphabet}
\sym{def:delta}{\Delta}{diameter parameter for the given assignments}
\sym{def:alternating}{\A_d}{alternating group in degree $d$}
\sym{def:orbit-inverse-words}{I_a}{current inverse candidate for $a$}
\sym{def:orbit-error}{g_a}{error of the candidate}
\sym{def:orbit-loop-error}{f_a}{error in the base product}
\sym{def:orbit-reversal}{w^*}{reversal using the current candidates}
\sym{def:orbit-two-part}{E}{common multiple for the two-parts of point orders}
\sym{def:orbit-outer-power}{D_{\rm out}}{power killing all outer actions}
\sym{def:orbit-updates}{V_i}{types to handle at level $i$}
\sym{def:orbit-point-order}{H}{odd point-order multiple}
\sym{def:orbit-point}{P_O}{point group}
\end{symbols}

\subsubsection{Probes and a fixed alphabet}

In what follows a polynomial bound means $\term{def:points}{k}^{O(1)}$ unless
another parameter is specified.

\begin{lemma}[Number of model types]\label{lem:orbit-model-count}
For each $b\ge2$ there are at most $b^{O(1)}$ distinct
\term{def:orbit-model}{models} with $\term{def:degree}{\mu(T)}\le b$.
\end{lemma}
\begin{proof}
\proofid{ps:lem:orbit-model-count}
\pstep The choice $b=\term{def:points}{k}$ includes every model by
Lemma~\ref{lem:simple-section-degree}, since each is a section of $\term{def:symmetric}{\Sym_k}$.
\pstep If $\term{def:degree}{\mu}(\term{def:orbit-model}{T})\le b$, Lemma~\ref{lem:simple-action-degree} gives
$|\term{def:orbit-model}{T}|\le\lfloor b\rfloor!$, so $\term{def:alternating}{\A_d}$ has $d\le b$
by $d!/2>(d-1)!$ for $d\ge5$.
\pstep For Lie type take the least dyadic scale $g\ge\lb b$ in \eqref{eq:rank},
so $\term{def:lie-rank}{r}=O(\lb b)$ and $\term{def:lie-field}{q}=b^{O(1)}$,
with boundedly many types per $(\term{def:lie-rank}{r},\term{def:lie-field}{q})$ and only the sporadic and Tits groups left
by Theorem~\ref{ext:lie-list}.
\end{proof}
\begin{lemma}[Order outside the alternating family]\label{lem:orbit-model-order}
For each model in the \term{def:orbit-families}{second family},
\begin{equation}\label{eq:orbit-order}
 \log |\term{def:orbit-model}{T}|=O\big((\log\term{def:degree}{\mu(T)})^2\big).
\end{equation}
\end{lemma}
\begin{proof}
\proofid{ps:lem:orbit-model-order}
\psetup Let $g$ be the least dyadic scale at least $\lb\term{def:degree}{\mu(T)}$.
\pstep The sporadic groups, the Tits group and the small alternating groups have bounded order,
so it suffices to consider $\term{def:orbit-model}{T}$ of Lie type.
\pstep Equation~\eqref{eq:rank} gives $\term{def:lie-rank}{r}=O(g)$,
so Corollary~\ref{cor:scale-order} yields
$\log|\term{def:orbit-model}{T}|=O(\term{def:lie-rank}{r}g)=O(g^2)$ and $g\le2\lb\term{def:degree}{\mu}(\term{def:orbit-model}{T})$.
\end{proof}

\begin{lemma}[Outer automorphisms of a model]\label{lem:orbit-model-outer}
For either \term{def:orbit-families}{family},
\begin{equation}\label{eq:orbit-out}
 |\term{def:outer-auto}{\Out(T)}|=O(1+\log\term{def:degree}{\mu(T)})=O(\lb \term{def:points}{k}).
\end{equation}
\end{lemma}
\begin{proof}
\proofid{ps:lem:orbit-model-outer}
\pstep Each model is nonabelian simple and has a nontrivial action of degree
$\term{def:degree}{\mu(T)}$ by Lemma~\ref{lem:simple-action-degree}, so
Theorem~\ref{ext:outer-degree} gives $|\term{def:outer-auto}{\Out}(\term{def:orbit-model}{T})|\le3\lb\term{def:degree}{\mu}(\term{def:orbit-model}{T})$.
\pstep For an automorphism $\theta$ of $\term{def:alternating}{\A_d}$ with $d\ge10$,
take the ordered list $Y$ of all three-cycles and their preimages under $\theta$.
\begin{itemize}
\item Both $Y$ and its entrywise image $\theta(Y)$ are covering lists with identical word equalities,
so Proposition~\ref{prop:labels} gives identical matrices after renumbering
the $d$ points, showing $\theta$ is conjugation by a permutation.
\item The centralizer in $\term{def:symmetric}{\Sym_d}$ fixes the support of every three-cycle
and hence every point by intersections, giving $|\term{def:outer-auto}{\Out}(\term{def:alternating}{\A_d})|=2$.
\end{itemize}
\pstep Since $\term{def:orbit-model}{T}$ is a section of $\term{def:symmetric}{\Sym_k}$, Lemma~\ref{lem:simple-section-degree}
gives $|\term{def:outer-auto}{\Out(T)}|\le3\lb \term{def:points}{k}$.
\end{proof}

\subsubsection{Reading and moving a singleton}

Suppose an unknown inner automorphism sends $z$ to
$xzx^{-1}$. The \term{def:reader}{reader} in \eqref{eq:reader}
recovers $x$ from the two lists indexed by $z$.
In a factor action a change of frame can also be an outer
automorphism. Requiring the list to be invariant under all of
$\term{def:aut}{\Aut(T)}$ lets us use the same entries at both
ends of a move.

\begin{definition}[Probe list]\label{def:orbit-probes}
For a \term{def:orbit-model}{model} $\term{def:orbit-model}{T}$, a probe list is a subset $\DD\subseteq \term{def:orbit-model}{T}$
satisfying $\theta(\DD)=\DD$ for every $\theta\in\term{def:aut}{\Aut}(\term{def:orbit-model}{T})$ and
\term{def:reader-data}{the reader conditions} for $A=\term{def:points}{k}^{O(1)}$.
\end{definition}

\begin{definition}[Uniform power spelling\defcompare{ST}{Section~1}]\label{def:orbit-power-spelling}
A uniform power spelling for $\term{def:orbit-model}{T}$ is a family $(w_a)_{a\in\Z}$
of signed words in a variable $x$ and constants of $\term{def:orbit-model}{T}$ satisfying
\[
 w_a(x)=x^a\quad(x\in \term{def:orbit-model}{T}),\qquad \sup_{a\in\Z}|w_a|\le \term{def:points}{k}^{O(1)}.
\]
\end{definition}

\localterm{def:orbit-offered}{Offered subgroups}%
For each $z\in\term{def:orbit-probes}{\DD}$ choose an offered subgroup $C_z\le \term{def:orbit-model}{T}$ with
$z\in C_z$ and $\sum_{z\in\term{def:orbit-probes}{\DD}}|C_z|\le \term{def:points}{k}^{O(1)}$.

\begin{definition}[Moving a singleton]\label{def:orbit-moving}
The \term{def:orbit-offered}{offered subgroups} allow movement if there is an absolute $c$
such that for $z\in\term{def:orbit-probes}{\DD}$, $j\in\Z$, $\epsilon=\pm1$ and each finite integer
interval $J$ with $|J|\ge \term{def:points}{k}^c$, one can choose $a_i\in \term{def:orbit-offered}{C_z}$ satisfying
\begin{equation}\label{eq:orbit-moving}
 \prod_{i\in J}^{\longrightarrow} C^i\big(B(\term{def:orbit-singleton}{I_u(a_i)})\big)
       = C^j\big(B(\term{def:orbit-singleton}{I_u}(z^\epsilon))\big)
\end{equation}
simultaneously for all $|\term{def:orbit-node}{O}|\le \term{def:points}{k}^2$, $u\in \term{def:orbit-node}{O}$ and $B,C\in\term{def:aut}{\Aut}(\term{def:orbit-model}{T}^{\term{def:orbit-node}{O}})$.
The equality persists if all singletons are replaced by identities.
\end{definition}

Think of the interval $\term{def:orbit-moving}{J}$ as the available positions in a
repeated word. The desired reading may occur at a time $j$
outside $\term{def:orbit-moving}{J}$. We can choose the entries $\term{def:orbit-moving}{a_i}$ using $z,j,\epsilon$
and $\term{def:orbit-moving}{J}$, but a single choice must work for every transport
$\term{def:orbit-moving}{B},\term{def:orbit-moving}{C}$ and every point $u$. Lemma~\ref{lem:orbit-repetitions}
uses this uniformity when the word is chosen before its action
is known.

\begin{definition}[Sampling power]\label{def:orbit-hit}
A positive integer $j_T\le \term{def:points}{k}^{O(1)}$ is a sampling power for $\term{def:orbit-probes}{\DD}$
if a uniform $v\in \term{def:orbit-model}{T}$ satisfies
\begin{equation}\label{eq:orbit-hit}
 \min_{z\in\term{def:orbit-probes}{\DD}}\Pr(v^{j_T}=z)\ge \term{def:points}{k}^{-O(1)}.
\end{equation}
In particular the same power must work for $1$.
\end{definition}

For example, in the alternating family we want to see
a prescribed three-cycle $z$. If $v=zc$ with $c$ a disjoint
cycle of length $\term{def:orbit-hit}{j_T}\equiv1\bmod 6$, then $v^{\term{def:orbit-hit}{j_T}}=z$.
The same power produces $1$ when $v=c$.
Lemma~\ref{lem:orbit-sampling-alt} counts the choices of $c$.

\localterm{def:orbit-data}{Probe data}%
Probe data for $\term{def:orbit-model}{T}$ consist of a \term{def:orbit-probes}{probe list},
\term{def:orbit-offered}{offered subgroups} allowing
\term{def:orbit-moving}{movement}, a \term{def:orbit-hit}{sampling power},
\term{def:orbit-power-spelling}{uniform power spellings}, and an
involution of $\term{def:orbit-model}{T}$ with polynomial-size automorphism orbit.

\localterm{def:orbit-basic-list}{Probe lists for two cases}%
For the \term{def:orbit-families}{alternating family} use the \term{def:alt-list}{alternating list}.
For a second-family model of polynomial order take $\term{def:orbit-probes}{\DD}=\term{def:orbit-model}{T}$.
\localterm{def:orbit-basic-subgroup}{Subgroups for these lists}%
In the \term{def:orbit-basic-list}{first case} choose $\term{def:orbit-offered}{C_z}$ to be the alternating group on
any five letters containing the support of $z$. In the second take $\term{def:orbit-offered}{C_z}=\term{def:orbit-model}{T}$.

\begin{lemma}[Sampling in the alternating family]\label{lem:orbit-sampling-alt}
The \term{def:alt-list}{alternating list} \term{def:orbit-hit}{admits a
sampling power}.
\end{lemma}
\begin{proof}
\proofid{ps:lem:orbit-sampling-alt}
\psetup Put $\term{def:orbit-hit}{j_T}=\max\{j\le d-3:j\equiv1\bmod6\}$ and choose three
letters containing the support of $z\in\term{def:orbit-probes}{\DD}$. Let $c$ be a $\term{def:orbit-hit}{j_T}$-cycle on the remaining letters and put $v=zc$.
\pstep Since $\term{def:orbit-hit}{j_T}\equiv1\bmod6$ and $c$ is disjoint from $z$, the permutation $v$ is even and $v^{\term{def:orbit-hit}{j_T}}=z$.
\pstep Counting extensions and using $d-3-\term{def:orbit-hit}{j_T}\le5$ gives
\[
\begin{aligned}
\#\{zc\}&=\binom{d-3}{\term{def:orbit-hit}{j_T}}(\term{def:orbit-hit}{j_T}-1)!=\frac{(d-3)!}{\term{def:orbit-hit}{j_T}(d-3-\term{def:orbit-hit}{j_T})!}, \\
\Pr(v^{\term{def:orbit-hit}{j_T}}=z)&\ge\frac{2(d-3)!}{d!\,\term{def:orbit-hit}{j_T}(d-3-\term{def:orbit-hit}{j_T})!}\ge\frac1{60d^4}.
\end{aligned}\qedhere
\]
\end{proof}

\localterm{def:orbit-basic-readings}{Readings at one output point}%
Fix $z\in\term{def:orbit-probes}{\DD}$ and its \term{def:orbit-offered}{offered subgroup} $\term{def:orbit-offered}{C_z}$. Each choice of data in
\eqref{eq:orbit-moving} and output point $v\in \term{def:orbit-node}{O}$ gives the sequence
of maps
\[
 \term{def:orbit-offered}{C_z}\longrightarrow \term{def:orbit-model}{T},\qquad a\longmapsto
 \operatorname{pr}_v\big(\term{def:orbit-moving}{C}^i(\term{def:orbit-moving}{B}(\term{def:orbit-singleton}{I_u}(a)))\big),\qquad i\in\Z.
\]
Identify sequences differing by postcomposition at every time with
one fixed automorphism of $\term{def:orbit-model}{T}$.
\localterm{def:orbit-residue}{Reading on a cycle}%
If the transported point reaches $v$, let $h$ be its cycle length,
$t\in\{0,\ldots,h-1\}$ its first nonnegative visit to $v$, and $\theta$
the return automorphism in source labels.

\localterm{def:orbit-basic-group}{Group of representative readings}%
Retain one coordinate per nontrivial \term{def:orbit-basic-readings}{sequence class}.
At time $i$ let $S_i$ be the image of $\term{def:orbit-offered}{C_z}$ under simultaneous
evaluation on those coordinates using a common input. Put
$H=\langle S_i:i\in\Z\rangle$.

\begin{lemma}[Consecutive positions in a family of readings]\label{lem:orbit-shift-generation}
For the \term{def:orbit-basic-readings}{coordinate readings} of any
fixed $\term{def:orbit-offered}{C_z}\le \term{def:orbit-model}{T}$ and a finite bound on $|\term{def:orbit-node}{O}|$, each
$1+\lceil\lb|\term{def:orbit-basic-group}{H}|\rceil$ consecutive
subgroups $\term{def:orbit-basic-group}{S_i}$ generate $\term{def:orbit-basic-group}{H}$.
\end{lemma}
\begin{proof}
\proofid{ps:lem:orbit-shift-generation}
\psetup Write $\term{def:orbit-basic-readings}{B_i}(a)$ for the simultaneous value on one representative
per nontrivial sequence class and $\term{def:orbit-basic-group}{S_i}=\term{def:orbit-basic-readings}{B_i}(\term{def:orbit-offered}{C_z})$.
\pstep Shifting a sequence by $h\in\Z$ replaces $\term{def:orbit-moving}{B}$ in
\eqref{eq:orbit-moving} by $\term{def:orbit-moving}{C}^h\term{def:orbit-moving}{B}\in
\term{def:aut}{\Aut(T^O)}$.
\pstep Any relation among the $\term{def:orbit-basic-readings}{B_i}(a)$ holds on every sequence,
since omitted sequences are trivial or differ from a representative
by postcomposition with a fixed automorphism in $\term{def:aut}{\Aut(T)}$.
\pstep Applying the relation to the shifted sequences for $h=\pm1$
therefore defines mutually inverse automorphisms of
$\term{def:orbit-basic-group}{H}$ sending $\term{def:orbit-basic-readings}{B_i}(a)$ to $B_{i\pm1}(a)$.
\pstep Since the forward shift carries $\term{def:orbit-basic-group}{S_i}$
onto $\term{def:orbit-basic-group}{S_{i+1}}$, Lemma~\ref{lem:interval-generation} applies.
\end{proof}

\begin{definition}[Classical probe bounds]\label{def:orbit-classical-bounds}
Let $\term{def:classical-space}{r},\term{def:classical-space}{q}$ be the dimension and field size from \dref{def:classical-space}.
The \term{def:orbit-data}{probe data} meet the classical bounds if all sizes and lengths,
including the \term{def:orbit-hit}{sampling power}, are at most $\term{def:classical-space}{q}^{O(\term{def:classical-space}{r})}$,
the minimum probability in \eqref{eq:orbit-hit} is at least $\term{def:classical-space}{q}^{-O(\term{def:classical-space}{r})}$,
and an interval of length $(n\term{def:classical-space}{q^r})^{O(1)}$ suffices in
\eqref{eq:orbit-moving} for $|\term{def:orbit-node}{O}|\le n$.
\end{definition}

\begin{proposition}[Classical probe bounds]\label{prop:orbit-classical}\prooflink{prop:orbit-classical}
Each \term{def:classical-quotient}{classical model} of natural
dimension $\term{def:classical-space}{r}\ge160$ admits \term{def:orbit-data}{probe data} meeting the
\term{def:orbit-classical-bounds}{classical bounds}.
\end{proposition}

The proof of Proposition~\ref{prop:orbit-classical} appears in
Section~\ref{sec:orbit-classical}.

\begin{lemma}[Probe data in both families]\label{lem:orbit-models}
Every \term{def:orbit-model}{model} \term{def:orbit-data}{admits
probe data}, uniformly in $\term{def:points}{k}$.
\end{lemma}
\begin{proof}
\proofid{ps:lem:orbit-models}
\psetup For the \term{def:orbit-moving}{movement} test with $z\ne1$, identify each visited output
with the source labels at its first visit. For alternating $\term{def:orbit-model}{T}$ write $\term{def:orbit-residue}{\theta}=\term{def:conjugation}{\Ad_v}$ for the
return automorphism and $u,u'$ for support letters. Let $s$ count
the representative readings.
\pstep For a classical model of dimension $\term{def:classical-space}{r}\ge160$,
let $l$ be its absolute rank and $q_0$ its field parameter.
Then $r\le3l$ and the matrix field has size $q\le q_0^2$. Thus
\eqref{eq:rank} gives $r\log q\le6l\log q_0=O(\lb k)$.
Apply Proposition~\ref{prop:orbit-classical} with $n=k^2$. Both
$q^{O(r)}$ and $(nq^r)^{O(1)}$ are polynomial in $k$, and the
success probability is at least $k^{-O(1)}$.
\pstep Choose the probe lists for the two remaining families.
\begin{itemize}
\item For the remaining second-family models, $|\term{def:orbit-model}{T}|=\term{def:points}{k}^{O(1)}$ by
\eqref{eq:rank-order} in bounded rank and finiteness of the other cases, so take $\term{def:orbit-probes}{\DD}=\term{def:orbit-model}{T}$ in Proposition~\ref{prop:mixed}, \term{def:orbit-power-spelling}{spell}
$x^a=x^{a\bmod |\term{def:orbit-model}{T}|}$ and use $\term{def:orbit-hit}{j_T}=1$ for probability $1/|\term{def:orbit-model}{T}|$. Since $\term{def:orbit-model}{T}$ is nonabelian simple, Theorem~\ref{ext:odd} gives even order,
so pairing elements with their inverses leaves an involution with automorphism
orbit of size $\le|\term{def:orbit-model}{T}|$, and $\term{def:orbit-basic-subgroup}{C_z}=\term{def:orbit-model}{T}$ costs $|\term{def:orbit-model}{T}|^2$ in total.
\item For $\term{def:orbit-model}{T}=\term{def:alternating}{\A_d}$ with $d\ge10$, use $1$ and the three-cycles in
Proposition~\ref{prop:mixed-alt}, with powers from Corollary~\ref{cor:powers} and
probability $\ge1/(60d^4)$ by Lemma~\ref{lem:orbit-sampling-alt}. A double
transposition has at most $3\binom d4$ automorphic images, and $\term{def:orbit-basic-subgroup}{C_z}=\term{def:alternating}{\A_5}$ costs
$60|\term{def:orbit-probes}{\DD}|$ in total.
\end{itemize}
\pstep For $z=1$ take $\term{def:orbit-moving}{a_i}=1$, while for $z\ne1$
Lemma~\ref{lem:orbit-factor-action} gives the nontrivial readings on $\term{def:orbit-offered}{C_z}$
in the form
\[
a\longmapsto\begin{cases} \term{def:orbit-residue}{\theta}^m(a)&i=\term{def:orbit-residue}{t}+m\term{def:orbit-residue}{h},\ m\in\Z, \\
1&i\not\equiv \term{def:orbit-residue}{t}\bmod \term{def:orbit-residue}{h},\end{cases}\qquad0\le \term{def:orbit-residue}{t}<\term{def:orbit-residue}{h}\le \term{def:points}{k}^2.
\]
\pstep Classify the readings up to output automorphism by $\term{def:orbit-residue}{h},\term{def:orbit-residue}{t}$ and the following return
data.
\begin{itemize}
\item At polynomial order store $\term{def:orbit-residue}{\theta}$ itself, giving at most
$\term{def:points}{k}^4|\term{def:orbit-model}{T}|^2$ records by Theorem~\ref{ext:two}.
\item For $v\in\term{def:symmetric}{\Sym_d}$ as in the proof of Lemma~\ref{lem:orbit-model-outer} record the five
cycle lengths and $25$ forward distances of the support letters of $\term{def:orbit-offered}{C_z}$, marking
distinct cycles by $\infty$ for at most $\term{def:points}{k}^4(d+1)^{30}$ records.
\end{itemize}
\pstep As in Section~\ref{sec:mixedalt}, matching distances determine the equalities
$v^i(u)=v^j(u')$, so the bijection on supporting cycles extends to $\beta\in
\term{def:symmetric}{\Sym_d}$ satisfying
\[
\begin{aligned}
\beta(v^m(u))&=(v')^m(u), \\
\term{def:conjugation}{\Ad}_\beta(v^m a v^{-m})&=(v')^m a(v')^{-m}\qquad(a\in \term{def:orbit-offered}{C_z}).
\end{aligned}
\]
\pstep Thus $s=\term{def:points}{k}^{O(1)}$ and
$\log|\term{def:orbit-basic-group}{H}|\le s\log|\term{def:orbit-model}{T}|$, so
Lemma~\ref{lem:orbit-shift-generation} gives generation on
any interval of $1+\lceil\lb |\term{def:orbit-basic-group}{H}|\rceil=\term{def:points}{k}^{O(1)}$ positions.
\pstep Bound the diameter on each simple projection of $\term{def:orbit-basic-group}{H}$ in
this interval.
\begin{itemize}
\item For $\term{def:orbit-offered}{C_z}=\term{def:orbit-model}{T}$ every projection onto $\term{def:orbit-model}{T}$ has diameter one.
\item For $\term{def:orbit-offered}{C_z}=\term{def:alternating}{\A_5}$ the successive five-point cliques generate $\term{def:alternating}{\A}(B)$ on each
nonsingleton component $B$ by the clique argument in Proposition~\ref{prop:mixed-alt}. Some interval group
supplies a three-cycle there, and paths on ordered triples give all others at cost
$\le2d^3+1$, hence diameter $\le d(2d^3+1)$ by Lemma~\ref{lem:three-cycle-width}.
\end{itemize}
\pstep The $\term{def:points}{k}^{O(1)}$ simple projections have trivial common kernel on $\term{def:orbit-basic-group}{H}$, so
retaining one per kernel gives signed diameter $\term{def:points}{k}^{O(1)}$ by Lemma~\ref{lem:direct}.
\pstep \term{def:orbit-moving}{Realize} the reading of $\term{def:orbit-moving}{z^\epsilon}$ at time $j$ on a
polynomial interval.
\begin{enumerate}
\item Apply Lemma~\ref{lem:slots} to write the simultaneous reading as an ordered
product of elements of $\term{def:orbit-basic-group}{S_i}$.
\item Lift each element to a common $\term{def:orbit-moving}{a_i}\in \term{def:orbit-offered}{C_z}$ and restore the output automorphisms
to obtain \eqref{eq:orbit-moving}, with both sides trivial at omitted points.\qedhere
\end{enumerate}
\end{proof}

\subsubsection{Short transports and raw words}

\localterm{def:orbit-transports}{Uniform transports}%
Fix a nonempty alphabet of polynomial size and a polynomially bounded
integer $n\ge1$ limiting the number of points. A list of positive words supplies
uniform transports if, for every permutation action on at most $n$
points and every pair $u,v$ in one orbit, some listed word sends
$u$ to $v$.

\begin{lemma}[Short transports]\label{lem:orbit-walk}
A polynomial list of polynomial-length words supplies
\term{def:orbit-transports}{uniform transports}.
\end{lemma}
\begin{proof}
\proofid{ps:lem:orbit-walk}
\psetup Put $\term{def:near-invariance}{\delta}=1/(2\term{def:orbit-transports}{n}^2)$ and denote the endpoint probabilities
from a fixed start on an orbit $B$ by $(p_u)_{u\in B}$. Over tables on $\term{def:points}{[r]}$ for $1\le r\le\term{def:orbit-transports}{n}$,
let $M$ count triples of a table, a start and a reachable target. Take the least integer $t>2\term{def:orbit-transports}{n}\ln M$.
\pstep Use the common law of Lemma~\ref{lem:walk} with tolerance $\term{def:near-invariance}{\delta}$
and order parameter $\term{def:orbit-transports}{n}^2$ since the action
has image order $\le \term{def:orbit-transports}{n}!\le2^{\term{def:orbit-transports}{n}^2}$.
\pstep For right motion apply the law in the opposite group and reverse
the sampled word, so adjoining a generator on the right changes
the endpoint law by at most $\term{def:near-invariance}{\delta}$.
\pstep Summing adjacent differences along shortest paths bounds the
endpoint probabilities by
\[
\begin{aligned}
|p_u-p_v|&\le (|B|-1)\term{def:near-invariance}{\delta}\qquad(u,v\in B), \\
\min_{u\in B}p_u&\ge |B|^{-1}-(\term{def:orbit-transports}{n}-1)\term{def:near-invariance}{\delta}\ge \frac1{2\term{def:orbit-transports}{n}}.
\end{aligned}
\]
\pstep For an alphabet of size $s$ there are at most
$\sum_{r=1}^n(r!)^s r^2$ triples. Thus $\log M$ and $t$ are
polynomially bounded in $k$. Since $M e^{-t/(2n)}<1$, the
\term{def:finite-cover}{covering estimate} gives one list of $t$ words
supplying every required transport.
\end{proof}

\localterm{def:orbit-universal-tour}{Universal tour}%
We adapt universal traversal sequences \cite{OrbitAKLLR} to directed
edges labeled by alphabet symbols. A universal tour is one
positive word whose path from each start traverses every accessible
labeled edge in every action within the \term{def:orbit-transports}{transport bounds}.

\begin{lemma}[Short tour]\label{lem:orbit-tour}
There is a polynomial-length \term{def:orbit-universal-tour}{universal tour}.
\end{lemma}
\begin{proof}
\proofid{ps:lem:orbit-tour}
\psetup Let $a_1,\ldots,a_s$ be the alphabet. Each requirement specifies
a table on $[r]$ with $1\le r\le\term{def:orbit-transports}{n}$, a starting
point, a reachable source $v$ and a label $a_j$. We must traverse
the edge out of $v$ labeled $a_j$. The number of requirements satisfies
\[
 M\le\sum_{r=1}^n(r!)^s r^2s.
\]
Take a \term{def:orbit-transports}{transport list} $\mathcal L$ from
Lemma~\ref{lem:orbit-walk}. We build the tour one block $w a_i$ at a
time, where $w\in\mathcal L$.
\pstep Fix the prefix already written. In each table the current point
is in the orbit of the starting point, so some $w\in\mathcal L$ sends
it to the required source $v$. Choosing $(w,i)$ uniformly from
$\mathcal L\times[s]$ therefore meets each outstanding requirement
with probability at least $1/(s|\mathcal L|)$. Appending a block
preserves every earlier traversal.
\pstep With $b=1+\lfloor\lb M\rfloor$, the
\term{def:finite-cover}{covering estimate} gives a tour of length at most
\[
 b\,s|\mathcal L|\big(1+\max_{w\in\mathcal L}|w|\big)=k^{O(1)},
\]
since $n,s$ and both size bounds on $\mathcal L$ are polynomial in $k$.
\end{proof}

\localterm{def:orbit-raw}{Local action list}%
A list $\mathcal W$ of positive binary words prescribes local actions
if for each $\term{def:orbit-action}{A_O}$, $u\in \term{def:orbit-node}{O}$ and $z\in\term{def:orbit-probes}{\DD}$, some word
fixes $u$ and acts there by $\term{def:conjugation}{\Ad_z}$.
For any prescribed $v\ne u$ we must also be able to choose the word
to fix $v$ and act trivially there.

\localterm{def:orbit-local-stabilizer}{Kernel of the local outer action}%
For $s\in\{1,2\}$ fix distinct points $u_1,\ldots,u_s\in \term{def:orbit-node}{O}$.
Let $J\le \term{def:orbit-action}{A_O}$ be their pointwise stabilizer restricted to elements
acting by inner automorphisms at each $u_j$. Write
$\rho:J\to \term{def:orbit-model}{T}^s$ for the resulting map under $\term{def:inner}{\Inn}(\term{def:orbit-model}{T})\cong \term{def:orbit-model}{T}$.
\localterm{def:orbit-local-law}{Sampling on a local stabilizer}%
For a walk law $\nu$ of tolerance $\term{def:near-invariance}{\delta}$ on $\term{def:orbit-action}{A_O}$, put
$\nu_J(X)=\nu(X\cap \term{def:orbit-local-stabilizer}{J})/\nu(\term{def:orbit-local-stabilizer}{J})$ when $\nu(\term{def:orbit-local-stabilizer}{J})>0$.

\begin{lemma}[Cost of prescribing local actions]\label{lem:orbit-raw}
There is a polynomial-size \term{def:orbit-raw}{local action list}
of word length at most $\exp(O((\lb \term{def:points}{k})^2+\log\term{def:delta}{\Delta}))$.
\end{lemma}
\begin{proof}
\proofid{ps:lem:orbit-raw}
\psetup Put $b=[\term{def:orbit-action}{A_O}:\term{def:orbit-local-stabilizer}{J}]$ and take $(z_i)=(z)$ or $(z,1)$ for $s=1,2$ respectively. For independent
uniform $v_i\in \term{def:orbit-model}{T}$ set $\eta=\prod_{i=1}^s\Pr(v_i^{\term{def:orbit-hit}{j_T}}=z_i)$. Let $N$ count pairs of a binary
action table on $\term{def:orbit-product}{N_O}$ realized by the given assignments and a prescribed target.
If $N=0$ take the empty list. Otherwise let
$\bar b$ be the largest index and $\eta_*$ the least $\eta$ over these pairs.
For a common signed lift length bound $D\ge1$ put
\[
  \term{def:near-invariance}{\delta}=\min\{1/(2\bar b^2),\eta_*/(4\bar bD)\}.
\]
\pstep Lemma~\ref{lem:orbit-factor-size} and \eqref{eq:orbit-out} bound the index,
and $\term{def:orbit-product}{N_O}$ supplies surjectivity
\[
 \term{def:orbit-local-stabilizer}{b}\le (|\term{def:orbit-node}{O}|\,|\term{def:outer-auto}{\Out}(\term{def:orbit-model}{T})|)^s=\term{def:points}{k}^{O(1)},
 \qquad \term{def:orbit-local-stabilizer}{\rho}(\term{def:orbit-product}{N_O})=\term{def:orbit-model}{T}^s
\]
with distinct coordinate kernels when $s=2$.
\pstep Coset representatives of signed binary length $\le b-1$ give Schreier
generators \cite[Lemma~3.8]{HS} of length $\le2b-1$ whose projections generate
$\term{def:orbit-model}{T}^s$ with the following signed diameters.
\begin{itemize}
\item In the alternating family each projection has diameter at most
$\term{def:delta}{\Delta}$ since $\term{def:orbit-model}{T}$ is a composition factor of a given transition
group, so Lemma~\ref{lem:direct} gives $\term{def:points}{k}^{O(1)}(1+\term{def:delta}{\Delta})$.
\item In the second family \eqref{eq:orbit-order} bounds the diameter by
$|\term{def:orbit-model}{T}|^s=\exp(O((\lb \term{def:points}{k})^2))$.
\end{itemize}
\pstep The Schreier length multiplier $2\term{def:orbit-local-stabilizer}{b}-1$ allows the common
choice $D=\exp(O((\lb \term{def:points}{k})^2+\log\term{def:delta}{\Delta}))$.
\pstep By Lemma~\ref{lem:orbit-models} and \eqref{eq:orbit-hit}, the one or two
independent coordinates give $\eta_*\ge \term{def:points}{k}^{-O(1)}$ uniformly in $\term{def:orbit-model}{T}$.
\pstep Since $|\term{def:orbit-action}{A_O}|\le \term{def:points}{k}!\le2^{\term{def:points}{k}^2}$, take $W$ to be a positive binary word
sampled by Lemma~\ref{lem:walk} with tolerance $\term{def:near-invariance}{\delta}$
followed by $x$, preserving left translation tolerance and giving log length
$O((\lb \term{def:points}{k})^2+\log\term{def:delta}{\Delta})$.
\pstep Each left coset has a representative in at most $b-1$ signed generator steps,
so for the law $\term{def:orbit-local-law}{\nu}$ of $W$ we have
\[
\begin{aligned}
|\term{def:orbit-local-law}{\nu}(g\term{def:orbit-local-stabilizer}{J})-\term{def:orbit-local-law}{\nu}(\term{def:orbit-local-stabilizer}{J})|&\le b\term{def:near-invariance}{\delta}, \\
\term{def:orbit-local-law}{\nu}(\term{def:orbit-local-stabilizer}{J})&\ge b^{-1}-b\term{def:near-invariance}{\delta}\ge(2b)^{-1}.
\end{aligned}
\]
\pstep Since $g\term{def:orbit-local-stabilizer}{J}=\term{def:orbit-local-stabilizer}{J}$ for $g\in \term{def:orbit-local-stabilizer}{J}$, conditioning divides the variation bound
by $\term{def:orbit-local-law}{\nu}(\term{def:orbit-local-stabilizer}{J})$, so averaging one signed lift $g$ of length $\le D$ per
element of $\term{def:orbit-model}{T}^s$ gives
\[
\begin{aligned}
\|g\term{def:orbit-local-law}{\nu_J}-\term{def:orbit-local-law}{\nu_J}\|_{\term{def:law}{\rm TV}}&\le D\term{def:near-invariance}{\delta}/\term{def:orbit-local-law}{\nu}(\term{def:orbit-local-stabilizer}{J})\le2bD\term{def:near-invariance}{\delta},
\\
\|\term{def:orbit-local-stabilizer}{\rho}_*\term{def:orbit-local-law}{\nu_J}-\operatorname{Unif}(\term{def:orbit-model}{T}^s)\|_{\term{def:law}{\rm TV}}&\le2bD\term{def:near-invariance}{\delta}\le\eta_*/2.
\end{aligned}
\]
\pstep Include $W^{\term{def:orbit-hit}{j_T}}$ for each model in
Lemma~\ref{lem:orbit-model-count}, adding $\term{def:points}{k}^{O(1)}$ words of
length $\le \term{def:points}{k}^{O(1)}|W|$ with
\[
\Pr\big(W^{\term{def:orbit-hit}{j_T}}\text{ gives the prescribed entries}\big)
 \ge\term{def:orbit-local-law}{\nu}(\term{def:orbit-local-stabilizer}{J})(\eta-\eta_*/2)\ge\frac{\eta_*}{4\bar b}.
\]
\pstep For fixed $\term{def:orbit-model}{T}$ and numbered points, each binary generator has
$\le(\term{def:points}{k}^2)!|\term{def:orbit-model}{T}|^{2\term{def:points}{k}^2}$ possible tables since
$|\term{def:aut}{\Aut(T)}|\le|\term{def:orbit-model}{T}|^2$ by Theorem~\ref{ext:two}, so
$|\term{def:orbit-model}{T}|\le \term{def:points}{k}!$ and the polynomial target count per table give $N=\exp(\term{def:points}{k}^{O(1)})$.
\pstep Take $t=\lceil4\bar b\ln(2N)/\eta_*\rceil=k^{O(1)}$.
The \term{def:finite-cover}{covering estimate} gives $t$ words $W$
meeting all $N$ requirements since $Ne^{-t\eta_*/(4\bar b)}\le1/2$.
Include all the specified powers of each word in $\mathcal W$.
\end{proof}

\begin{definition}[Enlarged alphabet]\label{def:orbit-alphabet}
Let $\mathcal T$ list the nonempty binary
\term{def:orbit-transports}{transports} of Lemma~\ref{lem:orbit-walk}
on at most $\term{def:points}{k}^2$ points. Use
$\mathcal X=(x,y,\term{def:orbit-raw}{\mathcal W},\mathcal T)$,
counting each entry as one symbol until binary expansion.
An empty transport takes no symbol.
\end{definition}

\localterm{def:orbit-enlarge}{Enlargement at an alternating level}%
At an alternating level enlarge $Y\subseteq \term{def:orbit-series}{U_i}$ by all signed products
of at most four conjugates of elements of $Y$, with conjugators in
$\bigcup_{j=0}^5 \term{def:orbit-raw}{\mathcal W}^{j}$. Normality keeps this list in $\term{def:orbit-series}{U_i}$.

\begin{lemma}[Three-cycles from one entry]\label{lem:orbit-triples}
The \term{def:orbit-enlarge}{enlargement} gives every three-cycle
at each alternating coordinate on which $\term{def:orbit-enlarge}{Y}$ is nontrivial.
\end{lemma}
\begin{proof}
\proofid{ps:lem:orbit-triples}
\psetup Fix a coordinate and a member of $\term{def:orbit-enlarge}{Y}$ with value $g\ne1$ there.
\pstep Construct an oriented triple using the $\term{def:conjugation}{\Ad_t}$ actions of
Lemma~\ref{lem:orbit-raw}.
\begin{enumerate}
\item Choose a three-cycle $t$ with $\term{def:commutator}{[g,t]}\ne1$, so
$|\term{def:support}{\supp}(\term{def:commutator}{[g,t]})|\le6$.
\item Choose $u=(a\,b\,c)$ meeting that support only at $a$, giving
$\term{def:commutator}{[[g,t],u]}=(a\,\term{def:commutator}{[g,t]}(a)\,b)$.
\item As in Lemma~\ref{lem:error-conjugates}, conjugate by at most three further
three-cycles to reach any oriented triple.
\end{enumerate}
\pstep Four signed conjugates suffice before those final conjugations, since
\[
\begin{aligned}
\term{def:commutator}{[[g,t],u]}&=\term{def:commutator}{[g,t]}\,\term{def:conjugation}{\Ad_u}(\term{def:commutator}{[g,t]}^{-1}) \\
&=g\,\term{def:conjugation}{\Ad_t}(g^{-1})\,\term{def:conjugation}{\Ad}_{ut}(g)\,\term{def:conjugation}{\Ad_u}(g^{-1}).
\end{aligned}\qedhere
\]
\end{proof}

\Needspace{11\baselineskip}
\subsubsection{Positive inverses on earlier actions}\label{sec:orbit-inverse}

\begin{definition}[Simultaneous positive inverse]\label{def:orbit-inverse}
A positive word $\term{def:orbit-inverse-words}{I_a}$ is a simultaneous inverse of the symbol $a$
on a family of actions if $\term{def:actions}{\rho}(a\term{def:orbit-inverse-words}{I_a})=1$ for each action $\term{def:actions}{\rho}$
in the family.
\end{definition}
We maintain one such word for each symbol of
$\term{def:orbit-alphabet}{\mathcal X}$. A single permutation $a$
of order $m$ has inverse $a^{m-1}$. For many assignments the
corresponding common exponent can be too large. We first handle
the alternating case by collecting three-cycles and combining
the resulting candidates.

\subsubsection{Compressing lists of three-cycles}

\localterm{def:orbit-alt-evals}{Alternating evaluations}%
Fix $10\le m\le \term{def:points}{k}$, an alphabet of polynomial size in $\term{def:points}{k}$ and a
polynomial signed diameter bound. Allow evaluations in
$\term{def:alternating}{\A_d}$ for $10\le d\le m$ that are trivial
or generate $\term{def:alternating}{\A_d}$ within the stated \term{def:signed-diam}{diameter bound}.
\localterm{def:orbit-success}{Successful triple list}%
A list $Y$ succeeds at a generating evaluation $\term{def:orbit-alt-evals}{\rho}$ if
$\{(i\,j\,l):i,j,l\in[d]\text{ distinct}\}\subseteq\term{def:orbit-alt-evals}{\rho}(Y)$.
\localterm{def:orbit-alt-template}{Inversion template for a list}%
By Proposition~\ref{prop:mixed-alt} and \dref{def:reader-data},
fix $b=\term{def:orbit-alt-evals}{m}^{O(1)}$ above the mixed identity thresholds for every
$10\le d\le \term{def:orbit-alt-evals}{m}$. On a set of evaluations where $\term{def:orbit-success}{Y}$
\term{def:orbit-success}{succeeds}, an inversion template is a positive
word $A(z)$ with $b-1$ occurrences of $z$ that gives $z^{-1}$
for all $z\in\term{def:alternating}{\A_d}$ at those evaluations.

\localterm{def:orbit-alt-pair}{List and template for an evaluation set}%
For a set of \term{def:orbit-alt-evals}{evaluations} use a pair consisting of a list of
$\term{def:orbit-alt-evals}{m}^{O(1)}$ positive words \term{def:orbit-success}{successful} throughout the set and a
\term{def:orbit-alt-template}{template} required to \term{def:orbit-alt-template}{invert} there. The length of the pair
bounds each list entry and the fixed part of the template in the
original alphabet.

\begin{lemma}[Inversion for alternating groups]\label{lem:orbit-alt-inv}
The \term{def:orbit-alt-evals}{allowed alternating evaluations}
\term{def:orbit-inverse}{admit simultaneous positive inverses}
of length at most $\exp(O((\lb \term{def:points}{k})\log \term{def:orbit-alt-evals}{m}))$.
\end{lemma}
\begin{proof}
\proofid{ps:lem:orbit-alt-inv}
\psetup If no evaluation generates a model, use each letter as its own inverse. Otherwise the alphabet has size $h\ge2$. Let $t$ be the least integer with $2^t>\term{def:orbit-alt-evals}{m}(\term{def:orbit-alt-evals}{m}!)^h$. Write $s$
for the sample size in one trial and $\term{def:orbit-success}{Y}=(Y_1,\ldots,Y_r)$ for its list
of powers. In the balanced tree over the $t$ lists assign each leaf the
generating evaluations where its list \term{def:orbit-success}{succeeds} and each parent the union of
its children's sets. Write $A,B$ for the child templates, $u$ for a bound on
both child lengths and $1$ for the empty word.
\pstep Since $|\term{def:alternating}{\A_d}|\le 2^{\term{def:orbit-alt-evals}{m}^2}$, Lemma~\ref{lem:walk} and Corollary~\ref{cor:walk-uniform}
give one law on positive words $v$ of length $\term{def:points}{k}^{O(1)}$ within
$\term{def:orbit-alt-evals}{m}^{-10}$ of uniform on every generating evaluation, using tolerance
$\term{def:orbit-alt-evals}{m}^{-10}$ divided by the fixed polynomial diameter bound.
\pstep For $d\le \term{def:orbit-alt-evals}{m}$ Lemma~\ref{lem:orbit-sampling-alt} gives, with $s=\term{def:orbit-alt-evals}{m}^{O(1)}$ independent
samples,
\[
\begin{aligned}
\Pr(v^{\term{def:orbit-hit}{j_{\A_d}}}=z)&\ge1/(60\term{def:orbit-alt-evals}{m}^4)-\term{def:orbit-alt-evals}{m}^{-10}, \\
\Pr(\text{some triple missed})&\le d^3(1-1/(60\term{def:orbit-alt-evals}{m}^4)+\term{def:orbit-alt-evals}{m}^{-10})^s\le1/2.
\end{aligned}
\]
\pstep In one trial collect $v^{j_{\term{def:alternating}{\A}_e}}$
for all $s$ samples and all $10\le e\le m$ in a single list of size
$r=s(m-9)$. For each generating evaluation this list succeeds with
probability at least $1/2$. The number of evaluations is at most
$\sum_{d=10}^m(d!)^h\le m(m!)^h<2^t$. The
\term{def:finite-cover}{covering estimate} thus gives $t$ lists with
at least one successful list for every generating evaluation.
\pstep In the natural setting with degree bound $\term{def:orbit-alt-evals}{m}$ and the least
\term{def:visit-scale}{dyadic scale} $\ge\lb \term{def:orbit-alt-evals}{m}$, any list of size $\term{def:orbit-alt-evals}{m}^{O(1)}$ containing all three-cycles
gives \term{def:model-name}{signed names} of length $\term{def:orbit-alt-evals}{m}^{O(1)}$ for the
canonical triples and the coefficients of Proposition~\ref{prop:mixed-alt}
by Proposition~\ref{prop:labels}
and Corollary~\ref{cor:model-name}, taking the polynomial input bound large
enough for pairs of lists.
\pstep Each leaf list $\term{def:covering-list}{Y}$ \term{def:orbit-success}{succeeds} on its assigned
evaluations, so Corollary~\ref{cor:invert} with covering alphabet $\term{def:covering-list}{Y}$ and
$Q=\term{def:orbit-alt-evals}{m}$ gives positive inverses of length $\exp(O(\log^2 \term{def:orbit-alt-evals}{m}))$ in $\term{def:orbit-success}{Y}$.
\pstep Substitute the \term{def:orbit-inverse}{inverses} into the \term{def:model-name}{coefficient names} and expand $\term{def:orbit-success}{Y}$ at each leaf to obtain the template
\[
\begin{aligned}
\term{def:orbit-alt-template}{A(z)}&=C_1 z C_2 z\cdots z C_b=z^{-1}\quad\text{by
\eqref{eq:mixed}}, \\
\text{fixed length}&\le \term{def:points}{k}^{O(1)}\exp(O(\log^2\term{def:orbit-alt-evals}{m})).
\end{aligned}
\]
\pstep At each parent, \term{def:model-name}{name} the
canonical triples and coefficients in the concatenated lists on the union of their
assigned sets, padding triples with identities for $d<\term{def:orbit-alt-evals}{m}$ and using
the two evaluations of Lemma~\ref{lem:merge-inv} for each inverse $z^{-1}$,
\[
 \term{def:orbit-alt-template}{A}(B(z)z)\,B(z\term{def:orbit-alt-template}{A}(1))
 =\begin{cases}
 (B(z)z)^{-1}B(z)&\text{on $A$'s \term{def:orbit-alt-pair}{assigned set}},\\
 \term{def:orbit-alt-template}{A}(1)(z\term{def:orbit-alt-template}{A}(1))^{-1}&\text{on $B$'s \term{def:orbit-alt-pair}{assigned set}}
 \end{cases}
 =z^{-1}.
\]
\pstep By Lemma~\ref{lem:merge-weight} each merged replacement of an
inverse list entry has length $\le 2bu+(b^2-1)u$, so the new positive
triple list and the fresh template $C_1z\cdots zC_b$ again form a
\term{def:orbit-alt-pair}{pair} of length $\term{def:orbit-alt-evals}{m}^{O(1)}(1+\term{def:orbit-alt-pair}{u})$.
\pstep Since $t=O(1+h\term{def:orbit-alt-evals}{m}\lb \term{def:orbit-alt-evals}{m})=\term{def:points}{k}^{O(1)}$, after $O(\lb \term{def:points}{k})$ levels the root gives $\term{def:orbit-alt-template}{A(a)}=a^{-1}$
on every generating evaluation and $\term{def:orbit-alt-template}{A}(a)=1=a^{-1}$ on the trivial evaluation, with
\[
\log(1+u)=O(\lb \term{def:points}{k}+\log^2 \term{def:orbit-alt-evals}{m}+(\lb \term{def:points}{k})\log \term{def:orbit-alt-evals}{m})=O((\lb \term{def:points}{k})\log \term{def:orbit-alt-evals}{m}).\qedhere
\]
\end{proof}

\subsubsection{Loops at one level}

The candidate for $a^{-1}$ may already undo the point
permutation and the outer automorphisms on each factor.
In that case the remaining error lies in
$\term{def:orbit-product}{N_O}$. The following pair of words
lets us work inside this smaller group even though an exact
positive inverse of the surrounding word is still unavailable.

\begin{definition}[Error in the product]\label{def:orbit-loop-error}
For positive candidates $(J_a)_{a\in\term{def:orbit-alphabet}{\mathcal X}}$, call each $f_a=aJ_a$
an error in the product if
$\term{def:orbit-action}{\psi_O}(f_a)\in\term{def:orbit-product}{N_O}$
for every $a\in\term{def:orbit-alphabet}{\mathcal X}$ and every orbit $\term{def:orbit-node}{O}$ under consideration.
\end{definition}

\localterm{def:orbit-reversal}{Reversal using candidates}%
For $w=a_1\cdots a_s$ in $\term{def:orbit-alphabet}{\mathcal X}$ put
$w^*=\term{def:orbit-loop-error}{J_{a_s}}\cdots \term{def:orbit-loop-error}{J_{a_1}}$.

\begin{definition}[Loop alphabet]\label{def:orbit-loops}
From a fixed list of words $w$ including the empty word, form the loops
\begin{equation}\label{eq:orbit-loops}
 w\term{def:orbit-reversal}{w^*},\qquad w \term{def:orbit-loop-error}{f_a} \term{def:orbit-reversal}{w^*}\quad(a\in\term{def:orbit-alphabet}{\mathcal X}).
\end{equation}
Omit empty entries.
\end{definition}

Think of $w^*$ as a proposed way back after reading $w$.
Both loops use the same way back. Their quotient cancels it,
so the value of the quotient does not depend on how well $w^*$
approximates $w^{-1}$.

\begin{lemma}[Recovering conjugates from loops]\label{lem:orbit-loop-quotient}
For \term{def:orbit-loop-error}{errors in the product}, all
\term{def:orbit-loops}{loop pairs} satisfy
\[
 (w\term{def:orbit-loop-error}{f_a}\term{def:orbit-reversal}{w^*})(w\term{def:orbit-reversal}{w^*})^{-1}=\term{def:conjugation}{\Ad_w}(\term{def:orbit-loop-error}{f_a})\in\term{def:orbit-product}{N_O}.
\]
\end{lemma}
\begin{proof}
\proofid{ps:lem:orbit-loop-quotient}
\pstep Since $\term{def:orbit-loop-error}{aJ_a}\in \term{def:orbit-product}{N_O}$ for every $a$,
reversal gives $\term{def:orbit-reversal}{w^*}\equiv w^{-1}\pmod{\term{def:orbit-product}{N_O}}$, placing both loops in $\term{def:orbit-product}{N_O}$.
\pstep Cancelling $\term{def:orbit-reversal}{w^*}$ in the quotient
leaves $w\term{def:orbit-loop-error}{f_a}w^{-1}$, with $w\term{def:orbit-reversal}{w^*}=1$ for $w=1$.
\pstep In particular $w=1$ supplies $\term{def:orbit-loop-error}{f_a}$
as a loop, so its positive inverse corrects $\term{def:orbit-loop-error}{J_a}$ by
$a(\term{def:orbit-loop-error}{J_a} \term{def:orbit-loop-error}{f_a^{-1}})=1$.
\pstep Where all errors vanish, $\term{def:orbit-reversal}{w^*}=w^{-1}$
and every loop is trivial.
\end{proof}

\begin{lemma}[Alternating loops]\label{lem:orbit-loops}
For alternating actions of model degrees $10\le \term{def:orbit-alt-evals}{d}\le \term{def:orbit-alt-evals}{m}\le \term{def:points}{k}$
with \term{def:orbit-loop-error}{errors in the product}, some
polynomial-size \term{def:orbit-loops}{loop alphabet} \term{def:orbit-inverse}{admits
simultaneous positive inverses} of log length $O((\lb \term{def:points}{k})\log \term{def:orbit-alt-evals}{m})$ in loops.
\end{lemma}
\begin{proof}
\proofid{ps:lem:orbit-loops}
\psetup For the alternating family use
\[
w=w_1\cdots w_b s,\qquad 0\le b\le5,\quad w_j\in\term{def:orbit-raw}{\mathcal W},
\]
where $s$ is a short point \term{def:orbit-transports}{transport} in $\term{def:orbit-alphabet}{\mathcal X}$ or is
empty.
\pstep Lemma~\ref{lem:orbit-loop-quotient} gives signed quotients $(\term{def:orbit-loops}{wf_aw^*})(w\term{def:orbit-reversal}{w^*})^{-1}=\term{def:conjugation}{\Ad_w}(\term{def:orbit-loop-error}{f_a})$
for the diameter estimate.
\pstep If $\term{def:orbit-action}{\psi_O}(\term{def:orbit-loop-error}{f_a})\ne1$, generate three-cycles at any chosen
point.
\begin{enumerate}
\item Choose $s$ by Lemma~\ref{lem:orbit-walk} so that the
\term{def:orbit-frame-motion}{destination} of the chosen point has
a nontrivial entry of $\term{def:orbit-loop-error}{f_a}$.
\item Since $\term{def:orbit-action}{\psi_O}(\term{def:orbit-series}{U_i})=\term{def:orbit-product}{N_O}$ at the level $i$ of $\term{def:orbit-node}{O}$
by the proof of Lemma~\ref{lem:orbit-factor-size}, lift $\term{def:conjugation}{\Ad_s}(\term{def:orbit-loop-error}{f_a})$
to $\term{def:orbit-series}{U_i}$ for this orbit alone and apply Lemma~\ref{lem:orbit-triples}
to the lift.
\item Every resulting conjugate projects to $\term{def:conjugation}{\Ad}_{w_1\cdots w_b s}(\term{def:orbit-loop-error}{f_a})$,
independently of the lift.
\item Express a three-cycle by at most four signed quotients, hence at most eight signed
loops.
\end{enumerate}
\pstep Each projected loop list is trivial when all errors vanish and
otherwise has signed diameter $\le8\term{def:orbit-alt-evals}{d}$ on $\term{def:alternating}{\A_d}$
by Lemma~\ref{lem:three-cycle-width}, so Lemma~\ref{lem:orbit-alt-inv}
inverts the common loop alphabet at log cost $O((\lb \term{def:points}{k})\log \term{def:orbit-alt-evals}{m})$.
\end{proof}

\subsubsection{Updating all the symbols}

\localterm{def:orbit-two-part}{Power for the two-part}%
Let $E=2^{\lfloor\lb(\term{def:points}{k}^2)\rfloor}$. By the cycle decomposition, the
two-part of every permutation order on at most $\term{def:points}{k}^2$ points divides $E$.
\localterm{def:orbit-outer-power}{Power for outer actions}%
Choose an absolute $c$ with $|\term{def:outer-auto}{\Out}(\term{def:orbit-model}{T})|\le c\lb \term{def:points}{k}$ for every model by
\eqref{eq:orbit-out}, and set $D_{\rm out}=\lcm(1,\ldots,\lceil c\lb \term{def:points}{k}\rceil)$.
By Appendix~\ref{ext:primes}, $D_{\rm out}=\term{def:points}{k}^{O(1)}$.

\localterm{def:orbit-inverse-words}{Current inverse words}%
For each $a\in\term{def:orbit-alphabet}{\mathcal X}$ start with the empty word as the current
positive inverse candidate $I_a$.
\localterm{def:orbit-error}{Inversion error}%
Write $g_a=a\term{def:orbit-inverse-words}{I_a}$ for its error.
\localterm{def:orbit-updates}{Update lists}%
At each simple level $i$, choose a list $V_i$ of eligible models
with $\term{def:degree}{\mu}(\term{def:orbit-model}{T})>\lceil\lb \term{def:points}{k}\rceil$ subject to
\begin{equation}\label{eq:orbit-lists-cost}
 \sum_i\sum_{\term{def:orbit-model}{T}\in V_i}\log\term{def:degree}{\mu}(\term{def:orbit-model}{T})=O(\lb \term{def:points}{k}).
\end{equation}

\localterm{def:orbit-covered}{Covered collection}%
A collection of simple actions is covered by $(\term{def:orbit-updates}{V_i})$ if it contains
every strict simple prerequisite of its members and every type of
degree $\term{def:degree}{\mu}(\term{def:orbit-model}{T})>\lceil\lb \term{def:points}{k}\rceil$ used at level $i$ belongs to $\term{def:orbit-updates}{V_i}$.
\localterm{def:orbit-point-order}{Point-order condition}%
Fix an odd positive integer $H\le \term{def:points}{k}^{O(1)}$. The point-order condition
at level $i$ requires $\term{def:ord}{\ord}_{\term{def:orbit-point}{P_O}}(\term{def:orbit-error}{g_a})_{\term{def:orbit-odd}{\rm odd}}\mid H$ for every
$a\in\term{def:orbit-alphabet}{\mathcal X}$ and every point group $\term{def:orbit-point}{P_O}$ of the collection
at that level immediately before the update.

The successive updates must be compatible. For example,
an action treated in the first round still sees all later
changes to the inverse words. Once every inverse is correct there, each
$\term{def:orbit-error}{g_a}$ is trivial on that action.
This gives the preservation condition in the next definition.

\begin{definition}[Extension of inverse words]\label{def:orbit-extension}
For \term{def:orbit-inverse-words}{candidates} $I=(\term{def:orbit-inverse-words}{I_a})_{a\in\term{def:orbit-alphabet}{\mathcal X}}$
write $C(I)=\{\term{def:actions}{\rho}:\term{def:actions}{\rho}(a \term{def:orbit-inverse-words}{I_a})=1\text{ for every }a\in\term{def:orbit-alphabet}{\mathcal X}\}$.
An update $I\mapsto I'$ extends the \term{def:orbit-inverse}{inverses}
to a set $\mathcal B$ of actions if $C(I)\cup\mathcal B\subseteq C(I')$.
\end{definition}

\localterm{def:orbit-procedure}{Inversion procedure}%
An inversion procedure prescribes one update at each simple level
as a function of the \term{def:orbit-updates}{lists} and $\term{def:orbit-point-order}{H}$, for all numerical choices.
On a \term{def:orbit-covered}{covered collection}, if the \term{def:orbit-point-order}{point-order condition}
has held through level $i$, the update at $i$ must \term{def:orbit-extension}{extend}
the \term{def:orbit-inverse-words}{inverse words} to the actions at that level.
\localterm{def:orbit-update-power}{Power for one update}%
For this \term{def:orbit-point-order}{odd multiple} $\term{def:orbit-point-order}{H}$ use the power
\[
 D_1=\term{def:orbit-point-order}{H}\term{def:orbit-two-part}{E}\term{def:orbit-outer-power}{D_{\rm out}}\lcm(1,\ldots,\lceil\lb \term{def:points}{k}\rceil).
\]

\begin{proposition}[Successive inversion]\label{prop:orbit-inverse}
There is an \term{def:orbit-procedure}{inversion procedure}
with every word of length at most $\exp(O((\lb \term{def:points}{k})^2))$ in
$\term{def:orbit-alphabet}{\mathcal X}$.
\end{proposition}
\begin{proof}
\proofid{ps:prop:orbit-inverse}
\psetup Start the $\term{def:orbit-series}{q}$ scheduled steps with empty
$\term{def:orbit-inverse-words}{I_a}$ and keep the words at derived steps.
Write $L(j)=\lcm(1,\ldots,j)$. At a simple level $i$
the right side of each update uses the previous $\term{def:orbit-inverse-words}{I_a}$. In the second family put $e=\term{def:orbit-update-power}{D_1}\prod_{\term{def:orbit-model}{T}\in
\term{def:orbit-updates}{V_i}}|\term{def:orbit-model}{T}|$. In the alternating family put $m=\max(\{2\}\cup\{\term{def:degree}{\mu}(\term{def:orbit-model}{T}):\term{def:orbit-model}{T}\in \term{def:orbit-updates}{V_i}\})$,
$\term{def:orbit-loop-error}{J_a}=\term{def:orbit-inverse-words}{I_a} \term{def:orbit-error}{g}_{\term{def:orbit-error}{a}}^{\term{def:orbit-update-power}{D_1}-1}$ and $\term{def:orbit-loop-error}{f_a}=a\term{def:orbit-loop-error}{J_a}$.
\pstep In a \term{def:orbit-covered}{covered collection} under the
\term{def:orbit-point-order}{point-order condition}, the first power fixes
the points and Lemma~\ref{lem:orbit-model-outer} bounds the outer orders,
giving
\[
\begin{aligned}
\term{def:ord}{\ord}_{\term{def:orbit-point}{P_O}}(\term{def:orbit-error}{g_a})&\mid \term{def:orbit-point-order}{H}\term{def:orbit-two-part}{E}, \\
(\term{def:orbit-error}{g}_{\term{def:orbit-error}{a}}^{\term{def:orbit-point-order}{H}\term{def:orbit-two-part}{E}})^{\term{def:orbit-outer-power}{D_{\rm out}}}&\in \term{def:orbit-product}{N_O}.
\end{aligned}
\]
\pstep Since $\term{def:degree}{\mu}(\term{def:orbit-model}{T})\le\lceil\lb \term{def:points}{k}\rceil$ implies $\term{def:orbit-model}{T}\le\term{def:symmetric}{\Sym}_{\term{def:degree}{\mu}(\term{def:orbit-model}{T})}$ and $\operatorname{exp}(\term{def:orbit-product}{N_O})\mid\lcm(1,\ldots,\lceil\lb
\term{def:points}{k}\rceil)$,
\[
\term{def:orbit-error}{g}_{\term{def:orbit-error}{a}}^{\term{def:orbit-update-power}{D_1}}\in\begin{cases}\{1\}&\term{def:orbit-model}{T}\notin \term{def:orbit-updates}{V_i}, \\
\term{def:orbit-product}{N_O}&\term{def:orbit-model}{T}\in \term{def:orbit-updates}{V_i}.\end{cases}
\]
\pstep For the second family, each listed factor order divides $e/\term{def:orbit-update-power}{D_1}$, so
\[
\term{def:orbit-inverse-words}{I_a}\longleftarrow \term{def:orbit-inverse-words}{I_a}
\term{def:orbit-error}{g_a^{e-1}},\qquad a(\term{def:orbit-inverse-words}{I_a} \term{def:orbit-error}{g_a^{e-1}})=\term{def:orbit-error}{g_a^e}=1. \]
\pstep Each prime power in $(j,2j]$ contributes its prime to
$\binom{2j}{j}$ by the factorial valuation formula, so rounding both
least common multiple arguments up to powers of two gives
\[
\begin{aligned}
 L(2j)&\mid L(j)\binom{2j}{j},\\
 \log L(2^t)&\le \sum_{h=1}^t 2^h\log 2=O(2^t),\\
 \log \term{def:orbit-update-power}{D_1}&=O(\lb \term{def:points}{k}).
\end{aligned}
\]
\pstep The second-family multiplier for $1+\max_a|\term{def:orbit-inverse-words}{I_a}|$ is at most $e$,
with \eqref{eq:orbit-order} giving
\[
\begin{aligned}
\log e&=\log\term{def:orbit-update-power}{D_1}+\sum_{\term{def:orbit-model}{T}\in \term{def:orbit-updates}{V_i}}\log|\term{def:orbit-model}{T}| \\
&=O\Big(\lb \term{def:points}{k}+\sum_{\term{def:orbit-model}{T}\in \term{def:orbit-updates}{V_i}}(\log\term{def:degree}{\mu}(\term{def:orbit-model}{T}))^2\Big).
\end{aligned}
\]
\pstep In the alternating family $\term{def:orbit-loop-error}{f_a}=a\term{def:orbit-loop-error}{J_a}=\term{def:orbit-error}{g}_{\term{def:orbit-error}{a}}^{\term{def:orbit-update-power}{D_1}}$ gives two cases.
\begin{itemize}
\item If $\term{def:orbit-updates}{V_i}=\varnothing$, take $\term{def:orbit-inverse-words}{I_a}\longleftarrow \term{def:orbit-loop-error}{J_a}$ since $\term{def:orbit-loop-error}{f_a}=1$.
\item Otherwise every unlisted degree in the covered collection at this level
is at most $\lceil\lb \term{def:points}{k}\rceil<m$, so use Lemma~\ref{lem:orbit-loops} at degree bound
$m$ to \term{def:orbit-inverse}{invert} the loops
simultaneously and take $\term{def:orbit-inverse-words}{I_a}\longleftarrow \term{def:orbit-loop-error}{J_a} \term{def:orbit-loop-error}{f_a^{-1}}$ with the resulting positive
\term{def:orbit-inverse}{inverse}.
\end{itemize}
\pstep Both updates \term{def:orbit-extension}{extend} the \term{def:orbit-inverse}{inverses} since previously correct
actions have $\term{def:orbit-error}{g_a}=1$ and trivial loops.
\pstep For alternating steps the power costs $\exp(O(\lb \term{def:points}{k}))$, a transport of length $s$
uses $s$ copies of $\term{def:orbit-loop-error}{J_a}$ in reverse order and
Lemma~\ref{lem:orbit-loops} adds $O((\lb \term{def:points}{k})\log m)$ to log length.
\pstep The loop positions are indexed by the fixed lists and symbols
in Lemma~\ref{lem:orbit-loops}, so Lemma~\ref{lem:orbit-alt-inv} with
diameter bound $8m$ fixes the inverse words from
$\term{def:orbit-point-order}{H}$ and $(\term{def:orbit-updates}{V_i})_i$ before evaluation even
when the \term{def:orbit-point-order}{point-order condition fails}.
\pstep Since $\term{def:degree}{\mu}(\term{def:alternating}{\A_d})=d$ and $\term{def:orbit-series}{q}=O(\lb \term{def:points}{k})$, \eqref{eq:orbit-lists-cost} gives the total
bound
\[
\begin{aligned}
\sum_{i:\term{def:orbit-updates}{V_i}\ne\varnothing}\log\max_{\term{def:orbit-model}{T}\in \term{def:orbit-updates}{V_i}}\term{def:degree}{\mu(T)}&\le\sum_i\sum_{\term{def:orbit-model}{T}\in
\term{def:orbit-updates}{V_i}}\log\term{def:degree}{\mu}(\term{def:orbit-model}{T})=O(\lb \term{def:points}{k}), \\
\sum_i\sum_{\term{def:orbit-model}{T}\in \term{def:orbit-updates}{V_i}}(\log\term{def:degree}{\mu}(\term{def:orbit-model}{T}))^2&\le\Big(\sum_i\sum_{\term{def:orbit-model}{T}\in
\term{def:orbit-updates}{V_i}}\log\term{def:degree}{\mu}(\term{def:orbit-model}{T})\Big)^2=O((\lb \term{def:points}{k})^2), \\
\text{total log cost}&=O(\term{def:orbit-series}{q}\lb \term{def:points}{k}+(\lb \term{def:points}{k})^2)=O((\lb \term{def:points}{k})^2).
\end{aligned}\qedhere
\]
\end{proof}

\localterm{def:orbit-second-evals}{Evaluations in the second family}%
For an alphabet of polynomial size in $\term{def:points}{k}$, allow evaluations on
\term{def:orbit-families}{second-family models} $\term{def:orbit-model}{T}$ with $\term{def:degree}{\mu}(\term{def:orbit-model}{T})\le \term{def:points}{k}$ whose images
generate either $\term{def:orbit-model}{T}$ or the trivial group.

\begin{proposition}[Inversion in the second family]\label{prop:orbit-nonalt-inv}\prooflink{prop:orbit-nonalt-inv}
The \term{def:orbit-second-evals}{evaluations in the second family}
\term{def:orbit-inverse}{admit simultaneous positive inverses}
of one common length $u$ with $\log(u+1)=O((\lb \term{def:points}{k})^2)$.
\end{proposition}

Section~\ref{sec:orbit-classical} proves Proposition~\ref{prop:orbit-nonalt-inv}
by grouping the models according to field size.

\begin{lemma}[One final update]\label{lem:orbit-final-update}
If the \term{def:orbit-error}{errors} on a collection of
\term{def:orbit-action}{simple actions} have point orders with a
polynomially bounded positive common multiple,
there is an \term{def:orbit-extension}{extension} to that
collection multiplying one plus the maximum length by at most
$\exp(O((\lb \term{def:points}{k})^2))$.
\end{lemma}
\begin{proof}
\proofid{ps:lem:orbit-final-update}
\psetup For the given common multiple $M$ put $D_1=M \term{def:orbit-outer-power}{D_{\rm out}}$
and $\term{def:orbit-loop-error}{J_a}=\term{def:orbit-inverse-words}{I_a} \term{def:orbit-error}{g_a^{D_1-1}}$. Write $\term{def:orbit-loop-error}{\widehat J_a}$ for the candidate
after the alternating correction, $\term{def:orbit-loop-error}{f_a}=a\term{def:orbit-loop-error}{\widehat J_a}$
and $u,u'$ for the maximum word lengths before and after the full update.
Let $N$ count the distinct binary action tables on $\term{def:orbit-product}{N_O}$
in the \term{def:orbit-families}{second family} of the collection.
\pstep The point orders divide $M$, so the power $a \term{def:orbit-loop-error}{J_a}=\term{def:orbit-error}{g}_{\term{def:orbit-error}{a}}^{M \term{def:orbit-outer-power}{D_{\rm out}}}$ lies in $\term{def:orbit-product}{N_O}$.
\pstep For $\term{def:points}{k}\ge10$ append to each $\term{def:orbit-loop-error}{J_a}$ the loop inverse of $a\term{def:orbit-loop-error}{J_a}$
from Lemma~\ref{lem:orbit-loops} with $\term{def:orbit-alt-evals}{m}=\term{def:points}{k}$,
keeping $\term{def:orbit-loop-error}{J_a}$ unchanged for $\term{def:points}{k}<10$, so
\[
 \term{def:orbit-action}{\psi_O}(\term{def:orbit-loop-error}{f_a})\in
 \begin{cases}
 \{1\}&\text{in the alternating family},\\
 \term{def:orbit-product}{N_O}&\text{otherwise by Lemma~\ref{lem:orbit-loop-quotient}}.
 \end{cases}
\]
\pstep Any nontrivial $\term{def:orbit-action}{\psi_O}(\term{def:orbit-loop-error}{f_a})$ normally generates
$\term{def:orbit-product}{N_O}$ in $\term{def:orbit-action}{A_O}$ by Lemmas~\ref{lem:residualrounds}
and~\ref{lem:orbit-factor-action} and transitivity on simple factors.
\pstep Choose a common list of positive conjugators, including the empty word, for all $\term{ps:lem:orbit-final-update}{N}$ tables.
\begin{enumerate}
\item Each table determines all $\term{def:orbit-loop-error}{f_a}$, and the count in the proof of
Lemma~\ref{lem:orbit-raw} and Lemma~\ref{lem:orbit-factor} give
\[
 N\le\exp(\term{def:points}{k}^{O(1)}),\qquad
 |\term{def:orbit-action}{A_O}|\le \term{def:points}{k}!\le 2^{2\term{def:points}{k}^2}.
\]
\item If $N>0$, add the polynomially many positive conjugators $\term{def:pair-trial}{P}$
of polynomial length from Lemma~\ref{lem:pair-compression} for generators $(x,y)$ and
relators $(\term{def:orbit-loop-error}{f_a})_{a\in\term{def:orbit-alphabet}{\mathcal X}}$.
\item The trials generate the normal closure and are products of
$\term{def:conjugation}{\Ad_P}(\term{def:orbit-loop-error}{f_a})$,
so the listed conjugates generate $\term{def:orbit-product}{N_O}$ on each table
with some $\term{def:orbit-action}{\psi_O}(\term{def:orbit-loop-error}{f_a})\ne1$.
\end{enumerate}
\pstep Rebuild the \term{def:orbit-loops}{loops} using $\term{def:orbit-loop-error}{\widehat J_a}$
in each reversal, so Lemma~\ref{lem:orbit-loop-quotient} recovers every
listed conjugate and each projected loop alphabet is trivial
or generates $\term{def:orbit-model}{T}$.
\pstep Apply Proposition~\ref{prop:orbit-nonalt-inv} to $\term{def:orbit-loops}{wf_aw^*},w\term{def:orbit-reversal}{w^*}$
on the second family at log cost $O((\lb \term{def:points}{k})^2)$ and append
the \term{def:orbit-inverse}{inverse} of $\term{def:orbit-loop-error}{f_a}$ to $\term{def:orbit-loop-error}{\widehat J_a}$.
\pstep Previously \term{def:orbit-inverse}{inverted} actions see only trivial
errors in both stages and the alternating actions see
$\term{def:orbit-loop-error}{f_a}=1$ at the second stage, so all
subsequent loops vanish by Lemma~\ref{lem:orbit-loop-quotient}.
\pstep The initial power and the two
loop inversions give
\[
1+u'\le(1+u)\exp(O(\lb \term{def:points}{k}))\bigl(\exp(O((\lb
\term{def:points}{k})^2))\bigr)^2.\qedhere
\]
\end{proof}
\clearpage
\section{Reading and routing the factor orbits}\label{sec:factor-tests}

To decide which comparisons can be combined, we need information
about earlier actions while working at a later one.
\focusresult{lem:orbit-record} recovers that information from a
single coordinate. The first two trees use it to choose inverses.
A third tree deals with the orders left on the points of an orbit.
The objective at a split is to find a short cycle on one branch
and a time at which all its points return together.
\focusresult{lem:orbit-return} gives that common return.

\Needspace{12\baselineskip}
\subsection{Two tags and their signed tests}\label{sec:orbit-tags}

How can one point of an orbit tell us which earlier actions
we must handle? A word that acts on an earlier factor can move
the point, and the resulting motion can
\term{def:orbit-witness-detection}{detect} that factor.
In Lemma~\ref{lem:orbit-record} we use such witnesses to read
two integers from the point. The first records which models of degree above $\lceil\lb \term{def:points}{k}\rceil$ occur
at which earlier levels. The second records
the odd parts of certain point orders there.

Both integers are least common multiples. For example, if
the earlier \term{def:orbit-order}{order attributes} are $9$ and
$15$, then $\term{def:orbit-order-tag}{d_2}=45$. An exponent
divisible by $45$ accounts for both odd parts at once.
Lemma~\ref{lem:orbit-tag-inverses} uses one multiple of each tag
to construct inverses on all strict simple prerequisites.
The \term{def:orbit-residual}{third tag} measures the error that
remains on the orbit itself after this choice.

\begin{symbols}
\sym{def:points}{k}{upper bound on the assignment degree}
\sym{def:orbit-node}{O}{simple orbit}
\sym{def:orbit-earlier-relation}{O'\prec O}{strict simple prerequisite}
\sym{def:orbit-point}{P_O}{point group}
\sym{def:orbit-model}{T}{simple model}
\sym{def:orbit-probes}{\DD}{probe list}
\sym{def:degree}{\mu(T)}{least faithful permutation degree}
\sym{def:orbit-series}{q}{number of scheduled steps}
\sym{def:orbit-type-prime}{\ell_{i,T}}{prime encoding a level and a model}
\sym{def:orbit-attribute}{f(O)}{type attribute}
\sym{def:orbit-order}{h(O)}{order attribute}
\sym{def:orbit-tags}{d_1(O)}{tag recording earlier types}
\sym{def:orbit-order-tag}{d_2(O)}{tag recording earlier orders}
\sym{def:orbit-odd}{n_{\rm odd}}{odd part of a positive integer}
\sym{def:orbit-type-range}{R_1}{bound for the first tag}
\sym{def:orbit-order-range}{R_2}{bound for the second and third tags}
\sym{def:orbit-runs}{M}{multiple used to select types}
\sym{def:orbit-runs}{H}{odd point-order multiple}
\sym{def:orbit-decode}{V_i(M)}{models selected at level $i$}
\sym{def:orbit-samples}{\mathcal G}{errors before simple steps across all runs}
\sym{def:orbit-alphabet}{\mathcal X}{enlarged alphabet}
\sym{def:orbit-series}{U_i}{group at level $i$}
\sym{def:orbit-generators}{Y_i}{list generating the joint images}
\sym{def:orbit-labels}{Z_i}{list for computing labels}
\sym{def:orbit-factor-position}{u_t(y)}{factor in position $t$ of a model label}
\sym{def:orbit-cells}{c}{cell of a signature partition}
\sym{def:orbit-cells}{\mathcal P}{partition of signatures}
\sym{def:orbit-cell-model}{T_c}{model of a cell}
\sym{def:orbit-intersection}{c(y,t,u)}{cell refined by one factor value}
\sym{def:orbit-cell-map}{E_c}{name on a cell}
\sym{def:adjacent}{a_i}{adjacent generator}
\sym{def:orbit-adjacent-relations}{m_{ij}}{order in an adjacent-generator relation}
\sym{def:orbit-correction}{c_i(w)}{correction of an inner action}
\sym{def:orbit-residual}{d_3(O;M,H)}{tag for remaining point orders}
\end{symbols}

\localterm{def:orbit-earlier-relation}{Strict simple prerequisite}%
Write $\term{def:orbit-node}{O'}\prec \term{def:orbit-node}{O}$ if $\term{def:orbit-node}{O'}$ is a simple node among the strict
\term{def:orbit-prereq}{prerequisites} of $\term{def:orbit-node}{O}$.

\subsubsection{Numerical choices}

The first tag encodes a set of pairs by a product of distinct
primes. To control the product, a pair of degree $b$ must receive
a prime whose logarithm is $O(\log b)$. We use the central
binomial coefficient argument for Chebyshev's estimate
\cite{Chebyshev}. The same count of prime powers gives the
least common multiple bound in Appendix~\ref{ext:primes}.

\localterm{def:orbit-type-prime}{Type prime}%
Assign to the \term{def:orbit-schedule}{scheduled pairs} $(i,\term{def:orbit-model}{T})$ with $\term{def:degree}{\mu}(\term{def:orbit-model}{T})>\lceil\lb \term{def:points}{k}\rceil$
distinct odd primes $\ell_{i,\term{def:orbit-model}{T}}$ satisfying
\[
 \term{def:degree}{\mu}(\term{def:orbit-model}{T})\le\ell_{i,\term{def:orbit-model}{T}}\le\term{def:degree}{\mu}(\term{def:orbit-model}{T})^C
\]
for one absolute constant $C$.
\Needspace{7\baselineskip}
\begin{lemma}[Choosing the type primes]\label{lem:orbit-primes}
The \term{def:orbit-type-prime}{type primes} exist for an absolute $C$.
\end{lemma}
\begin{proof}
\proofid{ps:lem:orbit-primes}
\psetup Count only the pairs requiring a prime, including each model
once per eligible level. The same model at two levels needs two primes.
For a degree $b=\term{def:degree}{\mu(T)}>\lceil\lb k\rceil$, the number
of pairs of degree at most $b$ is at most $q b^{O(1)}\le b^A$ for an
absolute integer $A\ge1$, by Lemma~\ref{lem:orbit-model-count} and
$q=O(\lb k)$.
\pstep Put $u=b^A$, $n=8u^2$, and let $m$ be the number of distinct
prime divisors of $\binom{2n}{n}$. Each prime $p$ contributes at most
$2n$ to this integer, since
\[
 v_p\binom{2n}{n}
 =\sum_{a\ge1}\left(\left\lfloor\frac{2n}{p^a}\right\rfloor
              -2\left\lfloor\frac{n}{p^a}\right\rfloor\right)
 \le\lfloor\log_p(2n)\rfloor .
\]
\pstep Since $u\ge2$ and $2n=16u^2\le 2^{4u}$, we have
\[
 2^n\le \prod_{j=1}^n\frac{n+j}{j}
 =\binom{2n}{n}\le(2n)^m\le 2^{4um}.
\]
Thus $m\ge2u$. Discarding primes at most $b$ leaves at least
$2u-b\ge u$ choices in $(b,16b^{2A}]$.
\pstep Assign the primes in nondecreasing order of degree, breaking ties
arbitrarily. At a pair of degree $b$ fewer than $b^A$ primes have
been used, so one of these choices is free. It is odd and at most
$b^{2A+4}$, giving $C=2A+4$.
\end{proof}

\localterm{def:orbit-attribute}{Type attribute}%
For $\term{def:orbit-node}{O}$ of type $\term{def:orbit-model}{T}$ at level $i$ set
$f(\term{def:orbit-node}{O})=\term{def:orbit-type-prime}{\ell_{i,T}}$ if $\term{def:degree}{\mu}(\term{def:orbit-model}{T})>\lceil\lb \term{def:points}{k}\rceil$ and $f(\term{def:orbit-node}{O})=1$ otherwise.
\localterm{def:orbit-tags}{First tag}%
The first tag records the types of earlier orbits through
\begin{equation}\label{eq:orbit-tags}
 d_1(\term{def:orbit-node}{O})=\lcm_{\term{def:orbit-earlier-relation}{O'\prec O}}\term{def:orbit-attribute}{f(O')},
\end{equation}
with the empty least common multiple equal to $1$.

\localterm{def:orbit-type-range}{First tag bound}%
Round the type bound up to a power of two,
$R_1=2^{\lceil10C\lb \term{def:points}{k}\rceil}$.
\begin{lemma}[Cost of the first tag]\label{lem:orbit-type-cost}
Every simple orbit satisfies $\term{def:orbit-tags}{d_1(O)}\le\term{def:orbit-type-range}{R_1}$.
\end{lemma}
\begin{proof}
\proofid{ps:lem:orbit-type-cost}
\pstep Lemma~\ref{lem:orbit-prereq} places each distinct pair contributing a prime to $\term{def:orbit-tags}{d_1(O)}$ in the schedule of $\term{def:orbit-point}{P_O}$.
\pstep By Lemmas~\ref{lem:orbit-primes}, \ref{lem:orbit-budget} and \ref{lem:orbit-factor-size},
\[
 \log\term{def:orbit-tags}{d_1(O)}
 \le C\sum_{(j,\term{def:orbit-model}{T})}\log\term{def:degree}{\mu}(\term{def:orbit-model}{T})
 \le 5C\log|\term{def:orbit-node}{O}|\le 10C\log \term{def:points}{k} .
\]
\end{proof}

\localterm{def:orbit-order-range}{Order tag bound}%
For the order tags use $R_2=2^{\lceil10\lb \term{def:points}{k}\rceil}$.
\localterm{def:orbit-odd}{Odd part}%
Write $n_{\rm odd}=n/2^{\term{def:dia-valuation}{v_2}(n)}$ for the odd part of $n\ge1$.

\localterm{def:orbit-runs}{Numerical run}%
Index the runs by odd integers $M,H$ with
$1\le M\le \term{def:orbit-type-range}{R_1^8}$ and $1\le H\le \term{def:orbit-order-range}{R_2^8}$.
\localterm{def:orbit-decode}{Decoded model list}%
In the \term{def:orbit-runs}{run} $(\term{def:orbit-runs}{M},\term{def:orbit-runs}{H})$ the list at level $i$ is
\[
 V_i(\term{def:orbit-runs}{M})=\{\term{def:orbit-model}{T}:(i,\term{def:orbit-model}{T})\text{ scheduled},\ \term{def:degree}{\mu}(\term{def:orbit-model}{T})>\lceil\lb \term{def:points}{k}\rceil,\ \term{def:orbit-type-prime}{\ell_{i,T}}\mid \term{def:orbit-runs}{M}\}.
\]
\begin{lemma}[Total degree cost of decoding]\label{lem:orbit-decoding}
For every \term{def:orbit-runs}{run}, $\sum_i\sum_{\term{def:orbit-model}{T}\in\term{def:orbit-decode}{V_i(M)}}\log\term{def:degree}{\mu}(\term{def:orbit-model}{T})\le\log \term{def:orbit-runs}{M}$.
\end{lemma}
\begin{proof}
\proofid{ps:lem:orbit-decoding}
\pstep The distinct primes from Lemma~\ref{lem:orbit-primes} give
\[
 \prod_i\prod_{\term{def:orbit-model}{T}\in \term{def:orbit-decode}{V_i}(\term{def:orbit-runs}{M})}\term{def:degree}{\mu}(\term{def:orbit-model}{T})
 \le\prod_i\prod_{\term{def:orbit-model}{T}\in \term{def:orbit-decode}{V_i}(\term{def:orbit-runs}{M})}\term{def:orbit-type-prime}{\ell_{i,T}}\mid \term{def:orbit-runs}{M} .
\]
\end{proof}

\localterm{def:orbit-samples}{Errors before simple steps}%
Carry out Proposition~\ref{prop:orbit-inverse} with $\term{def:orbit-decode}{V_i(M)}$
and $\term{def:orbit-runs}{H}$ for each run, whether or not the \term{def:orbit-point-order}{point-order condition} holds.
Let $\mathcal G$ collect the words $\term{def:orbit-error}{g_a}=a\term{def:orbit-inverse-words}{I_a}$ for $a\in\term{def:orbit-alphabet}{\mathcal X}$
immediately before each simple step of each run.

\Needspace{7\baselineskip}
\begin{lemma}[Number of errors]\label{lem:orbit-sample-size}
The list $\term{def:orbit-samples}{\mathcal G}$ has polynomial size in $\term{def:points}{k}$.
\end{lemma}
\begin{proof}
\proofid{ps:lem:orbit-sample-size}
\pstep Lemma~\ref{lem:orbit-decoding} gives the list budget $\log \term{def:orbit-runs}{M}\le 8\log\term{def:orbit-type-range}{R_1}=O(\lb \term{def:points}{k})$ for Proposition~\ref{prop:orbit-inverse} independently of the order attributes.
\pstep Counting one error per symbol at each indicated stage gives
\[
 |\term{def:orbit-samples}{\mathcal G}|
 \le (\term{def:orbit-type-range}{R_1} \term{def:orbit-order-range}{R_2})^8\term{def:orbit-series}{q}|\term{def:orbit-alphabet}{\mathcal X}|=\term{def:points}{k}^{O(1)} .
\]
\end{proof}

Taking the orders of all elements of a point group would
discard the information gained by treating earlier levels.
We need only errors from the fixed list
$\term{def:orbit-samples}{\mathcal G}$ whose conjugates generate
a soluble subgroup. The normal closure in \eqref{eq:orbit-h}
tests precisely that condition.

\begin{definition}[Order attribute]\label{def:orbit-order}
For a simple orbit $\term{def:orbit-node}{O}$ let
\begin{equation}\label{eq:orbit-h}
 h(\term{def:orbit-node}{O})=\lcm\left\{\term{def:ord}{\ord}_{\term{def:orbit-point}{P_O}}(g)_{\term{def:orbit-odd}{\rm odd}}:
 g\in\term{def:orbit-samples}{\mathcal G},\
 \langle g|_{\term{def:orbit-point}{P_O}}\rangle^{\term{def:orbit-point}{P_O}}\text{ is soluble}\right\},
\end{equation}
where $\langle g|_{\term{def:orbit-point}{P_O}}\rangle^{\term{def:orbit-point}{P_O}}$ denotes the normal closure
of the image of $g$ in $\term{def:orbit-point}{P_O}$.
\end{definition}

\localterm{def:orbit-order-tag}{Second tag}%
The second tag combines the \term{def:orbit-order}{order attributes} of strict simple
prerequisites,
\[
 d_2(\term{def:orbit-node}{O})=\lcm_{\term{def:orbit-node}{O'}\term{def:orbit-earlier-relation}{\prec} \term{def:orbit-node}{O}}\term{def:orbit-order}{h}(\term{def:orbit-node}{O'}).
\]

Assign each auxiliary test the tags of its associated orbit.
Transitivity of $\term{def:orbit-earlier-relation}{\prec}$ ensures that each tag of a prerequisite
divides the corresponding tag of the node requiring it.

\begin{lemma}[Bound on the order data]\label{lem:orbit-tag-bound}
For every orbit $\term{def:orbit-node}{O}$,
\[
 \lcm\big(\term{def:orbit-order}{h(O)},\term{def:orbit-order-tag}{d_2(O)}\big)
    \mid \term{def:orbit-exponent}{c(P_O)}\le |\term{def:orbit-node}{O}|^5\le \term{def:points}{k}^{10}.
\]
\end{lemma}
\begin{proof}
\proofid{ps:lem:orbit-tag-bound}
\psetup Let $P$ be transitive of degree $r$ and let $M,N\trianglelefteq P$ with $M\le N$ and
$\term{def:orbit-exponent}{N/M}$ soluble. For each term $D$ of the series in
Lemma~\ref{lem:orbit-series} take its image $(D\cap N)M/M$ in $N/M$.
\pstep Bound each section of the induced series in $\term{def:orbit-exponent}{N/M}$ by the
type of $\term{lem:orbit-series}{S_j}$.
\begin{itemize}
\item For nonabelian $S_j$, the image of $D\cap N$ in $S_j^{a_j}$ is normal, hence by Lemma~\ref{lem:residualrounds} a
perfect product of factors with trivial soluble quotient.
\item For $S_j=C_p$, the section has exponent dividing $p$.
\end{itemize}
\pstep Successively powering down the induced series shows that every section exponent $\operatorname{exp}(\term{def:orbit-exponent}{N/M})$ divides the same product of cyclic orders, so taking the least common multiple over $M,N$ and using $\term{def:degree}{\mu}(C_p)=p$ in \eqref{eq:orbit-list} gives
\[
\begin{aligned}
\term{def:orbit-exponent}{c(P)}&\mid\prod_{j:S_j\ \mathrm{cyclic}} |S_j|, \\
\term{def:orbit-exponent}{c}(P)&\le\prod_{j:S_j\ \mathrm{cyclic}} |S_j|\le\prod_j \term{def:degree}{\mu(S_j)}\le
r^5.
\end{aligned}
\]
\pstep The normal closure of $g$ in $\term{def:orbit-point}{P_O}$ is soluble exactly for
$g\in\operatorname{Rad}(\term{def:orbit-point}{P_O})$, so \eqref{eq:orbit-h} gives
$\term{def:orbit-order}{h}(\term{def:orbit-node}{O})\mid\operatorname{exp}(\operatorname{Rad}(\term{def:orbit-point}{P_O}))\mid \term{def:orbit-exponent}{c}(\term{def:orbit-point}{P_O})$.
\pstep By Lemmas~\ref{lem:orbit-prereq} and~\ref{lem:orbit-factor-size} each radical of $\term{def:orbit-point}{P_{O'}}$ for $\term{def:orbit-node}{O'}\term{def:orbit-earlier-relation}{\prec} \term{def:orbit-node}{O}$ lifts to a soluble normal section of $\term{def:orbit-point}{P_O}$, a transitive group of degree $|\term{def:orbit-node}{O}|\le \term{def:points}{k}^2$, so
\[
\begin{aligned}
\term{def:orbit-order}{h}(\term{def:orbit-node}{O'})&\mid\operatorname{exp}(\operatorname{Rad}(\term{def:orbit-point}{P_{O'}}))\mid \term{def:orbit-exponent}{c}(\term{def:orbit-point}{P_O}), \\
\lcm(\term{def:orbit-order}{h}(\term{def:orbit-node}{O}),\term{def:orbit-order-tag}{d_2(O)})&\mid \term{def:orbit-exponent}{c}(\term{def:orbit-point}{P_O})\le |\term{def:orbit-node}{O}|^5\le \term{def:points}{k}^{10}.
\end{aligned}\qedhere
\]
\end{proof}

\begin{lemma}[Inversion on earlier actions]\label{lem:orbit-tag-inverses}
The \term{def:orbit-runs}{run} $(\term{def:orbit-runs}{M},\term{def:orbit-runs}{H})$ \term{def:orbit-inverse}{inverts} the alphabet
simultaneously on the strict simple prerequisites of every orbit
with $\term{def:orbit-tags}{d_1(O)}\mid \term{def:orbit-runs}{M}$ and
$\term{def:orbit-order-tag}{d_2(O)}\mid \term{def:orbit-runs}{H}$.
\end{lemma}
\begin{proof}
\proofid{ps:lem:orbit-tag-inverses}
\psetup Fix a run $(\term{def:orbit-runs}{M},\term{def:orbit-runs}{H})$ and take the union of the strict simple
prerequisites of all $\term{def:orbit-node}{O}$ with $\term{def:orbit-tags}{d_1}(\term{def:orbit-node}{O})\mid \term{def:orbit-runs}{M}$ and $\term{def:orbit-order-tag}{d_2}(\term{def:orbit-node}{O})\mid \term{def:orbit-runs}{H}$. At level $i$ consider a member
$\term{def:orbit-node}{O'}$ with $\term{def:orbit-node}{O'}\term{def:orbit-earlier-relation}{\prec} \term{def:orbit-node}{O}$ for such an $\term{def:orbit-node}{O}$ and write
$\term{def:orbit-error}{g_a}=a\term{def:orbit-inverse-words}{I_a}$ for the current error.
\pstep Transitivity of $\term{def:orbit-earlier-relation}{\prec}$ makes the union closed under
strict simple prerequisites, so we may induct on $i$ with $\term{def:orbit-inverse-words}{I_a}=a^{-1}$ on all earlier members.
\pstep Verify the two input conditions at $\term{def:orbit-node}{O'}$.
\begin{enumerate}
\item If $\term{def:degree}{\mu}(\term{def:orbit-model}{T})>\lceil\lb \term{def:points}{k}\rceil$ then $\term{def:orbit-type-prime}{\ell_{i,T}}=\term{def:orbit-attribute}{f}(\term{def:orbit-node}{O'})\mid \term{def:orbit-tags}{d_1}(\term{def:orbit-node}{O})\mid \term{def:orbit-runs}{M}$, giving $\term{def:orbit-model}{T}\in \term{def:orbit-decode}{V_i}(\term{def:orbit-runs}{M})$.
\item The error $\term{def:orbit-error}{g_a}$ kills the strict simple prerequisites of $\term{def:orbit-node}{O'}$, so
Lemma~\ref{lem:orbit-radical} puts its point image in $\operatorname{Rad}(\term{def:orbit-point}{P_{O'}})$.
\item Since $\term{def:orbit-error}{g_a}\in\term{def:orbit-samples}{\mathcal G}$, we obtain $\term{def:ord}{\ord}_{\term{def:orbit-point}{P_{O'}}}(\term{def:orbit-error}{g_a})_{\term{def:orbit-odd}{\rm odd}}\mid \term{def:orbit-order}{h}(\term{def:orbit-node}{O'})\mid
\term{def:orbit-order-tag}{d_2}(\term{def:orbit-node}{O})\mid \term{def:orbit-runs}{H}$.
\end{enumerate}
\pstep With the list bound of Lemma~\ref{lem:orbit-decoding}, $\term{def:orbit-runs}{H}$ \term{def:orbit-point-order}{meets the point-order condition} and
Proposition~\ref{prop:orbit-inverse} \term{def:orbit-extension}{extends} the \term{def:orbit-inverse}{inverses} through level $i$.
\end{proof}

\subsubsection{Lists for the joint images of pairs}

\begin{definition}[Signed tests]\label{def:orbit-tests}
At a coordinate $\term{def:orbit-coordinate}{\pi}$ of $\term{def:orbit-series}{U_i}$ a signed test is an equality
$\term{def:orbit-coordinate}{\pi}(v)=\term{def:orbit-coordinate}{\pi}(w)$ for fixed signed words $v,w\in \term{def:orbit-series}{U_i}$.
Intermediate words forming $v,w$ may range over $\term{def:orbit-group}{U}$.
All signed lengths in the rest of this subsection are measured in
$\term{def:orbit-alphabet}{\mathcal X}$.
\end{definition}

The map $\term{def:orbit-coordinate}{\pi}$ is defined only on $\term{def:orbit-series}{U_i}$. For instance,
conjugating $v\in \term{def:orbit-series}{U_i}$ by $a\in \term{def:orbit-group}{U}$ gives an admissible test
$\term{def:orbit-coordinate}{\pi}(a^{-1}va)=\term{def:orbit-coordinate}{\pi}(v)$ by normality, even when $\term{def:orbit-coordinate}{\pi}(a)$ is
undefined. We can therefore test motion between coordinates
without evaluating the conjugating letter at a coordinate.

\localterm{def:orbit-joint}{Joint image}%
For two assignments $\rho,\rho'$, possibly equal, the joint image
of $\term{def:orbit-series}{U_i}$ is $(\rho,\rho')(\term{def:orbit-series}{U_i})$.
\localterm{def:orbit-generators}{Joint generating list}%
A joint generating list $Y_i$ consists of polynomially many
signed words in $\term{def:orbit-series}{U_i}$ generating every \term{def:orbit-joint}{joint image}.
Include the empty word if the list would otherwise be empty.

\begin{definition}[List for computing labels]\label{def:orbit-labels}
At a simple level of scale $\term{def:orbit-scale}{g}$ enlarge $\term{def:orbit-generators}{Y_i}$
to $Z_i$ by Lemma~\ref{lem:dict} for the
\term{def:orbit-families}{second family} or by the
\term{def:orbit-enlarge}{alternating enlargement} for the first.
If there is no eligible coordinate, take $Z_i=\term{def:orbit-generators}{Y_i}$.
\end{definition}

\localterm{def:orbit-signature}{Coordinate signature}%
The signature of a coordinate records its model and the
\term{def:model-labels}{canonical labels} of $\term{def:orbit-generators}{Y_i}$ computed from $\term{def:orbit-labels}{Z_i}$.

The two lists serve different purposes. The extra entries in
$\term{def:orbit-labels}{Z_i}$ let us choose a common system of
labels, while the entries in $\term{def:orbit-generators}{Y_i}$
already generate the joint images. Keeping only the latter labels
in a signature saves the cost of recording the enlargement.
We first distinguish the kernels by their signatures and then
impose relations that recover the quotient by their intersection.

\begin{lemma}[Covering lists at a simple level]\label{lem:orbit-cover-cost}
For any \term{def:orbit-generators}{joint generating list} at scale $\term{def:orbit-scale}{g}$, the list $\term{def:orbit-labels}{Z_i}$ is a \term{def:covering-list}{covering list} of total signed length
\[
 \sum_{z\in \term{def:orbit-labels}{Z_i}}(1+|z|)\le \exp(O(\lb \term{def:points}{k}+\term{def:orbit-scale}{g}^2))(1+\max_{y\in \term{def:orbit-generators}{Y_i}}|y|).
\]
\end{lemma}
\begin{proof}
\proofid{ps:lem:orbit-cover-cost}
\psetup Fix $\term{def:models}{C_0}\ge20$ large enough for the uniform polynomial bound $|\term{def:orbit-generators}{Y_i}|\le\term{def:points}{k}^{C_0}$ at all levels.
\pstep Lemma~\ref{lem:orbit-factor} and generation on repeated pairs give $\langle\term{def:orbit-coordinate}{\pi}(\term{def:orbit-generators}{Y_i})\rangle=\term{def:orbit-model}{T}$ at every eligible coordinate, forcing $|Y_i|\ge2$ whenever one exists since $T$ is nonabelian.
\begin{itemize}
\item With no eligible coordinate take $\term{def:model-bound}{Q}=\term{def:points}{k}$, since the covering condition is vacuous.
\item In the second family apply Lemma~\ref{lem:dict} in the order setting with
$\term{def:model-bound}{Q}=\exp(O(\lb \term{def:points}{k}+\term{def:orbit-scale}{g}^2))$ by Lemmas~\ref{lem:orbit-model-count} and~\ref{lem:orbit-model-order} since $\term{def:degree}{\mu}(\term{def:orbit-model}{T})\le2^g$.
\item In the first family apply Lemma~\ref{lem:orbit-triples} to the nontrivial
projection in the natural setting with $\term{def:model-bound}{Q}=\term{def:points}{k}$, each conjugator in $\term{def:orbit-raw}{\mathcal W}$
costing one letter of $\term{def:orbit-alphabet}{\mathcal X}$.
\end{itemize}
\pstep Counting the entries of the enlargement and substituting the words of $\term{def:orbit-generators}{Y_i}$ gives
\[
\begin{aligned}
\log \term{def:model-bound}{Q}&=O(\lb \term{def:points}{k}+\term{def:orbit-scale}{g}^2), \\
\sum_{z\in \term{def:orbit-labels}{Z_i}}(1+|z|)&\le \term{def:model-bound}{Q}^{O(1)}(1+\max_{y\in \term{def:orbit-generators}{Y_i}}|y|).
\end{aligned}
\]
\end{proof}

\begin{lemma}[Signatures and kernels]\label{lem:orbit-kernel-test}
Two eligible coordinates at level $i$ have equal \term{def:orbit-signature}{signatures} exactly when their kernels coincide.
\end{lemma}
\begin{proof}
\proofid{ps:lem:orbit-kernel-test}
\pstep If $\ker\term{def:orbit-coordinate}{\pi}=\ker\term{def:orbit-coordinate}{\pi}'$, the isomorphism $\term{def:orbit-coordinate}{\pi}(w)\mapsto\term{def:orbit-coordinate}{\pi}'(w)$ matches all of $\term{def:orbit-labels}{Z_i}$, so Proposition~\ref{prop:labels} gives identical labels.
\pstep By Lemma~\ref{lem:orbit-factor}, $\term{def:orbit-coordinate}{\pi},\term{def:orbit-coordinate}{\pi}'$ factor through restrictions
of assignments $\term{def:orbit-joint}{\rho},\term{def:orbit-joint}{\rho'}$ respectively, so generation on pairs gives
\[
  \langle(\term{def:orbit-coordinate}{\pi},\term{def:orbit-coordinate}{\pi}')(\term{def:orbit-generators}{Y_i})\rangle=(\term{def:orbit-coordinate}{\pi},\term{def:orbit-coordinate}{\pi}')(\term{def:orbit-series}{U_i})
\]
even when $\term{def:orbit-joint}{\rho}=\term{def:orbit-joint}{\rho'}$.
\pstep Equal signatures identify the labeled maps on $\term{def:orbit-generators}{Y_i}$, so the joint image
in these labels lies in the diagonal of $\term{def:orbit-model}{T}\times \term{def:orbit-model}{T}$,
giving $\ker\term{def:orbit-coordinate}{\pi}=\ker\term{def:orbit-coordinate}{\pi}'$.
\end{proof}

\begin{lemma}[Separating orbit signatures]\label{lem:orbit-hashes}
A polynomial family of linear maps to $O(\lb \term{def:points}{k})$ bits \term{def:signature-family}{separates} every set of at most $2\term{def:points}{k}^2$ distinct \term{def:orbit-signature}{signatures}.
\end{lemma}
\begin{proof}
\proofid{ps:lem:orbit-hashes}
\pstep Index the models by fixed-length binary strings and pad each $\term{def:model-labels}{\lambda(y)}$ to the maximum width in its family.
\begin{itemize}
\item An order label needs $\lceil\lb \term{def:model-bound}{Q}\rceil=O((\lb \term{def:points}{k})^2)$ bits by Lemma~\ref{lem:orbit-cover-cost}.
\item A natural label needs $d^2\le \term{def:points}{k}^2$ permutation matrix entries.
\end{itemize}
\pstep Since $|\term{def:orbit-generators}{Y_i}|=\term{def:points}{k}^{O(1)}$, Lemma~\ref{lem:signature-maps} applies to these strings of polynomial length, with each output bit a balanced parity of depth $O(\lb \term{def:points}{k})$.
\end{proof}

\localterm{def:orbit-factor-position}{Label positions}%
Write the label of $y\in \term{def:orbit-generators}{Y_i}$ as $u_1(y)\cdots u_s(y)$ with identity
padding to a fixed number $s\ge1$ of positions. In the order setting use the
entire label in one position, with at most $\term{def:model-bound}{Q}$ possible values.
In the natural setting the padded three-cycle factorization of
Corollary~\ref{cor:slots} uses at most $\term{def:points}{k}^2$ positions.
\begin{lemma}[Reading one position]\label{lem:orbit-position-read}
Each $\term{def:orbit-factor-position}{u_t(y)}$ is computable from the label of $y$ in depth $O(\log \term{def:model-bound}{Q})$ with $\term{def:model-bound}{Q}^{O(1)}$ possible values.
\end{lemma}
\begin{proof}
\proofid{ps:lem:orbit-position-read}
\pstep In the \term{def:order-model}{order setting} the position is the label itself, one of at most $\term{def:model-bound}{Q}$ indices.
\pstep In the natural setting compare all pairs of images in parallel and compute
\[
 \term{def:alt-rank}{r_i}=1+\sum_{j<i}\mathbf1_{y(j)<y(i)},\qquad
 \term{def:alt-parity}{e_i}=\bigoplus_{j\le i}((j-r_j)\bmod 2).
\]
\pstep Compressing triples of binary summands to two by parallel full adders, adding the last two rows and taking balanced prefix parities each cost depth $O(\lb\term{def:points}{k})$.
\pstep For the fixed position in Corollary~\ref{cor:slots} use the insertion table of Lemma~\ref{lem:alt-reader} on $(d,i,\term{def:alt-rank}{r_i},e_{i-1})$, selecting the prescribed three-cycle or $1$ over all $d\le \term{def:points}{k}$ in depth $O(\lb \term{def:points}{k})$.
\end{proof}

\localterm{def:orbit-cells}{Signature cells}%
Universal hashing \cite{OrbitCW} motivates our use of linear maps
to avoid collisions. Partition the signatures by model, by model
and a linear map value, or by model and one factor
$\term{def:orbit-factor-position}{u_t(y)}$.
Use the linear maps of Lemma~\ref{lem:orbit-hashes}.
\localterm{def:orbit-cell-model}{Cell model}%
For a cell $\term{def:orbit-cells}{c}$ of a \term{def:orbit-cells}{partition} $\term{def:orbit-cells}{\mathcal P}$ let $T_c$ be its model.
\localterm{def:orbit-intersection}{Refinement by a position}%
Refine $\term{def:orbit-cells}{c}$ at position $t$ of $y$ by
$\term{def:orbit-cells}{c}(y,t,u)=\term{def:orbit-cells}{c}\cap\{\term{def:orbit-factor-position}{u_t}(y)=u\}$. For a whole model this is just
the corresponding position cell.

\localterm{def:orbit-cell-map}{Name on a cell}%
A name $E_c(a)\in \term{def:orbit-series}{U_i}$ for a generator $a$ of $\term{def:orbit-cell-model}{T_c}$ has canonical value
\[
 \term{def:orbit-coordinate}{\pi}(E_c(a))=\begin{cases}
 a&\text{if the signature of }\term{def:orbit-coordinate}{\pi}\text{ lies in }\term{def:orbit-cells}{c},\\
 1&\text{otherwise}.
 \end{cases}
\]
Refine only original partition cells, once per position query.
Use the empty word for an empty cell and the same generator names
whenever two descriptions give the same nonempty set of signatures.
In particular a position cell uses the names of the corresponding
refinement of the whole model. Write $E_T$ for a whole model.
Extend the notation to other elements by fixed expressions in the generators.

\begin{lemma}[Naming a generator on a cell]\label{lem:orbit-cell-names}
Each \term{def:orbit-cell-map}{generator name} can be chosen with signed length $\term{def:model-bound}{Q}^{O(1)}$ in $\term{def:orbit-labels}{Z_i}$.
\end{lemma}
\begin{proof}
\proofid{ps:lem:orbit-cell-names}
\pstep By Lemma~\ref{lem:orbit-cover-cost} and Proposition~\ref{prop:labels}, the model and all labels of $\term{def:orbit-generators}{Y_i}$ are readable in depth $O(\log \term{def:model-bound}{Q})$ over tests with operands of length $\term{def:model-bound}{Q}^{O(1)}$.
\pstep Lemma~\ref{lem:orbit-hashes} and Lemma~\ref{lem:orbit-position-read} give the same depth for membership in $\term{def:orbit-cells}{c}$ or $\term{def:orbit-intersection}{c(y,t,u)}$ by parallel comparisons followed by conjunction.
\pstep Corollary~\ref{cor:model-name} with target $a$ on $\term{def:orbit-cell-model}{T_c}$ and identity on all other models gives $\term{def:orbit-cell-map}{E_c}(a)$.
\end{proof}

Use the multiplication table as a presentation in the order setting.
The natural setting needs the following smaller presentation.

\localterm{def:adjacent}{Adjacent generators}%
For the \term{def:orbit-families}{alternating family} we use Bourbaki's
presentation in type $A_{d-1}$ \cite[Proposition~2.1.1]{OrbitBRR}.
We invert the generators in that presentation, taking
$a_i=(i\ i+1)(1\ 2)$ for $1\le i<d$.
\localterm{def:orbit-adjacent-relations}{Adjacent-generator relations}%
Impose the relations
\[
 \term{def:adjacent}{a_1}=1,\qquad (\term{def:adjacent}{a_i} \term{def:adjacent}{a_j^{-1}})^{m_{ij}}=1\quad(i\ne j),\qquad
 m_{ij}=\begin{cases}3&|i-j|=1,\\2&|i-j|>1.\end{cases}
\]
\localterm{def:orbit-adjacent-pair}{Involutions in the extension}%
To the group given by these \term{def:orbit-adjacent-relations}{relations} adjoin $t$ with
$t^2=1$ and $t\term{def:adjacent}{a_i}t=\term{def:adjacent}{a_i^{-1}}$, and put $b_i=\term{def:adjacent}{a_i}t$.

\begin{lemma}[A presentation for alternating models]\label{lem:orbit-presentation}
The \term{def:adjacent}{adjacent generators} with the
\term{def:orbit-adjacent-relations}{specified relations} present
$\term{def:alternating}{\A_d}$.
\end{lemma}
\begin{proof}
\proofid{ps:lem:orbit-presentation}
\psetup For the subgroup $\langle \term{def:orbit-adjacent-pair}{b_1},\ldots,\term{def:orbit-adjacent-pair}{b_{d-2}}\rangle$ in the proposed extension take
candidate right coset representatives $r_d=1$ and $r_j=\term{def:orbit-adjacent-pair}{b_{d-1}}\cdots
\term{def:orbit-adjacent-pair}{b_j}$ for $1\le j<d$.
\pstep The involutive substitution $\term{def:adjacent}{a_i}\mapsto \term{def:adjacent}{a_i^{-1}}$ preserves the
relations since $\term{def:adjacent}{a_i^{-1}}\term{def:adjacent}{a_j}$ is conjugate to $(\term{def:adjacent}{a_i} \term{def:adjacent}{a_j^{-1}})^{-1}$, so adjoining $t$
gives an extension of index two.
\pstep Since $\term{def:orbit-adjacent-pair}{b_1}=t$, the $\term{def:orbit-adjacent-pair}{b_i}$ generate the extension and
satisfy
\[
\begin{aligned}
\term{def:orbit-adjacent-pair}{b_i^2}&=1, \\
(\term{def:orbit-adjacent-pair}{b_i} \term{def:orbit-adjacent-pair}{b_j})^{\term{def:orbit-adjacent-relations}{m_{ij}}}&=(\term{def:adjacent}{a_i} \term{def:adjacent}{a_j^{-1}})^{\term{def:orbit-adjacent-relations}{m_{ij}}}=1\qquad(i\ne j).
\end{aligned}
\]
\pstep Commutation and the braid relation give
\[
r_j \term{def:orbit-adjacent-pair}{b_i}=\begin{cases} \term{def:orbit-adjacent-pair}{b_i} r_j&i<j-1, \\
r_{j-1}&i=j-1, \\
r_{j+1}&i=j, \\
\term{def:orbit-adjacent-pair}{b_{i-1}}r_j&i>j. \end{cases}
\]
\pstep Thus the index is at most $d$ and induction gives $|\langle
\term{def:orbit-adjacent-pair}{b_1},\ldots,\term{def:orbit-adjacent-pair}{b_{d-1}}\rangle|\le d!$, bounding the
original order by $d!/2$.
\pstep Conversely sorting each $\sigma\in\term{def:alternating}{\A_d}$ uses an even number
of adjacent transpositions, at most $\binom d2$, so pairing them via $(i\ i+1)(j\
j+1)=\term{def:adjacent}{a_i} \term{def:adjacent}{a_j^{-1}}$ gives a surjection attaining that order bound.
\end{proof}

Fix an order for each product below.

\localterm{def:orbit-cell-presentation}{Presentation on a cell}%
On each \term{def:orbit-cells}{cell} or \term{def:orbit-intersection}{refinement} $\term{def:orbit-cells}{c}$ impose the relators
of $\term{def:orbit-cell-model}{T_c}$ on the generator names $\term{def:orbit-cell-map}{E_c}(a)$.
\localterm{def:orbit-cell-commutation}{Commutation on disjoint cells}%
For disjoint $\term{def:orbit-cells}{c},d$, including refinements, also impose
$[\term{def:orbit-cell-map}{E_c}(a),E_d(b)]=1$ for every pair of generators of $\term{def:orbit-cell-model}{T_c},T_d$.

\localterm{def:orbit-cell-decomposition}{Decomposition by a partition}%
Each \term{def:orbit-cells}{partition} $\term{def:orbit-cells}{\mathcal P}$ decomposes a generator name
for the whole model $\term{def:orbit-model}{T}$ by the relation
\[
 \term{def:orbit-cell-map}{E_T}(a)=\prod_{\substack{\term{def:orbit-cells}{c}\in\term{def:orbit-cells}{\mathcal P}\\ \term{def:orbit-cell-model}{T_c}=\term{def:orbit-model}{T}}}\term{def:orbit-cell-map}{E_c}(a).
\]
\localterm{def:orbit-position-decomposition}{Decomposition by a position}%
For $y\in \term{def:orbit-generators}{Y_i}$, $1\le t\le s$ and each generator $a$ of $\term{def:orbit-cell-model}{T_c}$ impose
$\term{def:orbit-cell-map}{E_c}(a)=\prod_u E_{\term{def:orbit-intersection}{c(y,t,u)}}(a)$, with $u$ ranging over
the possible letters at position $t$ in $\term{def:orbit-cell-model}{T_c}$.
\localterm{def:orbit-reconstruction}{Reconstruction of a generator}%
Finally reconstruct each $y\in\term{def:orbit-generators}{Y_i}$ for every $\term{def:orbit-cells}{\mathcal P}$
by imposing
\begin{equation}\label{eq:orbit-reconstruction}
 y=\prod_{t=1}^s\ \prod_{\term{def:orbit-cells}{c}\in\term{def:orbit-cells}{\mathcal P}}\ \prod_u \term{def:orbit-cell-map}{E}_{\term{def:orbit-intersection}{c}(y,t,u)}(u),
\end{equation}
using the same range of $u$ in each cell.

\localterm{def:orbit-relations}{Cell relations}%
Call the \term{def:orbit-cell-presentation}{presentation}, \term{def:orbit-cell-commutation}{commutation}, \term{def:orbit-cell-decomposition}{partition},
\term{def:orbit-position-decomposition}{position} and \term{def:orbit-reconstruction}{reconstruction} relations together the
\emph{cell relations}.

\begin{lemma}[Validity of the relations]\label{lem:orbit-cell-valid}
Every \term{def:orbit-relations}{cell relator} belongs to $\term{def:orbit-series}{U_{i+1}}$.
\end{lemma}
\begin{proof}
\proofid{ps:lem:orbit-cell-valid}
\pstep On an eligible projection $\term{def:orbit-coordinate}{\pi}$, the values of $\term{def:orbit-cell-map}{E_c}$ are the identity map of the model on the occupied cell and the trivial map elsewhere, so presentation and commutation relators vanish.
\pstep Each partition and each position refinement of the occupied cell have exactly one part containing the \term{def:orbit-signature}{signature} of $\term{def:orbit-coordinate}{\pi}$, proving both decompositions at $\term{def:orbit-coordinate}{\pi}$.
\pstep In canonical labels the reconstruction evaluates to
\[
 \prod_{t=1}^s\prod_{\term{def:orbit-cells}{c}\in\term{def:orbit-cells}{\mathcal P}}\prod_u\term{def:orbit-coordinate}{\pi}(\term{def:orbit-cell-map}{E}_{\term{def:orbit-intersection}{c}(y,t,u)}(u))
 =\prod_{t=1}^s\term{def:orbit-factor-position}{u_t(y)}=\term{def:orbit-coordinate}{\pi}(y).
\]
\pstep The relators therefore lie in the intersection defining the \term{def:orbit-step}{simple step} $\term{def:orbit-series}{U_{i+1}}$, including the empty intersection $\term{def:orbit-series}{U_i}$.
\end{proof}

\begin{lemma}[Total length of the relations]\label{lem:orbit-cell-cost}
The \term{def:orbit-relations}{cell relators} have total length $\term{def:model-bound}{Q}^{O(1)}$ over $\term{def:orbit-labels}{Z_i}$.
\end{lemma}
\begin{proof}
\proofid{ps:lem:orbit-cell-cost}
\pstep By Lemmas~\ref{lem:orbit-hashes} and \ref{lem:orbit-position-read} each index in a cell or refinement ranges over $\term{def:model-bound}{Q}^{O(1)}$ values, including $|\term{def:orbit-generators}{Y_i}|$ generators and at most $\term{def:points}{k}^2$ positions.
\pstep The \term{def:orbit-cell-presentation}{presentations} and the words for position values have polynomial size in $\term{def:model-bound}{Q}$.
\begin{itemize}
\item The order setting uses at most $\term{def:model-bound}{Q}^2$ multiplication relations and one letter per element.
\item Lemma~\ref{lem:orbit-presentation} uses $O(d^2)$ relations of bounded length, and pairing adjacent transpositions after sorting spells any even permutation in at most $d^2$ letters.
\end{itemize}
\pstep The relations use a bounded number of nested products over these ranges, so substituting the $\term{def:orbit-cell-map}{E_c(a)}$ of Lemma~\ref{lem:orbit-cell-names} still costs $\term{def:model-bound}{Q}^{O(1)}$ in total.
\end{proof}

\localterm{def:orbit-cell-quotient}{Quotient satisfying the cell relations}%
Fix a \term{def:orbit-joint}{joint image} $K$ of $\term{def:orbit-series}{U_i}$. A cell quotient is any
quotient $G$ of $K$ satisfying the \term{def:orbit-relations}{cell relations}.
\localterm{def:orbit-minimal}{Minimal normal subgroups}%
In a nontrivial \term{def:orbit-cell-quotient}{cell quotient} $\term{def:orbit-cell-quotient}{G}$, write $M_0$ for the
unique minimal normal subgroup when it exists. Otherwise choose
two distinct minimal normal subgroups $M_1,M_2$.
\localterm{def:orbit-cell-subgroup}{Subgroup of a cell}%
For $\term{def:orbit-cells}{c}\in\term{def:orbit-cells}{\mathcal P}$ let
\[
 B_c=\langle \term{def:orbit-cell-map}{E}_{\term{def:orbit-intersection}{c}(y,t,u)}(\term{def:orbit-cell-model}{T_c}):y\in \term{def:orbit-generators}{Y_i},\ 1\le t\le s,\
                 u\text{ a possible letter}\rangle\le \term{def:orbit-cell-quotient}{G}.
\]

\begin{lemma}[Completeness on a pair]\label{lem:orbit-complete}
For each \term{def:orbit-joint}{joint image} $\term{def:orbit-cell-quotient}{K}$ of $\term{def:orbit-series}{U_i}$, the images
of the \term{def:orbit-relations}{cell relators} normally generate
the intersection of the kernels of all epimorphisms from $\term{def:orbit-cell-quotient}{K}$
onto models eligible at level $i$.
\end{lemma}
\begin{proof}
\proofid{ps:lem:orbit-complete}
\psetup Fix a joint image $\term{def:orbit-cell-quotient}{K}$ and let $N$ be the normal closure
of the cell relators in $\term{def:orbit-cell-quotient}{K}$. Call a product of eligible models, including the empty product,
an allowed product. Suppose some quotient of $\term{def:orbit-cell-quotient}{K}/N$ is not an allowed product
and take such a quotient $\term{def:orbit-cell-quotient}{G}$ of least order.
\pstep Two distinct minimal normal subgroups would give a subdirect embedding $\term{def:orbit-cell-quotient}{G}\hookrightarrow \term{def:orbit-cell-quotient}{G}/\term{def:orbit-minimal}{M_1}\times \term{def:orbit-cell-quotient}{G}/\term{def:orbit-minimal}{M_2}$ into allowed products, so one projection per kernel gives an allowed product by the argument of Lemma~\ref{lem:residualproduct}.
\pstep Thus $\term{def:orbit-minimal}{M_0}$ is unique and $\term{def:orbit-cell-quotient}{G}/\term{def:orbit-minimal}{M_0}$ is an allowed product of some $a\ge0$ factors.
\pstep The presentations induce homomorphisms $\term{def:orbit-cell-map}{E_c}:\term{def:orbit-cell-model}{T_c}\to \term{def:orbit-cell-quotient}{G}$, and commuting images on disjoint cells extend the decomposition identities from generators to all elements.
\pstep For every partition $\term{def:orbit-cells}{\mathcal P}$, the position relations put each $\term{def:orbit-cell-map}{E_c}(\term{def:orbit-cell-model}{T_c})$ in $\term{def:orbit-cell-subgroup}{B_c}$ and \eqref{eq:orbit-reconstruction} puts every generator from $\term{def:orbit-generators}{Y_i}$ in the product of the mutually commuting $\term{def:orbit-cell-subgroup}{B_c}$, whence
\[
\begin{aligned}
{}[\term{def:orbit-cell-subgroup}{B_c},\term{def:orbit-cell-subgroup}{B}_{\term{def:orbit-cells}{c}'}]&=1\quad(\term{def:orbit-cells}{c}\ne \term{def:orbit-cells}{c}'),\qquad
\term{def:orbit-cell-quotient}{G}=\prod_{\term{def:orbit-cells}{c}\in\term{def:orbit-cells}{\mathcal P}} \term{def:orbit-cell-subgroup}{B_c}, \\
\term{def:orbit-cell-map}{E_c}(\term{def:orbit-cell-model}{T_c})&\le \term{def:orbit-cell-subgroup}{B_c}\trianglelefteq \term{def:orbit-cell-quotient}{G}.
\end{aligned}
\]
\pstep If $\term{def:orbit-cell-map}{E_c}=1$, each refinement image lies in and centralizes the product of the other images at its position, hence is abelian and trivial by perfectness of $\term{def:orbit-cell-model}{T_c}$, giving $\term{def:orbit-cell-subgroup}{B_c}=1$.
\pstep Determine how many cells can contribute using the type of $\term{def:orbit-minimal}{M_0}$.
\begin{itemize}
\item For nonabelian $\term{def:orbit-minimal}{M_0}$, two nontrivial $\term{def:orbit-cell-subgroup}{B_c},\term{def:orbit-cell-subgroup}{B}_{\term{def:orbit-cells}{c}'}$ would both contain $\term{def:orbit-minimal}{M_0}$, forcing $[\term{def:orbit-minimal}{M_0},\term{def:orbit-minimal}{M_0}]\le[\term{def:orbit-cell-subgroup}{B_c},\term{def:orbit-cell-subgroup}{B}_{\term{def:orbit-cells}{c}'}]=1$.
\item For abelian $\term{def:orbit-minimal}{M_0}$, the $a$ factor maps of $\term{def:orbit-cell-quotient}{G}/\term{def:orbit-minimal}{M_0}$ pull back to eligible maps on $\term{def:orbit-series}{U_i}$ with distinct signatures by Lemma~\ref{lem:orbit-kernel-test}, so use a \term{def:signature-family}{separating map} from Lemma~\ref{lem:orbit-hashes} since $2^a\le|\term{def:orbit-cell-quotient}{G}/\term{def:orbit-minimal}{M_0}|\le(\term{def:points}{k}!)^2\le2^{2\term{def:points}{k}^2}$.
\end{itemize}
\pstep In either case choose the following $\term{def:orbit-cells}{\mathcal P}$ so that every refinement map in \eqref{eq:orbit-reconstruction} is trivial or equals its parent map.
\begin{itemize}
\item For nonabelian $\term{def:orbit-minimal}{M_0}$ take the model partition, since exactly one cell survives in each partition and the partition relations identify the surviving map in every position partition with the unique surviving $\term{def:orbit-cell-map}{E_T}$.
\item For abelian $\term{def:orbit-minimal}{M_0}$ partition by model and separating map value, since any refinement missing the factor signatures maps into $\term{def:orbit-minimal}{M_0}$ and hence trivially by perfectness, leaving at most one refinement per cell and position to equal $\term{def:orbit-cell-map}{E_c}$ by the position relation.
\end{itemize}
\pstep In either partition \eqref{eq:orbit-reconstruction} gives $\term{def:orbit-generators}{Y_i}\subseteq\prod_c
\term{def:orbit-cell-map}{E_c}(\term{def:orbit-cell-model}{T_c})$, so the commuting images generate $\term{def:orbit-cell-quotient}{G}$ and
form a direct product by $\term{def:orbit-cell-map}{E_c}(\term{def:orbit-cell-model}{T_c})\cap\prod_{\term{def:orbit-cells}{c}'\ne \term{def:orbit-cells}{c}} \term{def:orbit-cell-map}{E}_{\term{def:orbit-cells}{c}'}(\term{def:orbit-cell-model}{T}_{\term{def:orbit-cells}{c}'})\le
Z(\term{def:orbit-cell-map}{E_c}(\term{def:orbit-cell-model}{T_c}))=1$, contradicting the choice of $\term{def:orbit-cell-quotient}{G}$.
\pstep Every eligible projection of $\term{def:orbit-cell-quotient}{K}$ kills $N$ by pullback and Lemma~\ref{lem:orbit-cell-valid}, while the projections of the allowed product $\term{def:orbit-cell-quotient}{K}/N$ have trivial common kernel, giving $N=\bigcap_{\term{def:orbit-coordinate}{\pi}\text{ eligible}}\ker\term{def:orbit-coordinate}{\pi}$.
\end{proof}

\begin{lemma}[Simultaneous compression on pairs]\label{lem:orbit-joint-compression}
Given a \term{def:orbit-generators}{joint generating list} $\term{def:orbit-generators}{Y_i}$
and $r_1,\ldots,r_f\in \term{def:orbit-series}{U_i}$, at most $8\term{def:points}{k}^2(2\term{def:points}{k}^2+1)(4\term{def:points}{k}^2+1)$
ordered subproducts of the $r_j$, each conjugated by a polynomial-length
word in $\term{def:orbit-generators}{Y_i}$, generate the normal closure of the $r_j$ in every joint image.
\end{lemma}
\begin{proof}
\proofid{ps:lem:orbit-joint-compression}
\psetup If there are no assignments or $f=0$, the empty subproduct suffices. Otherwise count all ordered pairs of distinct padded assignments and all diagonal pairs.
\pstep For the $N$ ordered pairs $(\term{def:orbit-joint}{\rho},\term{def:orbit-joint}{\rho'})$ of assignments padded to $\term{def:points}{k}$ points,
each \term{def:orbit-joint}{joint image} $\term{def:orbit-joint}{K}$ satisfies
\[
 1\le N\le(\term{def:points}{k}!)^4\le2^{4\term{def:points}{k}^2},\qquad |\term{def:orbit-joint}{K}|\le(\term{def:points}{k}!)^2\le2^{2\term{def:points}{k}^2},
 \qquad \term{def:orbit-joint}{K}=\langle(\term{def:orbit-joint}{\rho},\term{def:orbit-joint}{\rho'})(\term{def:orbit-generators}{Y_i})\rangle .
\]
\pstep Since $\lceil\lb N\rceil\le4\term{def:points}{k}^2$ and $|\term{def:orbit-generators}{Y_i}|=\term{def:points}{k}^{O(1)}$, Lemma~\ref{lem:pair-compression} gives one list for all pairs with at most $8\term{def:points}{k}^2(2\term{def:points}{k}^2+1)(4\term{def:points}{k}^2+1)$ trials and $|\term{def:pair-trial}{P}|_{\term{def:orbit-generators}{Y_i}}\le \term{def:points}{k}^{O(1)}$ independently of the relator lengths.
\end{proof}
\begin{lemma}[Short lists at every level]\label{lem:orbit-short-lists}
There are \term{def:orbit-generators}{joint generating lists} $\term{def:orbit-generators}{Y_i}$ of maximum word length $\exp(O((\lb \term{def:points}{k})^2))$ throughout the \term{def:orbit-series}{series}.
\end{lemma}
\begin{proof}
\proofid{ps:lem:orbit-short-lists}
\psetup Start with $\term{def:orbit-generators}{Y_0}=(x,y)$ and put $n_i=1+\max_{y\in
\term{def:orbit-generators}{Y_i}}|y|$ for each successive generating list. At each simple step
write $\term{def:orbit-scale}{g}$ for its scale and $\term{def:model-bound}{Q}$ for the model bound used at that step.
\pstep The images of $\term{def:orbit-generators}{Y_0}$ generate every joint image of $\term{def:orbit-group}{U}$ by the definition of the simultaneous group.
\pstep \textup{Lemma~\ref{lem:orbit-quotient-schedule}} identifies the next joint image with the result of the scheduled step on $\term{def:orbit-joint}{K}$.
\begin{itemize}
\item At a derived step the pairwise commutators of $\term{def:orbit-generators}{Y_i}$ normally generate $K'$ since killing them makes the generating images commute.
\item At a simple step Lemmas~\ref{lem:orbit-cell-valid} and \ref{lem:orbit-complete} give normal generators in $\term{def:orbit-series}{U_{i+1}}$ of total length $\term{def:model-bound}{Q}^{O(1)}$ over $\term{def:orbit-labels}{Z_i}$ by Lemma~\ref{lem:orbit-cell-cost}.
\end{itemize}
\pstep Lemma~\ref{lem:orbit-joint-compression} gives at most $8\term{def:points}{k}^2(2\term{def:points}{k}^2+1)(4\term{def:points}{k}^2+1)$ words in $\term{def:orbit-generators}{Y_{i+1}}\subseteq \term{def:orbit-series}{U_{i+1}}$ by normality, each costing at most the total relator length plus $\term{def:points}{k}^{O(1)}n_i$ in $\term{def:orbit-alphabet}{\mathcal X}$.
\pstep Using Lemma~\ref{lem:orbit-cover-cost} and summing the bounds for successive lists $\term{def:orbit-generators}{Y_i}$ over $\term{def:orbit-series}{q}=O(\lb
\term{def:points}{k})$ steps by \eqref{eq:orbit-calendar} gives
\[
\begin{aligned}
\log(n_{i+1}/n_i)&\le\begin{cases}O(\lb \term{def:points}{k}+\term{def:orbit-scale}{g}^2)&\text{simple step}, \\
O(\lb \term{def:points}{k})&\text{derived step},\end{cases} \\
\max_i\log n_i&=O((\lb \term{def:points}{k})^2).
\end{aligned}
\]
\end{proof}

Fix the lists of Lemma~\ref{lem:orbit-short-lists} for the rest of the construction.

\begin{lemma}[Conditional names at a simple step]\label{lem:orbit-conditional-name}
At a simple level $j$, a fixed value per model conditioned by a
bounded fan-in test of depth $O((\lb \term{def:points}{k})^2)$ on
\term{def:orbit-tests}{signed tests} of length $\exp(O((\lb \term{def:points}{k})^2))$
has a \term{def:model-name}{name} in $\term{def:orbit-series}{U_j}$ of length $\exp(O((\lb \term{def:points}{k})^2))$, trivial when false.
\end{lemma}
\begin{proof}
\proofid{ps:lem:orbit-conditional-name}
\psetup With no eligible coordinate take the empty name. Otherwise write $a$ for the test depth and $t$ for the maximum of $1$,
the signed operand lengths and the lengths of the words in $\term{def:orbit-labels}{Z_j}$.
\pstep Lemmas~\ref{lem:orbit-short-lists} and \ref{lem:orbit-cover-cost}
give $t=\exp(O((\lb \term{def:points}{k})^2))$ for the \term{def:covering-list}{covering list}
$\term{def:orbit-labels}{Z_j}$ since $\term{def:orbit-scale}{g}=O(\lb \term{def:points}{k})$.
\pstep Corollary~\ref{cor:model-name}, treating the operands in $\term{def:orbit-series}{U_j}$ as extra
letters before substitution, gives a \term{def:model-name}{name} in $\term{def:orbit-series}{U_j}$ of length
\[
 t\,\term{def:model-bound}{Q}^{O(1)}2^{O(a)}
 =\exp(O((\lb \term{def:points}{k})^2)).\qedhere
\]
\end{proof}
\subsubsection{Correcting an inner action}

\localterm{def:orbit-constant}{Constants at a simple level}%
At a simple level $i$ of scale $\term{def:orbit-scale}{g}$, a constant on $\term{def:orbit-model}{T}$ is a word
with one prescribed value in the canonical labels of all coordinates
of type $\term{def:orbit-model}{T}$ and value $1$ at every other model.
\localterm{def:orbit-correction}{Inner-action correction}%
A correction for $w$ is a signed word $c_i(w)\in \term{def:orbit-series}{U_i}$ with zero
signed count of each symbol such that for every eligible
\term{def:orbit-coordinate}{coordinate} $\term{def:orbit-coordinate}{\pi}$ in canonical labels,
\[
 \term{def:orbit-coordinate}{\pi}\circ\term{def:conjugation}{\Ad_w}=\term{def:conjugation}{\Ad_z}\circ\term{def:orbit-coordinate}{\pi}
 \quad\text{on }\term{def:orbit-series}{U_i}\quad\Longrightarrow\quad \term{def:orbit-coordinate}{\pi}(c_i(w))=z^{-1}.
\]

\begin{lemma}[Removing an inner action]\label{lem:orbit-correction}
Every \term{def:word}{signed word} $w$ in $\term{def:orbit-alphabet}{\mathcal X}$ has an
\term{def:orbit-correction}{inner-action correction} of length at most
\[
 \exp(O(\lb \term{def:points}{k}+\term{def:orbit-scale}{g}^2))\bigl(1+\max_{z\in \term{def:orbit-labels}{Z_i}}|z|+|w|\bigr).
\]
\end{lemma}

\begin{proof}
\proofid{ps:lem:orbit-correction}
\psetup Fix $w$ and, for each eligible $\term{def:orbit-coordinate}{\pi}$ satisfying
$\term{def:orbit-coordinate}{\pi}\circ\term{def:conjugation}{\Ad_w}=\term{def:conjugation}{\Ad_z}\circ\term{def:orbit-coordinate}{\pi}$ on $\term{def:orbit-series}{U_i}$, write $z$ for the conjugating element. For each model
$\term{def:orbit-model}{T}$, when a probe is written as $a=\term{def:commutator}{[u,v]}$, denote the names of its operands by $b_u,b_v$ and put
$\term{def:orbit-constant}{d_a}=\term{def:commutator}{[b_u,b_v]}$.
\pstep For each eligible model $\term{def:orbit-model}{T}$ construct two lists in $\term{def:orbit-series}{U_i}$ for the reader of \eqref{eq:reader}, taking $\term{def:orbit-correction}{c_i}(w)=1$ if there are no coordinates.
\begin{enumerate}
\item Write $a=\term{def:commutator}{[u,v]}$ for $a\in\term{def:orbit-probes}{\DD}$ by Lemma~\ref{lem:orbit-models} and \term{def:model-name}{name} the operands
by Corollary~\ref{cor:model-name}.
\item The commutator $\term{def:orbit-constant}{d_a}$ has zero signed counts, and its conjugate
$w \term{def:orbit-constant}{d_a} w^{-1}$ for the second list still lies in $\term{def:orbit-series}{U_i}$ by normality.
\end{enumerate}
\pstep Check the lists at each prescribed $\term{def:orbit-coordinate}{\pi}$.
\begin{itemize}
\item For type $\term{def:orbit-model}{T}$, we have $\term{def:orbit-coordinate}{\pi}(\term{def:orbit-constant}{d_a})=a$ and $\term{def:orbit-coordinate}{\pi}(w \term{def:orbit-constant}{d_a} w^{-1})=z a z^{-1}$.
\item For any other type both values are $1$ since $\term{def:orbit-coordinate}{\pi}\circ\term{def:conjugation}{\Ad_w}$ retains the type of
$\term{def:orbit-coordinate}{\pi}$.
\end{itemize}
\pstep At each prescribed coordinate the reader $\term{def:reader}{\Phi_T}$ yields $z$ for its own type and $1$ for other types, so the product of the inverse outputs has zero signed counts and satisfies
\[
\begin{aligned}
 \term{def:orbit-coordinate}{\pi}(\term{def:orbit-correction}{c_i(w)})&=z^{-1}, \\
 |\term{def:orbit-correction}{c_i}(w)|&\le\sum_T|\term{def:reader}{\Phi_T}|\big(2|w|+\max_{a\in\term{def:orbit-probes}{\DD_T}}|\term{def:orbit-constant}{d_a}|\big).
\end{aligned}
\]
\pstep By Lemmas~\ref{lem:orbit-model-count} and~\ref{lem:orbit-models} the reader lengths and model count are polynomial, and Corollary~\ref{cor:model-name} bounds each $|\term{def:orbit-constant}{d_a}|$ by $\term{def:model-bound}{Q}^{O(1)}(1+\max_{z\in\term{def:orbit-labels}{Z_i}}|z|)$ with $\log \term{def:model-bound}{Q}=O(\lb \term{def:points}{k}+\term{def:orbit-scale}{g}^2)$.
\end{proof}

\subsubsection{Reading an orbit and its strict prerequisites}

\localterm{def:orbit-index}{Canonical point index}%
For a coordinate $\term{def:orbit-coordinate}{\pi}$ of $\term{def:orbit-node}{O}$, order the distinct signatures of
$\term{def:orbit-coordinate}{\pi}\circ\term{def:conjugation}{\Ad_w}$ lexicographically for the \term{def:orbit-transports}{transports}
$w$ of Lemma~\ref{lem:orbit-walk}, including $1$.
The index of a point is the position of its signature in this order.

\begin{lemma}[Reading the action in canonical labels]\label{lem:orbit-edge-read}
For $\term{def:word}{|v|}\le\exp(O((\lb \term{def:points}{k})^2))$, the action of $\term{def:word}{v}$ on \term{def:orbit-index}{point indices} and \term{def:orbit-probes}{probes} is readable from one coordinate in depth $O((\lb \term{def:points}{k})^2)$ over \term{def:orbit-tests}{signed tests} of length $\exp(O((\lb \term{def:points}{k})^2))$.
\end{lemma}
\begin{proof}
\proofid{ps:lem:orbit-edge-read}
\psetup Write $\term{def:orbit-frame}{\lambda_u}:\term{def:orbit-series}{U_i}\to\term{def:orbit-model}{T}$ for the canonical frame at the point $u$ reached by a transport $w$ from $\term{def:orbit-coordinate}{\pi}$.
\pstep By Lemmas~\ref{lem:orbit-walk} and \ref{lem:orbit-kernel-test}, the distinct signatures at $w$ correspond bijectively to the points of $\term{def:orbit-node}{O}$.
\pstep Apply Proposition~\ref{prop:labels} to each entire transported list, including all extra entries, so that
\[
 \term{def:orbit-coordinate}{\pi}(w\term{def:orbit-labels}{Z_i}w^{-1})=(\term{def:orbit-coordinate}{\pi}\circ\term{def:conjugation}{\Ad_w})(\term{def:orbit-labels}{Z_i}),
 \qquad (\term{def:orbit-coordinate}{\pi}\circ\term{def:conjugation}{\Ad_w})\circ\term{def:conjugation}{\Ad_v}=\term{def:orbit-coordinate}{\pi}\circ\term{def:conjugation}{\Ad}_{wv}.
\]
\pstep Matching the signature at $wv$ to the ordered signatures at $w$ gives the destination $\term{def:orbit-index}{u^v}$ of each $u$, including the original point at $w=1$.
\pstep For $a\in\term{def:orbit-probes}{\DD}$ take the common model constant $z_a\in \term{def:orbit-series}{U_i}$ from Corollary~\ref{cor:model-name}, so $\term{def:orbit-frame}{\lambda_{u^v}}(z_a)=a$ at every destination of that model and reading $(wv)z_a(wv)^{-1}$ as an extra letter in the source labeling from $w\term{def:orbit-labels}{Z_i}w^{-1}$ gives
\[
 \term{def:orbit-probes}{a}\longmapsto
 \term{def:orbit-frame}{\lambda_u}(vz_av^{-1})=(\term{def:orbit-frame}{\lambda_u}\circ\term{def:conjugation}{\Ad_v})(z_a).
\]
\pstep The two frames at $u^v$ have the same kernel, so the change of labels is an automorphism of $\term{def:orbit-model}{T}$ and permutes the invariant set $\term{def:orbit-probes}{\DD}$.
\pstep By Lemmas~\ref{lem:orbit-short-lists} and \ref{lem:orbit-cover-cost}, the transported operands have length $\exp(O((\lb\term{def:points}{k})^2))$, and parallel comparisons and rank counts on polynomially many strings add depth $O(\lb \term{def:points}{k})$ to the label circuits.
\end{proof}

\localterm{def:orbit-soluble-closure}{Normal closure in a point group}%
For $\term{def:orbit-samples}{g}\in\term{def:orbit-samples}{\mathcal G}$ put $D=\langle \term{def:orbit-samples}{g}|_{\term{def:orbit-point}{P_O}}\rangle^{\term{def:orbit-point}{P_O}}$,
the normal closure of its image in the \term{def:orbit-point}{point group}.

\begin{lemma}[Reading the order attribute]\label{lem:orbit-order}
The attribute $\term{def:orbit-order}{h(O)}$ can be read from one
coordinate using \term{def:orbit-tests}{signed tests} of length
$\exp(O((\lb \term{def:points}{k})^2))$ and bounded fan-in depth $O((\lb \term{def:points}{k})^2)$.
\end{lemma}
\begin{proof}
\proofid{ps:lem:orbit-order}
\psetup If there are no such orbits the claim is vacuous.
For $\term{def:orbit-samples}{g}\in\term{def:orbit-samples}{\mathcal G}$ write $\term{def:orbit-soluble-closure}{D}$
for its normal closure in $\term{def:orbit-point}{P_O}=\langle x,y\rangle$ and $l_u$ for the cycle length of $u\in \term{def:orbit-node}{O}$
under $\term{def:orbit-samples}{g}$. Put $a=\lceil5\lb(\term{def:points}{k}^2)\rceil$.
\pstep Use only the tables of $(x,y)$ arising on orbits $\term{def:orbit-node}{O}$ of the given
assignments, so Lemmas~\ref{lem:orbit-factor} and~\ref{lem:orbit-factor-size}
give
\[
  1\le N\le \term{def:points}{k}^2((\term{def:points}{k}^2)!)^2,\qquad
  |\term{def:orbit-point}{P_O}|\le \term{def:points}{k}!\le 2^{2\term{def:points}{k}^2}.
\]
\pstep For each $\term{def:orbit-samples}{g}\in\term{def:orbit-samples}{\mathcal G}$,
Lemma~\ref{lem:pair-compression} with generators $(x,y)$ and sole relator
$\term{def:orbit-samples}{g}$ gives one polynomial-size list generating $\term{def:orbit-soluble-closure}{D}$ on all $N$ tables,
keeping $\term{def:orbit-samples}{g}$ as a word in $\term{def:orbit-alphabet}{\mathcal X}$ since the
table determines the action of every symbol.
\pstep If $\term{def:orbit-soluble-closure}{D}$ is soluble, its image on each of its orbits of size $r$ has only elementary abelian nontrivial sections in the series of Lemma~\ref{lem:orbit-series}, and their number $m$ satisfies
\[
 2^m\le\prod_j\term{def:degree}{\mu(S_j)}\le r^5\le
 |\term{def:orbit-node}{O}|^5\le k^{10}\le2^a
 \qquad\text{by Lemma~\ref{lem:orbit-factor-size}}.
\]
\pstep Each \term{def:derived-subgroup}{derived step} kills one abelian section,
so all orbit images and hence $\term{def:orbit-soluble-closure}{D}$ vanish after $a$ steps,
while conversely $\term{def:orbit-soluble-closure}{D}^{(a)}=1$ implies solubility.
\pstep Fix the words for these $a$ \term{def:derived-subgroup}{derived steps} before reading any coordinate.
\begin{enumerate}
\item At each step reapply Lemma~\ref{lem:pair-compression} to the current list
and its pairwise commutators, which normally generate the derived subgroup
since the quotient makes the generators commute.
\item Each step multiplies the maximum length plus one by $\term{def:points}{k}^{O(1)}$, so the final words have length $(1+|\term{def:orbit-samples}{g}|)\term{def:points}{k}^{O(a+1)}=\exp(O((\lb \term{def:points}{k})^2))$ by Proposition~\ref{prop:orbit-inverse}.
\item Retain $\term{def:orbit-samples}{g}$ precisely when all final words act trivially on all points,
equivalently $\term{def:orbit-soluble-closure}{D}^{(a)}=1$.
\end{enumerate}
\pstep For each retained $\term{def:orbit-samples}{g}$ use Lemma~\ref{lem:orbit-edge-read} to read point returns and odd prime powers by
\[
\begin{aligned}
l_u&=\min\{s\in[1,\term{def:points}{k}^2]:u^{\term{def:orbit-samples}{g}^s}=u\}, \\
p^b\mid\term{def:ord}{\ord}_{\term{def:orbit-point}{P_O}}(\term{def:orbit-samples}{g})&\Longleftrightarrow \exists u\in \term{def:orbit-node}{O}:\
p^b\mid l_u.
\end{aligned}
\]
\pstep By Lemmas~\ref{lem:orbit-sample-size} and~\ref{lem:orbit-tag-bound}, parallel comparison of the union of these patterns with odd candidates up to $\term{def:points}{k}^{10}$ recovers $\term{def:orbit-order}{h(O)}$ in depth $O(\lb \term{def:points}{k})$ after one parallel application of Lemma~\ref{lem:orbit-edge-read}.
\end{proof}

\localterm{def:orbit-witness-test}{Witness test}%
At a simple level $j$ a witness test checks equality to a given
model or divisibility of the \term{def:orbit-order}{order attribute} $h$ by a given
prime power.
\localterm{def:orbit-witness-detection}{Detection in the point action}%
A word $v\in \term{def:orbit-series}{U_j}$ detects the \term{def:orbit-witness-test}{test} if for every later orbit $\term{def:orbit-node}{O}$,
\begin{equation}\label{eq:orbit-witness}
 v|_{\term{def:orbit-point}{P_O}}\ne1
 \quad\Longleftrightarrow\quad
 \text{some $O'\prec O$ at level $j$ passes the test}.
\end{equation}
\localterm{def:orbit-witness-prescription}{Witness prescription}%
Prescribe a fixed entry per model on the matching level-$j$
projections and identity elsewhere at that level.
Call $\term{def:orbit-node}{O}$ free of witnesses if no $\term{def:orbit-node}{O'}\term{def:orbit-earlier-relation}{\prec} \term{def:orbit-node}{O}$ at level $j$
\term{def:orbit-witness-test}{passes} the test.

\localterm{def:orbit-residual}{Third tag}%
For a \term{def:orbit-runs}{run} $(\term{def:orbit-runs}{M},\term{def:orbit-runs}{H})$ with final words $\term{def:orbit-inverse-words}{I_a}$, set
\begin{equation}\label{eq:orbit-residual}
 d_3(\term{def:orbit-node}{O};\term{def:orbit-runs}{M},\term{def:orbit-runs}{H})=\lcm_{a\in\term{def:orbit-alphabet}{\mathcal X}}\term{def:ord}{\ord}_{\term{def:orbit-point}{P_O}}(a\term{def:orbit-inverse-words}{I_a})_{\term{def:orbit-odd}{\rm odd}}.
\end{equation}
Represent a value above $\term{def:points}{k}^{10}$ by a failure bit.

\begin{definition}[Common record]\label{def:orbit-record}
All points of $\term{def:orbit-node}{O}$ share a record consisting of its level, model,
size, ordered signatures, attributes $\term{def:orbit-attribute}{f},\term{def:orbit-order}{h}$, tags $\term{def:orbit-tags}{d_1},\term{def:orbit-order-tag}{d_2}$, the
point and $\term{def:orbit-probes}{\DD}$ tables of $\term{def:orbit-alphabet}{\mathcal X}$, and the \term{def:orbit-residual}{third tag}
or failure bit for every run.
\end{definition}

\localterm{def:orbit-local-record}{Record at a point}%
At a point append its \term{def:orbit-index}{canonical index} to the \term{def:orbit-record}{common record}.

For example, two points exchanged by a letter have the same
table for that letter. Their indices select different rows.
A later request can thus specify one point by its row number
while using the same condition on the rest of the record
throughout the orbit.

\begin{lemma}[Reading the record]\label{lem:orbit-record}
The \term{def:orbit-local-record}{record at a point} can be read
in depth $O((\lb \term{def:points}{k})^2)$ over \term{def:orbit-tests}{signed tests} of
length $\exp(O((\lb \term{def:points}{k})^2))$.
\end{lemma}

\begin{proof}
\proofid{ps:lem:orbit-record}
\psetup Run the \term{def:orbit-witness-test}{witness tests} at earlier simple levels $j<i$ in parallel. With no such level, $\term{def:orbit-tags}{d_1}=\term{def:orbit-order-tag}{d_2}=1$. For one such test,
write $P$ for any point group $\term{def:orbit-point}{P_{O''}}$ of a later witness-free orbit $\term{def:orbit-node}{O''}$ and $w$ for a word realizing a prescription at level $j$.
For the detector prescribe $1\ne \term{def:orbit-witness-prescription}{z_T}\in \term{def:orbit-model}{T}$ on matches of type $\term{def:orbit-model}{T}$ and $1$ elsewhere.
\pstep By Lemma~\ref{lem:orbit-edge-read}, transport $\term{def:orbit-labels}{Z_i}$ using the \term{def:orbit-index}{canonical point indices} for the
signatures and point and probe tables, substituting even a long word $w$ directly to
read $w \term{def:orbit-labels}{Z_i} w^{-1}$.
\pstep Read $\term{def:orbit-attribute}{f(O)}$ from the model and level and $\term{def:orbit-order}{h(O)}$ by
Lemma~\ref{lem:orbit-order}, giving every \term{def:orbit-witness-test}{witness test}
depth $O((\lb \term{def:points}{k})^2)$.
\pstep Lemma~\ref{lem:orbit-conditional-name} gives a word
in $\term{def:orbit-series}{U_j}$ for any \term{def:orbit-witness-prescription}{witness
prescription}, with length $\exp(O((\lb \term{def:points}{k})^2))$.
\pstep By Lemmas~\ref{lem:orbit-prereq} and~\ref{lem:orbit-quotient-schedule} every eligible projection of $\term{def:orbit-series}{U_j}|_P$ pulls back to a nonmatching prerequisite, so $w|_P\in \term{def:orbit-series}{U_{j+1}}|_P$ simultaneously for all such $P$.
\pstep For $j<l<\term{def:orbit-series}{q}$ induct on $l$ to lift every \term{def:orbit-witness-prescription}{prescription} from $\term{def:orbit-series}{U_l}|_P$ into $\term{def:orbit-series}{U_{l+1}}|_P$ on all witness-free actions while keeping its values at level $j$.
\begin{itemize}
\item At a derived step choose $z=\term{def:commutator}{[u,v]}$ by Theorem~\ref{ext:ore}, taking $u=v=1$ for $z=1$, and
commute the two lifted prescriptions to reach $[\term{def:orbit-series}{U_l},\term{def:orbit-series}{U_l}]|_P=\term{def:orbit-series}{U_{l+1}}|_P$.
\item At a simple step let $\bar\pi$ be any eligible projection of $\term{def:orbit-series}{U_l}|_P$
in labels making its pullback $\term{def:orbit-coordinate}{\pi}$ canonical, and put $z=\bar\pi(w|_P)$,
so $\term{def:orbit-coordinate}{\pi}\circ\term{def:conjugation}{\Ad_w}=\term{def:conjugation}{\Ad_z}\circ\term{def:orbit-coordinate}{\pi}$ on $\term{def:orbit-series}{U_l}$ and the same correction from
Lemma~\ref{lem:orbit-correction} works for every $P$ by
\[
 \begin{aligned}
 \bar\pi\big((w \term{def:orbit-correction}{c_l}(w))|_P\big)&=z\,\term{def:orbit-coordinate}{\pi}(\term{def:orbit-correction}{c_l}(w))=1
       \quad\text{for every such }\bar\pi,\\
 (w \term{def:orbit-correction}{c_l}(w))|_P&\in \term{def:orbit-series}{U_{l+1}}|_P,\qquad \term{def:orbit-correction}{c_l}(w)\in \term{def:orbit-series}{U_l}\le \term{def:orbit-series}{U_{j+1}}.
 \end{aligned}
\]
\end{itemize}
\pstep For the prescribed values $\term{def:orbit-witness-prescription}{z_T}$ and $1$, Lemma~\ref{lem:orbit-end} and
factorization of each matching coordinate $\term{def:orbit-coordinate}{\pi}$ through $\term{def:orbit-point}{P_O}$ give a \term{def:orbit-witness-detection}{detector}
$\term{def:orbit-witness-detection}{v}\in \term{def:orbit-series}{U_j}$ satisfying \eqref{eq:orbit-witness}
since
\[
\begin{aligned}
\text{no match}&\Longrightarrow v|_{\term{def:orbit-point}{P_O}}\in \term{def:orbit-series}{U_q}|_{\term{def:orbit-point}{P_O}}=1, \\
\text{match at }\term{def:orbit-node}{O'}\term{def:orbit-earlier-relation}{\prec} \term{def:orbit-node}{O}&\Longrightarrow \term{def:orbit-coordinate}{\pi}(v)=\term{def:orbit-witness-prescription}{z_T}\ne1
  \Longrightarrow v|_{\term{def:orbit-point}{P_O}}\ne1.
\end{aligned}
\]
\pstep With $n=\exp(O((\lb \term{def:points}{k})^2))$ bounding initial names and all $1+\max_{z\in \term{def:orbit-labels}{Z_l}}|z|$, the maximum $L_l$ of $n$ and the current lift lengths satisfies
\[
 L_{l+1}\le
 \begin{cases}
  4L_l &\text{at a derived step},\\
  L_l\exp(O(\lb \term{def:points}{k}+\term{def:orbit-scale}{g^2})) &\text{at a simple step},
 \end{cases}
\]
so \eqref{eq:orbit-calendar} gives $L_q=\exp(O((\lb \term{def:points}{k})^2))$.
\pstep Recover the three tags from prime-power patterns on $\term{def:orbit-point}{P_O}$.
\begin{itemize}
\item Use the \term{def:orbit-witness-detection}{detectors} at each $j<i$
to test $\term{def:orbit-type-prime}{\ell_{j,T}}\mid \term{def:orbit-tags}{d_1}(\term{def:orbit-node}{O})$ for the types assigned primes there.
\item Use the \term{def:orbit-witness-detection}{detectors} for $\term{def:orbit-order}{h(O')}$ to read the prime powers dividing $\term{def:orbit-order-tag}{d_2}(\term{def:orbit-node}{O})$.
\item For $\term{def:orbit-residual}{d_3}$ apply the point-return tests of
Lemma~\ref{lem:orbit-order} to every final error of each of the at most
$\term{def:orbit-type-range}{R_1^8}\term{def:orbit-order-range}{R_2^8}$ runs, omitting the solubility filter.
\end{itemize}
\pstep Compare in parallel with squarefree products of assigned primes up to $\term{def:orbit-type-range}{R_1}$ for $\term{def:orbit-tags}{d_1}$ and with odd integers up to $\term{def:points}{k}^{10}$ for $\term{def:orbit-order-tag}{d_2},\term{def:orbit-residual}{d_3}$, taking all odd prime powers above $\term{def:points}{k}^2$ as absent from point orders by Lemma~\ref{lem:orbit-factor-size} and reporting failure if no third-tag candidate matches.
\pstep Witness words, $\term{def:orbit-samples}{\mathcal G}$ entries and the final errors in
\eqref{eq:orbit-residual} all have length $\exp(O((\lb \term{def:points}{k})^2))$
by the witness bound above and Proposition~\ref{prop:orbit-inverse}, and each path uses $O(1)$ labelings with parallel comparisons,
ranks and selection by Proposition~\ref{prop:labels}, so the total depth is $O(\log
\term{def:model-bound}{Q}+\lb \term{def:points}{k})=O((\lb \term{def:points}{k})^2)$ and temporary order tables can be discarded after extracting
labels, point permutations and $\term{def:orbit-probes}{\DD}$ actions of $\term{def:orbit-alphabet}{\mathcal X}$.
\end{proof}

\localterm{def:orbit-select}{Selection from a record}%
At level $i$ a selection uses disjoint conditions on the \term{def:orbit-local-record}{point record}
to choose among polynomially many fixed entries per model.
The conditions have bounded fan-in and depth $O((\lb \term{def:points}{k})^2)$.
If none holds, the value is $1$.

The full depth bound here is needed only for the initial spellings.
Once the \term{def:orbit-record}{record} bits are supplied separately, comparison with any
polynomial table of keys or indices has depth $O(\lb \term{def:points}{k})$.

\Needspace{12\baselineskip}
\subsection{Routing the tests and obtaining a common return}\label{sec:orbit-routing}

A numerical test tells us which child should handle an orbit.
To combine the answers we also need the two branches to behave
differently under the same word. In Lemma~\ref{lem:orbit-cycles}
we choose words $\term{def:orbit-cycle-candidate}{K}$ that can exhibit a $\term{def:orbit-cycle-candidate}{p}$-cycle on one branch
and have point order prime to $\term{def:orbit-cycle-candidate}{p}$ on the other.

For example, suppose $\term{def:orbit-cycle-candidate}{K}$ acts
as $(a\,b)$ on one orbit and $(1\,2\,3)$ on another.
Take $p=3$. The words $K$ and $K^3$ have the same effect on
$a,b$, but on the three-cycle $K$ advances one step and $K^3$
fixes every point. We will use this difference to control the
two answers separately. Lemma~\ref{lem:orbit-return} gives a
common return time for all the points of the selected cycle.

\begin{symbols}
\sym{def:points}{k}{upper bound on the assignment degree}
\sym{def:orbit-branches}{S}{branch on which no threshold divides the tag}
\sym{def:orbit-branches}{R}{branch on which some threshold divides the tag}
\sym{def:orbit-keys}{i}{level in a node key}
\sym{def:orbit-model}{T}{simple model}
\sym{def:orbit-node}{O}{simple orbit}
\sym{def:orbit-point}{P_O}{point group}
\sym{def:orbit-series}{q}{number of scheduled steps}
\sym{def:orbit-alphabet}{\mathcal X}{enlarged alphabet}
\sym{def:orbit-probes}{\DD}{probe list}
\sym{def:orbit-singleton}{I_u(z)}{singleton at $u$}
\sym{def:orbit-attribute}{f(O)}{type attribute}
\sym{def:orbit-order}{h(O)}{order attribute}
\sym{def:orbit-tags}{d_1}{type tag}
\sym{def:orbit-order-tag}{d_2}{order tag}
\sym{def:orbit-residual}{d_3}{tag for remaining point orders}
\sym{def:orbit-runs}{M}{odd multiple of the first tags}
\sym{def:orbit-runs}{H}{odd multiple of the second tags}
\sym{def:orbit-last-multiple}{J}{odd multiple of the third tags}
\sym{def:orbit-two-part}{E}{power for the two-parts of point orders}
\sym{def:orbit-earlier}{\mathcal E}{actions kept throughout a third tree}
\sym{def:orbit-inverse-words}{I_a}{inverse word fixed at the tree entrance}
\sym{def:orbit-error}{g_a}{error on the remaining actions}
\sym{def:orbit-solution}{b}{reference word in a solution}
\sym{def:orbit-variant}{a}{variant of the reference}
\sym{def:orbit-witness-pair}{P_j}{variant supplied by the extra call at level $j$}
\sym{def:orbit-witness-pair}{Q_j}{reference supplied by that call}
\sym{def:orbit-cycle-candidate}{K}{word used to select a cycle}
\sym{def:orbit-cycle-candidate}{p}{prime cycle length}
\sym{def:orbit-reference-block}{C}{block of child words and spacers}
\sym{def:orbit-companion}{C^*}{companion acting as the inverse of $C$}
\sym{def:orbit-return-reference}{B}{reference for a simultaneous return}
\end{symbols}

\begin{definition}[Branches of a period test]\label{def:orbit-branches}
For a \term{def:tree}{period test} on a tag $d$, write $R$ for the
$\term{def:tree}{T}$ branch of Section~\ref{sec:period-method}, where
$p^a\mid d$ for some tested prime power $p^a$.
On the $\term{def:tree}{S}$ branch, $p^a\nmid d$ for every tested power.
\end{definition}

With the single threshold $3^2$, the tags $45$ and $15$
go to $\term{def:orbit-branches}{R}$ and $\term{def:orbit-branches}{S}$, respectively. The prime in the eventual
cycle need not equal the prime in this test. In the first two
trees we use cycles of length $2$ for every threshold.

We apply Theorem~\ref{th:tree} three times. A leaf of the first
tree supplies a multiple $M$ of the type tags $d_1$ on the
surviving nodes. A leaf of the second supplies a multiple $H$
of the order tags $d_2$. Together they determine the inverses
$I_a$ on the strict simple prerequisites. Only now can we form
the errors $aI_a$ and test the odd parts of their point orders
using $d_3$ from \eqref{eq:orbit-residual}.

\begin{center}
\refstepcounter{table}\label{tab:orbit-search}
\textbf{Table~\thetable.} The three trees and their cycle tests\\[5pt]
\small\renewcommand{\arraystretch}{1.14}
\begin{tabular*}{\linewidth}{@{\extracolsep{\fill}}llllc@{}}
\toprule
Tag & At a leaf & Source of $K$ at a split & Cycle length on $R$ & Return power\\
\midrule
Types & $\term{def:orbit-tags}{d_1}\mid M$ & Extra calls & $2$ & $d\le k^4$\\
Orders & $\term{def:orbit-order-tag}{d_2}\mid H$ & Extra calls & $2$ & $d\le k^4$\\
Remaining orders & $\term{def:orbit-residual}{d_3}\mid J$ & Powers of $aI_a$ & Tested prime $p$ & $d\le k^{10}$\\
\bottomrule
\end{tabular*}
\end{center}
The last column of Table~\ref{tab:orbit-search} bounds a power
$B^d$ of the return reference that fixes the selected cycle
pointwise. The exponent may depend on the cycle. It must work
at all its points, even when the prime $p$ is large.

\subsubsection{Families and requests}\label{subsec:orbit-requests}

\localterm{def:orbit-keys}{Node key}%
A simple node $\term{def:orbit-node}{O}$ at level $i$ of type $\term{def:orbit-model}{T}$ has key
$(i,\term{def:orbit-model}{T},\term{def:orbit-order}{h}(\term{def:orbit-node}{O}),\term{def:orbit-tags}{d_1}(\term{def:orbit-node}{O}),\term{def:orbit-order-tag}{d_2}(\term{def:orbit-node}{O}))$.
For an auxiliary test append its own level to the key of its associated orbit.
\localterm{def:orbit-grouped}{Grouped node}%
Group all tests with the same \term{def:orbit-keys}{key} into one node.
Order the grouped nodes by the transitive closure of the union
of the actual prerequisite edges, with a prerequisite below its dependent.
An auxiliary node inherits the two tags of its associated orbit.

\begin{lemma}[Number of keys]\label{lem:orbit-key-count}
The number of \term{def:orbit-keys}{keys} is polynomial in $\term{def:points}{k}$.
\end{lemma}
\begin{proof}
\proofid{ps:lem:orbit-key-count}
\pstep There are $\term{def:orbit-series}{q}=O(\lb \term{def:points}{k})$ levels, including the possible auxiliary levels, and polynomially many models by Lemma~\ref{lem:orbit-model-count}.
\pstep Lemmas~\ref{lem:orbit-type-cost} and \ref{lem:orbit-tag-bound} bound the number of triples $(\term{def:orbit-order}{h},\term{def:orbit-tags}{d_1},\term{def:orbit-order-tag}{d_2})$ by $\term{def:points}{k}^{10}\term{def:orbit-type-range}{R_1} \term{def:orbit-order-range}{R_2}=\term{def:points}{k}^{O(1)}$.
\end{proof}

\begin{lemma}[Divisibility along grouped paths]\label{lem:orbit-key-order}
For \term{def:orbit-grouped}{groups} $\term{def:orbit-grouped}{D}'<\term{def:orbit-grouped}{D}$ and $r\in\{1,2\}$,
\[
 \lcm(\term{def:orbit-branches}{d_r}(\term{def:orbit-grouped}{D}'),b_r(\term{def:orbit-grouped}{D}'))\mid \term{def:orbit-branches}{d_r}(\term{def:orbit-grouped}{D}),
\]
where $(b_1,b_2)=(\term{def:orbit-attribute}{f},\term{def:orbit-order}{h})$ on simple nodes and $(1,1)$ on auxiliary nodes.
\end{lemma}
\begin{proof}
\proofid{ps:lem:orbit-key-order}
\pstep If a direct edge ends at a simple node $\term{def:orbit-node}{O'}$, then $\term{def:orbit-node}{O'}$ and its strict simple prerequisites are strict prerequisites of the upper node's associated orbit even when the upper test is auxiliary, so their type and order attributes divide $\term{def:orbit-tags}{d_1}$ and $\term{def:orbit-order-tag}{d_2}$ respectively.
\pstep A direct edge ending at an auxiliary test preserves the associated orbit and hence both $\term{def:orbit-keys}{d_1,d_2}$.
\pstep Each edge decreases the level and the divisibilities depend only on the endpoint keys, so transitivity gives the claim along any grouped path $\term{def:orbit-grouped}{D'<D}$.
\end{proof}

\localterm{def:orbit-closed}{Closed family}%
A family of \term{def:orbit-grouped}{grouped nodes} is closed if it contains every
prerequisite of each of its members.

\begin{definition}[Variant\defcompare{BKSS}{}]\label{def:orbit-variant}
For a positive reference $b$ on $\term{def:orbit-alphabet}{\mathcal X}$, a variant is a
positive word $a$ satisfying
\[
 |a|_z=|b|_z\quad(z\in\term{def:orbit-alphabet}{\mathcal X}),\qquad
 \text{binary expansion of }a\ne\text{binary expansion of }b.
\]
\end{definition}

Equal multiplicities guarantee equal length after expansion.
Distinct words on a larger alphabet can still coincide after
expansion. For example, if two symbols expand to $x$ and $xx$,
both orders of the symbols give $xxx$.

\begin{definition}[Solution of a closed family]\label{def:orbit-solution}
For a \term{def:orbit-closed}{closed family} choose a positive reference $b$
and a \term{def:orbit-variant}{variant} $\term{def:orbit-variant}{a_r}$ for each request $r$,
allowing repetitions. Require
$\term{def:orbit-variant}{a_r} b^{-1}\in\ker\term{def:test-pass}{\psi}$ for every auxiliary or nonmaximal simple
\term{def:test-pass}{test} $\term{def:test-pass}{\psi}$. On each constituent orbit $\term{def:orbit-node}{O}$ of a
maximal simple node the image of $\term{def:orbit-variant}{a_r}b^{-1}$ must equal the requested
element of $\term{def:orbit-product}{N_O}$ in \term{def:orbit-index}{canonical labels}.
\end{definition}

All the requests share $\term{def:orbit-solution}{b}$. We can therefore replace a
copy of $\term{def:orbit-solution}{b}$ by the appropriate $\term{def:orbit-variant}{a_r}$ at a fixed position.
The inverse in $\term{def:orbit-variant}{a_r}\term{def:orbit-solution}{b}^{-1}$ is used to compare the two group
values. The word written at that position is positive.

\localterm{def:orbit-variants}{Requested variants}%
The fixed request list includes identity everywhere.
The other requests range over a model $\term{def:orbit-model}{T}$,
an index $1\le u\le \term{def:points}{k}^2$, a \term{def:orbit-record}{record bit} (including the constant
true bit) and an entry $z$ of $\term{def:orbit-probes}{\DD}$ or of one of the offered
subgroups in Lemma~\ref{lem:orbit-models}. Request $\term{def:orbit-singleton}{I_u}(z)$ if
the model matches, $u$ exists and the bit is true, and $1$ otherwise.
\begin{lemma}[Restricting a request to keys]\label{lem:orbit-key-control}
Any \term{def:orbit-solution}{solution} supports the \term{def:orbit-variants}{requests} restricted to any set of maximal simple keys at polynomial cost.
\end{lemma}
\begin{proof}
\proofid{ps:lem:orbit-key-control}
\psetup Let $\mathcal K$ be the chosen set of \term{def:orbit-keys}{keys}, and let $\kappa(\term{def:orbit-node}{O})$ be the key of $\term{def:orbit-node}{O}$.
\pstep A \term{def:orbit-record}{record} contains at most $\term{def:points}{k}^2$ signatures of polynomial width by Lemma~\ref{lem:orbit-hashes}, polynomially many runs and tables on $\term{def:orbit-node}{O}$ and $\term{def:orbit-probes}{\DD}$ of polynomial size by Lemmas~\ref{lem:orbit-factor-size} and~\ref{lem:orbit-models}.
\pstep Lemmas~\ref{lem:orbit-key-count} and \ref{lem:orbit-models} give polynomial ranges for the model and probe, hence only $\term{def:points}{k}^{O(1)}$ requests over all bits and $\term{def:orbit-index}{u}\le \term{def:points}{k}^2$.
\pstep The test
\[
 \mathbf1_{\term{def:orbit-keys}{\kappa(O)}\in\mathcal K}
 =\bigvee_{\eta\in\mathcal K}\bigwedge_j \mathbf1_{\term{def:orbit-keys}{\kappa}(\term{def:orbit-node}{O})_j=\eta_j}
\]
on the bits indexed by $j$ has depth $O(\lb \term{def:points}{k})$ by balanced conjunction and disjunction.
\pstep Gating the requested $\term{def:orbit-variants}{I_u(z)}$ by this bit gives a polynomial list of \term{def:orbit-controls}{controls} to which Lemma~\ref{lem:orbit-controls} applies.

\end{proof}

\begin{lemma}[Concatenating passing pairs]\label{lem:orbit-test-products}
For any \term{def:test-pass}{test} $\term{def:test-pass}{\chi}$, equality modulo $\ker\term{def:test-pass}{\chi}$ on $\term{def:orbit-group}{U}$ is a congruence.
\end{lemma}
\begin{proof}
\proofid{ps:lem:orbit-test-products}
\pstep By Lemma~\ref{lem:orbit-test-normal}, $K=\ker\term{def:test-pass}{\chi}$ is normal in $\term{def:orbit-group}{U}$, so $ab^{-1}\in K\iff aK=bK\iff b^{-1}a\in K$.
\pstep Equality in $\term{def:orbit-group}{U}/K$ is preserved by multiplication on either side, including insertion of a common spacer.
\end{proof}

\subsubsection{Ordinary and extra calls}

When a maximal auxiliary node is set aside, a simple node
below it can become maximal. This is why we determine which
nodes to split only after removing the auxiliary nodes.
The ordinary calls below keep the prerequisites in both children
so that either answer still passes their tests.

\begin{definition}[Active nodes]\label{def:orbit-active}
At a split of a family $\mathcal F$, let $B$ be the set of maximal
auxiliary nodes to be removed. The active nodes are
$\{v\in\max(\mathcal F\setminus B):v\text{ is simple}\}$.
Keep all prerequisites and restore $B$ after the split.
\end{definition}

\localterm{def:orbit-ordinary}{Ordinary calls}%
In the ordinary calls send each \term{def:orbit-active}{active node} to the child
specified by its current tag. Send every other node to both children
and prescribe identity there, including at newly maximal simple nodes.
\begin{lemma}[Differences from ordinary children]\label{lem:orbit-child-image}
For every \term{def:orbit-active}{active orbit} $\term{def:orbit-node}{O}$, either \term{def:orbit-ordinary}{ordinary child} gives differences in $\term{def:orbit-product}{N_O}$ on $\term{def:orbit-action}{A_O}$.
\end{lemma}
\begin{proof}
\proofid{ps:lem:orbit-child-image}
\pstep Each child deletes only maximal nodes after removal of $\term{def:orbit-active}{B}$, so both families are \term{def:orbit-closed}{closed} and contain all strict prerequisites of $\term{def:orbit-node}{O}$.
\pstep Lemma~\ref{lem:orbit-key-control} prescribes identity at newly maximal simple nodes, and Lemma~\ref{lem:orbit-test-products} preserves membership in $\ker\term{def:test-pass}{\chi}$ for each shared test $\term{def:test-pass}{\chi}$.
\pstep At the level $i$ of $\term{def:orbit-node}{O}$, Lemma~\ref{lem:orbit-descent} now places the difference in $F_i=\term{def:orbit-product}{N_O}$ even in the child omitting $\term{def:orbit-node}{O}$.
\end{proof}

If one child receives all active nodes, use its solution on the whole
remaining family before restoring $\term{def:orbit-active}{B}$. When no node is active, use either child.

In tree $r=1,2$, call an actual strict simple prerequisite of an active
$\term{def:orbit-branches}{R}$ orbit a \emph{witness} if its attribute $b_r$ from
Lemma~\ref{lem:orbit-key-order} is divisible by a tested prime power.

\begin{lemma}[Locating a witness]\label{lem:orbit-witness-exists}
In the first two trees every active $\term{def:orbit-branches}{R}$ orbit has a witness outside the strict prerequisites of all active $\term{def:orbit-branches}{S}$ nodes.
\end{lemma}
\begin{proof}
\proofid{ps:lem:orbit-witness-exists}
\pstep A tested $p^a\mid\term{def:orbit-branches}{d_r(O)}=\lcm_{\term{def:orbit-node}{O}^\prime\term{def:orbit-earlier-relation}{\prec} \term{def:orbit-node}{O}}b_r(\term{def:orbit-node}{O}^\prime)$ divides at least one term $b_r(\term{def:orbit-node}{O}^\prime)$ by the maximum formula for $p$-adic valuations.
\pstep If the group of $\term{def:orbit-node}{O}^\prime$ lay below an active $\term{def:orbit-branches}{S}$ node $D$, Lemma~\ref{lem:orbit-key-order} would imply $p^a\mid\term{def:orbit-branches}{d_r(D)}$, contradicting its branch.
\end{proof}

\localterm{def:orbit-extra}{Extra calls}%
For each level $j$ containing a witness, designate every grouped
key at level $j$ containing an actual witness. At the $\term{def:orbit-branches}{S}$ successor
use the downward closure of these keys and the strict prerequisites
of the active $\term{def:orbit-branches}{S}$ nodes. For each model $\term{def:orbit-model}{T}$ fix the involution
$z_T$ with polynomial-size automorphism orbit from
\term{def:orbit-data}{its probe data} in Lemma~\ref{lem:orbit-models}.

\localterm{def:orbit-witness-pair}{Witness pair}%
In the level-$j$ \term{def:orbit-extra}{extra call} take a variant $P_j$ and reference
$Q_j$ with $P_jQ_j^{-1}$ equal to $\term{def:orbit-singleton}{I_1}(\term{def:orbit-extra}{z_T})$ on every constituent
of each designated key of type $\term{def:orbit-model}{T}$ and passing every other included test.

\begin{lemma}[Separation by the extra calls]\label{lem:orbit-witness-pair}
Solutions of the \term{def:orbit-extra}{extra calls} supply \term{def:orbit-witness-pair}{witness pairs} satisfying
\[
 \term{def:orbit-node}{O}\text{ lies on }\term{def:orbit-branches}{R}\quad\Longleftrightarrow\quad
 \exists j:\ (\term{def:orbit-witness-pair}{P_j} \term{def:orbit-witness-pair}{Q_j^{-1}})|_{\term{def:orbit-point}{P_O}}\ne1
\]
for every active orbit in either of the first two trees.
\end{lemma}
\begin{proof}
\proofid{ps:lem:orbit-witness-pair}
\pstep By Lemma~\ref{lem:orbit-witness-exists} no designated witness lies below an active $\term{def:orbit-branches}{S}$ node, and strict level decrease prevents comparability among the level-$\term{def:orbit-series}{j}$ witnesses.
\pstep The designated keys are therefore maximal in the extra call, so spell each $\term{def:orbit-extra}{z_T}$ in the \term{def:orbit-probes}{probes} by Lemma~\ref{lem:orbit-models} and use Lemma~\ref{lem:orbit-controls} to give $\term{def:orbit-variants}{I_1(z_T)}$ on just those keys with a single reference power.
\pstep On $\term{def:orbit-branches}{S}$ the difference passes all strict prerequisites, so Lemma~\ref{lem:orbit-descent} gives an image in $\term{def:orbit-product}{N_O}$ and hence the identity on $\term{def:orbit-point}{P_O}$.
\pstep On $\term{def:orbit-branches}{R}$ choose an actual witness $\term{def:orbit-node}{O}^\prime$ by Lemma~\ref{lem:orbit-witness-exists}, so the difference at its level projects to a singleton involution in the quotient $A_{\term{def:orbit-node}{O}^\prime}$ of $\term{def:orbit-point}{P_O}$ by Lemma~\ref{lem:orbit-prereq}.
\end{proof}

\localterm{def:orbit-trace-node}{Nodes along a call path}%
Along a path of \term{def:orbit-ordinary}{ordinary} or \term{def:orbit-extra}{extra calls} write $i(D)$
for the level of a node $D$ and $d(D)$ for its tag in the current tree.

\begin{lemma}[Tracing a surviving node]\label{lem:orbit-trace}
In either of the first two \term{def:period-tree}{period trees},
every surviving tag has a path with at most
$\term{def:orbit-series}{q}$ \term{def:exception}{exceptions} through
the \term{def:orbit-ordinary}{ordinary} and
\term{def:orbit-extra}{extra calls}.
\end{lemma}
\begin{proof}
\proofid{ps:lem:orbit-trace}
\psetup Fix a surviving node and write $\term{def:orbit-trace-node}{D}$ for the node currently being traced.
\pstep Trace $\term{def:orbit-trace-node}{D}$ backwards through each call.
\begin{itemize}
\item In an ordinary call follow $\term{def:orbit-trace-node}{D}$ itself when $\term{def:orbit-trace-node}{d(D)}$ selects the branch.
\item Otherwise $\term{def:orbit-trace-node}{D}$ was nonmaximal in the parent since every maximal auxiliary node was removed and every maximal simple node followed its tag, so trace to a higher parent node even if that node was removed.
\item In an extra call trace to a higher \term{def:orbit-active}{active} $\term{def:orbit-branches}{S}$ node for its strict prerequisites or to a higher active $\term{def:orbit-branches}{R}$ node through a designated witness, including when $\term{def:orbit-trace-node}{D}$ is the witness key itself.
\end{itemize}
\pstep By Lemma~\ref{lem:orbit-key-order}, each forward change $\term{def:orbit-trace-node}{D}\to \term{def:orbit-trace-node}{D'}$ gives $i(\term{def:orbit-trace-node}{D'})<\term{def:orbit-trace-node}{i(D)}$ and $d(\term{def:orbit-trace-node}{D'})\mid
\term{def:orbit-trace-node}{d(D)}$, allowing at most $\term{def:orbit-series}{q}$ exceptions in
Theorem~\ref{th:tree}.
\end{proof}

\begin{lemma}[Multiples from the first two trees]\label{lem:orbit-two-leaves}
At every second-tree leaf some \term{def:orbit-runs}{run} $(\term{def:orbit-runs}{M},\term{def:orbit-runs}{H})$ satisfies $\term{def:orbit-tags}{d_1}\mid \term{def:orbit-runs}{M}$ and $\term{def:orbit-order-tag}{d_2}\mid \term{def:orbit-runs}{H}$ simultaneously at all surviving nodes.
\end{lemma}
\begin{proof}
\proofid{ps:lem:orbit-two-leaves}
\pstep Use Theorem~\ref{th:tree} with $\term{def:orbit-series}{q}$ exceptions and bounds $\term{def:orbit-type-range}{R_1},\term{def:orbit-order-range}{R_2}$ at the first root and each first-tree leaf respectively, admissible by Lemmas~\ref{lem:orbit-type-cost} and \ref{lem:orbit-tag-bound}.
\pstep By Lemma~\ref{lem:orbit-trace} each surviving tag divides the corresponding leaf multiple, and oddness gives
\[
 \term{def:orbit-tags}{d_1}\mid \term{def:orbit-runs}{M}\le \term{def:orbit-type-range}{R_1^8},\qquad \term{def:orbit-order-tag}{d_2}\mid \term{def:orbit-runs}{H}\le \term{def:orbit-order-range}{R_2^8}
\]
for their \term{def:orbit-odd}{odd parts}.
\pstep Every second-tree family is a subset of its parent, preserving $\term{def:orbit-tags}{d_1}\mid \term{def:orbit-runs}{M}$ at the second leaf.
\end{proof}

\subsubsection{Inverses kept throughout the third tree}

\localterm{def:orbit-earlier}{Fixed earlier actions}%
At the entrance to each third tree fix the \term{def:orbit-inverse}{inverses} $\term{def:orbit-inverse-words}{I_a}$ of
Lemma~\ref{lem:orbit-tag-inverses} using the multiples $\term{def:orbit-runs}{M},\term{def:orbit-runs}{H}$ obtained
in Lemma~\ref{lem:orbit-two-leaves}. For each node present at the entrance,
take the actual strict simple prerequisites of its associated orbit,
even when the node is auxiliary and that orbit is absent as a simple node.
Keep the union $\mathcal E$ of these actions fixed throughout the tree.
\begin{lemma}[Size of the third tag]\label{lem:orbit-third-cost}
For every current orbit, including the orbits of auxiliary tests, $\term{def:orbit-residual}{d_3(O;M,H)}\mid \term{def:orbit-exponent}{c}(\term{def:orbit-point}{P_O})\le \term{def:orbit-order-range}{R_2}$.
\end{lemma}
\begin{proof}
\proofid{ps:lem:orbit-third-cost}
\pstep Lemmas~\ref{lem:orbit-two-leaves} and \ref{lem:orbit-tag-inverses} give $a\term{def:orbit-inverse-words}{I_a}=1$ on every action in $\term{def:orbit-earlier}{\mathcal E}$, since the auxiliary keys retain the tags of the associated orbit.
\pstep Lemma~\ref{lem:orbit-radical} puts the image of each $\term{def:orbit-error}{g_a}=a\term{def:orbit-inverse-words}{I_a}$ in the soluble radical of $\term{def:orbit-point}{P_O}$.
\pstep By the definition of $\term{def:orbit-exponent}{c(P_O)}$ the least common multiple in \eqref{eq:orbit-residual} divides $\term{def:orbit-exponent}{c}(\term{def:orbit-point}{P_O})$, bounded by $\term{def:points}{k}^{10}$ by Lemma~\ref{lem:orbit-tag-bound}.
\end{proof}

Refine each key by the third tag of its associated orbit, keeping
$\term{def:orbit-runs}{M},\term{def:orbit-runs}{H}$ fixed. Take the transitive closure of the actual edges between
the refined groups and use only ordinary calls in the third tree.

\begin{lemma}[Returning to the original keys]\label{lem:orbit-refinement}
A \term{def:orbit-solution}{solution} on the refined family gives a solution on the original family at polynomial cost.
\end{lemma}
\begin{proof}
\proofid{ps:lem:orbit-refinement}
\pstep Forgetting the last field maps every refined edge to an old edge, so the full preimage of the \term{def:orbit-closed}{closed family} $\term{def:orbit-closed}{\mathcal F}$ is closed.
\pstep By Lemma~\ref{lem:orbit-third-cost} each key splits into at most $\term{def:orbit-order-range}{R_2}$ keys, distinguished by the \term{def:orbit-record}{record} for the fixed run.
\pstep Every refinement of an old maximal node remains maximal, so Lemma~\ref{lem:orbit-key-control} keeps the requests there and imposes $1$ at each newly maximal simple node $\term{def:orbit-grouped}{D}$.
\end{proof}

\localterm{def:orbit-last-multiple}{Last multiple}%
At a third-tree leaf let $J\le \term{def:orbit-order-range}{R_2^8}$ be the \term{def:orbit-odd}{odd part}
of the multiple from Theorem~\ref{th:tree}.
\begin{lemma}[Inverses at the last leaf]\label{lem:orbit-leaf-inverses}
At any third-tree leaf there are positive \term{def:orbit-inverse}{inverses} of length $\exp(O((\lb \term{def:points}{k})^2))$ on all surviving actions, including those of auxiliary tests.
\end{lemma}
\begin{proof}
\proofid{ps:lem:orbit-leaf-inverses}
\pstep If a direct edge ends at a simple node, its point group is a quotient of the upper associated $\term{def:orbit-point}{P_O}$ by Lemma~\ref{lem:orbit-prereq}, so using the same $a\term{def:orbit-inverse-words}{I_a}$ on both actions makes the lower $\term{def:orbit-residual}{d_3}$ divide the upper one.
\pstep Direct edges ending at auxiliary tests preserve $\term{def:orbit-residual}{d_3}$, so divisibility persists on refined paths and the ordinary-call argument of Lemma~\ref{lem:orbit-trace} gives at most $\term{def:orbit-series}{q}$ exceptions.
\pstep Theorem~\ref{th:tree} with the bound of Lemma~\ref{lem:orbit-third-cost} and $|\term{def:orbit-node}{O}|\le \term{def:points}{k}^2$ from Lemma~\ref{lem:orbit-factor-size} give
\[
 \term{def:orbit-residual}{d_3}(\term{def:orbit-node}{O};\term{def:orbit-runs}{M},\term{def:orbit-runs}{H})\mid\term{def:orbit-last-multiple}{J},
 \qquad\term{def:ord}{\ord}_{\term{def:orbit-point}{P_O}}(a\term{def:orbit-inverse-words}{I_a})\mid\term{def:orbit-two-part}{E}\term{def:orbit-last-multiple}{J}\le \term{def:points}{k}^2\term{def:orbit-order-range}{R_2^8} .
\]
\pstep Lemma~\ref{lem:orbit-final-update} with this common multiple extends the inverses of Lemma~\ref{lem:orbit-tag-inverses} at the stated cost, leaving the earlier $\term{def:orbit-inverse-words}{I_a}$ available on $\term{def:orbit-earlier}{\mathcal E}$.
\end{proof}

\begin{lemma}[Depth of the three trees]\label{lem:orbit-tree-depth}
The three successive \term{def:period-tree}{period trees} have total depth $O(\lb \term{def:points}{k})$ with polynomial branching.
\end{lemma}
\begin{proof}
\proofid{ps:lem:orbit-tree-depth}
\pstep Each vertex has two ordinary calls and at most one extra call per simple level at the same successor depth, hence at most $2+\term{def:orbit-series}{q}$ children.
\pstep Theorem~\ref{th:tree} bounds the sum of the three depths by $O(\log(2\term{def:orbit-type-range}{R_1})+2\log(2\term{def:orbit-order-range}{R_2})+3\term{def:orbit-series}{q})=O(\lb \term{def:points}{k})$.
\end{proof}

\subsubsection{Choosing a short cycle}

\begin{definition}[Cycle candidates]\label{def:orbit-cycle-candidate}
At a split a candidate $(K,p)$ consists of a prime $p\le \term{def:points}{k}^2$
and a positive concatenation $K$ of $\term{def:points}{k}^{O(1)}$ words from
\term{def:orbit-extra}{extra calls} or copies of the fixed $\term{def:orbit-error}{g_a}$.
\end{definition}

The list has an asymmetric requirement. Every candidate
must have order prime to $\term{def:orbit-cycle-candidate}{p}$ on every active $\term{def:orbit-branches}{S}$ orbit, but different active
$\term{def:orbit-branches}{R}$ orbits may use different candidates. This permits us to
try several powers of one word without first determining
the cycle lengths on all orbits.

\localterm{def:orbit-selection}{Cycle selection}%
A list of \term{def:orbit-cycle-candidate}{candidates} separates the branches if each $(\term{def:orbit-cycle-candidate}{K},\term{def:orbit-cycle-candidate}{p})$
satisfies $\term{def:orbit-cycle-candidate}{p}\nmid\term{def:ord}{\ord}_{\term{def:orbit-point}{P_O}}(\term{def:orbit-cycle-candidate}{K})$ on every \term{def:orbit-active}{active} $\term{def:orbit-branches}{S}$ orbit,
while on each \term{def:orbit-active}{active} $\term{def:orbit-branches}{R}$ orbit some $(\term{def:orbit-cycle-candidate}{K},\term{def:orbit-cycle-candidate}{p})$ on the list
has a cycle of length $\term{def:orbit-cycle-candidate}{p}$.

For instance, consider the threshold $3^2$ in the third tree.
If a permutation has an $18$-cycle, its sixth power has a
$3$-cycle there. On an orbit where its order is divisible by
at most one factor of $3$, the same sixth power has order
prime to $3$. We include all the relevant powers in the list
so that we need not predict the length $18$.
\localterm{def:orbit-parity-list}{Parity of witness words}%
In the first two trees a list of words $G=\term{def:orbit-witness-pair}{P_j} \term{def:orbit-witness-pair}{Q_j^{t-1}}$ from
\term{def:orbit-witness-pair}{witness pairs} separates by parity if every $G$ has odd point
order on all \term{def:orbit-active}{active} $\term{def:orbit-branches}{S}$ orbits and each \term{def:orbit-active}{active}
$\term{def:orbit-branches}{R}$ orbit has an even cycle for some $G$ on the list.

\begin{lemma}[Selecting a prime cycle]\label{lem:orbit-cycles}
At each split a polynomial-size \term{def:orbit-selection}{cycle
selection} \term{def:orbit-selection}{separates} the branches, using only
$\term{def:orbit-cycle-candidate}{p}=2$ in the first two trees.
\end{lemma}

\begin{proof}
\proofid{ps:lem:orbit-cycles}
\psetup With no active $\term{def:orbit-branches}{R}$ orbit take the empty list.
Otherwise in the first two trees put $\term{def:orbit-cycle-candidate}{p}=2$, $\term{def:orbit-parity-list}{G}=\term{def:orbit-witness-pair}{P_j}\term{def:orbit-witness-pair}{Q_j^{t-1}}$ and
$\term{def:orbit-cycle-candidate}{K}=\term{def:orbit-parity-list}{G}^s$, where $t=\term{def:orbit-two-part}{E}u$, $1\le u\le \term{def:points}{k}^2\max_T|\term{def:aut}{\Aut}(\term{def:orbit-model}{T})\cdot \term{def:orbit-extra}{z_T}|$ and
$1\le s\le \term{def:points}{k}^2$. In the third tree use $\term{def:orbit-cycle-candidate}{K}=\term{def:orbit-error}{g_b^s}$ for $b\in \term{def:orbit-alphabet}{\mathcal X}$
at each tested odd threshold $\term{def:orbit-cycle-candidate}{p}^{a+1}\le \term{def:points}{k}^2$, with $1\le s\le \term{def:points}{k}^2$ and $\term{def:orbit-cycle-candidate}{p}^a\mid s$.
\pstep By Lemma~\ref{lem:orbit-models} and the polynomial ranges of $j,t,s,\term{def:orbit-cycle-candidate}{p},b$ all lists have polynomial size and each $\term{def:orbit-cycle-candidate}{K}$ uses polynomially many blocks.
\pstep In the first two trees a singleton involution has at most $\term{def:points}{k}^2\max_T|\term{def:aut}{\Aut}(\term{def:orbit-model}{T})\cdot \term{def:orbit-extra}{z_T}|$ conjugates by Lemmas~\ref{lem:orbit-factor-action} and~\ref{lem:orbit-factor-size}, so the list for $\term{def:orbit-parity-list}{G}$ includes $u$ equal to every possible orbit length.
\pstep Use Lemma~\ref{lem:orbit-witness-pair} to compare the point orders of $\term{def:orbit-parity-list}{G}$ in the two branches.
\begin{itemize}
\item On $\term{def:orbit-branches}{S}$ the point image equals that of $\term{def:orbit-witness-pair}{Q_j^t}$, of odd order.
\item On $\term{def:orbit-branches}{R}$ take $u$ equal to the orbit length of the singleton involution under $\term{def:orbit-witness-pair}{Q_j}$ in the witnessing quotient $\term{def:orbit-action}{A_{O'}}$ of $\term{def:orbit-point}{P_O}$, so $\term{def:orbit-witness-pair}{Q_j^t}$ centralizes it there and has odd order dividing $\term{def:ord}{\ord}_{\term{def:orbit-point}{P_O}}(\term{def:orbit-witness-pair}{Q_j^t})$.
\end{itemize}
\pstep On the witnessing quotient the commuting factors give
\[
\begin{aligned}
\term{def:ord}{\ord}(\term{def:orbit-parity-list}{G})&=\term{def:ord}{\ord}((\term{def:orbit-witness-pair}{P_j} \term{def:orbit-witness-pair}{Q_j^{-1}})\term{def:orbit-witness-pair}{Q_j^t})=2\term{def:ord}{\ord}(\term{def:orbit-witness-pair}{Q_j^t}), \\
2&\mid\term{def:ord}{\ord}_{\term{def:orbit-point}{P_O}}(\term{def:orbit-parity-list}{G}),
\end{aligned}
\]
so a cycle of length $2s$ gives a two-cycle of $\term{def:orbit-cycle-candidate}{K}=\term{def:orbit-parity-list}{G}^s$.
\pstep In the third tree the threshold range suffices since no prime power larger than $\term{def:points}{k}^2$
divides the least common multiple of the point orders of the $\term{def:orbit-error}{g_b}$ for $b\in
\term{def:orbit-alphabet}{\mathcal X}$.
\pstep The threshold determines whether $\term{def:orbit-cycle-candidate}{K}$ can have a
$\term{def:orbit-cycle-candidate}{p}$-cycle.
\begin{itemize}
\item On $\term{def:orbit-branches}{S}$, $v_p(\term{def:ord}{\ord}_{\term{def:orbit-point}{P_O}}(\term{def:orbit-error}{g_b}))\le a$ gives $\term{def:orbit-cycle-candidate}{p}\nmid\term{def:ord}{\ord}_{\term{def:orbit-point}{P_O}}(\term{def:orbit-cycle-candidate}{K})$.
\item On $\term{def:orbit-branches}{R}$ choose a tested $\term{def:orbit-cycle-candidate}{p}^{a+1}\mid \term{def:orbit-residual}{d_3}(\term{def:orbit-node}{O};\term{def:orbit-runs}{M},\term{def:orbit-runs}{H})$, so by \eqref{eq:orbit-residual} some $\term{def:orbit-error}{g_b}$ has a cycle of length $l$ divisible by $\term{def:orbit-cycle-candidate}{p}^{a+1}$ and $s=l/\term{def:orbit-cycle-candidate}{p}$ is admissible with $l/\gcd(l,s)=\term{def:orbit-cycle-candidate}{p}$.\qedhere
\end{itemize}
\end{proof}

\begin{corollary}[Matching one destination]\label{cor:orbit-destination}
For every candidate in a \term{def:orbit-selection}{cycle selection}
and every point on an \term{def:orbit-active}{active} $\term{def:orbit-branches}{S}$ orbit, some $\term{def:orbit-cycle-candidate}{K}^{\term{def:orbit-cycle-candidate}{p}j}$,
$1\le j\le |\term{def:orbit-node}{O}|$, has the same destination as $\term{def:orbit-cycle-candidate}{K}$.
\end{corollary}
\begin{proof}
\proofid{ps:cor:orbit-destination}
\psetup Fix a candidate $(\term{def:orbit-cycle-candidate}{K},\term{def:orbit-cycle-candidate}{p})$ and a point $u$ on an active $\term{def:orbit-branches}{S}$ orbit $\term{def:orbit-node}{O}$, and let $l$ be its
$\term{def:orbit-cycle-candidate}{K}$-cycle length.
\pstep The point order of $\term{def:orbit-cycle-candidate}{K}$ is prime to $\term{def:orbit-cycle-candidate}{p}$, so $\gcd(l,\term{def:orbit-cycle-candidate}{p})=1$
and some $1\le j\le l\le|\term{def:orbit-node}{O}|$ satisfies $\term{def:orbit-cycle-candidate}{p}j\equiv1\bmod l$, giving $u^{\term{def:orbit-cycle-candidate}{K}^{\term{def:orbit-cycle-candidate}{p}j}}=u^K$.
\end{proof}

\subsubsection{Companions and simultaneous returns}

The chosen cycle is fixed before we construct the words that read
its points. We need one power returning every point of the cycle.

\localterm{def:orbit-reference-block}{Reference block}%
At a split let $C$ be a concatenation of polynomially many blocks,
each a child word or a fixed positive spacer.
In the third tree require each spacer to have length $\exp(O((\lb \term{def:points}{k})^2))$
over $\term{def:orbit-alphabet}{\mathcal X}$, as holds for $x,y$ and polynomial powers of the
candidates $\term{def:orbit-error}{g_b^s}$ of Lemma~\ref{lem:orbit-cycles}.
\localterm{def:orbit-companion}{Companion}%
In the third tree call a positive word $\term{def:orbit-reference-block}{C}^*$ a companion of $\term{def:orbit-reference-block}{C}$
if it acts as $\term{def:orbit-reference-block}{C}^{-1}$ on the fixed actions $\term{def:orbit-earlier}{\mathcal E}$.
\localterm{def:orbit-return-reference}{Return reference}%
For a \term{def:orbit-reference-block}{block} $\term{def:orbit-reference-block}{C}$ and $1\le m\le \term{def:points}{k}^{O(1)}$ form the return reference
\[
 B=\begin{cases}
 \term{def:orbit-reference-block}{C}^{2m}&\text{in the first two trees},\\
 \term{def:orbit-reference-block}{C}^m(\term{def:orbit-companion}{C^*})^{2m}\term{def:orbit-reference-block}{C}^m&\text{in the third tree}.
 \end{cases}
\]

The two end blocks $\term{def:orbit-reference-block}{C}^m$ are reserved for independent changes.

A product of individual return times is cheap for two points.
For $p$ points it could cost $|O|^p$. In the third tree the
middle block of $B$ cancels the two ends on the fixed actions.
The remaining motion belongs to a soluble group of bounded
exponent, so one exponent returns every point at once.

\begin{lemma}[Cost of companions]\label{lem:orbit-companion}
For a third-tree \term{def:orbit-reference-block}{block} $\term{def:orbit-reference-block}{C}$ there is a
\term{def:orbit-companion}{companion} of length at most
\[
 \term{def:points}{k}^{O(1)}\max\{L,\exp(O((\lb \term{def:points}{k})^2))\}
\]
in $\term{def:orbit-alphabet}{\mathcal X}$, where $L$ bounds the child
words and their stored companions.
\end{lemma}

\begin{proof}
\proofid{ps:lem:orbit-companion}
\psetup Fix the inverse words $\term{def:orbit-inverse-words}{I_a}$ at entry to the third tree
and write $\term{def:orbit-reference-block}{C}=\term{def:orbit-reference-block}{C_1}\cdots \term{def:orbit-reference-block}{C_b}$ for a concatenation of $b$ blocks.
\pstep With the inverses from Lemmas~\ref{lem:orbit-two-leaves} and \ref{lem:orbit-tag-inverses}, construct companions from the third-tree leaves upwards.
\begin{enumerate}
\item On a leaf take $(a_1\cdots a_s)^*=\term{def:orbit-inverse-words}{I_{a_s}}\cdots \term{def:orbit-inverse-words}{I_{a_1}}$, increasing the length once by
$\max_a|\term{def:orbit-inverse-words}{I_a}|\le\exp(O((\lb \term{def:points}{k})^2))$.
\item Apply this substitution once per fixed spacer, keeping the spacer and its companion within the fixed $\exp(O((\lb \term{def:points}{k})^2))$ bound.
\item At internal nodes use stored companions in reverse order and take $(\term{def:orbit-companion}{C^*})^*=\term{def:orbit-reference-block}{C}$ since
$\term{def:orbit-companion}{C^*}=\term{def:orbit-reference-block}{C}^{-1}$ on $\term{def:orbit-earlier}{\mathcal E}$.
\end{enumerate}
\pstep For $b=\term{def:points}{k}^{O(1)}$ blocks the same estimate applies to \term{def:orbit-variant}{variants} even after dropping a
test, since only $\term{def:orbit-earlier}{\mathcal E}$ requires \term{def:orbit-inverse}{inversion} and
\[
\begin{aligned}
\term{def:orbit-reference-block}{C}=\term{def:orbit-reference-block}{C_1}\cdots \term{def:orbit-reference-block}{C_b}&\Longrightarrow \term{def:orbit-companion}{C^*}=\term{def:orbit-companion}{C_b^*}\cdots \term{def:orbit-companion}{C_1^*}, \\
\max\{|\term{def:orbit-reference-block}{C}|,|\term{def:orbit-companion}{C^*}|\}&\le b\max_i\{|\term{def:orbit-reference-block}{C_i}|,|\term{def:orbit-companion}{C_i^*}|\}.
\end{aligned}\qedhere
\]
\end{proof}

\begin{lemma}[Simultaneous return]\label{lem:orbit-return}
For the \term{def:orbit-selection}{cycle selection} of Lemma~\ref{lem:orbit-cycles}
and any \term{def:orbit-return-reference}{return reference} $\term{def:orbit-return-reference}{B}$, each
$\term{def:orbit-cycle-candidate}{p}$-cycle of a listed pair $(\term{def:orbit-cycle-candidate}{K},\term{def:orbit-cycle-candidate}{p})$ on an \term{def:orbit-active}{active}
$\term{def:orbit-branches}{R}$ orbit is fixed pointwise by some $\term{def:orbit-return-reference}{B}^d$ with
$1\le d\le\term{def:points}{k}^{10}$.
\end{lemma}
\begin{proof}
\proofid{ps:lem:orbit-return}
\psetup In the first two trees write $l_1,l_2$ for the $\term{def:orbit-return-reference}{B}$-cycle lengths of the two selected points.
\pstep Choose the return power of $\term{def:orbit-return-reference}{B}$ according to the
tree.
\begin{itemize}
\item In the first two trees take $d=l_1 l_2\le |\term{def:orbit-node}{O}|^2\le \term{def:points}{k}^4$ by Lemma~\ref{lem:orbit-factor-size} to fix both points.
\item In the third tree $\term{def:orbit-return-reference}{B}|_{\term{def:orbit-earlier}{\mathcal E}}=(\term{def:orbit-reference-block}{C}^m \term{def:orbit-reference-block}{C}^{-2m} \term{def:orbit-reference-block}{C}^m)|_{\term{def:orbit-earlier}{\mathcal E}}=1$, so
Lemma~\ref{lem:orbit-radical} places the point image in $\operatorname{Rad}(\term{def:orbit-point}{P_O})$ and
Lemma~\ref{lem:orbit-tag-bound} gives $\term{def:orbit-return-reference}{B}^d|_{\term{def:orbit-point}{P_O}}=1$ for $d=\term{def:orbit-exponent}{c}(\term{def:orbit-point}{P_O})\le \term{def:points}{k}^{10}$.\qedhere
\end{itemize}
\end{proof}
\clearpage
\section{Combining the orbit comparisons}\label{sec:orbit-comparison}

A change designed for one child of the tree can also change the
answer on the other child. \focusresult{prop:orbit-split} uses
the return times to read the unwanted effect and cancel it.
The length estimate in \focusresult{lem:orbit-root-solution}
then follows by multiplying the costs along a path.
The last subsection verifies the group calculations used at a
classical factor, where a table of all elements could already
exceed the length budget.

\Needspace{12\baselineskip}
\subsection{Combining the two branches}\label{sec:orbit-merge}

Suppose the children of a split make independent changes
at opposite ends of a word $V$, giving $XVY$. The $\term{def:orbit-branches}{R}$ child
can choose $X$ on its own orbits, but the effect of that
choice on an $\term{def:orbit-branches}{S}$ orbit is unknown. We need the $\term{def:orbit-branches}{S}$ answer
to be independent of $X$. In Lemma~\ref{lem:orbit-erase} we
achieve this with a fixed sequence of right changes. Their
positions determine how they are conjugated by the intervening
word, so their combined effect can depend on $X$ even though
the choices are fixed.

What remains of $X$ on the $\term{def:orbit-branches}{R}$ side? We arrange for a single
step around a selected cycle. Each point then sees its own
entry and a contribution from just one neighbour.
Lemma~\ref{lem:orbit-cycle-names} cancels the neighbour's
contribution. The resulting singletons let us read the effect
of the $\term{def:orbit-branches}{S}$ choices on $\term{def:orbit-branches}{R}$ and correct it in
Proposition~\ref{prop:orbit-split}.

The use of rows to combine two independently chosen sets of
requests has a counterpart in \cite[Sections~12--14]{XRSep}.
Here the interaction between the children is determined by
motion on a selected cycle. We first use a power that matches
one destination on $S$, then a common return that fixes all
the selected points on $R$.

\begin{symbols}
\sym{def:points}{k}{upper bound on the assignment degree}
\sym{def:orbit-alphabet}{\mathcal X}{enlarged alphabet}
\sym{def:orbit-raw}{\mathcal W}{local action list}
\sym{def:orbit-series}{U_i}{level subgroup}
\sym{def:orbit-node}{O}{orbit of simple coordinates}
\sym{def:orbit-action}{\psi_O}{action on the product}
\sym{def:orbit-coordinate}{\pi}{simple coordinate}
\sym{def:orbit-correction}{c_i(w)}{inner-action correction}
\sym{def:orbit-model}{T}{simple model}
\sym{def:outer-auto}{\Out(T)}{outer automorphism group}
\sym{def:orbit-product}{N_O}{product of simple factors}
\sym{def:orbit-frame}{\lambda}{frame at a point}
\sym{def:orbit-frame-motion}{\lambda^P}{frame after a prefix}
\sym{def:conjugation}{\Ad_P}{conjugation by a prefix}
\sym{def:orbit-singleton}{I_u(z)}{singleton at $u$}
\sym{def:orbit-probes}{\DD}{probe list}
\sym{def:orbit-offered}{C_z}{subgroup offered for $z$}
\sym{def:orbit-branches}{R}{branch meeting a threshold}
\sym{def:orbit-branches}{S}{branch missing every threshold}
\sym{def:orbit-tests-action}{\chi}{auxiliary test}
\sym{def:orbit-cycle-candidate}{K}{candidate word}
\sym{def:orbit-cycle-candidate}{p}{candidate prime}
\sym{def:orbit-tour}{C}{tour word}
\sym{def:orbit-companion}{C^*}{companion word}
\sym{def:orbit-return-reference}{B}{return reference}
\sym{def:orbit-trial-unit}{V_0}{one cycle test}
\sym{def:orbit-trial}{V}{cycle trial}
\sym{def:orbit-left-change}{U_X}{trial after a left change}
\sym{def:orbit-initial}{I_X}{initial part of a segment}
\sym{def:orbit-tour-edge}{J}{tour edge $K^p V$}
\sym{def:orbit-point-tour}{D_X}{point tour in a segment}
\sym{def:orbit-tail}{Z}{required tail correction}
\sym{def:orbit-successor}{\sigma}{cycle successor}
\sym{def:orbit-tuple}{Q}{tuple on a cycle}
\sym{def:orbit-response}{F(Q)}{segment difference}
\sym{def:orbit-later}{f_i}{later contributions at $i$}
\sym{def:orbit-default}{b}{default action on the cycle}
\sym{def:orbit-block-letter}{A_Q}{block letter for $Q$}
\sym{def:reference-row}{R_0}{row reference}
\sym{def:orbit-header}{a_j}{header for request $j$}
\sym{def:orbit-header-tail}{P}{tail difference after a header}
\sym{def:orbit-padding}{E_a}{padding word for $a$}
\sym{def:delta}{\Delta}{diameter parameter}
\end{symbols}

At a split, write $\term{def:orbit-branches}{R}$ and $\term{def:orbit-branches}{S}$ also for the two classes of \term{def:orbit-active}{active}
nodes. Lemma~\ref{lem:orbit-controls} will put each child's changes in
$\term{def:orbit-product}{N_O}$ on the opposite class by imposing identity at newly maximal keys.
The requests of Section~\ref{subsec:orbit-requests} must be
preserved up the trees of Section~\ref{sec:orbit-routing}.

\localterm{def:orbit-reduced}{Reduced family}%
At a split the reduced family is the \term{def:orbit-closed}{closed family} left after
removing all maximal \term{def:orbit-tests-action}{auxiliary nodes}.
\localterm{def:orbit-split-cost}{Cost of a split}%
Let $n$ be the longest of the child words, their companions and the
fixed words of Section~\ref{sec:orbit-routing}. A \term{def:orbit-solution}{solution} has
polynomial cost at this split if every output word, including each
required \term{def:orbit-companion}{companion}, has length at most $\term{def:points}{k}^{O(1)}n$.

\begin{proposition}[One split]\label{prop:orbit-split}\prooflink{prop:orbit-split}
Given \term{def:orbit-solution}{solutions} to the
\term{def:orbit-ordinary}{ordinary} and \term{def:orbit-extra}{extra calls},
the \term{def:orbit-reduced}{reduced family} \term{def:orbit-solution}{admits a solution} of
\term{def:orbit-split-cost}{polynomial cost}.
\end{proposition}

\subsubsection{Moving a choice and reading its value}

\localterm{def:orbit-slot}{Slot reference}%
At a slot let $a$ denote the word before any replacement.
\localterm{def:orbit-left}{Left difference}%
Relative to this \term{def:orbit-slot}{reference}, the left difference of a replacement
$a'$ is $X=a'\term{def:orbit-slot}{a}^{-1}$.
\localterm{def:orbit-right}{Right difference}%
Its right difference is $Y=\term{def:orbit-slot}{a}^{-1}a'$, so $a'=\term{def:orbit-left}{X}\term{def:orbit-slot}{a}=\term{def:orbit-slot}{a}Y$.

\begin{lemma}[Differences in slot order]\label{lem:orbit-slots}
The difference of a product at either end is the ordered
product of the \term{def:orbit-left}{left} or
\term{def:orbit-right}{right differences} transported to that
end through the unchanged word.
\end{lemma}
\begin{proof}
\proofid{ps:lem:orbit-slots}
\psetup Write the reference word at one changed slot as $P\term{def:orbit-slot}{a}Q$ and the replacement there as
$\term{def:orbit-left}{X}\term{def:orbit-slot}{a}=\term{def:orbit-slot}{a}\term{def:orbit-right}{Y}$. For $s$ changes write $\term{def:orbit-left}{X_1},\ldots,\term{def:orbit-left}{X_s}$ for their left differences
in slot order.
\pstep Conjugating the insertion $\term{def:orbit-left}{X}$ to either end gives
\[
\begin{aligned}
(P \term{def:orbit-left}{X} \term{def:orbit-slot}{a} Q)(P \term{def:orbit-slot}{a} Q)^{-1}&=\term{def:conjugation}{\Ad_P}(\term{def:orbit-left}{X})=\term{def:conjugation}{\Ad}_{P \term{def:orbit-slot}{a}}(\term{def:orbit-right}{Y}), \\
(P \term{def:orbit-slot}{a} Q)^{-1}(P \term{def:orbit-slot}{a} \term{def:orbit-right}{Y} Q)&=\term{def:conjugation}{\Ad}_{Q^{-1}}(\term{def:orbit-right}{Y})=\term{def:conjugation}{\Ad}_{(\term{def:orbit-slot}{a}Q)^{-1}}(\term{def:orbit-left}{X}).
\end{aligned}
\]
\pstep Move the insertions $\term{def:orbit-left}{X_j}$ past unchanged letters only,
preserving their product order.
\begin{itemize}
\item To collect on the left, use $P \term{def:orbit-left}{X}=\term{def:conjugation}{\Ad_P}(\term{def:orbit-left}{X})P$ for $j=1,\ldots,s$.
\item To collect on the right, use $\term{def:orbit-left}{X} Q=Q\term{def:conjugation}{\Ad}_{Q^{-1}}(\term{def:orbit-left}{X})$ for $j=s,\ldots,1$.\qedhere
\end{itemize}
\end{proof}

\begin{definition}[Conditional probe]\label{def:orbit-probe}
For $z\in\term{def:orbit-probes}{\DD}$ and a Boolean condition
$\beta$, the conditional probe at $u$ is the list
\[
 \bigl(\term{def:orbit-singleton}{I_u(a)}^\beta\bigr)_{a\in\term{def:orbit-offered}{C_z}},
 \qquad \beta\in\{0,1\}.
\]
\end{definition}

The entry $a=z$ gives the desired singleton when $\term{def:orbit-probe}{\beta}=1$.
Moving it by \eqref{eq:orbit-moving} requires the other entries
of $\term{def:orbit-offered}{C_z}$ as well. The same condition applies to every entry,
so a false condition makes the whole product trivial.

In a repeated pattern with reference $A$, number copies from $0$ upwards
for collection at the left and up to $0$ in the last copy for collection
at the right. A reading at time $j\in\Z$ uses the same transport as a
slot in copy $j$, even if that copy lies outside the word.
A signed reading of the probe indexed by $z$ asks for $z^{\pm1}$.
To read another entry of $\term{def:orbit-offered}{C_z}$ we use the full list indexed by
$\term{def:orbit-probes}{\DD}$ under the same condition and transport, spelling the entry
in $\term{def:orbit-probes}{\DD}$ by Lemma~\ref{lem:orbit-models}.

\begin{lemma}[Signed readings in a repeated pattern]\label{lem:orbit-repetitions}
If every copy offers the same \term{def:orbit-probe}{conditional probes},
then at either end a signed product of $\term{def:points}{k}^{O(1)}$ probe readings at arbitrary
times can be \term{def:orbit-moving}{realized} in $\term{def:points}{k}^{O(1)}$ copies
uniformly in the times and transports.
\end{lemma}
\begin{proof}
\proofid{ps:lem:orbit-repetitions}
\psetup Fix the end and put $\term{def:orbit-moving}{C}=\term{def:conjugation}{\Ad_A}$. For each probe let $\term{def:orbit-moving}{B}$ denote its
within-copy transport to that end, common to all $a\in \term{def:orbit-offered}{C_z}$.
\pstep By Lemma~\ref{lem:orbit-slots}, copy $i$ contributes
$\term{def:orbit-moving}{C}^i \term{def:orbit-moving}{B}(\term{def:orbit-singleton}{I_u(a)})$, using the prefix $A^i$
at the left or the inverse suffix $(A^{-i})^{-1}$ at the right.
\pstep For each requested time $j$ and sign $\epsilon$, Lemma~\ref{lem:orbit-models}
and \eqref{eq:orbit-moving} give choices $\term{def:orbit-moving}{a_i}\in\term{def:orbit-offered}{C_z}$
on each sufficiently long polynomial interval $\term{def:orbit-moving}{J}$, independent of
$u,\term{def:orbit-moving}{B},\term{def:orbit-moving}{C}$ and the gate, satisfying
\[
 \prod_{i\in \term{def:orbit-moving}{J}}^{\longrightarrow} \term{def:orbit-moving}{C}^i \term{def:orbit-moving}{B}(\term{def:orbit-singleton}{I_u}(\term{def:orbit-moving}{a_i}))
 =\term{def:orbit-moving}{C}^j \term{def:orbit-moving}{B}(\term{def:orbit-singleton}{I_u}(z^\epsilon)).
\]
\pstep A disabled probe replaces every $\term{def:orbit-singleton}{I_u(a_i)}$ and the target by $1$, so allocating
disjoint successive intervals to the factors gives the prescribed product
by Lemma~\ref{lem:orbit-slots} even when the conditions are unknown.
\pstep In particular, a right slot ending copy $-1$ gives a virtual reading at the
initial boundary for left collection using only actual copies
$i\ge0$ and the transport $\term{def:conjugation}{\Ad}_{A^{-1}}\term{def:orbit-moving}{B}$.
\end{proof}

\begin{definition}[Controls at maximal simple nodes\defcompare{Barrington}{}]\label{def:orbit-controls}
Fix a \term{def:orbit-solution}{solution} of a \term{def:orbit-closed}{closed family}
with reference $\term{def:orbit-solution}{b}$. A control at a maximal simple node is
a signed expression of length $\term{def:points}{k}^{O(1)}$ in the requested
\term{def:orbit-probe}{probes} and their transports by
$\term{def:conjugation}{\Ad}_{b^j}$ for fixed $j\in\Z$. Fix one rule per grouped key,
model and canonical output index, common to all constituent orbits.
Its inputs are the \term{def:orbit-record}{record bits} and entries
transported to that point. It uses $O(1)$ stages of bounded fan-in
circuits of depth $O(\lb \term{def:points}{k})$ and lookups with $\term{def:points}{k}^{O(1)}$ possible
joint input values per lookup, processing tables on $\term{def:orbit-probes}{\DD}$ entrywise
in parallel.
\end{definition}
Barrington's branching program method, in the form of
Lemma~\ref{lem:bits}, converts the Boolean condition into a
group word. We also need the positive words implementing different
controls to fit the same position. Requiring a common reference
power allows us to change the control without changing the
surrounding transports.

\begin{definition}[Preparation of controls\defcompare{Barrington}{}]\label{def:orbit-prepared}
Choose any subset of the maximal simple \term{def:orbit-keys}{keys} of a
\term{def:orbit-closed}{closed family} with \term{def:orbit-solution}{solution} reference
$\term{def:orbit-solution}{b}$. A preparation of a list of \term{def:orbit-controls}{controls}
uses a common power $b^m$ with $1\le m\le \term{def:points}{k}^{O(1)}$.
Each control has a \term{def:orbit-variant}{variant} of $b^m$ with the prescribed
\term{def:orbit-left}{left} or \term{def:orbit-right}{right difference} on the selected keys.
The difference must \term{def:test-pass}{pass} every other test of the family.
\end{definition}

\localterm{def:orbit-gate}{First matching row}%
In a \term{def:orbit-controls}{control} with matching bits $b_1,\ldots,b_s$, row $i$ is
the first match if $b_i\land\bigwedge_{h<i}\neg b_h$ holds.
If all bits vanish there is no match.

\begin{definition}[Constants at one point]\label{def:orbit-confined}
The list of constants confined to $u$ under a
\term{def:orbit-probe}{condition} $\term{def:orbit-probe}{\beta}\in\{0,1\}$ is
$(d_z^{\term{def:orbit-probe}{\beta}})_{z\in\term{def:orbit-probes}{\DD}}$, where
$d_z=\term{def:orbit-singleton}{I_u(z)}$.
\end{definition}

\begin{lemma}[Tests at a fixed point]\label{lem:orbit-control-tests}
Given the full \term{def:orbit-singleton}{singleton list} at a point,
its record-bit copies and the transported inputs of a
\term{def:orbit-controls}{control} there, the control's condition can
\term{def:orbit-confined}{gate} constants at polynomial signed cost.
\end{lemma}
\begin{proof}
\proofid{ps:lem:orbit-control-tests}
\psetup For a constant $a$ use Lemma~\ref{lem:orbit-models} to take a spelling $a=z_1\cdots z_t$ with $z_i\in
\term{def:orbit-probes}{\DD}$ and $t=\term{def:points}{k}^{O(1)}$. Write $\term{def:orbit-gate}{b_i}$ for a table match bit and $r$ for a
key from Lemma~\ref{lem:orbit-record}.
\pstep For a record bit $\term{def:orbit-probe}{\beta}$, the \term{def:orbit-variants}{requested variants}
supply every factor in
$\prod_i \term{def:orbit-singleton}{I_u(z_i)}^{\term{def:orbit-probe}{\beta}}=\term{def:orbit-singleton}{I_u}(a)^{\term{def:orbit-probe}{\beta}}$.
\pstep Corollary~\ref{cor:lookup} realizes each lookup at polynomial cost
by spelling its constants in $\term{def:orbit-probes}{\DD}$, in particular
each bit of $\alpha(z)$ for $z\in\term{def:orbit-probes}{\DD}$ and $\alpha\in\term{def:aut}{\Aut}(\term{def:orbit-model}{T})$ since
$\alpha(\term{def:orbit-probes}{\DD})=\term{def:orbit-probes}{\DD}$.
\pstep Lemma~\ref{lem:bits} gives signed cost $2^{O(\lb \term{def:points}{k})}=\term{def:points}{k}^{O(1)}$ for the depth-$O(\lb
\term{def:points}{k})$ tests
\[
\begin{aligned}
\text{first match at }i&\iff \term{def:orbit-gate}{b_i}\land\bigwedge_{j<i}\neg \term{def:orbit-gate}{b_j},
\\
r\in D&\iff\bigvee_{d\in D}(r=d)\qquad(|D|=\term{def:points}{k}^{O(1)}).
\end{aligned}\qedhere
\]
\end{proof}

\begin{lemma}[Restricting a variable answer]\label{lem:orbit-confine}
With the inputs of Lemma~\ref{lem:orbit-control-tests} at $\term{def:orbit-singleton}{u}$ and $\term{def:orbit-product}{v}\in\term{def:orbit-product}{N_O}$,
one can spell $\term{def:orbit-singleton}{I_u}(\operatorname{pr}_{\term{def:orbit-singleton}{u}}(\term{def:orbit-product}{v}))^{\term{def:orbit-probe}{\beta}}$
for the \term{def:orbit-controls}{control bit} $\term{def:orbit-probe}{\beta}$ at polynomial signed cost.
\end{lemma}
\begin{proof}
\proofid{ps:lem:orbit-confine}
\psetup Fix $u$ and put $\term{def:orbit-confined}{d_z}=\term{def:orbit-singleton}{I_u}(z)$ for the supplied probes.
\pstep Apply the reader \eqref{eq:reader} of Lemma~\ref{lem:orbit-models} to $v\in \term{def:orbit-product}{N_O}$
at $u$ and to identity lists elsewhere, giving
\[
\term{def:reader}{\Phi}\big((\term{def:orbit-confined}{d_z})_z,(v \term{def:orbit-confined}{d_z} v^{-1})_z\big)=\term{def:orbit-singleton}{I_u}(\operatorname{pr}_u(v)).
\]
\pstep Gate the output using only inputs available at $\term{def:orbit-singleton}{u}$.
\begin{enumerate}
\item For a reading transported from another point, apply the first
formula to the transported tuple to retain its entry at $u$.
\item Lemma~\ref{lem:orbit-control-tests} now supplies
$\term{def:orbit-confined}{d_z^\beta}$ for the resulting bit $\term{def:orbit-probe}{\beta}$.
\item Replacing $\term{def:orbit-confined}{d_z}$ by $\term{def:orbit-confined}{d}_{\term{def:orbit-confined}{z}}^{\term{def:orbit-probe}{\beta}}$ in the first formula returns
$\term{def:orbit-singleton}{I_u}(\operatorname{pr}_u(v))$ when $\term{def:orbit-probe}{\beta}=1$ and
$\term{def:reader}{\Phi}((1)_z,(1)_z)=1$ when $\term{def:orbit-probe}{\beta}=0$.\qedhere
\end{enumerate}
\end{proof}

\localterm{def:orbit-test-kernel}{Subgroup passing a test}%
For a test $\term{def:test-pass}{\chi}$, let $D=\ker\term{def:test-pass}{\chi}$ be the subgroup of
elements \term{def:test-pass}{passing} it. For an \term{def:orbit-tests-action}{auxiliary test}
this kernel is taken inside its domain.

\begin{lemma}[Preparing controls]\label{lem:orbit-controls}
The \term{def:orbit-variants}{requested variants} of any \term{def:orbit-solution}{solution} suffice for a
\term{def:orbit-prepared}{preparation} of any polynomial-size list
of \term{def:orbit-controls}{controls}.
\end{lemma}

\begin{proof}
\proofid{ps:lem:orbit-controls}
\psetup Denote the solution reference by $\term{def:orbit-solution}{b}$ and any slot reference by
$\term{def:orbit-slot}{a}$. For each unselected test $\term{def:test-pass}{\chi}$ let $\term{def:orbit-test-kernel}{D}=\ker\term{def:test-pass}{\chi}$.
\pstep \term{def:orbit-prepared}{Prepare} one reference $\term{def:orbit-solution}{b}^m$ for all prescriptions.
\begin{enumerate}
\item Allocate disjoint intervals to each selected key, model and index $u\le \term{def:points}{k}^2$
by Lemmas~\ref{lem:orbit-key-count}, \ref{lem:orbit-model-count} and~\ref{lem:orbit-factor-size},
including the refinements by one field $\term{def:orbit-residual}{d_3}\le \term{def:points}{k}^{10}$ when used.
\item Confine inputs to $u$ by Lemma~\ref{lem:orbit-confine}.
A missing index or different model supplies only identity inputs.
Gate the final output by the record-bit key test of Lemma~\ref{lem:orbit-control-tests}
using Lemma~\ref{lem:orbit-confine} again, so on a wrong key even an
out-of-range lookup contributes $1$.
\item To realize $\term{def:conjugation}{\Ad}_{b^j}(X)$ use virtual time $j$ for left collection
in Lemma~\ref{lem:orbit-repetitions} and time $j+1$ for right collection,
since $\term{def:conjugation}{\Ad}_{b^{j+1}}(\term{def:conjugation}{\Ad}_{b^{-1}}X)=\term{def:conjugation}{\Ad}_{b^j}X$.
\item Include a slot for the identity variant in each prescription
and leave unused slots at $b$.
\item Take $m=\term{def:points}{k}^{O(1)}$ since $O(1)$ successive formulas of depth $O(\lb \term{def:points}{k})$
expand to length $2^{O(\lb \term{def:points}{k})}$ and each factor needs only polynomially many copies.
\end{enumerate}
\pstep At auxiliary nodes and nonmaximal simple nodes of the family
the original differences lie in
$\term{def:orbit-test-kernel}{D}$, so $a^{-1}D a=D$ by
Lemma~\ref{lem:orbit-test-normal} preserves the tests under products,
conjugation and conversion to right differences.
\pstep On each orbit $\term{def:orbit-node}{O}$ of an unselected maximal simple \term{def:orbit-keys}{key},
the key test sets every contribution in $\term{def:orbit-product}{N_O}$ to $1$.
\pstep In the \term{def:orbit-ordinary}{ordinary calls}, selecting the \term{def:orbit-active}{active}
keys sent to each child leaves every strict prerequisite of each active orbit
unselected in both children, so both differences lie in
$\term{def:orbit-product}{N_O}$ there by Lemma~\ref{lem:orbit-descent}.
\pstep Equal counts in $\term{def:orbit-alphabet}{\mathcal X}$ preserve expanded slot
lengths, so a distinct binary expansion in the identity slot distinguishes the words.
\end{proof}

\begin{lemma}[Edge tables from boundary readings]\label{lem:orbit-edge-tables}
At a fixed output frame, readings of every ungated
\term{def:orbit-singleton}{singleton list} at the boundaries of a tour
of polynomial length covering all accessible labeled edges determine the forward and inverse
edge tables on that orbit at depth $O(\lb \term{def:points}{k})$.
\end{lemma}
\begin{proof}
\proofid{ps:lem:orbit-edge-tables}
\psetup For each boundary prefix $P$ write
$\term{def:orbit-frame-motion}{\lambda^P}=\theta\circ\operatorname{pr}_u$ in the canonical labels.
\pstep The readings identify $u$ and $\theta|_{\term{def:orbit-probes}{\DD}}$ since
$\term{def:orbit-probes}{\DD}$ generates $\term{def:orbit-model}{T}$ and
\[
 \term{def:orbit-frame-motion}{\lambda^P}(\term{def:orbit-singleton}{I_v}(z))=
 \begin{cases}\theta(z)&v=u,\\1&v\ne u.\end{cases}
\]
\pstep If the next boundary has frame $\eta\circ\operatorname{pr}_v$
after symbol $w$, the rule
$\term{def:orbit-frame-motion}{\lambda^{Pw}}=\term{def:orbit-frame-motion}{\lambda^P}\circ\term{def:conjugation}{\Ad_w}$
gives the edge $u\mapsto v$ with map $\theta^{-1}\eta$ on $\term{def:orbit-probes}{\DD}$.
\pstep For each point and label, select a visit in parallel and invert the resulting
permutations by searching over $|\term{def:orbit-node}{O}|,|\term{def:orbit-probes}{\DD}|\le \term{def:points}{k}^{O(1)}$
entries, giving depth $O(\lb \term{def:points}{k})$ also for a bounded number of lookups.
\end{proof}

\subsubsection{Two ends of a word and the return test}

\term{def:orbit-prepared}{Prepare} $\term{def:orbit-branches}{R}$ for left changes with reference $b$ and $\term{def:orbit-branches}{S}$ for
right changes with reference $a$, using
Lemma~\ref{lem:orbit-controls}. Include the singleton lists,
their choices from the small subgroups and their copies
\term{def:orbit-confined}{gated} by \term{def:orbit-record}{record} bits. Use the \term{def:orbit-cycle-candidate}{candidates}
of Lemma~\ref{lem:orbit-cycles}, with the witness pairs of
Lemma~\ref{lem:orbit-witness-pair} in the first two trees. Both children
need tables of the actual words, including the answers from other calls.

\localterm{def:orbit-spacer}{Spacer}%
For each candidate $(K,p)$ use the empty word, the letters of
$\term{def:orbit-alphabet}{\mathcal X}$ (in particular $x,y$), and the
powers $K^j$ for $1\le j\le p$ as spacers. The tours below may be chosen
separately for each candidate.
\localterm{def:orbit-tour}{Tour through both ends of a word}%
We adapt universal traversal sequences \cite{OrbitAKLLR} in two
stages to build the tour \term{def:orbit-reference-block}{block}
\[
 C=ba\,w_1\,ba\,w_2\cdots ba\,w_f\,ba.
\]
Choose the first \term{def:orbit-spacer}{spacers} so that reading forward
from the starts of the $ba$ slots gives a \term{def:orbit-universal-tour}{universal tour}
in the symbols $ba\,w$. Choose the remaining spacers so that
reading backward from the ends of those slots gives a tour in
$(ba)^{-1}w^{-1}$. Use positive spacers in $C$ throughout,
in reverse tour order for the second stage.

\begin{lemma}[Independent readings at the two ends]\label{lem:orbit-end-readings}
For some \term{def:orbit-tour}{tour word} $\term{def:orbit-tour}{C}$ and $\term{def:orbit-return-reference}{m}$ with
$|\term{def:orbit-tour}{C}|$ in tour symbols and $\term{def:orbit-return-reference}{m}$ both polynomial in $\term{def:points}{k}$, the
\term{def:orbit-return-reference}{return reference} $\term{def:orbit-return-reference}{B}$
offers the prepared probes and copies gated by any individual spacer-table
bit, independently for $\term{def:orbit-branches}{R}$ on the left and $\term{def:orbit-branches}{S}$ on the right.
\end{lemma}
\begin{proof}
\proofid{ps:lem:orbit-end-readings}
\psetup Write $g=ba$ and use the first $\term{def:orbit-return-reference}{m}$ copies of $\term{def:orbit-tour}{C}$ for $\term{def:orbit-branches}{R}$, the last
$\term{def:orbit-return-reference}{m}$ for $\term{def:orbit-branches}{S}$, leaving any middle string unchanged.
The spacer list and $\term{def:orbit-tour}{C}$ are fixed before choosing $\term{def:orbit-return-reference}{m}$.
\pstep For $\term{def:orbit-spacer}{w}=x,y$ the empty-spacer edges give
$g^{-1}(gw)=w$ and $g(g^{-1}w^{-1})=w^{-1}$, so both symbol groups act
transitively and Lemma~\ref{lem:orbit-tour} supplies polynomial tours.
\pstep The $b$ slots at the starts of $ba$ and the $a$ slots at their ends give
the respective boundary probes of both tours at virtual time $0$ by
Lemma~\ref{lem:orbit-repetitions} applied to $\term{def:orbit-tour}{C}$.
\pstep Lemma~\ref{lem:orbit-edge-tables} gives both sets of edge tables, so dividing
out the empty-spacer edge and inverting as needed recovers each
$\term{def:orbit-spacer}{w}$ on all points and probe labels at depth $O(\lb \term{def:points}{k})$.
\pstep By Lemmas~\ref{lem:orbit-control-tests} and~\ref{lem:orbit-confine},
each bit of the full spacer tables can gate every entry at every output
point, so Lemma~\ref{lem:orbit-repetitions} fits all these alternatives
in a common $\term{def:orbit-return-reference}{m}=\term{def:points}{k}^{O(1)}$ copies of $\term{def:orbit-tour}{C}$ per end.
\pstep Disjointness gives the joint value $\term{def:orbit-left}{X}\term{def:orbit-return-reference}{B}\term{def:orbit-right}{Y}$
for individual changes $\term{def:orbit-left}{X},\term{def:orbit-right}{Y}$, regardless of their values on the opposite branch.
\end{proof}

\localterm{def:orbit-trial-unit}{Unit of a cycle trial}%
For a \term{def:orbit-cycle-candidate}{candidate} $(\term{def:orbit-cycle-candidate}{K},\term{def:orbit-cycle-candidate}{p})$ and $1\le d\le \term{def:points}{k}^{10}$ take
$V_0=(\term{def:orbit-return-reference}{B}^d\term{def:orbit-cycle-candidate}{K})^{\term{def:orbit-cycle-candidate}{p}}\term{def:orbit-return-reference}{B}^d$ with the \term{def:orbit-return-reference}{return reference} $\term{def:orbit-return-reference}{B}$.
\localterm{def:orbit-trial}{Cycle trial}%
A trial uses $1\le t\le \term{def:points}{k}^{O(1)}$ and
\begin{equation}\label{eq:orbit-V}
 V=\term{def:orbit-trial-unit}{V_0^{2t}}.
\end{equation}
Reserve the first $t$ copies for $\term{def:orbit-branches}{R}$ and the last $t$ for $\term{def:orbit-branches}{S}$.

\begin{definition}[Acceptance of a cycle]\label{def:orbit-accept}
Index a proposed $\term{def:orbit-cycle-candidate}{p}$-cycle of $\term{def:orbit-cycle-candidate}{K}$ by a canonical point $u$.
At $i$ use the power tables to require
$\min\{j\ge1:i^{\term{def:orbit-cycle-candidate}{K}^j}=i\}=\term{def:orbit-cycle-candidate}{p}$ and $u\in\{i^{\term{def:orbit-cycle-candidate}{K}^j}:0\le j<\term{def:orbit-cycle-candidate}{p}\}$.
Also require
\begin{equation}\label{eq:orbit-cycle-test}
 i^{(\term{def:orbit-return-reference}{B}^{\term{def:orbit-trial-unit}{d}}\term{def:orbit-cycle-candidate}{K})^j}=i^{\term{def:orbit-cycle-candidate}{K}^j}\qquad(1\le j\le \term{def:orbit-cycle-candidate}{p}).
\end{equation}
\end{definition}

It matters that we compare every intermediate point.
For example, suppose $\term{def:orbit-cycle-candidate}{p}=2$ and $\term{def:orbit-return-reference}{B}^{\term{def:orbit-trial-unit}{d}}$ and $\term{def:orbit-cycle-candidate}{K}$ induce the same
transposition on the proposed pair. Then $(\term{def:orbit-return-reference}{B}^{\term{def:orbit-trial-unit}{d}}\term{def:orbit-cycle-candidate}{K})^2$ and $\term{def:orbit-cycle-candidate}{K}^2$
both fix the pair pointwise. The comparison at $j=1$ rejects
the pair because $\term{def:orbit-return-reference}{B}^{\term{def:orbit-trial-unit}{d}}\term{def:orbit-cycle-candidate}{K}$ fixes $i$ and $\term{def:orbit-cycle-candidate}{K}$ moves it.

\begin{lemma}[Simultaneous acceptance]\label{lem:orbit-accept}
A point $i$ \term{def:orbit-accept}{passes} the \term{def:orbit-accept}{acceptance test}
exactly when $i$ lies on a $\term{def:orbit-cycle-candidate}{p}$-cycle of $\term{def:orbit-cycle-candidate}{K}$ containing $u$
and fixed pointwise by $\term{def:orbit-return-reference}{B}^{\term{def:orbit-trial-unit}{d}}$.
\end{lemma}
\begin{proof}
\proofid{ps:lem:orbit-accept}
\psetup For $0\le j\le \term{def:orbit-cycle-candidate}{p}$ call the equality $i^{(\term{def:orbit-return-reference}{B}^{\term{def:orbit-trial-unit}{d}} \term{def:orbit-cycle-candidate}{K})^j}=i^{\term{def:orbit-cycle-candidate}{K}^j}$ a match at boundary $j$.
\pstep Starting from the automatic match at $0$, a match at $j-1$ gives the criterion for the
next $\term{def:orbit-return-reference}{B}^{\term{def:orbit-trial-unit}{d}} \term{def:orbit-cycle-candidate}{K}$ block
\[
\begin{aligned}
i^{(\term{def:orbit-return-reference}{B}^{\term{def:orbit-trial-unit}{d}} \term{def:orbit-cycle-candidate}{K})^j}=i^{\term{def:orbit-cycle-candidate}{K}^j}&\iff (i^{\term{def:orbit-cycle-candidate}{K}^{j-1}})^{\term{def:orbit-return-reference}{B}^{\term{def:orbit-trial-unit}{d}} \term{def:orbit-cycle-candidate}{K}}=i^{\term{def:orbit-cycle-candidate}{K}^j} \\
&\iff(i^{\term{def:orbit-cycle-candidate}{K}^{j-1}})^{\term{def:orbit-return-reference}{B}^{\term{def:orbit-trial-unit}{d}}}=i^{\term{def:orbit-cycle-candidate}{K}^{j-1}}.
\end{aligned}
\]
\pstep The initial test singles out the $\term{def:orbit-cycle-candidate}{K}$-cycle of
length $\term{def:orbit-cycle-candidate}{p}$ containing $u$, and $j=1,\ldots,\term{def:orbit-cycle-candidate}{p}$ exhausts its points in
\eqref{eq:orbit-cycle-test}.
\end{proof}

Fix a candidate $(K,p)$ and its return reference $B$. For a trial
specify a model $T$, an orbit size $r\le k^2$, a point $1\le u\le r$
and a power $1\le d\le k^{10}$. The model and size are fields of the
\term{def:orbit-record}{common record}. List $k^{O(1)}$ tuples in
$T^p$, indexed from $u$ in successor order.
On $R$ each left change $X$ places one listed tuple on the accepted cycle
and is trivial off it. A model or size mismatch, rejection or a false
optional record bit gives $X=1$ on the whole orbit.
Use the bit at $u$ for the entire tuple. An index bit is fixed by $u$
itself, and all other bits are common to the orbit.
On $\term{def:orbit-branches}{S}$ we know only that $\term{def:orbit-left}{X}\in \term{def:orbit-product}{N_O}$.

\begin{lemma}[Independent choices in a trial]\label{lem:orbit-trial-changes}
One $\term{def:orbit-trial}{t}=\term{def:points}{k}^{O(1)}$ lets the \term{def:orbit-trial}{trial} realize
$\term{def:orbit-left}{X}\term{def:orbit-trial}{V}\term{def:orbit-right}{Y}$ for every listed $\term{def:orbit-left}{X}$ and every right probe $\term{def:orbit-right}{Y}$ on $\term{def:orbit-branches}{S}$
from Lemma~\ref{lem:orbit-end-readings}.
\end{lemma}
\begin{proof}
\proofid{ps:lem:orbit-trial-changes}
\pstep By Lemmas~\ref{lem:orbit-end-readings} and~\ref{lem:orbit-repetitions},
the first $\term{def:orbit-return-reference}{B}$ in each $\term{def:orbit-return-reference}{B}^{\term{def:orbit-trial-unit}{d}}$ run supplies the boundary readings at
$(\term{def:orbit-return-reference}{B}^{\term{def:orbit-trial-unit}{d}}\term{def:orbit-cycle-candidate}{K})^j$, $0\le j\le \term{def:orbit-cycle-candidate}{p}$, at virtual time $0$ in $\term{def:orbit-trial-unit}{V_0}$.
\pstep At the initial boundary the $\term{def:orbit-spacer}{K^j}$ tables
give the cycle and the index of $i$ relative to $u$, so parallel comparison
with the boundary points tests \eqref{eq:orbit-cycle-test} at depth $O(\lb \term{def:points}{k})$.
\pstep On acceptance, Lemma~\ref{lem:orbit-accept} gives $\term{def:orbit-return-reference}{B}^{\term{def:orbit-trial-unit}{d}}=\term{def:orbit-cycle-candidate}{K^p}=1$ on
the cycle points, hence $\term{def:orbit-trial-unit}{V_0}$ and $\term{def:orbit-trial}{V}$
fix each of them.
\pstep For each prescribed entry, Lemma~\ref{lem:orbit-models}
supplies a spelling in $\term{def:orbit-probes}{\DD}$,
Lemma~\ref{lem:orbit-control-tests} gates it by the tests and record bit,
and Lemma~\ref{lem:orbit-confine} restricts it to its point.
\pstep At the right, the final $\term{def:orbit-return-reference}{B}$ supplies
all the $\term{def:orbit-branches}{S}$ probes for every model, including those gated by spacer-table bits.
\pstep Applying Lemma~\ref{lem:orbit-repetitions} to each end of
$\term{def:orbit-trial-unit}{V}_{\term{def:orbit-trial-unit}{0}}^{2\term{def:orbit-trial}{t}}$ gives $\term{def:orbit-trial}{t}=\term{def:points}{k}^{O(1)}$ for the two
disjoint sets of choices, whose values combine as $\term{def:orbit-left}{X}\term{def:orbit-trial}{V}\term{def:orbit-right}{Y}$.
\end{proof}

\subsubsection{Erasing the left change on \texorpdfstring{$S$}{S}}

\localterm{def:orbit-left-change}{Trial after a left change}%
Keep $\term{def:orbit-branches}{S}$ at reference in the \term{def:orbit-trial}{trial} $\term{def:orbit-trial}{V}$.
For an $\term{def:orbit-branches}{R}$ choice with left difference $\term{def:orbit-left}{X}$ put $U_X=\term{def:orbit-left}{X}\term{def:orbit-trial}{V}$.
The subscript $0$ denotes $\term{def:orbit-left}{X}=1$.

\begin{definition}[Initial word]\label{def:orbit-initial}
The initial word of a segment is $I_X=\term{def:orbit-left-change}{U_X}\term{def:orbit-cycle-candidate}{K}\term{def:orbit-trial}{V}$.
\end{definition}

The middle $\term{def:orbit-cycle-candidate}{K}$ moves the points of an accepted cycle one step.
The correction tour must leave those points fixed on $\term{def:orbit-branches}{R}$ and still
reach the destinations of $\term{def:orbit-cycle-candidate}{K}$ on $\term{def:orbit-branches}{S}$. A single power suffices since
on $\term{def:orbit-branches}{S}$ each cycle length of $\term{def:orbit-cycle-candidate}{K}$ is prime to $\term{def:orbit-cycle-candidate}{p}$.

\localterm{def:orbit-tour-edge}{Power edge}%
Use $J=\term{def:orbit-cycle-candidate}{K^p} \term{def:orbit-trial}{V}$, with the final trial $\term{def:orbit-trial}{V}$ available for a right change.
\localterm{def:orbit-point-tour}{Point tour in a segment}%
Choose a \term{def:orbit-universal-tour}{universal point tour} $D_X$ in the symbols
$\term{def:orbit-left-change}{U_X},\term{def:orbit-trial}{V},\term{def:orbit-tour-edge}{J}$, repeating the same choice at every $\term{def:orbit-left-change}{U_X}$.
\localterm{def:orbit-segment}{Segment}%
A segment before the $\term{def:orbit-branches}{S}$ changes is the word
$\term{def:orbit-initial}{I_X}\term{def:orbit-point-tour}{D}_{\term{def:orbit-point-tour}{X}}^{\term{def:orbit-periodic-tail}{n}}$ for $\term{def:orbit-periodic-tail}{n}\ge1$. Allow $\term{def:orbit-branches}{S}$ to change
the right slots of all symbols in the tail $\term{def:orbit-point-tour}{D}_{\term{def:orbit-point-tour}{X}}^{\term{def:orbit-periodic-tail}{n}}$.
Use a single tour in the symbol indices independently of all values.

\localterm{def:orbit-tail}{Tail correction}%
On an \term{def:orbit-active}{active} $\term{def:orbit-branches}{S}$ orbit, Lemma~\ref{lem:orbit-controls}
gives $\term{def:orbit-left}{X}\in \term{def:orbit-product}{N_O}$.
Relative to the actual tail $\term{def:orbit-point-tour}{D}_{\term{def:orbit-point-tour}{X}}^{\term{def:orbit-periodic-tail}{n}}$, the required left difference is
\begin{equation}\label{eq:orbit-Z}
 Z=\term{def:orbit-initial}{I_X^{-1}}\term{def:orbit-initial}{I_0}\term{def:orbit-point-tour}{D}_{\term{def:orbit-point-tour}{0}}^{\term{def:orbit-periodic-tail}{n}}\term{def:orbit-point-tour}{D}_{\term{def:orbit-point-tour}{X}}^{-\term{def:orbit-periodic-tail}{n}}.
\end{equation}
Indeed, the desired equality is $I_X Z D_X^n=I_0D_0^n$.
The product in \eqref{eq:orbit-Z} corrects the initial word and
the tail in that order. Although the choices in the tail must be
fixed before $\term{def:orbit-left}{X}$ is known, each insertion
is conjugated by the prefix leading to it. Those prefixes already
depend on $X$. We use this dependence to realize the two factors
of $Z$ separately.

\begin{lemma}[Boundary readings in the correction tail]\label{lem:orbit-tail-readings}
At an active $\term{def:orbit-branches}{S}$ orbit, fixed choices independent of $\term{def:orbit-left}{X}$ supply
the boundary readings of polynomially many virtual copies of
$\term{def:orbit-point-tour}{D_X}$ and all accessible edge tables
using polynomially many actual copies.
\end{lemma}
\begin{proof}
\proofid{ps:lem:orbit-tail-readings}
\psetup Collect on the left at the canonical frame $\term{def:orbit-frame}{\lambda}$ and let $P$
be the prefix in one tour up to and including a chosen symbol.
\pstep By Lemma~\ref{lem:orbit-trial-changes} the symbols
$\term{def:orbit-left-change}{U_X},\term{def:orbit-trial}{V},\term{def:orbit-tour-edge}{J}$ all offer identical right
probes, independent of $\term{def:orbit-left}{X}$, since $(\term{def:orbit-left}{X}\term{def:orbit-trial}{V})^{-1}(\term{def:orbit-left}{X}\term{def:orbit-trial}{V}\term{def:orbit-right}{Y})=\term{def:orbit-right}{Y}$.
\pstep By Lemmas~\ref{lem:orbit-slots} and~\ref{lem:orbit-repetitions}
such a probe at time $i$ gives the reading at
$\term{def:orbit-frame-motion}{\lambda^{D_X^iP}}$ uniformly in $\term{def:orbit-left}{X}$,
including the initial boundary by taking $P=\term{def:orbit-point-tour}{D_X}$ and $i=-1$.
\pstep Lemma~\ref{lem:orbit-edge-tables} supplies both directions of each edge on the orbit of the starting point under $\term{def:orbit-left-change}{U_X},\term{def:orbit-trial}{V},\term{def:orbit-tour-edge}{J}$.
\pstep This orbit is closed under $\term{def:orbit-tour-edge}{J}\term{def:orbit-trial}{V}^{-1}=\term{def:orbit-cycle-candidate}{K^p}$, hence under $\term{def:orbit-cycle-candidate}{K}^{\pm1}$ on points by Corollary~\ref{cor:orbit-destination}, and Lemma~\ref{lem:orbit-end-readings} supplies the actual $\term{def:orbit-cycle-candidate}{K}$ table on points and probes.
\end{proof}

\localterm{def:orbit-periodic-tail}{Inner returns}%
At a point on a cycle of length $l$ under $\term{def:orbit-point-tour}{D_X}$ put
$h=l|\term{def:outer-auto}{\Out}(\term{def:orbit-model}{T})|$ and write $n=mh+t$ with $0\le t<h$.
When $\term{def:orbit-point-tour}{D_0^h},\term{def:orbit-point-tour}{D_X^h}$ act there by inner automorphisms, let
$b_0,b_X$ be their conjugators in the selected frame.

\begin{lemma}[Erasing the left change]\label{lem:orbit-erase}
There is a polynomial $\term{def:orbit-periodic-tail}{n}$ and a fixed set of $\term{def:orbit-branches}{S}$ choices in
the tail for which the \term{def:orbit-segment}{segment} on $\term{def:orbit-branches}{S}$ has value $\term{def:orbit-initial}{I_0}\term{def:orbit-point-tour}{D}_{\term{def:orbit-point-tour}{0}}^{\term{def:orbit-periodic-tail}{n}}$
for every $\term{def:orbit-branches}{R}$ choice.
\end{lemma}

\begin{proof}
\proofid{ps:lem:orbit-erase}
\psetup Fix the canonical frame $\term{def:orbit-frame}{\lambda}$ at $u$ on an active $\term{def:orbit-branches}{S}$ orbit.
Write $\term{def:orbit-periodic-tail}{l}$ for the $\term{def:orbit-point-tour}{D_X}$-cycle length at $u$,
$\term{def:orbit-periodic-tail}{h}=\term{def:orbit-periodic-tail}{l}|\term{def:outer-auto}{\Out}(\term{def:orbit-model}{T})|$ and $L$ for the number of symbols in the tour.
For a proposed length $\term{def:orbit-periodic-tail}{n}$ put $\term{def:orbit-periodic-tail}{m}=\lfloor \term{def:orbit-periodic-tail}{n}/\term{def:orbit-periodic-tail}{h}\rfloor$, $\term{def:orbit-periodic-tail}{t}=\term{def:orbit-periodic-tail}{n}\bmod \term{def:orbit-periodic-tail}{h}$
and $Y_e=\term{def:orbit-point-tour}{D_0^e}\term{def:orbit-point-tour}{D_X^{-e}}$ for $e=\term{def:orbit-periodic-tail}{t},\term{def:orbit-periodic-tail}{h}$.
Let $P_\nu$ be the prefix before slot $\nu$ in $\term{def:orbit-point-tour}{D_X^e}$.
Use arbitrary defaults for undefined entries of rejected candidates.
\pstep Since $\term{def:orbit-left}{X}\in\term{def:orbit-product}{N_O}$ by Lemma~\ref{lem:orbit-controls}, the tours agree modulo $\term{def:orbit-product}{N_O}$,
so $Y_e\in \term{def:orbit-product}{N_O}$, their $\term{def:orbit-periodic-tail}{l}$th powers fix $u$ and their $\term{def:orbit-periodic-tail}{h}$th powers
act there by inner automorphisms.
\pstep Read $\term{def:orbit-periodic-tail}{l}$ as the first return to $u$ among the virtual boundaries
$\term{def:orbit-point-tour}{D_X^j}$ for $1\le j\le|\term{def:orbit-node}{O}|$ by Lemma~\ref{lem:orbit-tail-readings}
and tabulate $\term{def:orbit-periodic-tail}{m},\term{def:orbit-periodic-tail}{t}$ at each possible $\term{def:orbit-periodic-tail}{h}$ to obtain
\begin{equation}
\label{eq:orbit-tail-power} \term{def:orbit-point-tour}{D}_{\term{def:orbit-point-tour}{0}}^{\term{def:orbit-periodic-tail}{n}}\term{def:orbit-point-tour}{D}_{\term{def:orbit-point-tour}{X}}^{-\term{def:orbit-periodic-tail}{n}}=(\term{def:orbit-point-tour}{D}_{\term{def:orbit-point-tour}{0}}^{\term{def:orbit-periodic-tail}{h}})^{\term{def:orbit-periodic-tail}{m}}\,(\term{def:orbit-point-tour}{D}_{\term{def:orbit-point-tour}{0}}^{\term{def:orbit-periodic-tail}{t}} \term{def:orbit-point-tour}{D}_{\term{def:orbit-point-tour}{X}}^{-\term{def:orbit-periodic-tail}{t}})\,(\term{def:orbit-point-tour}{D}_{\term{def:orbit-point-tour}{X}}^{\term{def:orbit-periodic-tail}{h}})^{-\term{def:orbit-periodic-tail}{m}}.
\end{equation}
\pstep By Lemma~\ref{lem:orbit-tail-readings} read $Y_t,Y_h$ using at most
$eL+1=\term{def:points}{k}^{O(1)}$ virtual boundaries for each $e\le \term{def:orbit-periodic-tail}{h}$ in the
repeated tour $\term{def:orbit-point-tour}{D_X^e}$.
\begin{enumerate}
\item Replacing $\term{def:orbit-left-change}{U_X}$ by $\term{def:orbit-trial}{V}$ inserts $\term{def:orbit-left}{X}^{-1}=\term{def:orbit-trial}{V} \term{def:orbit-left-change}{U_X^{-1}}$ on the left.
\item For each such slot $\nu$ follow $\term{def:orbit-trial}{V},\term{def:orbit-left-change}{U_X^{-1}}$ from the frame
$r=\term{def:orbit-frame-motion}{\lambda^{P_\nu}}$ and compose the resulting orientation with the
inverse starting orientation on the right, obtaining the table of
$\term{def:conjugation}{\Ad}_{r(\term{def:orbit-left}{X}^{-1})}$ for \eqref{eq:reader} since
$r^{\term{def:orbit-trial}{V}\term{def:orbit-left-change}{U_X^{-1}}}=\term{def:conjugation}{\Ad}_{r(\term{def:orbit-left}{X}^{-1})}\circ r$.
\item Multiply in slot order by Lemma~\ref{lem:orbit-slots} to obtain
$\term{def:orbit-frame}{\lambda}(Y_e)=\prod_\nu\term{def:orbit-frame-motion}{\lambda^{P_\nu}}(\term{def:orbit-left}{X}^{-1})$.
\end{enumerate}
\pstep Read the conjugator $\term{def:orbit-periodic-tail}{b_X}$ at $\term{def:orbit-point-tour}{D}_{\term{def:orbit-point-tour}{X}}^{\term{def:orbit-periodic-tail}{h}}$ by \eqref{eq:reader}
from its endpoint table on $\term{def:orbit-probes}{\DD}$ and evaluate
the point-fixing factors of \eqref{eq:orbit-tail-power} by
\[
\begin{aligned}
\term{def:orbit-periodic-tail}{b_0}&=\term{def:orbit-frame}{\lambda}(Y_h)\term{def:orbit-periodic-tail}{b_X}, \\
\term{def:orbit-frame}{\lambda}(\term{def:orbit-point-tour}{D}_{\term{def:orbit-point-tour}{0}}^{\term{def:orbit-periodic-tail}{n}} \term{def:orbit-point-tour}{D}_{\term{def:orbit-point-tour}{X}}^{-\term{def:orbit-periodic-tail}{n}})&=\term{def:orbit-periodic-tail}{b}_{\term{def:orbit-periodic-tail}{0}}^{\term{def:orbit-periodic-tail}{m}}\,\term{def:orbit-frame}{\lambda}(Y_t)\,\term{def:orbit-periodic-tail}{b}_{\term{def:orbit-periodic-tail}{X}}^{-\term{def:orbit-periodic-tail}{m}}.
\end{aligned}
\]
\pstep Lemma~\ref{lem:orbit-models} \term{def:orbit-power-spelling}{spells} $\term{def:orbit-periodic-tail}{b}_{\term{def:orbit-periodic-tail}{0}}^{\term{def:orbit-periodic-tail}{m}},\term{def:orbit-periodic-tail}{b}_{\term{def:orbit-periodic-tail}{X}}^{-\term{def:orbit-periodic-tail}{m}}$
in length $\term{def:points}{k}^{O(1)}$ uniformly in $\term{def:orbit-periodic-tail}{m}$.
\pstep For the initial factor, Lemma~\ref{lem:orbit-tail-readings} gives all six edge maps in
\[
 \term{def:orbit-initial}{I_X^{-1}}\term{def:orbit-initial}{I_0}
 =\term{def:orbit-trial}{V}^{-1}\term{def:orbit-cycle-candidate}{K}^{-1}\term{def:orbit-left-change}{U_X^{-1}}\term{def:orbit-trial}{V}\term{def:orbit-cycle-candidate}{K}\term{def:orbit-trial}{V}\in \term{def:orbit-product}{N_O}
\]
since $\term{def:orbit-left-change}{U_X^{-1}}\term{def:orbit-trial}{V}=\term{def:orbit-trial}{V}^{-1}\term{def:orbit-left}{X}^{-1}\term{def:orbit-trial}{V}$ and every intermediate point stays in the accessible orbit.
\pstep Compose these maps on $\term{def:orbit-probes}{\DD}$ at $u$ to obtain $\term{def:conjugation}{\Ad}_{\term{def:orbit-frame}{\lambda}(\term{def:orbit-initial}{I_X}^{-1}\term{def:orbit-initial}{I_0})}$ and apply the reader of \eqref{eq:reader} to recover $\term{def:orbit-frame}{\lambda}(\term{def:orbit-initial}{I_X^{-1}}\term{def:orbit-initial}{I_0})$.
\pstep Assemble the two factors at polynomial signed cost uniformly
in $\term{def:orbit-left}{X},\term{def:orbit-periodic-tail}{n}$ using the following \term{def:orbit-confined}{gates}.
\begin{enumerate}
\item By Lemmas~\ref{lem:orbit-factor-size} and~\ref{lem:orbit-model-outer},
$\term{def:orbit-periodic-tail}{h}\le |\term{def:orbit-node}{O}||\term{def:outer-auto}{\Out(T)}|=\term{def:points}{k}^{O(1)}$, so parallel comparisons of indices and table entries have depth $O(\lb \term{def:points}{k})$.
\item For each possible $\term{def:orbit-periodic-tail}{l}$ use its fixed $\term{def:orbit-periodic-tail}{m},\term{def:orbit-periodic-tail}{t}$ to spell the products and powers by Lemma~\ref{lem:orbit-models}. The virtual times and the number of factors are bounded independently of $\term{def:orbit-periodic-tail}{n}$ since $\term{def:orbit-periodic-tail}{t}<\term{def:orbit-periodic-tail}{h}$ and only the power spellings depend on $\term{def:orbit-periodic-tail}{m}$.
\item Use Lemmas~\ref{lem:orbit-control-tests} and~\ref{lem:orbit-confine} to keep the selected answer
at $u$ and multiply over $u\le \term{def:points}{k}^2$ and the polynomially many
models of Lemma~\ref{lem:orbit-model-count}.
\end{enumerate}
\pstep Choose $\term{def:orbit-periodic-tail}{n}$ above the resulting uniform interval bound
and apply Lemma~\ref{lem:orbit-repetitions} to the expression for this $\term{def:orbit-periodic-tail}{n}$,
whose probe choices work simultaneously for all $\term{def:orbit-point-tour}{D_X}$ transports, giving
\[
\begin{aligned}
\term{def:orbit-tail}{Z}&=(\term{def:orbit-initial}{I_X^{-1}}\term{def:orbit-initial}{I_0})(\term{def:orbit-point-tour}{D}_{\term{def:orbit-point-tour}{0}}^{\term{def:orbit-periodic-tail}{n}}\term{def:orbit-point-tour}{D}_{\term{def:orbit-point-tour}{X}}^{-\term{def:orbit-periodic-tail}{n}}), \\
\term{def:orbit-initial}{I_X} \term{def:orbit-tail}{Z} \term{def:orbit-point-tour}{D}_{\term{def:orbit-point-tour}{X}}^{\term{def:orbit-periodic-tail}{n}}&=\term{def:orbit-initial}{I_0} \term{def:orbit-point-tour}{D}_{\term{def:orbit-point-tour}{0}}^{\term{def:orbit-periodic-tail}{n}}.
\end{aligned}\qedhere
\]
\end{proof}

\Needspace{12\baselineskip}
\subsubsection{Isolating one entry on \texorpdfstring{$R$}{R}}

Freeze the $\term{def:orbit-branches}{S}$ choices of Lemma~\ref{lem:orbit-erase}, including
in the default segment with $\term{def:orbit-branches}{R}$ at reference.
Consider an $\term{def:orbit-branches}{R}$ orbit with an \term{def:orbit-accept}{accepted cycle}.

\localterm{def:orbit-successor}{Cycle successor}%
Write $\sigma(i)=i^K$ for the cycle successor.

\begin{definition}[Cycle tuple]\label{def:orbit-tuple}
Index $Q\in \term{def:orbit-model}{T}^{\term{def:orbit-cycle-candidate}{p}}$ by the points of the
\term{def:orbit-accept}{accepted cycle}. In canonical labels
the cycle tuple $Q$ prescribes the $\term{def:orbit-branches}{R}$ change
\[
 X_i=\begin{cases}
 Q_i & \text{on the cycle},\\
 1 & \text{off the cycle}.
 \end{cases}
\]
\end{definition}

Track the point $i$ when we collect differences at the
left end of a segment. The first change is read at $i$.
Every later change is read at its successor because the only
step along the cycle has already occurred. The next formula
keeps all these later readings in a single function.

\localterm{def:orbit-response}{Segment response}%
Let $F(\term{def:orbit-tuple}{Q})$ be the \term{def:orbit-left}{left difference} of the \term{def:orbit-segment}{segment}
with \term{def:orbit-tuple}{tuple} $\term{def:orbit-tuple}{Q}$ from the default segment.
\localterm{def:orbit-later}{Later contributions}%
For $a\in \term{def:orbit-model}{T}$ define $f_i(a)$ as the ordered product at $i$ of
the contributions of all $\term{def:orbit-left-change}{U_X}$ slots after the first, with
$\term{def:orbit-singleton}{I_{\sigma(i)}(a)}$ inserted on the left at each such slot.

\begin{lemma}[Response at one point]\label{lem:orbit-response}
On the \term{def:orbit-accept}{accepted} cycle the \term{def:orbit-response}{segment response}
satisfies
\begin{equation}\label{eq:orbit-response}
       \term{def:orbit-response}{F}(\term{def:orbit-tuple}{Q})_i=\term{def:orbit-tuple}{Q}_i\term{def:orbit-later}{f_i}(\term{def:orbit-tuple}{Q}_{\term{def:orbit-successor}{\sigma}(i)}).
\end{equation}
\end{lemma}
\begin{proof}
\proofid{ps:lem:orbit-response}
\psetup Fix a point $i$ on the \term{def:orbit-accept}{accepted} cycle and write $\term{def:orbit-right}{Y}$ for the
right change at a slot with left change $\term{def:orbit-left}{X}$.
\pstep By Lemma~\ref{lem:orbit-trial-changes}, $\term{def:orbit-trial}{V},\term{def:orbit-cycle-candidate}{K^p}$ fix each point of the \term{def:orbit-accept}{accepted} cycle and $\term{def:orbit-branches}{S}$ changes lie in $\term{def:orbit-product}{N_O}$ by Lemma~\ref{lem:orbit-controls}, so only
the single $\term{def:orbit-cycle-candidate}{K}$ in $\term{def:orbit-initial}{I_0}$ moves $i$ to $\term{def:orbit-successor}{\sigma}(i)$ before the
later $\term{def:orbit-left-change}{U_X}$ slots.
\pstep The right change $\term{def:orbit-right}{Y}$ preserves the left difference by $(\term{def:orbit-left}{X} \term{def:orbit-trial}{V} \term{def:orbit-right}{Y})(\term{def:orbit-trial}{V} \term{def:orbit-right}{Y})^{-1}=\term{def:orbit-left}{X}$, so
Lemma~\ref{lem:orbit-slots} gives $\term{def:orbit-response}{F}(\term{def:orbit-tuple}{Q})_i=\term{def:orbit-tuple}{Q_i} \term{def:orbit-later}{f_i}(Q_{\term{def:orbit-successor}{\sigma}(i)})$
in slot order.
\pstep The default prefixes are fixed across repetitions, hence so are the
functions $\term{def:orbit-later}{f_i}$, with $\term{def:orbit-later}{f_i}(1)=1$ from the trivial insertions.
\pstep Each default prefix preserves the cycle setwise, so conjugating
$\term{def:orbit-tuple}{Q}$ by that prefix gives identity off the cycle.
\end{proof}

\localterm{def:orbit-block}{Cycle block}%
Form a cycle block from $\term{def:orbit-cycle-candidate}{p}|\term{def:outer-auto}{\Out}(\term{def:orbit-model}{T})|$ copies of the \term{def:orbit-segment}{segment}.
Allow an $\term{def:orbit-branches}{R}$ change only in the first copy.
\localterm{def:orbit-default}{Default block action}%
When the default block acts by inner automorphisms on the accepted cycle,
write $b\in \term{def:orbit-model}{T}^{\term{def:orbit-cycle-candidate}{p}}$ for their tuple of conjugators.
\localterm{def:orbit-block-letter}{Block letter}%
Write $A_Q=\term{def:orbit-response}{F(Q)}\term{def:orbit-default}{b}$
for the block letter associated to $\term{def:orbit-tuple}{Q}$.

\begin{lemma}[Action of a cycle block]\label{lem:orbit-block-action}
On acceptance, the \term{def:orbit-block}{block} with tuple $\term{def:orbit-tuple}{Q}$
acts by $\term{def:orbit-block-letter}{A_Q}$ on the cycle and agrees with the default block elsewhere.
\end{lemma}
\begin{proof}
\proofid{ps:lem:orbit-block-action}
\psetup Let $H$ denote the action of the default segment on the accepted orbit.
\pstep By Lemmas~\ref{lem:orbit-trial-changes} and~\ref{lem:orbit-controls},
the only nontrivial point motion on the cycle is the single $\term{def:orbit-cycle-candidate}{K}$ in
$\term{def:orbit-initial}{I_0}$, so $H^{\term{def:orbit-cycle-candidate}{p}}$ fixes each cycle point.
\pstep By Lemma~\ref{lem:orbit-factor-action} each component of $H^{\term{def:orbit-cycle-candidate}{p}}$
on the cycle has outer order dividing
$|\term{def:outer-auto}{\Out}(\term{def:orbit-model}{T})|$, hence $H^{\term{def:orbit-cycle-candidate}{p}|\term{def:outer-auto}{\Out}(\term{def:orbit-model}{T})|}$ acts by a
unique tuple $\term{def:orbit-default}{b}$ there since $Z(\term{def:orbit-model}{T})=1$, with
$\term{def:orbit-cycle-candidate}{p}|\term{def:outer-auto}{\Out}(\term{def:orbit-model}{T})|=\term{def:points}{k}^{O(1)}$ by Lemma~\ref{lem:orbit-model-outer}.
\pstep Only the first segment varies, so Lemma~\ref{lem:orbit-response} gives the
block action $\term{def:orbit-response}{F(Q)}H^{\term{def:orbit-cycle-candidate}{p}|\term{def:outer-auto}{\Out}(\term{def:orbit-model}{T})|}$ with $\term{def:orbit-response}{F}(\term{def:orbit-tuple}{Q})=1$
off the cycle.
\end{proof}

Consider the cycle $(1\,2\,3)$ from
Section~\ref{sec:orbit-routing}. We want $z$ at point $1$.
Putting $z$ there also changes the response at its predecessor
$3$. To control that change, put $\alpha$ at $3$ in both trials.
By \eqref{eq:orbit-response},
\[
 \begin{aligned}
 F(z,1,\alpha)&=(z,\ f_2(\alpha),\ \alpha f_3(z)),\\
 F(1,1,\alpha)&=(1,\ f_2(\alpha),\ \alpha).
 \end{aligned}
\]
Taking the first response times the inverse of the second leaves
$(z,1,\alpha f_3(z)\alpha^{-1})$. We can now vary the conjugator
of the unwanted entry while keeping $z$ fixed. The mixed identity
will cancel that entry for every possible value of $f_3(z)$.

\begin{lemma}[Signed constants on a cycle]\label{lem:orbit-cycle-names}
On the \term{def:orbit-accept}{accepted} cycle each fixed tuple has a polynomial-length
\term{def:zero-degree}{degree-zero} signed name in the
\term{def:orbit-block-letter}{block letters}.
\end{lemma}
\begin{proof}
\proofid{ps:lem:orbit-cycle-names}
\psetup Fix a point $i$, put $v=\term{def:orbit-successor}{\sigma}^{-1}(i)$ and take $z\in\term{def:orbit-probes}{\DD}$.
Write $q=\term{def:orbit-later}{f_v}(z)$ and let $\alpha\in \term{def:orbit-model}{T}$ vary.
\pstep Lemma~\ref{lem:orbit-block-action} and \eqref{eq:orbit-response} give
\[
\begin{aligned}
A_{\term{def:orbit-singleton}{I_i}(z)\term{def:orbit-singleton}{I_v}(\alpha)} A_{\term{def:orbit-singleton}{I_v}(\alpha)}^{-1}&=\term{def:orbit-response}{F}(\term{def:orbit-singleton}{I_i}(z)\term{def:orbit-singleton}{I_v}(\alpha))\term{def:orbit-response}{F}(\term{def:orbit-singleton}{I_v}(\alpha))^{-1}
\\
&=\term{def:orbit-singleton}{I_i}(z) \term{def:orbit-singleton}{I_v}\big(\alpha \term{def:orbit-later}{f_v}(z)\alpha^{-1}\big).
\end{aligned}
\]
\pstep When $\term{def:orbit-cycle-candidate}{p}=2$, the additional factors at $i$ cancel by
$\term{def:orbit-later}{f_i}(\alpha)\term{def:orbit-later}{f_i}(\alpha)^{-1}=1$.
\pstep Cancel the entry at $v$ using \eqref{eq:mixed} and the
\term{def:reader-data}{reader data} from Lemma~\ref{lem:orbit-models}.
\begin{enumerate}
\item Choose $\term{def:mixed}{\ell}=\term{def:points}{k}^{O(1)}$ with $\term{def:mixed}{C_\ell}=1$ and $z^\ell=z$ on $\term{def:orbit-probes}{\DD}$, so
$\term{def:mixed}{C_1}\cdots \term{def:mixed}{C_\ell}=1$ by evaluation at $1$.
\item Multiply the pairs in order $s=1,\ldots,\term{def:mixed}{\ell}$ with $\alpha=\term{def:mixed}{C_1}\cdots \term{def:mixed}{C_{s-1}}$.
\end{enumerate}
\pstep All entries off $\{v,i\}$ vanish, and $q=\term{def:orbit-later}{f_v}(z)$ gives
\[
\begin{aligned}
\text{at }v&:\quad(q\term{def:mixed}{C_1})\cdots(q\term{def:mixed}{C_\ell})(\term{def:mixed}{C_1}\cdots \term{def:mixed}{C_\ell})^{-1}=1, \\
\text{at }i&:\quad z^\ell=z.
\end{aligned}
\]
\pstep Each pair has degree $1-1=0$, so a singleton costs $2\term{def:mixed}{\ell}$ signed block letters of
total degree zero and any tuple follows by decomposing each
$\term{def:orbit-tuple}{Q_i}$ in $\term{def:orbit-probes}{\DD}$.
\end{proof}

\localterm{def:orbit-isolated}{Isolated probe}%
An isolated \term{def:orbit-probe}{probe} uses one reference of consecutive \term{def:orbit-segment}{segments}
for its entire offered subgroup. On $\term{def:orbit-branches}{R}$ the left differences are
the requested singletons on the \term{def:orbit-accept}{accepted cycle}, subject to an
optional \term{def:orbit-record}{record bit}. They are trivial on $\term{def:orbit-branches}{S}$ and on $\term{def:orbit-branches}{R}$ under
\term{def:orbit-accept}{rejection} or a false gate.

\begin{lemma}[Isolating one entry]\label{lem:orbit-singleton}
For a fixed model $\term{def:orbit-model}{T}$ and proposed cycle, any polynomial list of
\term{def:orbit-probe}{probes} can be \term{def:orbit-isolated}{isolated} with one common reference
of polynomially many segments.
\end{lemma}

\begin{proof}
\proofid{ps:lem:orbit-singleton}
\psetup Use blocks of $\term{def:orbit-cycle-candidate}{p}|\term{def:outer-auto}{\Out}(\term{def:orbit-model}{T})|=\term{def:points}{k}^{O(1)}$ segments by
Lemma~\ref{lem:orbit-model-outer}. Write $\term{def:orbit-isolated}{W}$
for the requested singleton tuple on the proposed cycle, $\term{def:orbit-default}{b}=\term{def:orbit-block-letter}{A_1}$ for the default action and $N$ for the number of blocks.
For a color class $D$ and $a\in \term{def:orbit-model}{T}$ use the tuple with $\term{def:orbit-tuple}{Q_i}=a$ on $D$ and $\term{def:orbit-tuple}{Q_i}=1$ elsewhere.
\pstep By Lemma~\ref{lem:orbit-cycle-names}, the name for
$\term{def:orbit-isolated}{W}$ in the formal letters
$\term{def:orbit-block-letter}{A_Q}$ uses only successor indices
and constants of $\term{def:orbit-model}{T}$, independently of $\term{def:orbit-default}{b}$ and the functions $\term{def:orbit-later}{f_i}$.
\pstep Alternate two colors around the $\term{def:orbit-cycle-candidate}{p}$-cycle,
using a third at the last point for odd $\term{def:orbit-cycle-candidate}{p}$ and an empty third class
for $\term{def:orbit-cycle-candidate}{p}=2$, so no point shares its successor's color.
\pstep Build an \term{def:candidate}{inverse candidate} on each color class $D$ with the coefficients of
Lemma~\ref{lem:orbit-cycle-names}.
\begin{enumerate}
\item Since $\term{def:orbit-tuple}{Q_i}=a$ and $Q_{\term{def:orbit-successor}{\sigma}(i)}=1$ for $i\in D$, \eqref{eq:orbit-response} gives $(\term{def:orbit-block-letter}{A_Q})_i=a \term{def:orbit-default}{b_i}$ there.
\item Use $a=\term{def:mixed}{C_1},\ldots,\term{def:mixed}{C_{\ell-1}}$ successively to spell $\term{def:orbit-default}{b_i^{-1}}$ since
$\term{def:orbit-default}{b_i}(\term{def:mixed}{C_1}\term{def:orbit-default}{b_i})\cdots(\term{def:mixed}{C_{\ell-1}}\term{def:orbit-default}{b_i})=1$.
\item Append that spelling to the block for $a$ to obtain $a$ itself, then substitute
the constant words into $x^{-1}=\term{def:mixed}{C_1}x \term{def:mixed}{C_2} x\cdots x \term{def:mixed}{C_\ell}$ at cost $O(\term{def:mixed}{\ell}^2)$ per
block letter $x$.
\end{enumerate}
\pstep \term{def:merge-candidates}{Merge} the three candidates twice by Lemma~\ref{lem:merge-inv} with degree-zero names
for $(\term{def:mixed}{C_j},\ldots,\term{def:mixed}{C_j})$ from Lemma~\ref{lem:orbit-cycle-names}.
\pstep At each point a color candidate \term{def:candidate-success}{succeeds},
giving $\term{def:orbit-block-letter}{A_Q^{-1}}$ everywhere with a
common polynomial length since the substituted coefficients in each
merge are fixed independently of $\term{def:orbit-tuple}{Q}$ and every argument has unit
weight in Lemma~\ref{lem:merge-weight} and Corollary~\ref{cor:merge-length}.
\pstep Give $\term{def:orbit-default}{b}$ and its powers degree-zero names.
\begin{enumerate}
\item Name singleton $\term{def:orbit-probes}{\DD}$-constants by Lemma~\ref{lem:orbit-cycle-names} and
conjugate their names by $\term{def:orbit-block-letter}{A_1}$, adding degree $1-1=0$.
\item Apply the reader to the constants and their conjugates to get $\term{def:orbit-singleton}{I_i}(\term{def:orbit-default}{b_i})$,
multiply over $i$ for $\term{def:orbit-default}{b}$, and reverse with opposite signs
for $\term{def:orbit-default}{b}^{-1}$.
\item Substitute the names of $\term{def:orbit-default}{b}$ and diagonal constants into
Lemma~\ref{lem:orbit-models} to \term{def:orbit-power-spelling}{spell} $\term{def:orbit-default}{b}^N$ in length $\term{def:points}{k}^{O(1)}$ uniformly in $N$.
\end{enumerate}
\pstep With $s$ the common inverse length, $P_N$ the signed name for $W\term{def:orbit-default}{b}^N$ and $L$ the degree-zero name for $\term{def:orbit-default}{b}^{-1}$, Lemma~\ref{lem:exactlength} with $B_0=\term{def:orbit-block-letter}{A_1}$ gives
\[
 \begin{aligned}
 |P_N^+|+s(1+|L^+|)&\le (s+1)(|P_N|+s|L|+1)\le \term{def:points}{k}^{O(1)},\\
 N\ge |P_N^+|+s(1+|L^+|)&\ \Longrightarrow\ A_{Q_1}\cdots A_{Q_N}=W \term{def:orbit-default}{b}^N .
 \end{aligned}
\]
\pstep Fix the choices in the following order so the default block is
common to all requested probes, all $a\in\term{def:orbit-offered}{C_z}$
and all requested gates.
\begin{enumerate}
\item Choose one $N$ above the maximum of the uniform thresholds and form all positive
spellings symbolically, indexing each $\term{def:orbit-tuple}{Q}$
from $u$ in successor order.
\item Apply Lemma~\ref{lem:orbit-trial-changes} once to the union
of the tuples actually occurring in these spellings, a polynomial list
fixed before $t$, gating each tuple by model, \term{def:orbit-accept}{acceptance}
and the requested common bit.
\item Fix the same tail and the same $\term{def:orbit-branches}{S}$ choices by Lemma~\ref{lem:orbit-erase}
for every tuple, including the default.
\end{enumerate}
\pstep Compare all outcomes against $N$ default blocks, acting by
$\term{def:orbit-default}{b}^N$ on an accepted cycle.
\begin{itemize}
\item On $\term{def:orbit-branches}{R}$ under \term{def:orbit-accept}{rejection} or a \term{def:orbit-probe}{false gate},
every $\term{def:orbit-tuple}{Q}=1$ and every block agrees with the default.
\item On \term{def:orbit-accept}{accepted} $\term{def:orbit-branches}{R}$ points with a \term{def:orbit-probe}{true gate}, the left difference is $(W \term{def:orbit-default}{b}^N)\term{def:orbit-default}{b}^{-N}=W$ on the cycle
and $1$ outside.
\item On $\term{def:orbit-branches}{S}$ erase each segment change by Lemma~\ref{lem:orbit-erase}.\qedhere
\end{itemize}
\end{proof}

\subsubsection{Reading a row in the opposite child}

\localterm{def:orbit-point-trial}{Trial at a point}%
For fixed $(K,p),d,T,r,u$ a trial at $u$ uses one reference for the
\term{def:orbit-isolated}{isolated probes} for every $z\in\term{def:orbit-probes}{\DD}$,
the entries of their offered subgroups and the \term{def:orbit-confined}{gated}
copies. It consists of whole segments, each of which uses the cycle
trial $\term{def:orbit-trial}{V}$ internally.
\localterm{def:orbit-row}{Row}%
Concatenate \term{def:orbit-point-trial}{trials} of every type, including every choice of $u$,
to form a row. Precede each trial by a positive word in $x,y$, possibly empty.
\localterm{def:reference-row}{Reference row}%
Let $R_0$ be the \term{def:orbit-row}{row} with the $\term{def:orbit-branches}{S}$ choices in place and
the $\term{def:orbit-branches}{R}$ choices at reference.
\localterm{def:orbit-signal}{Family of signals}%
If a trial has prefix $P$ in $\term{def:reference-row}{R_0}$, its family of signals
consists of the transported left differences $\term{def:conjugation}{\Ad_P}(X)$.

\localterm{def:orbit-cover}{Covering row}%
A \term{def:orbit-row}{row} covers the \term{def:orbit-active}{active} points if all its \term{def:orbit-signal}{families}
are trivial on $\term{def:orbit-branches}{S}$ and on each \term{def:orbit-active}{active} $\term{def:orbit-branches}{R}$ orbit the following
holds. Each nontrivial family supplies all of $\term{def:orbit-probes}{\DD}$ and its
\term{def:orbit-confined}{gated} copies at one point in a common orientation.
These points exhaust the orbit.

\begin{lemma}[Covering the active points]\label{lem:orbit-row}
There exists a \term{def:orbit-cover}{covering row} of
polynomial length in units of trials and spacer letters.
\end{lemma}

\begin{proof}
\proofid{ps:lem:orbit-row}
\psetup Let $\mathcal C$ be the candidate list from
Lemma~\ref{lem:orbit-cycles} and $\mathcal M$ the set of models.
For each $(K,p)\in\mathcal C$ fix its return reference $B$ using
the two child solutions. Keep this $B$ unchanged as the return power varies.
\pstep Form one \term{def:orbit-point-trial}{trial at a point} by
Lemma~\ref{lem:orbit-singleton} for every choice
\[
 ((K,p),d,T,r,u),\qquad 1\le d\le k^{10},\quad
 T\in\mathcal M,\quad 1\le u\le r\le k^2.
\]
The number of references is at most $|\mathcal C|k^{10}|\mathcal M|k^4
=k^{O(1)}$ by Lemmas~\ref{lem:orbit-cycles} and~\ref{lem:orbit-model-count}.
Orbits of the same model and size use the same list, even if different
trials succeed on them.
\pstep Use $x,y$ and one symbol for each reference as the alphabet
of the \term{def:orbit-universal-tour}{universal tour} in
Lemma~\ref{lem:orbit-tour} on at most $k^2$ points. Retain each trial
occurrence with its preceding spacer and discard any trailing spacer
to form $\term{def:reference-row}{R_0}$.
\pstep To verify coverage, now fix an active $R$ orbit $O$.
By Lemma~\ref{lem:orbit-cycles} some listed $K$ has a $p$-cycle on $O$.
For this candidate's $B$, Lemma~\ref{lem:orbit-return} gives a single
$d\le k^{10}$ fixing the whole cycle under $B^d$. Choose $u$ on it.
The trial for this candidate, $d$, the model of $O$, $r=|O|$ and $u$
therefore accepts by Lemma~\ref{lem:orbit-accept}.
\pstep For every starting point $i$ the tour traverses this trial's
edge out of $u$, since $x,y$ act transitively and $|O|\le k^2$ by
Lemma~\ref{lem:orbit-factor-size}. Its prefix $P$ satisfies $i^P=u$.
Thus Lemma~\ref{lem:orbit-singleton} supplies the entire
\term{def:orbit-signal}{family} at $i$ in the orientation of
$\term{def:conjugation}{\Ad_P}$. Rejected trials give only identities.
\pstep On $S$, Lemma~\ref{lem:orbit-erase} gives the same segment value
$\term{def:orbit-initial}{I_0}\term{def:orbit-point-tour}{D}_0^n$ for
every trial choice on $\term{def:orbit-branches}{R}$.
Hence every signal is trivial on $\term{def:orbit-branches}{S}$.
\end{proof}

\localterm{def:orbit-header}{Header}%
Use Lemma~\ref{lem:orbit-controls} separately for left differences
on $\term{def:orbit-branches}{S}$. For request $W_j$ take the resulting common reference $a_0$
and a header variant $a_j$ with $a_j a_0^{-1}=W_j$ on $\term{def:orbit-branches}{S}$.
For the trivial request use the identity variant.

On $\term{def:orbit-branches}{R}$ we know only that $\term{def:orbit-header}{a_j} \term{def:orbit-header}{a_0^{-1}}\in \term{def:orbit-product}{N_O}$.

\localterm{def:orbit-header-tail}{Required tail value}%
The tail following the \term{def:orbit-header}{header} must give the left difference
\begin{equation}\label{eq:orbit-header}
 P=\term{def:orbit-header}{a_j^{-1}}\term{def:orbit-header}{W_j} \term{def:orbit-header}{a_0}\in \term{def:orbit-product}{N_O}
\end{equation}
on $\term{def:orbit-branches}{R}$.
Indeed the resulting difference is $\term{def:orbit-header}{a_j} P \term{def:orbit-header}{a_0^{-1}}$.
We first explain how a row reveals the information needed to
compute \eqref{eq:orbit-header} on an \term{def:orbit-active}{active} $\term{def:orbit-branches}{R}$ orbit.

\localterm{def:orbit-temporary}{Temporary labels}%
Let the first nontrivial \term{def:orbit-signal}{family} at $i$ read
$(\gamma_i(z))_{z\in\term{def:orbit-probes}{\DD}}$ in canonical labels.
The temporary labels at $i$ are obtained by applying $\gamma_i^{-1}$.
\localterm{def:orbit-reading}{Reading a row}%
A reading supplies, at each output point, the point and $\term{def:orbit-probes}{\DD}$
tables of each letter and \term{def:orbit-header}{header} in
\term{def:orbit-temporary}{temporary labels}, together with the
\term{def:orbit-record}{common record}. We encode a bit by a prescribed
nonidentity constant in these labels for true and $1$ for false.
All changes must be trivial on $\term{def:orbit-branches}{S}$.

\localterm{def:orbit-row-pattern}{Tour of row boundaries}%
Use the \term{def:orbit-cover}{covering row} $\term{def:reference-row}{R_0}$ from Lemma~\ref{lem:orbit-row}
in a \term{def:orbit-universal-tour}{universal point tour} in the symbols $\term{def:reference-row}{R_0}w$.
Here $w$ may be empty, a letter of $\term{def:orbit-alphabet}{\mathcal X}$ or a header word.
Append one row for the final vertex and keep the spacers identical
on both sides.

\begin{lemma}[Reading probes at row boundaries]\label{lem:orbit-row-boundaries}
A polynomial-length signed product of \term{def:orbit-probe}{probe} readings at
boundaries preceding rows in the \term{def:orbit-row-pattern}{tour}
can be \term{def:orbit-moving}{realized} in polynomially many repetitions without changing
the tail on $\term{def:orbit-branches}{S}$.
\end{lemma}
\begin{proof}
\proofid{ps:lem:orbit-row-boundaries}
\psetup Take the covering row $\term{def:reference-row}{R_0}$ of
Lemma~\ref{lem:orbit-row}. Fix a product of $s$ signed readings and
let $P$ denote the prefix of the \term{def:orbit-row-pattern}{tour}
up to each chosen row.
\pstep At each row start the prefix $P$ transports the \term{def:orbit-probe}{probe} by
$\term{def:conjugation}{\Ad}_P$ in every tour copy, with the same transport for
the full offered subgroup $\term{def:orbit-offered}{C_z}$ from Lemma~\ref{lem:orbit-singleton}.
\pstep Lemma~\ref{lem:orbit-repetitions} therefore gives the $s$ signed factors in
order while unused rows remain at $\term{def:reference-row}{R_0}$ and
Lemma~\ref{lem:orbit-erase} keeps the $\term{def:orbit-branches}{S}$ tail fixed.
\end{proof}

\begin{lemma}[Reading tables from a row]\label{lem:orbit-row-tables}
Polynomially many copies of a \term{def:orbit-cover}{covering row}
suffice for a \term{def:orbit-reading}{reading} on every
\term{def:orbit-active}{active} $\term{def:orbit-branches}{R}$ orbit.
\end{lemma}
\begin{proof}
\proofid{ps:lem:orbit-row-tables}
\psetup For each model $\term{def:orbit-model}{T}$ use
the probe list of Lemma~\ref{lem:orbit-models} and choose
$z_0\in\term{def:orbit-probes}{\DD}\setminus\{1\}$. At a visit let $\term{def:orbit-gate}{b_h}$ indicate whether
family $h$ has a nontrivial signal there. At the initial vertex take
family $j$ as a candidate for the first nontrivial family and write
$\term{def:orbit-signal}{a_z}$ for its signals. Use a separate interval for each model,
using only the families of that model and naming vertices by
indices in this polynomial list.
\pstep The tour of Lemma~\ref{lem:orbit-tour} in
$\term{def:orbit-row-pattern}{R_0w}$ visits every point since
$\term{def:reference-row}{R_0^{-1}}(\term{def:reference-row}{R_0} w)=w$ for $w=x,y$, and a family \term{def:orbit-cover}{covering} $i$ in
Lemma~\ref{lem:orbit-row} distinguishes $i$ from each
$j\ne i$ by a nonidentity \term{def:orbit-probe}{probe}.
\pstep Construct the signed expressions for candidate $j$ assuming its
initial list $(\term{def:orbit-signal}{a_z})_z$ is nontrivial.
\begin{enumerate}
\item Use this list as the constants in Corollary~\ref{cor:lookup}, where
each signal for $z_0$ at any boundary belongs in these labels to
$\term{def:orbit-probes}{\DD}$, so comparison with $1$ gives $\term{def:orbit-gate}{b_h}$.
\item By Lemma~\ref{lem:bits}, the first true $\term{def:orbit-gate}{b_h}$ names the vertex
at each visit since each family is supported at one point and the
row covers every point.
\item At the initial vertex obtain $\term{def:orbit-confined}{d_z}$ by \term{def:orbit-confined}{gating}
$\term{def:orbit-signal}{a_z}$ with $\bigwedge_{h<j}\neg \term{def:orbit-gate}{b_h}$.
\end{enumerate}
\pstep For any proposed output $v$ computed in the candidate labels,
select the first valid answer by two applications of the
\term{def:reader}{reader} in \eqref{eq:reader},
\[
\begin{aligned}
v'&=\term{def:reader}{\Phi}\big((\term{def:orbit-confined}{d_z})_z,(v \term{def:orbit-confined}{d_z} v^{-1})_z\big), \\
v''&=\term{def:reader}{\Phi}\big((\term{def:orbit-signal}{a_z})_z,(v'\term{def:orbit-signal}{a_z}(v')^{-1})_z\big).
\end{aligned}
\]
\pstep Only the first \term{def:orbit-cover}{nontrivial family} contributes to the ordered product of the $v''$.
\begin{itemize}
\item If $\term{def:orbit-signal}{a_z}=1$ throughout, the candidate's lookups need not be
correct, but $\term{def:reader}{\Phi}$ still gives $v''=1$ regardless of $v'$.
\item For a \term{def:orbit-cover}{nontrivial family}, $\term{def:orbit-signal}{a_z}=\gamma(z)$
for one automorphism $\gamma$ of $\term{def:orbit-model}{T}$, so the reader gives
$v''=\gamma(\gamma^{-1}(v'))=v'$ by applying $\gamma$ to
\eqref{eq:reader}, while the first gate gives $v'=v$ at
$j=\min\{h:\term{def:orbit-gate}{b_h}=1\}$ and $v'=1$ at all later indices.
\end{itemize}
\pstep At a visit from $i$ to $j$ select the signals of the first
matching family at $j$ using the bits $\term{def:orbit-gate}{b_h}$, so a prefix with
canonical map $\eta$ gives $(\term{def:orbit-temporary}{\gamma_i^{-1}}
\eta\term{def:orbit-temporary}{\gamma_j}(z))_{z\in\term{def:orbit-probes}{\DD}}$ in temporary labels.
\pstep Recover the remaining tables from the boundary readings.
\begin{enumerate}
\item For consecutive permutations $\theta,\eta$ on $\term{def:orbit-probes}{\DD}$ take
$\theta^{-1}\eta$ as the edge map for $\term{def:reference-row}{R_0}w$.
\item Follow the inverse empty edge and then $\term{def:reference-row}{R_0}w$ to recover $w$.
\item At the start read each \term{def:orbit-record}{record} bit by testing its \term{def:orbit-confined}{gated} \term{def:orbit-probe}{probe} for $z\ne1$ against $1$.
\end{enumerate}
\pstep Lemma~\ref{lem:orbit-row-boundaries} \term{def:orbit-moving}{realizes} the signed expressions in $\term{def:points}{k}^{O(1)}$
rows without changing the $\term{def:orbit-branches}{S}$ tail.
\end{proof}

\localterm{def:orbit-canonical}{Canonical frame at a vertex}%
The canonical frame of a temporarily labeled vertex is its
\term{def:orbit-index}{canonical point index} together with the change of labels on $\term{def:orbit-probes}{\DD}$.
\localterm{def:orbit-marked}{Marked set}%
For vertex $i$ let $M_i$ consist of the words $w\in\term{def:orbit-raw}{\mathcal W}$
fixing $i$ and inducing the identity on $\term{def:orbit-probes}{\DD}$ there.

\begin{proof}[Proof of Proposition~\ref{prop:orbit-split}]
\proofid{ps:prop:orbit-split}
\psetup For a request $\term{def:orbit-header}{W_j}$ with header $\term{def:orbit-header}{a_j}$ and starting frame $\term{def:orbit-frame}{\lambda}$, write
$\term{def:orbit-frame-motion}{\mu}=\term{def:orbit-frame-motion}{\lambda}^{\term{def:orbit-header}{a_j}^{-1}}$. On $\term{def:orbit-branches}{R}$ put $z_0=\term{def:orbit-frame}{\lambda}(\term{def:orbit-header}{a_j^{-1}}\term{def:orbit-header}{a_0})$.
By Lemma~\ref{lem:orbit-child-image} both child differences lie in $\term{def:orbit-product}{N_O}$ on each active orbit. Use the cycle selection of Lemma~\ref{lem:orbit-cycles} and the powers $\term{def:orbit-return-reference}{B}^{\term{def:orbit-trial-unit}{d}}$ of Lemma~\ref{lem:orbit-return} for the trials in the covering row.
\pstep If $\term{def:orbit-branches}{R}=\varnothing$ or $\term{def:orbit-branches}{S}=\varnothing$ the other child
\term{def:orbit-solution}{solves} the reduced family, so assume both branches are nonempty.
\pstep \term{def:orbit-prepared}{Prepare} the header and use the \term{def:orbit-reading}{readings} of
Lemma~\ref{lem:orbit-row-tables} on each \term{def:orbit-active}{active} $\term{def:orbit-branches}{R}$ orbit
to compute each $\term{def:orbit-marked}{M_i}$ from the point and $\term{def:orbit-probes}{\DD}$ tables for
$\term{def:orbit-raw}{\mathcal W}$, invariant under relabeling since $\gamma\,1\,\gamma^{-1}=1$.
\pstep For $i\ne j$ Lemma~\ref{lem:orbit-raw} gives $w\in \term{def:orbit-marked}{M_j}\setminus
\term{def:orbit-marked}{M_i}$ with nontrivial inner action at $i$ and identity at $j$, so matching the marked
set to the record identifies every index, with the unique index $1$
when $|\term{def:orbit-node}{O}|=1$.
\pstep Recover the change of labels one $z\in \term{def:orbit-probes}{\DD}$ at a time.
\begin{enumerate}
\item In the common record take the first $w\in\term{def:orbit-raw}{\mathcal W}$ fixing $i$
and acting by $\term{def:conjugation}{\Ad_z}$ there in canonical labels, available by Lemma~\ref{lem:orbit-raw}.
\item Compare its observed table $\term{def:orbit-temporary}{\gamma_i^{-1}}\term{def:conjugation}{\Ad_z}\term{def:orbit-temporary}{\gamma_i}=\term{def:conjugation}{\Ad}_{\term{def:orbit-temporary}{\gamma_i}^{-1}(z)}$
with each $\term{def:conjugation}{\Ad_y}$ for $y\in\term{def:orbit-probes}{\DD}$.
\end{enumerate}
\pstep Since $\langle\term{def:orbit-probes}{\DD}\rangle=\term{def:orbit-model}{T}$, the match is unique and extends
to any decomposition $a=z_1\cdots z_t$ by
\[
\begin{aligned}
\term{def:conjugation}{\Ad_y}=\term{def:conjugation}{\Ad}_{y'}&\Longrightarrow(y')^{-1}y\in Z(\term{def:orbit-model}{T})=1, \\
\term{def:orbit-temporary}{\gamma_i^{-1}}(a)&=\prod_j\term{def:orbit-temporary}{\gamma_i^{-1}}(z_j).
\end{aligned}
\]
\pstep Evaluate the requested entry in the recovered \term{def:orbit-canonical}{canonical
frame}.
\begin{enumerate}
\item At the initial vertex $i$ use $\term{def:orbit-frame}{\lambda}=\term{def:orbit-temporary}{\gamma_i^{-1}}\circ\operatorname{pr}_i$, so the inverse header table gives $\term{def:orbit-frame-motion}{\mu}$ in the same output labels.
\item Follow $\term{def:orbit-header}{a_0}$ from $\term{def:orbit-frame-motion}{\mu}$ to obtain $\term{def:orbit-frame-motion}{\lambda}^{\term{def:orbit-header}{a_j}^{-1}\term{def:orbit-header}{a_0}}$, an inner change since
$\term{def:orbit-header}{a_j^{-1}}\term{def:orbit-header}{a_0}\in \term{def:orbit-product}{N_O}$, and apply the reader to recover $z_0$.
\item At the destination $v=i^{\term{def:orbit-header}{a_j^{-1}}}$ read the requested bit from the common record and the canonical index of $v$. Apply $\term{def:orbit-temporary}{\gamma_v^{-1}}$ to the requested $\term{def:orbit-probes}{\DD}$ spelling there and then the inverse header's temporary map, taking $1$ on a mismatch.
\end{enumerate}
\pstep The family indices, canonical indices and individual
$\term{def:orbit-probes}{\DD}$ entries each have $\term{def:points}{k}^{O(1)}$ possibilities,
so parallel table equality $\bigwedge_{z\in\term{def:orbit-probes}{\DD}}(x_z=y_z)$ and
a bounded number of successive lookups cost depth $O(\lb \term{def:points}{k})$
before the reader and products.
\pstep With $\term{def:orbit-frame}{\lambda}$ in the initial temporary labels, apply the
two reader gates of Lemma~\ref{lem:orbit-row-tables} to the final
answer of each candidate family and \term{def:orbit-header-tail}{realize}
\eqref{eq:orbit-header} by Lemma~\ref{lem:orbit-row-boundaries} for all
requests in $\term{def:points}{k}^{O(1)}$ repetitions of one tail reference, obtaining on $\term{def:orbit-branches}{R}$
\[
\begin{aligned}
\term{def:orbit-frame}{\lambda}(\term{def:orbit-header-tail}{P})&=\term{def:orbit-frame-motion}{\mu}(\term{def:orbit-header}{W_j})z_0=\term{def:orbit-frame}{\lambda}(\term{def:orbit-header}{a_j^{-1}} \term{def:orbit-header}{W_j} \term{def:orbit-header}{a_0}), \\
\term{def:orbit-header}{a_j} \term{def:orbit-header-tail}{P} \term{def:orbit-header}{a_0^{-1}}&=\term{def:orbit-header}{a_j}(\term{def:orbit-header}{a_j^{-1}} \term{def:orbit-header}{W_j} \term{def:orbit-header}{a_0})\term{def:orbit-header}{a_0^{-1}}=\term{def:orbit-header}{W_j}.
\end{aligned}
\]
\pstep On $\term{def:orbit-branches}{S}$ the unchanged tail gives $\term{def:orbit-header-tail}{P}=1$ and $\term{def:orbit-header}{a_j}
\term{def:orbit-header}{a_0^{-1}}=\term{def:orbit-header}{W_j}$ by the header \term{def:orbit-header}{prescription}, so Lemma~\ref{lem:orbit-controls} preserves
shared tests and the common spacers cancel.
\pstep Differing binary headers distinguish the words since all replacements preserve counts
in $\term{def:orbit-alphabet}{\mathcal X}$, and the bounded number of tour,
\term{def:orbit-prepared}{preparation}, segment and row stages costs $(\term{def:points}{k}^{O(1)})^{O(1)}=\term{def:points}{k}^{O(1)}$ times the
maximum child and fixed length, including $\term{def:orbit-companion}{C^*}$ by Lemma~\ref{lem:orbit-companion}.
\end{proof}

\subsubsection{Restoring the auxiliary tests}

At the split we removed the maximal auxiliary tests. To restore
them we put the same change in two different sets of slots.
The sets must give equal sums in every abelian target and still
let us choose the order of the changes on the simple nodes.

Recall $abba$ and $baab$ from Section~\ref{sec:post}.
The useful feature of the two sets of positions is that only one
contains $0$. Put copies of a change $X$ in even slots, using one
set on each side, and put the same $Y$ in the first odd slot on
both sides. Exactly one $X$ then precedes $Y$ on one side and
none on the other. After we space the slots by a joint return,
this difference in order will give a commutator at the selected
point. Equal sums will hide the change from every removed test.

\localterm{def:orbit-equal-sums}{Equal auxiliary sums}%
For stride $2e$, take disjoint finite sets $I,J\subseteq\Z_{\ge0}$
with $|I|=|J|$ and $0\in I$. We say their auxiliary sums agree if
for every reference $B$, offset $a\in\Z$, removed \term{def:orbit-tests-action}{auxiliary test} $\term{def:orbit-tests-action}{\chi}$
and $X\in\operatorname{dom}\term{def:orbit-tests-action}{\chi}$,
\[
 \sum_{i\in I}\term{def:orbit-tests-action}{\chi}(\term{def:conjugation}{\Ad_{B^{a+2ei}}}(X))=
 \sum_{i\in J}\term{def:orbit-tests-action}{\chi}(\term{def:conjugation}{\Ad}_{B^{a+2ei}}(X)).
\]
\begin{lemma}[Equal sums at every stride]\label{lem:orbit-collision}
One pair $\term{def:orbit-equal-sums}{I},\term{def:orbit-equal-sums}{J}$ of index sets bounded by $O(\term{def:points}{k}^7)$ has
\term{def:orbit-equal-sums}{equal auxiliary sums} for every integer $\term{def:orbit-equal-sums}{e}\ge1$.
\end{lemma}
\begin{proof}
\proofid{ps:lem:orbit-collision}
\psetup Take $\term{def:orbit-equal-sums}{I},\term{def:orbit-equal-sums}{J}$ from Corollary~\ref{cor:allabelian} before fixing $\term{def:orbit-equal-sums}{e}$, a reference $B$,
a removed test $\term{def:orbit-tests-action}{\chi}:D\to C$, an element $X\in D$
or an offset $\term{def:orbit-equal-sums}{a}\in\Z$.
\pstep By Lemma~\ref{lem:orbit-factor}, $\term{def:orbit-action}{\psi_O}$ factors through an assignment $\term{def:actions}{\rho_0}$
with $\ker\term{def:actions}{\rho_0}\le\ker\term{def:orbit-tests-action}{\chi}\le D$, so $\term{def:orbit-tests-action}{\chi}$ induces an abelian map
$\bar\chi$ on $K=\term{def:actions}{\rho_0}(D)\le\term{def:symmetric}{\Sym_k}$.
\pstep Since $D$ is normal by Lemma~\ref{lem:orbit-test-normal}, the permutation
$x=\term{def:actions}{\rho_0}(B^{2\term{def:orbit-equal-sums}{e}})$ normalizes $K$ and $z=\term{def:actions}{\rho_0}(\term{def:conjugation}{\Ad}_{B^a}(X))$ belongs to $K$.
\pstep Corollary~\ref{cor:allabelian} gives equal sums over $\term{def:orbit-equal-sums}{I},\term{def:orbit-equal-sums}{J}$ for the
\term{def:abelian-sequence}{abelian sequence}
\[
  u(i)=\bar\chi(x^izx^{-i})=\term{def:orbit-tests-action}{\chi}(\term{def:conjugation}{\Ad}_{B^{a+2\term{def:orbit-equal-sums}{e}i}}(X)).\qedhere
\]
\end{proof}
\localterm{def:orbit-joint-return}{Joint return}%
For a reference $b$ of the \term{def:orbit-reduced}{reduced family}, let $e$ be the
least positive integer for which $\term{def:conjugation}{\Ad}_{b^e}$ fixes both singletons
$\term{def:orbit-singleton}{I_u}(z),\term{def:orbit-singleton}{I_u}(w)$. We call $e$ their joint return.

\begin{lemma}[Preparing the operands]\label{lem:orbit-operands}
For $z,w\in\term{def:orbit-probes}{\DD}$ the two singletons
and their inverses admit a common \term{def:orbit-prepared}{preparation}
conditioned on each possible \term{def:orbit-joint-return}{joint return}.
\end{lemma}
\begin{proof}
\proofid{ps:lem:orbit-operands}
\psetup For the reduced reference $\term{def:orbit-solution}{b}$, let $e_z,e_w$ be the orbit lengths of $\term{def:orbit-singleton}{I_u}(z),\term{def:orbit-singleton}{I_u}(w)$
under $\term{def:conjugation}{\Ad_b}$ and write $\term{def:orbit-joint-return}{e}=\lcm(e_z,e_w)$.
\pstep By Lemmas~\ref{lem:orbit-factor-action} and~\ref{lem:orbit-models},
conjugation sends a singleton to a singleton with entry in
$\term{def:orbit-probes}{\DD}$, so
$\term{def:orbit-joint-return}{e}\le e_z e_w\le (|\term{def:orbit-node}{O}||\term{def:orbit-probes}{\DD}|)^2\le(\term{def:points}{k}^2|\term{def:orbit-probes}{\DD}|)^2$ by Lemma~\ref{lem:orbit-factor-size} even if one entry is trivial.
\pstep Test all possible joint returns $\term{def:orbit-joint-return}{e}$ in parallel.
\begin{enumerate}
\item At $u$ compare the transported entries under each trial power of $\term{def:orbit-solution}{b}$ with $z,w$,
since a nonidentity entry at $u$ determines its transported singleton.
\item Select the least \term{def:orbit-joint-return}{joint return} by balanced conjunctions.
\end{enumerate}
\pstep For each $\term{def:orbit-joint-return}{e}$ use Lemma~\ref{lem:orbit-controls} to
\term{def:orbit-prepared}{prepare} $X,Y$ and the inverse changes with one reference $B=\term{def:orbit-solution}{b}^m$, \term{def:orbit-controls}{gating} on the
return, key and bit and prescribing $1$ on unselected and newly maximal simple nodes.
\pstep On selected nodes the inverse changes give $\term{def:orbit-singleton}{I_u}(z^{-1}),\term{def:orbit-singleton}{I_u}(w^{-1})$ and the joint
return gives
\[
\begin{aligned}
\term{def:conjugation}{\Ad}_{\term{def:orbit-restored-interval}{B}^e}(X)&=\term{def:conjugation}{\Ad}_{\term{def:orbit-solution}{b}^e}^{m}(X)=X, \\
\term{def:conjugation}{\Ad}_{B^e}(Y)&=\term{def:conjugation}{\Ad}_{\term{def:orbit-solution}{b}^e}^{m}(Y)=Y.
\end{aligned}
\]
\pstep Every change \term{def:test-pass}{passes} all prerequisites of a removed test
$\term{def:orbit-tests-action}{\chi}$, hence belongs to $\operatorname{dom}\term{def:orbit-tests-action}{\chi}$ by
Lemma~\ref{lem:orbit-descent}.
\end{proof}

\localterm{def:orbit-restored-interval}{Schedule for one commutator}%
For the changes $X,Y$ of Lemma~\ref{lem:orbit-operands} at joint
return $\term{def:orbit-joint-return}{e}$, take $\term{def:orbit-equal-sums}{I},\term{def:orbit-equal-sums}{J}$ from Lemma~\ref{lem:orbit-collision} and
put $m=|\term{def:orbit-equal-sums}{I}|=|\term{def:orbit-equal-sums}{J}|$. Begin the commutator interval at a multiple of $\term{def:orbit-joint-return}{e}$
in the full string of $B$ slots. Place $X$ at offsets $2\term{def:orbit-joint-return}{e}i$ for
$i\in \term{def:orbit-equal-sums}{I}$ in the variant and for $i\in \term{def:orbit-equal-sums}{J}$ in the reference.
Place $Y$ at offset $\term{def:orbit-joint-return}{e}$ on both sides. At successive multiples of
$\term{def:orbit-joint-return}{e}$ beyond the occupied slots append the changes for $z^{-1}$
exactly $m$ times and then the change for $w^{-1}$ once on both sides.

\begin{lemma}[Restoring removed tests]\label{lem:orbit-restore}
A \term{def:orbit-solution}{solution} of the \term{def:orbit-reduced}{reduced family} yields
a \term{def:orbit-solution}{solution} for the original family
with a polynomial increase in length.
\end{lemma}

\begin{proof}
\proofid{ps:lem:orbit-restore}
\psetup For each removed test $\term{def:orbit-tests-action}{\chi}:D\to A$ write $a$ for the
starting offset of the commutator interval under consideration and $Z$ for any change common to
both schedules at another offset. Let $L$ count all slots.
\pstep For each requested singleton build a sequence of
\term{def:orbit-restored-interval}{commutator intervals}.
\begin{enumerate}
\item By Lemma~\ref{lem:orbit-models} decompose its entry in
$\term{def:orbit-probes}{\DD}$ and write each letter as $\term{def:commutator}{[z,w]}$
with $z,w\in\term{def:orbit-probes}{\DD}$.
\item For every possible return $\term{def:orbit-joint-return}{e}$ \term{def:orbit-prepared}{prepare} $X,Y$ and the inverse changes by
Lemma~\ref{lem:orbit-operands}, using one reference $\term{def:orbit-restored-interval}{B}$ throughout.
\item In request and letter order start a fresh \term{def:orbit-restored-interval}{commutator interval}
for each $\term{def:orbit-joint-return}{e}$ at the next multiple of $\term{def:orbit-joint-return}{e}$.
\end{enumerate}
\pstep By Lemma~\ref{lem:orbit-slots} compare both schedules separately
to the unchanged $\term{def:orbit-restored-interval}{B}^L$,
so the left differences are ordered products of changes conjugated
by the powers of $\term{def:orbit-restored-interval}{B}$ at their absolute offsets.
\pstep All these conjugates belong to the domain $D$ of
$\term{def:orbit-tests-action}{\chi}$ by Lemmas~\ref{lem:orbit-operands}
and~\ref{lem:orbit-test-normal}, and
Lemma~\ref{lem:orbit-collision} gives at common offset $a$
\[
\sum_{i\in \term{def:orbit-equal-sums}{I}}\term{def:orbit-tests-action}{\chi}(\term{def:conjugation}{\Ad}_{\term{def:orbit-restored-interval}{B}^{a+2\term{def:orbit-joint-return}{e}i}}(X))=\sum_{i\in \term{def:orbit-equal-sums}{J}}\term{def:orbit-tests-action}{\chi}(\term{def:conjugation}{\Ad}_{\term{def:orbit-restored-interval}{B}^{a+2\term{def:orbit-joint-return}{e}i}}(X)).
\]
\pstep At every other offset $s$ the shared summand $\term{def:orbit-tests-action}{\chi}(\term{def:conjugation}{\Ad}_{\term{def:orbit-restored-interval}{B}^s}(Z))$
cancels, giving zero difference in $A$.
\pstep For every retained auxiliary or originally nonmaximal simple
test $\psi$, Lemmas~\ref{lem:orbit-operands} and~\ref{lem:orbit-test-products}
put the difference of the two schedules in
$\term{def:orbit-test-kernel}{\ker\psi}$ since each prepared change lies there.
\pstep At a selected point all occupied positions are multiples of
$\term{def:orbit-joint-return}{e}$, so the operands are fixed by transport and $0\in
\term{def:orbit-equal-sums}{I}$, $0\notin \term{def:orbit-equal-sums}{J}$ give
\[
\begin{aligned}
\text{reference}&:\quad (w z^m)z^{-m}w^{-1}=1, \\
\text{variant}&:\quad (z w z^{m-1})z^{-m}w^{-1}=\term{def:commutator}{[z,w]}.
\end{aligned}
\]
\pstep The other points and unselected nodes see trivial changes,
so every reference interval gives $1$ at the maximal simple keys
and the selected variant intervals give
$\prod_j \term{def:orbit-singleton}{I_u}(\term{def:commutator}{[z_j,w_j]})=\term{def:orbit-singleton}{I_u}(\prod_j\term{def:commutator}{[z_j,w_j]})$
in order.
\pstep All other \term{def:orbit-variant}{variants} follow the reference, using a dummy collision with $\term{def:orbit-joint-return}{e}=1$ and a
distinct identity variant as $\term{def:orbit-restored-interval}{X}$ for an empty or
identity request.
\pstep Every replacement preserves counts in $\term{def:orbit-alphabet}{\mathcal X}$,
and at offset zero of the first changed interval the prepared
variant for $X$ differs in binary from $B$ even for a false gate.
\pstep Polynomially many requests, letters and returns require
$\term{def:points}{k}^{O(1)}$ slots in total by Lemmas~\ref{lem:orbit-collision}
and~\ref{lem:orbit-operands}, including at most
$\term{def:orbit-joint-return}{e}-1$ padding slots before each interval.
\end{proof}

\subsubsection{The terminal construction and the total length}

\localterm{def:orbit-signed-solution}{Signed solution at a leaf}%
At a final leaf a signed solution gives a signed word over
$\term{def:orbit-alphabet}{\mathcal X}$ for each requested difference of a \term{def:orbit-solution}{solution}.
Each word must have zero signed count of every symbol.
\localterm{def:orbit-partial-leaf}{Partial signed solution}%
A partial \term{def:orbit-signed-solution}{signed solution} through level $i$ imposes these same
conditions through level $i$ only. Allow fixed entries per model
under the original key, point and bit conditions, retaining identity
wherever required by the tests.

\localterm{def:orbit-padding}{Padding word}%
For $a\in\term{def:orbit-alphabet}{\mathcal X}$ put $E_a=aJ_a$, where $J_a$ is the
\term{def:orbit-inverse}{simultaneous positive inverse} of $a$ at this leaf from
Lemma~\ref{lem:orbit-leaf-inverses}.

\begin{lemma}[Positive words at a leaf]\label{lem:orbit-leaves}
Each final leaf \term{def:orbit-solution}{admits a solution} of
log length $O((\lb \term{def:points}{k})^2)$ over $\term{def:orbit-alphabet}{\mathcal X}$.
\end{lemma}

\begin{proof}
\proofid{ps:lem:orbit-leaves}
\psetup Start at $\term{def:orbit-series}{U_0}$ with the empty word. Write $w$ for a current
partial solution, $u_i$ for the maximum length over all allowed
operand prescriptions after $i$ levels and $n=\exp(O((\lb \term{def:points}{k})^2))$
for a common \term{def:orbit-record}{record} and list bound.
When $z_j=\term{def:commutator}{[x_j,y_j]}$ denote the
conditional operand names by $A_j,B_j$. For padding by $\term{def:orbit-padding}{E_a}=a\term{def:orbit-padding}{J_a}$,
initialize $m_a$ to the forward count of $a$ and write $M_a$ for its maximum across words after
prefixing.
\pstep For each \term{def:orbit-select}{selection} at level $i$,
Lemma~\ref{lem:orbit-record} keeps condition depth at $O((\lb
\term{def:points}{k})^2)$, so write $z_j=\term{def:commutator}{[x_j,y_j]}$ by Theorem~\ref{ext:ore} and \term{def:model-name}{name} the
operands conditionally in $\term{def:orbit-series}{U_i}$ by Lemma~\ref{lem:orbit-conditional-name}.
\pstep With both \term{def:model-name}{names} trivial off their alternative, disjointness gives a word of zero
signed counts and length $\term{def:points}{k}^{O(1)}\exp(O((\lb \term{def:points}{k})^2))=\exp(O((\lb \term{def:points}{k})^2))$
satisfying at each eligible coordinate $\term{def:orbit-coordinate}{\pi}$
\[
\term{def:orbit-coordinate}{\pi}\Bigl(\prod_j \term{def:commutator}{[A_j,B_j]}\Bigr)=\begin{cases}z_j&\text{if alternative
}j\text{ holds}, \\
1&\text{if none holds}.\end{cases}
\]
\pstep At a simple level extend the partial \term{def:orbit-partial-leaf}{solutions} by correcting $\term{def:orbit-partial-leaf}{w}$.
\begin{enumerate}
\item Each strict prerequisite is nonmaximal in the leaf and has
already passed, so Lemma~\ref{lem:orbit-descent} gives
$\term{def:orbit-action}{\psi_O}(w)\in \term{def:orbit-product}{N_O}$ on every required orbit of this level and the
canonical entry $z$ at $\term{def:orbit-coordinate}{\pi}$ satisfies $\term{def:orbit-coordinate}{\pi}(w y w^{-1})=z\term{def:orbit-coordinate}{\pi}(y)z^{-1}$ for $y\in
\term{def:orbit-series}{U_i}$.
\item Cancel $z$ using $\term{def:orbit-coordinate}{\pi}(\term{def:orbit-correction}{c_i}(w))=z^{-1}$ from Lemma~\ref{lem:orbit-correction}.
\item Use the \term{def:orbit-select}{selection} construction for $v\in \term{def:orbit-series}{U_i}$ giving the requested values at selected
maximal keys, points and bits and $1$ at nonmaximal nodes.
\end{enumerate}
\pstep Then $\term{def:orbit-action}{\psi_O}(w \term{def:orbit-correction}{c_i(w)}v)=\term{def:orbit-action}{\psi_O}(v)$, with both added
factors of zero signed count in $\term{def:orbit-series}{U_i}\le \term{def:orbit-series}{U_{j+1}}$ for every $j<i$, preserving earlier
tests.
\pstep At a derived level \term{def:orbit-partial-leaf}{prescribe} the earlier entries as $\term{def:commutator}{[u,v]}$ by
Theorem~\ref{ext:ore}.
\begin{enumerate}
\item Keep the original key, point and bit conditions, with $u=v=1$ wherever the
prescribed entry is $1$.
\item Take earlier \term{def:orbit-partial-leaf}{solutions} $A,B$ for the two operands, trivial on prerequisites of
every new test $\term{def:orbit-tests-action}{\chi}:D\to C$ since no prerequisite carries a nontrivial request.
\item Lemma~\ref{lem:orbit-descent} gives $A,B\in D$, so $\term{def:orbit-tests-action}{\chi}(\term{def:commutator}{[A,B]})=0$ while
$\term{def:commutator}{[A,B]}$ \term{def:orbit-partial-leaf}{realizes} the earlier entries with zero signed counts.
\end{enumerate}
\pstep Enlarge $n$ once to bound the length of $v$ and the list lengths independently of $w$ by Lemmas~\ref{lem:orbit-conditional-name} and~\ref{lem:orbit-short-lists}, so only the correction reads the old word and Lemma~\ref{lem:orbit-correction} gives
\[
\begin{aligned}
u_{i+1}&\le\begin{cases} \max\{n,u_i\}\exp(O(\lb \term{def:points}{k}+\term{def:orbit-scale}{g^2}))&\text{simple},
\\
4u_i&\text{derived},\end{cases} \\
\log(1+u_q)&=O((\lb \term{def:points}{k})^2)\quad\text{by \eqref{eq:orbit-calendar}}.
\end{aligned}
\]
\pstep Substitute $a^{-1}\mapsto \term{def:orbit-padding}{J_a}$ into the resulting
\term{def:orbit-signed-solution}{signed solution}, preserving values and domains
since $a\term{def:orbit-padding}{J_a}=1$ on every required action including the parents of auxiliary tests
by Lemma~\ref{lem:orbit-leaf-inverses}.
\pstep Equalize the counts by padding with $\term{def:orbit-padding}{E_a}$.
\begin{enumerate}
\item Zero signed counts give the substituted
word the counts of $\prod_a \term{def:orbit-padding}{E_a^{m_a}}$, with all $m_a=0$ for the empty reference.
\item Prefix the reference by $\term{def:orbit-padding}{E_x}$ and every variant by $\term{def:orbit-padding}{E_y}$, updating the copy
counts.
\item For each $a$ pad by $\term{def:orbit-padding}{E_a^{M_a-m_a}}$.
\end{enumerate}
\pstep The padding preserves all values while $\term{def:orbit-padding}{E_x},\term{def:orbit-padding}{E_y}$ give
different first binary letters, and the added length per original letter or prefix is
at most $|\term{def:orbit-alphabet}{\mathcal X}|\max_a|\term{def:orbit-padding}{E_a}|=\exp(O((\lb \term{def:points}{k})^2))$.
\end{proof}

We can now count the length of one word at the root. The
ordinary calls supply the two child solutions. The extra calls
supply words used to find a cycle. Once these words are in hand,
trying all return powers, reading the resulting rows and changing
the headers require no further calls. This is why the recursion
for length uses the longest child word multiplied by the number
of slots at a split.

\begin{lemma}[Length at the root]\label{lem:orbit-root-solution}
There is an absolute constant $D$ such that for every $k\ge2$ and
every collection of permutation assignments on $\{x,y\}$ of degree
at most $k$, the three trees give a \term{def:orbit-solution}{solution} for the family
of all nodes. Its reference and every variant have length at most
$2^{D\lceil\lb k\rceil^2}$ in $\term{def:orbit-alphabet}{\mathcal X}$.
\end{lemma}
\begin{proof}
\proofid{ps:lem:orbit-root-solution}
\psetup Put $s=\lceil\lb k\rceil$. We measure length in letters of
$\term{def:orbit-alphabet}{\mathcal X}$ throughout the induction. Each
call must return one reference and a variant for every member of the
same \term{def:orbit-variants}{request list}, including the identity.
In a third tree we also bound the length of a
\term{def:orbit-companion}{companion} for each returned word on the
actions $\term{def:orbit-earlier}{\mathcal E}$ fixed at entry.
\pstep Starting with all nodes, use the trees for
$\term{def:orbit-tags}{d_1},\term{def:orbit-order-tag}{d_2},
\term{def:orbit-residual}{d_3}$ in that order.
At each second-tree leaf fix the run $(M,H)$ and refine the keys by
$d_3$. The record already contains the fields for this run. In passing
back to the old keys, Lemmas~\ref{lem:orbit-refinement}
and~\ref{lem:orbit-controls} retain the old requests and impose $1$
at any newly maximal simple key. Count this conversion as one additional
step along the path.
\pstep By Lemma~\ref{lem:orbit-leaves} every nonempty final leaf has
a solution of log length $O(s^2)$. For an empty family use $xy$ as
reference and $yx$ for every variant. Form the companions of the leaf
words and the fixed spacers once by Lemma~\ref{lem:orbit-companion}.
Choose an absolute $c_0$ so that $L_0=2^{c_0s^2}$ bounds all these
lengths and all fixed spellings used at splits.
\pstep At a split, set aside the maximal auxiliary tests before routing
the active nodes. Suppose $L\ge L_0$ bounds the words returned by all
ordinary and extra calls, including any required companions.
\begin{itemize}
\item If all active nodes go to one side, that ordinary child solves the
reduced family. If there are no active nodes, either child suffices.
\item If both sides occur, use Proposition~\ref{prop:orbit-split}.
In the first two trees the extra calls supply the witness pairs.
In the third tree the fixed words $aI_a$ take their place.
The trials, the covering row and the header corrections are all built
from these words and the two ordinary solutions. They require no new
recursive calls.
\end{itemize}
Restore the removed tests by Lemma~\ref{lem:orbit-restore}. This returns
a solution for the original family with the same request list.
\pstep Each construction uses polynomially many slots in a bounded
number of stages. After expanding these stages into slots for child words and
fixed words, each slot costs at most $L$, regardless of the number of
orbits on which it is used. In the third tree a
concatenation $C_1\cdots C_b$ has companion $C_b^*\cdots C_1^*$,
using $(C_i^*)^*=C_i$ on $\mathcal E$ by Lemma~\ref{lem:orbit-companion}.
This rule also applies to the restoration words. Consequently a single
absolute $c_1$ bounds the cost of a split, including restoration, by
$k^{c_1}L$. Enlarge $c_1$ to cover the conversion of keys as well.
\pstep Let $h$ be the maximum number of remaining steps along a path,
including the conversion when it is still to come. Induction on $h$
bounds every output length by $L_0(k^{c_1})^h$, since the bound at a
branch uses the maximum over its children. By Lemma~\ref{lem:orbit-tree-depth}
we have $h\le c_2s$ at the root for an absolute $c_2$. Thus
\[
 L_0(k^{c_1})^h\le 2^{c_0s^2+c_1hs}
 \le 2^{(c_0+c_1c_2)s^2}.\qedhere
\]
\end{proof}

\phantomsection\label{proof:orbit-reduction}
\begin{proof}[Proof of Theorem~\ref{th:orbit-reduction}]
\proofid{ps:th:orbit-reduction}
\psetup For the empty collection take $xy,yx$.
Otherwise take the root reference $\term{def:orbit-solution}{b}$ and identity variant
$\term{def:orbit-variant}{a}$ from Lemma~\ref{lem:orbit-root-solution}.
Set $D=\bigcap_O\ker\term{def:orbit-action}{\psi_O}$ and $t=\lceil10\lb \term{def:points}{k}\rceil$.
For each assignment $\term{def:actions}{\rho}$ adjoin fixed points to reach degree $\term{def:points}{k}$ and write $G=\term{def:actions}{\rho}(D)$.
Take $I,J$ from Corollary~\ref{cor:allabelian} and $L=1+\max(I\cup J)$.
For $S=I,J$ let $P_S(\term{def:orbit-variant}{a},\term{def:orbit-solution}{b})$ consist of $L$ blocks indexed from zero, with $\term{def:orbit-variant}{a}$ at positions in $S$ and $\term{def:orbit-solution}{b}$ elsewhere.
\pstep The simple tests give $\term{def:orbit-variant}{a}\term{def:orbit-solution}{b}^{-1}\in D\trianglelefteq
\term{def:orbit-group}{U}$.
\pstep At a simple step, every $g\in D\cap \term{def:orbit-series}{U_i}$ acts trivially
by conjugation on each $\term{def:orbit-product}{N_O}$ at that level,
so its image lies in $Z(\term{def:orbit-product}{N_O})=1$ and
$D\cap \term{def:orbit-series}{U_i}=D\cap \term{def:orbit-series}{U_{i+1}}$ by intersection of the eligible kernels.
\pstep At a derived step $(D\cap \term{def:orbit-series}{U_i})'\le D\cap \term{def:orbit-series}{U_{i+1}}$, so the
one derived step per round and Lemma~\ref{lem:orbit-end} give
\[
 \term{def:soluble}{G^{(t)}}=\term{def:actions}{\rho}(D^{(t)})
 \le \term{def:actions}{\rho}(D\cap \term{def:orbit-series}{U_{3t}})=1.
\]
\pstep Let $B_{\max}$ be the greatest binary length of a letter of
$\term{def:orbit-alphabet}{\mathcal X}$. Lemmas~\ref{lem:orbit-walk}
and~\ref{lem:orbit-raw} give
$\log B_{\max}=O((\lb k)^2+\log\term{def:delta}{\Delta})$.
Expand $a,b$ to binary words $a_0,b_0$. By \dref{def:orbit-variant}
they are distinct, and equality of the counts of each letter in
$\mathcal X$ gives
\[
 |a_0|=|b_0|\le B_{\max}|a|_{\mathcal X}.
\]
This single expansion accounts for the entire diameter term.
\pstep With the same $I,J$ on every assignment and at every step, set
\[
 (a_{i+1},b_{i+1})=(P_I(a_i,b_i),P_J(a_i,b_i))\qquad(0\le i<t).
\]
The first blocks differ since $0\in I\setminus J$ and $a_i,b_i$ are
distinct words of the same length. Both new words contain $|I|=|J|$
copies of $a_i$ and $L-|I|$ copies of $b_i$, so they are
\term{def:balance}{balanced}.
\pstep For every $\term{def:actions}{\rho}$ we have $\term{def:actions}{\rho}(a_i b_i^{-1})\in\term{def:soluble}{G^{(i)}}$ by induction from $\term{def:orbit-variant}{a}\term{def:orbit-solution}{b}^{-1}\in D$.
\begin{enumerate}
\item Put $K=\term{def:soluble}{G^{(i)}}$, $x=\term{def:actions}{\rho}(b_i)$ and $z=\term{def:actions}{\rho}(a_i b_i^{-1})\in K$ at step $i<t$.
Since $K$ is characteristic in $G\trianglelefteq\term{def:actions}{\rho}(\term{def:orbit-group}{U})$, $x$ normalizes $K$.
\item By Lemma~\ref{lem:orbit-slots}, for $S=I,J$,
\[
 \term{def:actions}{\rho}(P_S(a_i,b_i))x^{-L}
 =\prod_{j\in S}^{\longrightarrow}\term{def:conjugation}{\Ad}_{x^j}(z).
\]
\item Corollary~\ref{cor:allabelian} gives equal images of the products in $K/\term{def:derived-subgroup}{K'}$, hence $\term{def:actions}{\rho}(a_{i+1}b_{i+1}^{-1})\in \term{def:derived-subgroup}{K'}=\term{def:soluble}{G^{(i+1)}}$.
\end{enumerate}
\pstep Since $\term{def:soluble}{G^{(t)}}=1$ on every assignment and $L=O(\term{def:points}{k}^7)$ by Corollaries~\ref{cor:abel-coeff} and~\ref{cor:allabelian}, the same balanced pair $a_t,b_t$ works throughout with
\[
 \log\term{def:word-length}{|a_t|}
 =\log\term{def:word-length}{|a_0|}+t\log L
 =O((\lb \term{def:points}{k})^2+\log\term{def:delta}{\Delta}).\qedhere
\]
\end{proof}
\subsection{Classical factors in the orbit construction}\label{sec:orbit-classical}

For a classical group of dimension $\term{def:classical-space}{r}$ over $\term{def:classical-space}{\F_q}$ we can
afford a cost of $\term{def:classical-space}{q}^{O(\term{def:classical-space}{r})}$ for the probes. A search through
the group can cost $\term{def:classical-space}{q}^{O(\term{def:classical-space}{r}^2)}$. The construction in
Proposition~\ref{prop:orbit-classical} starts with one copy of
$\term{def:classical-copy}{\SL_{64}}(\F_{\term{def:classical-space}{p}})$, where $\term{def:classical-space}{p}$ is the characteristic. Its elements
change only a bounded number of dimensions, even after we
include every automorphic image of the copy. This leaves
room to record all the probes and to recover a conjugator
one block of basis vectors at a time.

We also need one positive inverse for each letter across
many groups. In Proposition~\ref{prop:orbit-nonalt-inv} we group
the classical models by field size. A common exponent for
each group of models reduces the number of successive
\term{def:merge-candidates}{merges}.

\begin{symbols}
\sym{def:points}{k}{upper bound on the assignment degree}
\sym{def:classical-space}{r}{natural dimension}
\sym{def:classical-space}{q}{order of the field of entries}
\sym{def:classical-space}{p}{field characteristic}
\sym{def:classical-group}{K}{classical matrix group}
\sym{def:full-classical}{J}{full linear or isometry group}
\sym{def:classical-quotient}{T}{simple projective quotient}
\sym{def:degree}{\mu(T)}{least permutation degree}
\sym{def:classical-copy}{C}{embedded special linear group}
\sym{def:orbit-classical-copy}{C_0}{offered copy}
\sym{def:orbit-classical}{\DD}{list closed under all automorphisms}
\sym{def:classical}{\DD_0}{one conjugacy class and the identity}
\sym{def:orbit-classical-bounds}{n}{bound on the number of factors}
\sym{def:orbit-singleton}{I_v(a)}{singleton at $v$}
\sym{def:shift-readings}{\sigma}{shift automorphism}
\sym{def:shift-readings}{\tau}{initial transport}
\sym{def:orbit-simultaneous}{B_i}{simultaneous reading at time $i$}
\sym{def:orbit-reading-subgroup}{H_i}{subgroup at time $i$}
\sym{def:orbit-reading-group}{H}{group of simultaneous readings}
\sym{def:orbit-interval-size}{\ell}{length of a generating interval}
\sym{def:orbit-columns}{F}{source and target columns}
\sym{def:orbit-pairing-rows}{K_0}{corresponding rows}
\sym{def:orbit-gram}{G}{pairing matrix}
\sym{def:orbit-coefficients}{M}{correction coefficient}
\sym{def:mixed}{C_i}{coefficient of a mixed identity}
\sym{def:orbit-hit}{j_T}{sampling power}
\sym{def:orbit-field-multiple}{e_q}{order multiple for one field}
\end{symbols}

We use $\term{def:classical-space}{r}\ge160$ for the natural dimension
and $\term{def:classical-space}{q}$ for the size of the matrix field.
In \eqref{eq:rank} the absolute rank is at least $r/3$ and the field
parameter is $q$ or $\sqrt q$. Hence $r\log q=O(\lb k)$ whenever
$\term{def:degree}{\mu(T)}\le k$. Corollary~\ref{cor:scale-order}
gives polynomial order for bounded rank.

For Proposition~\ref{prop:orbit-classical} we apply the linear diameter
bound of Lemma~\ref{lem:section-diameter} to arbitrary shifted readings.
We then shorten the reader by computing changes of basis on
progressively smaller lists.

\subsubsection{The list and its automorphic images}

\localterm{def:orbit-classical-copy}{Offered classical copy}%
Identify $\term{def:classical-copy}{C}=\term{def:classical-copy}{\SL_{64}}(\F_{\term{def:classical-space}{p}})$ with its
projective image, since it fixes a nonzero complement pointwise.
We offer the copies $C_0=\term{def:aut}{\theta}(\term{def:classical-copy}{C})$ for $\term{def:aut}{\theta}\in\term{def:aut}{\Aut}(\term{def:classical-quotient}{T})$.

\begin{definition}[Classical probes\defcompare{OrbitCameron}{\S2.2}]\label{def:orbit-classical}
Writing $E_{ij}$ for a matrix unit in the coordinates of
$\term{def:classical-copy}{C}$, take
\[
 \DD=\{1\}\cup
 \{\term{def:aut}{\theta}(I+tE_{ij}):\term{def:aut}{\theta}\in\term{def:aut}{\Aut}(\term{def:classical-quotient}{T}),\
    t\in\F_{\term{def:classical-space}{p}}^\times,\ 1\le i,j\le64,\ i\ne j\}.
\]
For each nonidentity probe choose an
\term{def:orbit-classical-copy}{offered copy} $\term{def:aut}{\theta}(\term{def:classical-copy}{C})$ from
one such representation, and for $1$ choose any offered copy.
\end{definition}

The two lists have different uses. In an orbit comparison a change
of frame can apply any automorphism, so we keep all of $\DD$.
To recover $x\in T$ from its conjugation action we will use only
$\term{def:classical}{\DD_0}\subseteq\DD$, the identity and the
$T$-conjugates of one elementary matrix. We first count the possible
images of the entire embedded group and of that one matrix.

\begin{lemma}[Linear lifts of offered copies]\label{lem:orbit-copy-lift}
Every \term{def:orbit-classical-copy}{offered copy} $\term{def:orbit-classical-copy}{C_0}$
lifts in $\term{def:classical-group}{K}$ to a $\term{def:full-classical}{\GL}_{\term{def:classical-space}{r}}(\term{def:classical-space}{q})$-conjugate
of $\term{def:classical-copy}{C}$.
\end{lemma}
\begin{proof}
\proofid{ps:lem:orbit-copy-lift}
\psetup Fix $\term{def:aut}{\theta}\in\term{def:aut}{\Aut(T)}$ with $\term{def:orbit-classical-copy}{C_0}=\term{def:aut}{\theta}(\term{def:classical-copy}{C})$.
\pstep Since $\term{def:classical-space}{r}\ge160$, the order comparison following
Theorem~\ref{ext:classical-automorphisms} expresses $\term{def:aut}{\theta}$ by
a semilinear similarity, possibly composed in the linear case
with inverse transpose.
\pstep Field automorphisms fix the prime-field matrices of
$\term{def:classical-copy}{C}$ in its chosen basis, and inverse
transpose preserves the subgroup by interchanging the two
contragredient actions.
\pstep The resulting linear conjugate lies in
$\term{def:classical-group}{K}Z(\term{def:full-classical}{\GL}_{\term{def:classical-space}{r}}(\term{def:classical-space}{q}))$ since its projective
image lies in $\term{def:classical-quotient}{T}$, hence in $\term{def:classical-group}{K}$ by perfectness of the copy from Lemma~\ref{lem:classical-embedding}.
\pstep The copy fixes a nonzero complement pointwise, so it meets
$Z(\term{def:classical-group}{K})$ trivially and projects isomorphically onto $\term{def:orbit-classical-copy}{C_0}$.
\end{proof}

\begin{lemma}[Total size of the offered copies]\label{lem:orbit-copy-count}
There are at most $q^{259r}$ distinct restrictions of automorphisms
of $T$ to any fixed \term{def:orbit-classical-copy}{offered copy}.
Summing over distinct copies, we have
\[
 \sum_{C_0}|C_0|\le q^{387r},\qquad
 |\term{def:classical}{\DD_0}\setminus\{1\}|\le q^{4r}.
\]
\end{lemma}
\begin{proof}
\proofid{ps:lem:orbit-copy-count}
\psetup Use the copy $\term{def:classical-copy}{C}\le K$ from Lemma~\ref{lem:classical-embedding}
and identify it with its projective image.
Let $F:\F_q^{128}\to V$ be the coordinate inclusion for the support
of $C$ and $P:V\to\F_q^{128}$ the corresponding projection.
Each element of $C$ lifts to $I+FAP$ for a $128\times128$ matrix $A$.
\pstep An inner automorphism is conjugation by an element with a lift
$g\in K$. Its restriction to $C$ is determined by the $128$ columns
of $gF$ and the $128$ rows of $Pg^{-1}$ since
\[
 g(I+FAP)g^{-1}=I+(gF)A(Pg^{-1}).
\]
This gives at most $q^{256r}$ restrictions, using the same columns
and rows for every $A$.
\pstep Apply Theorem~\ref{ext:outer-degree} to the regular action of $T$.
Since $|T|\le q^{r^2}$ and $r\ge160$,
\[
 |\Out(T)|\le3\lb|T|\le3r^2\lb q\le q^{3r}.
\]
Every automorphism has the form $\beta\circ\Ad_x$, with $\beta$ one
of these coset representatives and $x\in T$. Thus at most $q^{259r}$
restrictions occur. For $C_0=\theta(C)$ the same count follows by
precomposing with $\theta$.
\pstep Each image of $C$ is determined by a restriction and has order
at most $p^{64^2}\le q^{128r}$. This proves the sum bound.
\pstep For the element of $C$ corresponding to $I+E_{12}$ the two
nonidentity blocks are $I+E_{12}$ and $I-E_{21}$. Thus its difference
from $I$ has rank two. Every conjugate has a lift $I+XY$ with $X$
of size $r\times2$ and $Y$ of size $2\times r$. The two columns and
two rows give at most $q^{4r}$ choices.
\end{proof}

\subsubsection{Moving a singleton through arbitrary shifts}

\localterm{def:shift-readings}{Readings of a shifted copy}%
Fix an \term{def:orbit-classical-copy}{offered copy} $\term{def:orbit-classical-copy}{C_0}$, a point $v\in \term{def:orbit-node}{O}$ with
$1\le|\term{def:orbit-node}{O}|\le \term{def:orbit-classical-bounds}{n}$, and $\sigma,\tau\in\term{def:aut}{\Aut}(\term{def:classical-quotient}{T}^{\term{def:orbit-node}{O}})$. At output $u\in \term{def:orbit-node}{O}$
the reading is the sequence of maps
\[
 \term{def:orbit-classical-copy}{C_0}\to \term{def:classical-quotient}{T},\qquad a\mapsto
 \operatorname{pr}_u\big(\sigma^i\tau(\term{def:orbit-singleton}{I_v(a)})\big),\qquad i\in\Z.
\]

We wish to \term{def:orbit-moving}{realize}
\[
                   \term{def:shift-readings}{\sigma}^j\term{def:shift-readings}{\tau}(\term{def:orbit-singleton}{I_v(z)}),\qquad z\in \term{def:orbit-classical-copy}{C_0},\quad j\in\Z,
\]
by an ordered product of $\term{def:shift-readings}{\sigma}^i\term{def:shift-readings}{\tau}(\term{def:orbit-singleton}{I_v}(\term{def:orbit-moving}{a_i}))$ on the given
interval, with $\term{def:orbit-moving}{a_i}\in \term{def:orbit-classical-copy}{C_0}$ independent of the number of
factors, $v$, $\term{def:shift-readings}{\sigma}$ and $\term{def:shift-readings}{\tau}$.
Inversion replaces $z$ by $z^{-1}$. If the choices are disabled,
all the terms and the requested value are trivial.

\localterm{def:orbit-output-map}{Initial output map}%
For a nontrivial \term{def:shift-readings}{reading}, let $t$ be the first nonnegative visit
to the output and $\alpha\in\term{def:aut}{\Aut}(\term{def:classical-quotient}{T})$ the coordinate isomorphism induced
from source to output by $\term{def:shift-readings}{\sigma}^t\term{def:shift-readings}{\tau}$.
\localterm{def:orbit-classical-cycle}{Return of a shifted copy}%
Write $h$ for the cycle length of the transported source, so $0\le \term{def:orbit-output-map}{t}<h$,
and $\theta$ for the return automorphism after $h$ steps expressed
in the original source labels.

\begin{lemma}[Simultaneous readings]\label{lem:orbit-sequences}
For a fixed \term{def:orbit-classical-copy}{offered copy} $\term{def:orbit-classical-copy}{C_0}$, the
coordinate readings of $\term{def:shift-readings}{\sigma^i\tau(I_v(a))}$, $a\in \term{def:orbit-classical-copy}{C_0}$, have
at most $(\term{def:orbit-classical-bounds}{n}\term{def:classical-space}{q}^{\term{def:classical-space}{r}})^{O(1)}$ nontrivial sequences up to a fixed output
automorphism.
\end{lemma}
\begin{proof}
\proofid{ps:lem:orbit-sequences}
\psetup Let $L$ be the pointwise stabilizer of $\term{def:orbit-classical-copy}{C_0}$ in
$\term{def:aut}{\Aut(T)}$. For a visited output write $\term{def:orbit-output-map}{t},\term{def:orbit-classical-cycle}{h}$ for the first visit and period,
$\term{def:orbit-output-map}{\alpha}$ for the output map and $\term{def:orbit-classical-cycle}{\theta}$
for the return automorphism.
\pstep Since automorphisms of $\term{def:shift-readings}{T^O}$ permute its simple factors by Lemma~\ref{lem:orbit-factor-action}, a
nontrivial reading of $\term{def:orbit-classical-copy}{C_0}$ has the form
\[
a\longmapsto\begin{cases} \term{def:orbit-output-map}{\alpha}(\term{def:orbit-classical-cycle}{\theta}^m(a))&i=\term{def:orbit-output-map}{t}+m\term{def:orbit-classical-cycle}{h},\quad
m\in\Z, \\
1&i\not\equiv \term{def:orbit-output-map}{t}\bmod \term{def:orbit-classical-cycle}{h},\end{cases}\qquad0\le \term{def:orbit-output-map}{t}<\term{def:orbit-classical-cycle}{h}\le \term{def:orbit-classical-bounds}{n}.
\]
\pstep After removing $\term{def:orbit-output-map}{\alpha}$, conjugating $\term{def:orbit-classical-cycle}{\theta}$
by $c\in L$ changes only the output labels, since for every $m\in\Z$
and $a\in \term{def:orbit-classical-copy}{C_0}$,
\[
 (c\term{def:orbit-classical-cycle}{\theta} c^{-1})^m(a)=c(\term{def:orbit-classical-cycle}{\theta}^m(a)).
\]
\pstep Two automorphisms agree on $C_0$ precisely when they lie in
the same left coset of $L$. Lemma~\ref{lem:orbit-copy-count} therefore
gives $[\Aut(T):L]\le q^{259r}$.
\pstep The almost simple group $\term{def:aut}{\Aut(T)}$ with socle
$\term{def:inner}{\Inn}(\term{def:classical-quotient}{T})\simeq \term{def:classical-quotient}{T}$ has at most $100\term{def:classical-space}{q^r}$ conjugacy classes by
Theorem~\ref{ext:classical-classes}, each splitting into
at most $[\term{def:aut}{\Aut}(\term{def:classical-quotient}{T}):L]$ orbits under $L$, so the at most $\term{def:orbit-classical-bounds}{n}^2$ choices
of $(\term{def:orbit-output-map}{t},\term{def:orbit-classical-cycle}{h})$ give at most $\term{def:orbit-classical-bounds}{n}^2 \term{def:classical-space}{q}^{O(\term{def:classical-space}{r})}$ sequences.

\end{proof}

\localterm{def:orbit-simultaneous}{Simultaneous reading}%
For this $\term{def:orbit-classical-copy}{C_0}$ take all $1\le |\term{def:orbit-node}{O}|\le \term{def:orbit-classical-bounds}{n}$, source and output points and
$\term{def:shift-readings}{\sigma},\term{def:shift-readings}{\tau}\in\term{def:aut}{\Aut}(\term{def:classical-quotient}{T}^{\term{def:orbit-node}{O}})$ together. Choose one representative per
nontrivial sequence class in Lemma~\ref{lem:orbit-sequences} modulo
output automorphisms, giving $s\le(\term{def:orbit-classical-bounds}{n}\term{def:classical-space}{q^r})^{O(1)}$ representatives.
Normalize each to $\term{def:orbit-output-map}{\alpha}=1$ and let $B_i(a)\in \term{def:classical-quotient}{T}^s$
collect the readings at time $i$.
\localterm{def:orbit-reading-subgroup}{Reading subgroup}%
Set $H_i=\term{def:orbit-simultaneous}{B_i}(\term{def:orbit-classical-copy}{C_0})$
\localterm{def:orbit-reading-group}{Group of simultaneous readings}%
and $H=\langle \term{def:orbit-reading-subgroup}{H_i}:i\in\Z\rangle$.

\localterm{def:orbit-interval-size}{Generating interval length}%
Set $\ell=1+\lceil\lb|\term{def:orbit-reading-group}{H}|\rceil$.

\localterm{def:orbit-reading-lift}{Linear lift of an interval}%
Fix an interval of $\term{def:orbit-interval-size}{\ell}$ positions.
Lift each nontrivial coordinate map through its linear copy
from Lemma~\ref{lem:orbit-copy-lift} and each trivial map to the
identity. Let $\widetilde H\le \term{def:classical-group}{K}^s$ be generated by the resulting
simultaneous subgroups on this interval.

\begin{lemma}[Uniform interval length]\label{lem:orbit-classical-interval}
For some absolute $c$, each $\term{def:orbit-simultaneous}{B_j}(z)$,
$j\in\Z$ and $z\in \term{def:orbit-classical-copy}{C_0}$, is an ordered product of one reading
per position in any finite interval of length at least $(\term{def:orbit-classical-bounds}{n}\term{def:classical-space}{q}^{\term{def:classical-space}{r}})^c$.
\end{lemma}
\begin{proof}
\proofid{ps:lem:orbit-classical-interval}
\psetup Fix an interval of $\term{def:orbit-interval-size}{\ell}$ positions and use the lift
$\term{def:orbit-reading-lift}{\widetilde H}$ on that interval. Use all elements of the lifted position subgroups as generators.
\pstep Lemma~\ref{lem:orbit-sequences} and $\term{def:orbit-reading-group}{H}\le \term{def:classical-quotient}{T}^s$ give
$\lb|\term{def:orbit-reading-group}{H}|\le s\term{def:classical-space}{r}^2\lb \term{def:classical-space}{q}=(\term{def:orbit-classical-bounds}{n}\term{def:classical-space}{q^r})^{O(1)}$.
\pstep Lemma~\ref{lem:orbit-shift-generation} applied to $\term{def:orbit-classical-copy}{C_0}$ gives
$\langle \term{def:orbit-reading-subgroup}{H_i}:i\text{ in the interval}\rangle=\term{def:orbit-reading-group}{H}$,
so $\term{def:orbit-reading-lift}{\widetilde H}$ surjects onto $\term{def:orbit-reading-group}{H}$.
\pstep Each lifted position subgroup projects trivially or onto a
linear conjugate of $\term{def:classical-copy}{C}$ by
Lemma~\ref{lem:orbit-copy-lift}, so Lemma~\ref{lem:section-diameter} gives
\[
 \operatorname{diam}_{\rm signed}(\term{def:orbit-reading-group}{H})
 \le\operatorname{diam}_{\rm signed}(\term{def:orbit-reading-lift}{\widetilde H})
 \le(s\term{def:classical-space}{q^r})^{O(1)}=(\term{def:orbit-classical-bounds}{n}\term{def:classical-space}{q^r})^{O(1)}.
\]

\pstep Take one integer $D\ge1$ bounding these diameters on every
interval of $\term{def:orbit-interval-size}{\ell}$ consecutive positions.
By Lemma~\ref{lem:slots}, on any interval $J$ of length at least
$4D\ell^2=(nq^r)^{O(1)}$ we have
\[
 \prod_{i\in J}^{\longrightarrow}H_i=H.
\]
Use $1$ in any extra positions. The target $\term{def:orbit-simultaneous}{B_j}(z)$
lies in $H$ even when $j\notin J$.
\pstep Choose a factorization of this target in the displayed product.
Lift each factor in $H_i$ to one $a_i\in C_0$ under $B_i$.
Each equality in the representative coordinates persists under its
output automorphism. Thus the same $a_i$ work in \eqref{eq:orbit-moving}
for every choice of source, output and transports.
\end{proof}

\subsubsection{A reader of depth linear in the dimension}

\begin{lemma}[Candidates for the matrix lift]\label{lem:orbit-lift-candidates}
Given the matrix entries of the unipotent lifts of
$(xzx^{-1})_{z\in\term{def:classical}{\DD_0}}$, one can compute
all scalar multiples $g\in\term{def:full-classical}{J}$ of a lift of
$x$, together with their inverses, in depth
$O(\log^2(2\term{def:classical-space}{r})\log \term{def:classical-space}{q})$.
\end{lemma}
\begin{proof}
\proofid{ps:lem:orbit-lift-candidates}
\psetup Let $g_0\in\term{def:classical-group}{K}$ lift the conjugator and
write $E_{ij}$ for the matrix units. Each element of $\term{def:classical-space}{\F_q}$ is encoded
in $\lceil\lb \term{def:classical-space}{q}\rceil$ bits.
For each $z\in\term{def:classical}{\DD_0}$ choose its unipotent lift $u$ in $K$.
It is unique since a nonidentity scalar changes the eigenvalues.
The corresponding entry in the conjugated list therefore lifts to
$g_0ug_0^{-1}$. Write $U$ for the group generated by the original lifts.
\pstep The image of $U$ contains a nontrivial conjugacy class of the
simple group $\term{def:classical-quotient}{T}$, so $UZ(\term{def:classical-group}{K})=\term{def:classical-group}{K}$ and $U$ is
absolutely irreducible since $Z(\term{def:classical-group}{K})$ acts by scalars and $\term{def:classical-group}{K}$ is
absolutely irreducible by the \hyperref[ext:matrix-units]{matrix units in Appendix~\ref*{ext:classical}}.
\pstep Lemma~\ref{lem:scalar-recovery} computes a scalar multiple of
$g_0$ and the matrices $g_0E_{ij}g_0^{-1}$ in depth
$O(\log^2(2\term{def:classical-space}{r})\log\term{def:classical-space}{q})$.
\pstep Test all nonzero scalar multiples $g$ in parallel for membership
in $\term{def:full-classical}{J}$ using the form equations on the
basis vectors and, in the quadratic case, their pairings.
\pstep For the first $i$ with $g_{i1}\ne0$, the rows of the inverse
follow from the common matrix units over $\term{def:classical-space}{\F_q}$,
\[
 \operatorname{row}_j(g^{-1})=
 g_{i1}^{-1}\operatorname{row}_i(g_0E_{1j}g_0^{-1}).
\]
\pstep Parallel first-index selection, field tables and balanced
sums add depth $O(\log(2\term{def:classical-space}{r})\log\term{def:classical-space}{q})$,
and one of the retained candidates is $g_0$.
\end{proof}

\localterm{def:isometry-block}{Isometry block}%
For an isometry group choose a Witt basis as in
Theorem~\ref{ext:classical-decomposition}.
Use one block per hyperbolic pair and one final block for the
anisotropic part, if present, of dimension at most two.
\localterm{def:linear-block}{Linear block}%
In the linear case use the pairs $(e_i,e_i^*)$ of basis vectors
and dual rows as blocks.

\localterm{def:orbit-blocks}{Source block}%
The source block at each stage is the image of the original
\term{def:isometry-block}{isometry block} or \term{def:linear-block}{linear block} under the \term{def:orbit-block-correction}{corrections}
already made.
\localterm{def:orbit-target}{Target block}%
Its target is the image of the original block under $g$, with
the corresponding row of $g^{-1}$ in the linear case.
\localterm{def:orbit-block-correction}{Block correction}%
A correction $h\in \term{def:full-classical}{J}$ sends the current \term{def:orbit-blocks}{source block} to its
\term{def:orbit-target}{target} and fixes all earlier targets. It acts by $v\mapsto hv$
on columns and $\term{def:linear-block}{\lambda}\mapsto\term{def:linear-block}{\lambda} h^{-1}$ on rows.

\localterm{def:orbit-columns}{Column list}%
In a call on several blocks, let $F$ list their source and target columns.
\localterm{def:orbit-pairing-rows}{Pairing rows}%
In the linear case let $K_0$ list the rows corresponding to $\term{def:orbit-columns}{F}$.
For forms take $K_0=\term{def:orbit-columns}{F}^*$, the map of pairings against the columns
that is linear in its argument, using the polar form in the orthogonal case.
\localterm{def:orbit-gram}{Pairing matrix}%
The pairing matrix is $G=\term{def:orbit-pairing-rows}{K_0}\term{def:orbit-columns}{F}$.

\begin{definition}[Correction coefficient\defcompare{OrbitHS}{}]\label{def:orbit-coefficients}
If $\term{def:orbit-columns}{F}$ has $\ell$ columns, a coefficient
of a \term{def:orbit-block-correction}{correction} $h$ is an
$\ell\times\ell$ matrix $M$ satisfying
\[
 h=I+\term{def:orbit-columns}{F}M\term{def:orbit-pairing-rows}{K_0}.
\]
\end{definition}

To apply $h$ to a vector $v$, compute its $\ell$ pairings
$\term{def:orbit-pairing-rows}{K_0}v$, multiply by $\term{def:orbit-coefficients}{M}$ and add the resulting linear combination
of the columns of $\term{def:orbit-columns}{F}$ to $v$. The columns can be dependent.
Only the represented map matters, so we never need to select a
unique $\term{def:orbit-coefficients}{M}$. When we compose two corrections the middle product
$\term{def:orbit-gram}{K_0F}$ is already known.

There is also a saving in the inverse. The Woodbury identity
in the form given by Henderson and Searle \cite{OrbitHS}
reduces inversion of $I+FMK_0$ to inversion of $I+MG$.
The latter has size $\ell$ even when the ambient dimension
is large, and the formula works for singular $M$.

Each block has at most two source and two target columns, so
its pairing and quadratic data take only $\term{def:classical-space}{q}^{O(1)}$ values.

\localterm{def:orbit-formal-space}{Formal column space}%
For one block introduce a formal space $W$ with an independent
basis vector for each \term{def:orbit-columns}{column}. Prescribe the pairings and any
quadratic values of these vectors from the column data.

\begin{lemma}[Correcting one isometry block]\label{lem:orbit-isometry}
For one \term{def:isometry-block}{isometry block},
a \term{def:orbit-coefficients}{correction coefficient} can
be selected from the \term{def:orbit-gram}{pairing matrix}
and the quadratic values of the columns when applicable.
\end{lemma}
\begin{proof}
\proofid{ps:lem:orbit-isometry}
\psetup For the formal block use the ambient space $\term{def:orbit-formal-space}{W}\oplus
\term{def:orbit-formal-space}{W}^\vee$ with totally isotropic dual and natural cross-pairing, conjugating the dual in the
Hermitian case and taking $Q(w,f)=Q(w)+f(w)$ in the quadratic case. For any coefficient $\term{def:orbit-coefficients}{M}$ and
vectors $x,y$ put $u=\term{def:orbit-columns}{F} \term{def:orbit-coefficients}{M} \term{def:orbit-pairing-rows}{F^*}x$ and $v=\term{def:orbit-columns}{F} \term{def:orbit-coefficients}{M} \term{def:orbit-pairing-rows}{F^*}y$.
\pstep First construct the prescribed map on the independent formal columns of
$\term{def:orbit-formal-space}{W}$.
\begin{enumerate}
\item The diagonal blocks of $\term{def:orbit-pairing-rows}{F^*}\term{def:orbit-columns}{F}$ and the quadratic values make the two blocks isometric
and nondegenerate, so send the first to the second and fix $\term{def:orbit-formal-space}{W}^\perp$.
\item Both blocks meet $\term{def:orbit-formal-space}{W}^\perp$ trivially and are orthogonal to it,
so the prescribed linear map is a bijective isometry between their direct
sums with $\term{def:orbit-formal-space}{W}^\perp$.
\item The cross-pairing makes the ambient form nondegenerate even
when $\term{def:orbit-formal-space}{W}$ has a radical, so both intersections with the ambient
kernel vanish and Theorem~\ref{ext:classical-witt} extends
this map to an ambient isometry $g$.
\end{enumerate}
\pstep For $h=g,g^{-1}$ the map $h-I$ kills $\ker \term{def:orbit-pairing-rows}{F^*}=\term{def:orbit-formal-space}{W}^\perp$ and has image in
$(\term{def:orbit-formal-space}{W}^\perp)^\perp=\term{def:orbit-formal-space}{W}$ since $\langle hx-x,y\rangle=\langle x,h^{-1}y-y\rangle=0$
for $y\in \term{def:orbit-formal-space}{W}^\perp$, so surjectivity of $\term{def:orbit-pairing-rows}{F^*}$ gives
\[
\begin{aligned}
g&=I+\term{def:orbit-columns}{F} \term{def:orbit-coefficients}{M} \term{def:orbit-pairing-rows}{F^*}, \\
g^{-1}&=I+\term{def:orbit-columns}{F} N \term{def:orbit-pairing-rows}{F^*}.
\end{aligned}
\]
\pstep Injectivity of formal $\term{def:orbit-columns}{F}$ and surjectivity of $\term{def:orbit-pairing-rows}{F^*}$ give
the column and inverse identities
\[
\begin{aligned}
(I+\term{def:orbit-coefficients}{M} \term{def:orbit-gram}{G})e_j&=e_l \qquad(j\text{ paired with }l), \\
\term{def:orbit-coefficients}{M}+N+\term{def:orbit-coefficients}{M} \term{def:orbit-gram}{G} N&=N+\term{def:orbit-coefficients}{M}+N \term{def:orbit-gram}{G} \term{def:orbit-coefficients}{M}=0.
\end{aligned}
\]
\pstep Preservation
reduces to identities in $\term{def:orbit-coefficients}{M},\term{def:orbit-gram}{G}$, the quadratic data and $\term{def:orbit-pairing-rows}{F^*}x,\term{def:orbit-pairing-rows}{F^*}y$.
\begin{itemize}
\item Pairings require $\langle x,v\rangle+\langle u,y\rangle+\langle u,v\rangle=0$.
\item Quadratic values, when present, require $Q(u)+\langle x,u\rangle=0$.
\end{itemize}
\pstep The formal $\term{def:orbit-pairing-rows}{F^*}$ is onto, so the identities hold at
all inputs and survive substitution of the actual, possibly dependent columns with
the same data.
\pstep For each earlier target column $w$, orthogonality gives
$\term{def:orbit-pairing-rows}{F^*}w=0$, hence $(I+\term{def:orbit-columns}{F} \term{def:orbit-coefficients}{M} \term{def:orbit-pairing-rows}{F^*})w=w$.
\end{proof}

\begin{lemma}[Correcting one linear block]\label{lem:orbit-linear}
For one \term{def:linear-block}{linear block}, a
\term{def:orbit-coefficients}{correction coefficient} can be
selected from the \term{def:orbit-gram}{pairing matrix} alone.
\end{lemma}
\begin{proof}
\proofid{ps:lem:orbit-linear}
\psetup Write $\term{def:orbit-columns}{F}=(v,w)$ and let $\term{def:orbit-pairing-rows}{K_0}$ have
rows $\term{def:linear-block}{\lambda},\term{def:linear-block}{\nu}$. Put $a=\term{def:linear-block}{\lambda} w$, $b=\term{def:linear-block}{\nu} v$ and $t=\mathbf1_{a=0}$.
For the correction $f=I+\term{def:orbit-columns}{F}\term{def:orbit-coefficients}{M}\term{def:orbit-pairing-rows}{K_0}$ take
\[
 \term{def:orbit-gram}{G}=\term{def:orbit-pairing-rows}{K_0}\term{def:orbit-columns}{F}=\begin{pmatrix}1&a\\b&1\end{pmatrix},
 \qquad \term{def:orbit-coefficients}{M}=\begin{pmatrix}-1&0\\1+b&-1\end{pmatrix}
      +t\begin{pmatrix}1\\-b\end{pmatrix}\begin{pmatrix}-b&1\end{pmatrix}.
\]
Let $u,\term{def:linear-block}{\lambda_0}$ be an earlier target column and row, when present.
\pstep The term multiplied by $t$ kills $\term{def:orbit-gram}{G}e_1$ on the right and
$e_2^{\mathsf T}\term{def:orbit-gram}{G}$ on the left, so
\[
\begin{aligned}
 \term{def:orbit-coefficients}{M} \term{def:orbit-gram}{G} e_1&=e_2-e_1 &&\Longrightarrow fv=w,\\
 e_2^{\mathsf T}\term{def:orbit-gram}{G} \term{def:orbit-coefficients}{M}&=e_1^{\mathsf T}-e_2^{\mathsf T} &&\Longrightarrow \term{def:linear-block}{\nu} f=\term{def:linear-block}{\lambda}.
\end{aligned}
\]
\pstep Since the first column of $I+\term{def:orbit-coefficients}{M}\term{def:orbit-gram}{G}$ is $e_2$, its determinant is
$a-t(1-ab)$, equal to $a$ if $a\ne0$ and $-1$ otherwise, so
multiplication gives the inverse formula of \cite{OrbitHS}
without inverting $\term{def:orbit-coefficients}{M}$,
\[
\begin{aligned}
 (I+\term{def:orbit-columns}{F}\term{def:orbit-coefficients}{M}\term{def:orbit-pairing-rows}{K_0})\term{def:orbit-columns}{F}&=\term{def:orbit-columns}{F}(I+\term{def:orbit-coefficients}{M}\term{def:orbit-gram}{G}),\\
 \term{def:orbit-block-correction}{f}\bigl(I-\term{def:orbit-columns}{F}(I+\term{def:orbit-coefficients}{M}\term{def:orbit-gram}{G})^{-1}\term{def:orbit-coefficients}{M} \term{def:orbit-pairing-rows}{K_0}\bigr)
 &=I+\term{def:orbit-columns}{F}\term{def:orbit-coefficients}{M}\term{def:orbit-pairing-rows}{K_0}-\term{def:orbit-columns}{F}\term{def:orbit-coefficients}{M}\term{def:orbit-pairing-rows}{K_0}=I.
\end{aligned}
\]

\pstep Earlier target columns $u$ and rows $\term{def:linear-block}{\lambda}_0$ satisfy
$\term{def:orbit-pairing-rows}{K_0}u=0$ and $\term{def:linear-block}{\lambda_0}\term{def:orbit-columns}{F}=0$, so $fu=u$ and
$\term{def:linear-block}{\lambda_0}f^{-1}=\term{def:linear-block}{\lambda_0}$.
\end{proof}

\localterm{def:orbit-coefficient-call}{Output of a block computation}%
A call on $s$ blocks takes $\term{def:orbit-gram}{G}=\term{def:orbit-pairing-rows}{K_0}\term{def:orbit-columns}{F}$ and any quadratic values
of the columns as input. It returns \term{def:orbit-coefficients}{coefficients} in the current
lists $\term{def:orbit-columns}{F},\term{def:orbit-pairing-rows}{K_0}$ for the individual \term{def:orbit-block-correction}{corrections}, their ordered
product and its inverse.
\localterm{def:orbit-list-change}{Change of lists}%
When the source blocks change and targets stay fixed, write the
new \term{def:orbit-columns}{column} and \term{def:orbit-pairing-rows}{row} lists as $\term{def:orbit-columns}{F}U,V\term{def:orbit-pairing-rows}{K_0}$, so $U,V$ record
the substitutions in the original lists.
\localterm{def:orbit-coeff-product}{Multiplication of coefficients}%
For $\term{def:orbit-gram}{G}=\term{def:orbit-pairing-rows}{K_0}\term{def:orbit-columns}{F}$ set $\term{def:orbit-coefficients}{M}\odot N=\term{def:orbit-coefficients}{M}+N+\term{def:orbit-coefficients}{M}\term{def:orbit-gram}{G}N$, the coefficient of
$(I+\term{def:orbit-columns}{F}\term{def:orbit-coefficients}{M}\term{def:orbit-pairing-rows}{K_0})(I+\term{def:orbit-columns}{F}N\term{def:orbit-pairing-rows}{K_0})$.

A correction on the first half of a list can move the sources
in the second half. The two recursive calls therefore run in
succession. To keep the cost linear in the number of blocks,
we update the remaining pairings using the coefficients of the
first correction and its inverse. The matrices needed at each
split have dimensions proportional to the size of that call.

\begin{lemma}[Reading conjugators]\label{lem:orbit-classical-reader}
The \term{def:orbit-classical}{classical probes} admit a
\term{def:reader}{reader} of length $q^{O(r)}$ using only the positions
of $\term{def:classical}{\DD_0}$ in both lists.
\end{lemma}
\begin{proof}
\proofid{ps:lem:orbit-classical-reader}
\psetup Run the tables on all scalar candidates in parallel, assigning
arbitrary outputs on invalid inputs and discarding candidates that fail the
\term{def:full-classical}{form test}. For each remaining $g\in \term{def:full-classical}{J}$ let $D(s)$ be the depth of
the coefficient computation on $s$ blocks. At a split write $g_1$ for the first product, $\term{def:orbit-coefficients}{M},N$
for its product and inverse coefficients padded by zeros, and $P,P'$ for the corresponding
coefficients on the updated second half. Write $v_i$ for the columns of $\term{def:orbit-columns}{F}$.
\pstep For each candidate from Lemma~\ref{lem:orbit-lift-candidates}
compute the \term{def:orbit-block-correction}{corrections}
recursively on $\term{def:orbit-coefficient-call}{s}$ blocks,
using the single-block tables of Lemmas~\ref{lem:orbit-isometry}
and~\ref{lem:orbit-linear} at depth $O(\log \term{def:classical-space}{q})$ for $s=1$.
\pstep For $s>1$ process the two halves successively.
\begin{enumerate}
\item Solve the first $\lfloor s/2\rfloor$ blocks to obtain $\term{def:orbit-coefficients}{M},N$.
\item Update the remaining sources by $g_1 \term{def:orbit-columns}{F}=\term{def:orbit-columns}{F}(I+\term{def:orbit-coefficients}{M} \term{def:orbit-gram}{G})$ and $\term{def:orbit-pairing-rows}{K_0}g_1^{-1}=(I+\term{def:orbit-gram}{G} N)\term{def:orbit-pairing-rows}{K_0}$,
retaining the targets and using $(g_1 v)^*=v^*g_1^{-1}$ for isometries.
\item Write the resulting lists as $\term{def:orbit-columns}{F} \term{def:orbit-list-change}{U},\term{def:orbit-list-change}{V} \term{def:orbit-pairing-rows}{K_0}$ and solve the remaining $\lceil
s/2\rceil$ blocks with pairing matrix $\term{def:orbit-list-change}{V} \term{def:orbit-gram}{G} \term{def:orbit-list-change}{U}$ and the updated quadratic values.
\end{enumerate}
\pstep For each new column formed from $\term{def:orbit-columns}{F}$,
compute the quadratic value by
\[
Q\Big(\sum_i a_i v_i\Big)=\sum_i a_i^2 Q(v_i)+\sum_{i<j}a_i a_j\langle
v_i,v_j\rangle.
\]
\pstep Convert each returned coefficient $P$ to $\term{def:orbit-list-change}{U} P \term{def:orbit-list-change}{V}$ in parallel using $(\term{def:orbit-columns}{F}
\term{def:orbit-list-change}{U})P(\term{def:orbit-list-change}{V} \term{def:orbit-pairing-rows}{K_0})=\term{def:orbit-columns}{F}(\term{def:orbit-list-change}{U} P \term{def:orbit-list-change}{V})\term{def:orbit-pairing-rows}{K_0}$.
\pstep Since $(I+\term{def:orbit-columns}{F} \term{def:orbit-coefficients}{M} \term{def:orbit-pairing-rows}{K_0})(I+\term{def:orbit-columns}{F} N \term{def:orbit-pairing-rows}{K_0})=I+\term{def:orbit-columns}{F}(\term{def:orbit-coefficients}{M}\term{def:orbit-coeff-product}{\odot} N)\term{def:orbit-pairing-rows}{K_0}$, the two halves give
\[
\begin{aligned}
\text{combined product coefficient}&=(\term{def:orbit-list-change}{U} P \term{def:orbit-list-change}{V})\term{def:orbit-coeff-product}{\odot} \term{def:orbit-coefficients}{M}, \\
\text{combined inverse coefficient}&=N\term{def:orbit-coeff-product}{\odot} (\term{def:orbit-list-change}{U} P' \term{def:orbit-list-change}{V}).
\end{aligned}
\]
\pstep A bounded number of matrix operations on $O(\term{def:orbit-coefficient-call}{s})$
indices uses field tables and balanced sums, so the depth satisfies
\[
\begin{aligned}
D(s)&\le D(\lfloor s/2\rfloor)+D(\lceil s/2\rceil)+O(\log(2s)\log \term{def:classical-space}{q}), \\
D(s)&\le O(\log \term{def:classical-space}{q})\sum_{a=0}^{\lceil\lb s\rceil}2^a\log(2\lceil s/2^a\rceil)=O(s\log
\term{def:classical-space}{q}).
\end{aligned}
\]
\pstep Evaluate all \term{def:orbit-block-correction}{corrections} $I+\term{def:orbit-columns}{F} \term{def:orbit-coefficients}{M} \term{def:orbit-pairing-rows}{K_0}$ in parallel in the
original basis, with \term{def:rank-change}{rank change} $\le4$ and $\le \term{def:classical-space}{q}^{8\term{def:classical-space}{r}}$
choices per block, ordering the corrections from last to first in the product
$g$ since each successive correction acts on the left and each basis vector $v$ reaches $gv$.
\pstep Select a lift before correcting the factors in $\term{def:full-classical}{J}$.
\begin{enumerate}
\item Apply Lemma~\ref{lem:coset-prefix} to each candidate's ordered factors and
retain the first $g$ whose final coset is $\term{def:classical-group}{K}$.
\item Such a lift exists by Lemma~\ref{lem:orbit-lift-candidates}, and any two lifts in $\term{def:classical-group}{K}$ differ by a central scalar.
\item Apply Lemma~\ref{lem:cosets} to the selected product $g\in \term{def:classical-group}{K}$ to obtain factors in $\term{def:classical-group}{K}$.
\end{enumerate}
\pstep Since $[\term{def:full-classical}{J}:\term{def:classical-group}{K}]\le4(\term{def:classical-space}{q}+1)$ by Theorem~\ref{ext:classical-indices}, each position admits $\term{def:classical-space}{q}^{O(\term{def:classical-space}{r})}$
adjusted factors and selection with adjustment takes depth $O(\term{def:classical-space}{r}\log \term{def:classical-space}{q})$.
\pstep Convert the circuit to a word in the two probe lists.
\begin{enumerate}
\item For $z\in\term{def:classical}{\DD_0}$ we have $xzx^{-1}\in\DD_0$.
There are at most $1+q^{4r}$ possibilities by Lemma~\ref{lem:orbit-copy-count}.
Corollary~\ref{cor:lookup} therefore supplies any bit of the unique
unipotent lift for Lemma~\ref{lem:orbit-lift-candidates} at cost $q^{O(r)}$.
\item For each distinct adjusted matrix at a position test equality entrywise
by a balanced conjunction, then use Lemma~\ref{lem:bits} to output
its image in $\term{def:classical-quotient}{T}$ on equality and $1$ otherwise.
\item Multiplying over all $\term{def:classical-space}{q}^{O(\term{def:classical-space}{r})}$ alternatives in each of
$O(\term{def:classical-space}{r})$ positions leaves one selected value per position and costs
$\term{def:classical-space}{r} \term{def:classical-space}{q}^{O(\term{def:classical-space}{r})}4^{O(\term{def:classical-space}{r}\log \term{def:classical-space}{q})}=\term{def:classical-space}{q}^{O(\term{def:classical-space}{r})}$.
\item By \eqref{eq:normal-width} every constant expands into
$O(\log|T|)$ letters from the nonidentity class in $\DD_0$.
Use the corresponding positions in the first list. Thus both lists
can be restricted to $\DD_0$.
\end{enumerate}
\end{proof}

\begin{corollary}[Spelling classical powers]\label{cor:orbit-classical-powers}
The \term{def:orbit-classical}{classical probes} give
\term{def:orbit-power-spelling}{uniform power spellings} of
length $\term{def:classical-space}{q}^{O(\term{def:classical-space}{r})}$.
\end{corollary}
\begin{proof}
\proofid{ps:cor:orbit-classical-powers}
\pstep Conjugation by $x$ permutes $\term{def:classical}{\DD_0}$.
By Lemmas~\ref{lem:orbit-copy-count} and~\ref{lem:orbit-classical-reader}
we have $|\DD_0|\le1+q^{4r}$ and a reader of length $q^{O(r)}$
on this list. Also $\log|T|\le r^2\log q$.
\pstep Corollary~\ref{cor:powers} on $\DD_0$ now gives one word for
each $a\in\Z$ at cost $q^{O(r)}=k^{O(1)}$ by \eqref{eq:rank},
uniformly in the exponent.
\end{proof}

\subsubsection{One power for all prescribed values}

For sampling we need many elements that give a prescribed
probe $z$ after taking one common power. The complement of
the $128$ supporting dimensions provides the freedom to vary
the element. If $c$ acts there with order dividing $\term{def:classical-space}{q}^m-1$,
then $c$ commutes with $z$, and the power
$(\term{def:classical-space}{q}^m-1)(\term{def:classical-space}{p}-1)\equiv1\bmod \term{def:classical-space}{p}$ kills $c$ and keeps $z$.
The construction below uses conjugates of a single such
element to obtain enough choices.

Singer \cite{Singer} used multiplication by a field generator
to cycle through the points of a finite projective space.
We need the linear action before quotienting by scalars.
It cycles through all $q^m-1$ nonzero vectors.

\localterm{def:orbit-central-power}{Order for the complementary blocks}%
In the complement of the $128$ dimensions supporting
$\term{def:classical-copy}{C}$ choose $m$ hyperbolic pairs with
at most two dimensions left over. In the linear case take two blocks
of dimension $m$ with the same bound on the remainder.
\localterm{def:orbit-complement-map}{Complementary isometry}%
On the first \term{def:orbit-central-power}{complementary block} use a
Singer cycle \cite[Section~2]{OrbitAS} of order $\term{def:classical-space}{q}^m-1$, namely
multiplication by a primitive $\xi\in\F_{\term{def:classical-space}{q}^m}^{\times}$ in an
$\term{def:classical-space}{\F_q}$-basis. Pair its matrix $A$ with the contragredient
$(A^{-1})^{\mathsf T}$ on the second block, applying the field
involution there in the unitary case. Extend by the identity and
write $s$ for the $[\term{def:full-classical}{J}:\term{def:classical-group}{K}]$th power of the resulting map.

\begin{proof}[Proof of Proposition~\ref{prop:orbit-classical}]
\proofid{ps:prop:orbit-classical}
\psetup Write $\term{def:mixed}{b}$ for a proposed mixed length. For sampling put $d=[\term{def:full-classical}{J}:\term{def:classical-group}{K}]$, let
$B\le \term{def:classical-group}{K}$ be the subgroup fixing the support block pointwise and
preserving its complement, and set $\term{def:orbit-hit}{j_T}=(\term{def:classical-space}{q}^m-1)(\term{def:classical-space}{p}-1)$. Take $z=1$ or an
elementary $z\in \term{def:classical-copy}{C}$ and $s'\in s^B$.
\pstep First bound the size and cost of the \term{def:orbit-data}{probe data}.
\begin{itemize}
\item Lemma~\ref{lem:orbit-copy-count} gives
$\sum_{z\in\term{def:orbit-classical}{\DD}} |C_z|
\le|\term{def:orbit-classical}{\DD}|\max_{\term{def:orbit-classical-copy}{C_0}}|\term{def:orbit-classical-copy}{C_0}|\le(\sum_{\term{def:orbit-classical-copy}{C_0}}|\term{def:orbit-classical-copy}{C_0}|)^2=\term{def:classical-space}{q}^{O(\term{def:classical-space}{r})}$.
\item A double transposition in the permutation matrices of $\term{def:classical-copy}{C}$
is an involution even in characteristic two, and its automorphic
images lie in the same union of copies.
\item The list is inverse-closed, and \eqref{eq:normal-width}
gives length $O(\log|\term{def:classical-quotient}{T}|)$ because $\term{def:orbit-classical}{\DD}$ contains a nontrivial
conjugacy class.
\item The elementary relation $\term{def:commutator}{[I+aE_{ij},I+E_{jh}]}=I+aE_{ih}$
for distinct $i,j,h$ in $\term{def:classical-copy}{\SL_{64}}(\F_{\term{def:classical-space}{p}})$ passes through all
automorphisms, giving the required commutators in $\term{def:orbit-classical}{\DD}$,
with $[1,1]$ for the identity.
\item Lemma~\ref{lem:orbit-classical-interval} gives \term{def:orbit-moving}{movement} in length $(\term{def:orbit-classical-bounds}{n}\term{def:classical-space}{q^r})^{O(1)}$,
while Lemma~\ref{lem:orbit-classical-reader} and Corollary~\ref{cor:orbit-classical-powers}
give the reader and powers in length $\term{def:classical-space}{q}^{O(\term{def:classical-space}{r})}$.
\end{itemize}
\pstep Use the reader on the lists for $x^{-\term{def:mixed}{b}}$.
\begin{enumerate}
\item Each signed letter needs a conjugate at time $0$ or $-b$, \term{def:orbit-moving}{realized} by
Lemma~\ref{lem:orbit-classical-interval} with one factor and shift $\term{def:conjugation}{\Ad_x}$.
\item Assign disjoint intervals in $\{1,\ldots,b-1\}$ in reader order, of total
length $\term{def:classical-space}{q}^{O(\term{def:classical-space}{r})}$ independently of $b$.
\end{enumerate}
\pstep Once $\term{def:mixed}{b}-1\ge \term{def:classical-space}{q}^{c\term{def:classical-space}{r}}$ for large enough $c$, put $1$ in the blanks
and at $\term{def:mixed}{C_b}$ to obtain
\[
\begin{aligned}
\prod_{i=1}^b x^i \term{def:mixed}{C_i} x^{-i}&=x^{-b}, \\
(x \term{def:mixed}{C_1})\cdots(x \term{def:mixed}{C_b})&=1,
\end{aligned}
\]
as required by \eqref{eq:mixed}.
\pstep Choose $\term{def:reader-data}{A}=\term{def:classical-space}{q}^{O(\term{def:classical-space}{r})}$ above the required sizes, reader length,
$\term{def:classical-space}{p}$ and the threshold $1+\term{def:classical-space}{q}^{c\term{def:classical-space}{r}}$, then take $\term{def:mixed}{b}\in[A,2A]$ with
$b\equiv1\bmod \term{def:classical-space}{p}$ so $z^b=z$ on $\term{def:orbit-classical}{\DD}$ by the order $\term{def:classical-space}{p}$ of each nonidentity probe as required by \dref{def:reader-data}.
\pstep To count the elements giving a prescribed probe, we use two
vector orbits. For $\term{def:classical-space}{r}\ge160$, Theorem~\ref{ext:classical-decomposition}
in the form cases and the two equal blocks in the linear case give
$m\ge15$ and $r-2m\le130$. Write $s_0$ for the complementary map
before powering and $Q=\term{def:classical-space}{q}^m-1$. The paired action preserves the
cross-pairing and, in the quadratic case, $x^{\mathsf T}y$. Thus
$s_0\in C_J(\term{def:classical-copy}{C})$ and $s_0^Q=1$.
\pstep Every nonzero vector in either block has period $Q$ under $s_0$.
Indeed, for $0<i<Q$ the map $A^i-I$ is multiplication by the nonzero
scalar $\xi^i-1$ on $\F_{q^m}$. Invertibility of this difference
persists on replacing $A$ by its inverse transpose and applying a
field automorphism.
\pstep By Theorem~\ref{ext:classical-indices},
$\term{def:orbit-complement-map}{s}=s_0^d\in C_K(\term{def:classical-copy}{C})$ and
$d\le4(q+1)\le q^4$. Choose one nonzero vector in each block.
Each orbit under $s$ has size
\[
 \frac{Q}{\gcd(Q,d)}\ge\frac{q^m-1}{q^4}>q^{m-4}-1.
\]
Its span therefore has dimension at least $m-4$. The two spans meet
only in zero, so at most $r-2(m-4)\le138$ more vectors are needed
to span the whole space.
\pstep A matrix commuting with $s$ is determined on both orbits by
the images of the two starting vectors. Together with the additional
vectors this gives at most $q^{140r}$ choices. Also $B$ is the
stabilizer in $\term{def:classical-group}{K}$ of the ordered $128$ support basis vectors
and the $128$ corresponding dual rows. Counting their images gives
$[K:B]\le q^{256r}$. Hence
\[
 |s^B|=\frac{|B|}{|C_B(s)|}\ge |K|q^{-(256+140)r}=|K|q^{-396r}.
\]
\pstep Since $B$ centralizes $C$, every $s'\in s^B$ commutes with $z$
and satisfies $(s')^Q=1$. Now $z^p=1$ and
$\term{def:orbit-hit}{j_T}=Q(\term{def:classical-space}{p}-1)\equiv1\bmod p$.
Thus $(zs')^{j_T}=z$ for $|s^B|$ distinct elements $zs'$ of $K$.
Uniform measure on $K$ projects to uniform measure on
$\term{def:classical-quotient}{T}$, and automorphisms of $T$ commute with powering.
Consequently \eqref{eq:orbit-hit} holds for every
$y\in\term{def:orbit-classical}{\DD}$ with the same exponent,
\[
 0<j_T\le q^{2r},\qquad
 \Pr_{v\in T}(v^{j_T}=y)\ge |s^B|/|K|\ge q^{-396r}.\qedhere
\]
\end{proof}

\Needspace{33\baselineskip}
\subsubsection{Positive inversion across the nonalternating family}

\localterm{def:orbit-field-multiple}{Order multiple for one field}%
For each field size $\term{def:classical-space}{q}$ occurring with $\term{def:classical-space}{r}\ge160$, set
$e_q=|\term{def:full-classical}{\GL}_{\lfloor c(\lb \term{def:points}{k})/\lb \term{def:classical-space}{q}\rfloor}(\term{def:classical-space}{q})|$.
Choose the absolute constant $c$ by \eqref{eq:rank} so that
$\lfloor c(\lb \term{def:points}{k})/\lb \term{def:classical-space}{q}\rfloor\ge \term{def:classical-space}{r}$.
\localterm{def:orbit-dyadic-band}{Band of field sizes}%
For dyadic $v\ge1$, the band at $v$ consists of the \term{def:orbit-second-evals}{second-family
evaluations} on classical models with $\term{def:classical-space}{r}\ge160$ and $v\le\lb \term{def:classical-space}{q}<2v$.

\begin{proof}[Proof of Proposition~\ref{prop:orbit-nonalt-inv}]
\proofid{ps:prop:orbit-nonalt-inv}
\psetup Fix the alphabet $\term{def:candidate}{Y}$. If no evaluation generates a model, take empty words.
Otherwise a noncyclic image forces $|\term{def:candidate}{Y}|\ge2$. Fix one realization per model and $\term{def:models}{C_0}\ge20$ uniformly with $|Y|\le \term{def:points}{k}^{C_0}$.
Write $u_1,u_2,u$ for the child and output lengths of a \term{def:merge-candidates}{merge}.
\pstep In the band at $\term{def:orbit-dyadic-band}{v}$, the dimension bound from \eqref{eq:rank} and block embedding give
$|\term{def:orbit-model}{T}|\mid\term{def:orbit-field-multiple}{e_q}$ since $\term{def:orbit-model}{T}$ is a section of
$\term{def:full-classical}{\GL}_{\term{def:classical-space}{r}}(\term{def:classical-space}{q})$, and
$\log \term{def:orbit-field-multiple}{e_q}\le\lfloor c(\lb \term{def:points}{k})/\lb \term{def:classical-space}{q}\rfloor^2\log \term{def:classical-space}{q}=O((\lb \term{def:points}{k})^2/\term{def:orbit-dyadic-band}{v})$.
\pstep Group the models by order and field, omitting empty families.
\begin{itemize}
\item By \eqref{eq:rank-order}, bounded dimensions, exceptional groups and the remaining
polynomial-order models admit Corollary~\ref{cor:invert} in the order setting with
$\term{def:model-bound}{Q}=\term{def:points}{k}^{O(1)}$ at least the alphabet size.
\item For each field in the band use the single inverse $y\mapsto y^{\term{def:orbit-field-multiple}{e_q}-1}$ since
$|\term{def:orbit-model}{T}|\mid\term{def:orbit-field-multiple}{e_q}$.
\end{itemize}
\pstep For bands with endpoints $\ge\term{def:orbit-dyadic-band}{v}$
take $\term{def:model-bound}{Q}=\exp(O((\lb \term{def:points}{k})^2/\term{def:orbit-dyadic-band}{v}))$ bounding the orders, type count,
$\term{def:points}{k}$ and alphabet size by Lemma~\ref{lem:orbit-model-count}
and $\term{def:orbit-dyadic-band}{v}=O(\lb \term{def:points}{k})$.
\pstep At each merge choose coefficients for the union of the two
assigned model sets, using the bound $\term{def:model-bound}{Q}$ at
the smaller endpoint and the final bound below when joining
the polynomial-order family.
\begin{enumerate}
\item Choose one length $b=\term{def:model-bound}{Q}^{O(1)}$ above all thresholds in
Proposition~\ref{prop:mixed}, then choose \eqref{eq:mixed} separately
on each model at that length.
\item For each slot multiply its conditional \term{def:model-name}{names}
over these models, using the identity off the matching model by
Corollary~\ref{cor:model-name}, at signed cost $\term{def:model-bound}{Q}^{O(1)}$ after
Lemma~\ref{lem:dict} on generating evaluations.
\end{enumerate}
\pstep By Corollary~\ref{cor:merge-length} and Lemma~\ref{lem:merge-inv},
$\log(1+u)\le\max_i\log(1+u_i)+O(\log\term{def:model-bound}{Q})$.
\pstep \term{def:merge-candidates}{Merge} the nonempty families in order of field size.
\begin{enumerate}
\item Within a \term{def:orbit-dyadic-band}{band} $\term{def:orbit-dyadic-band}{v}$ balance
the tree on at most $2^{2\term{def:orbit-dyadic-band}{v}}$ fields.
\item Join bands in decreasing $\term{def:orbit-dyadic-band}{v}$ and \term{def:merge-candidates}{merge} the polynomial-order family using
$\term{def:model-bound}{Q}=\exp(O((\lb \term{def:points}{k})^2))$.
\end{enumerate}
\pstep The log costs satisfy
\[
\begin{aligned}
\text{within band }\term{def:orbit-dyadic-band}{v}&\le(2\term{def:orbit-dyadic-band}{v}+1)O((\lb \term{def:points}{k})^2/\term{def:orbit-dyadic-band}{v})=O((\lb
\term{def:points}{k})^2), \\
\text{joining families}&\le O\Big((\lb \term{def:points}{k})^2\big(1+\sum_{j\ge0}2^{-j}\big)\Big)=O((\lb \term{def:points}{k})^2).
\end{aligned}
\]
\pstep Unit weights in Lemma~\ref{lem:merge-weight} preserve the common length for all $y\in
\term{def:candidate}{Y}$, and every output is $1=y^{-1}$ on a trivial evaluation.
\end{proof}

\clearpage
\appendix
\addtocontents{toc}{\protect\setcounter{tocdepth}{1}}
\section{External results for the main theorem}\label{app:inputs}

The permutation reduction in Theorem~\ref{th:orbit-reduction}
uses Theorems~\ref{ext:two}--\ref{ext:classical-classes}.
The sole additional input to the length bound is the alternating
group diameter estimate in Theorem~\ref{ext:bhk}. The transfer to
arbitrary maps in Lemma~\ref{lem:transfer} uses none of these inputs.

\paragraph{Scope of the formal proof.}
The Lean proof takes Theorems~\ref{ext:two}--\ref{ext:lie-degree}
and \ref{ext:classical-indices}--\ref{ext:bhk} as hypotheses.
The list in Theorem~\ref{ext:lie-list} uses the coordinates of
Theorem~\ref{ext:classical-decomposition} and the simplicity
convention of Theorem~\ref{ext:classical-matrices}.
Theorems~\ref{ext:primitive-product} and~\ref{ext:outer-degree}
are named axioms. Lemma~\ref{lem:orbit-root-solution} and
Corollary~\ref{cor:unrestricted-diameter} do not require
Theorem~\ref{ext:bhk}. It enters only in deducing
Theorem~\ref{th:bounds} and hence Theorem~\ref{th:separation}.

\noindent
\hyperref[ext:groups]{Simple groups}\quad
\hyperref[ext:degrees]{Degrees and orders}\quad
\hyperref[ext:classical]{Classical groups}\quad
\hyperref[ext:diameter]{Diameter}\quad
\hyperref[ext:elementary]{Elementary facts}

\Needspace{7\baselineskip}
\subsection{Generation and products in simple groups}\label{ext:groups}

\begin{externalresult}[Two generators {\cite[Theorem~B]{Two}}]\label{ext:two}
Every finite nonabelian simple group $T$ has $a,b\in T$ with
$T=\langle a,b\rangle$.
\end{externalresult}
Proposition~\ref{prop:labels} applies this to the model in the order
case. Coverage puts both images in the list. For each fixed ordered
generating pair, $\alpha\mapsto(\alpha(a),\alpha(b))$ embeds the
\emph{set} $\term{def:aut}{\Aut(T)}$ into $T^2$. This proves the counting bound used
in Lemmas~\ref{lem:orbit-models} and~\ref{lem:orbit-raw}.

\begin{externalresult}[Ore conjecture {\cite[Theorem~1]{Ore}}]\label{ext:ore}
For a finite nonabelian simple group $T$, the map
$(x,y)\mapsto \term{def:commutator}{xyx^{-1}y^{-1}}$ from $T^2$ to $T$ is onto.
\end{externalresult}
Changing from $x^{-1}y^{-1}xy$ to our convention just inverts
both inputs. In a product of such groups choose the two operands independently in
each coordinate, taking $(1,1)$ for an identity target. In
Lemma~\ref{lem:bits} this supplies a single \term{def:commutator}{commutator} per AND gate.
Proposition~\ref{prop:mixed} and Lemma~\ref{lem:table} use it in a
simple model. Lemmas~\ref{lem:orbit-record} and~\ref{lem:orbit-leaves}
split the prescribed values in the earlier simple coordinates before
lifting their operands. The lifting groups themselves need not be simple.

\begin{externalresult}[Normal subsets {\cite[Theorem~1.1]{LS},
\cite[Theorem~1.2]{Lifshitz}}]\label{ext:width}
There is an absolute $c>0$ such that for every finite nonabelian simple
group $T$ and \term{def:conjugation}{conjugation-invariant} $S\subseteq T$ of size at least two,
\[
   S^m=T\qquad\text{for every integer }m\ge c\,\log|T|/\log|S|.
\]
\end{externalresult}
Here is a derivation from the conjugate-product bound of Lifshitz.
For every positive integer $m$ there are $g_1,\ldots,g_m\in T$
such that, for an absolute $\delta>0$,
\[
 |\term{def:conjugation}{S^{g_1}}\cdots \term{def:conjugation}{S^{g_m}}|\ge\min\{|S|^{\delta m},|T|\}.
\]
All conjugates are $S$, so $c=1/\delta$ suffices for exactly $m$
positive factors. In Lemma~\ref{lem:class-width} a nonidentity class
has size at least two since $Z(T)=1$.

\begin{externalresult}[Schreier conjecture {\cite[Lemma~3.2]{Sabatini}}]\label{ext:schreier}
For each finite nonabelian simple group $M$, the quotient
$\term{def:outer-auto}{\Out(M)}=\term{def:aut}{\Aut(M)}/\term{def:inner}{\Inn(M)}$ is \term{def:soluble}{soluble}.
\end{externalresult}
For alternating and sporadic groups the outer group is abelian.
For Lie type the diagonal and field factors are abelian, and the
diagram factor is \term{def:soluble}{soluble} even in type $D_4$, where it can be
$\term{def:symmetric}{\Sym_3}$ \cite[Tables~5--7]{Atlas}. In Lemma~\ref{lem:irr},
$M$ is already nonabelian simple and $C_{\term{def:projective-constituent}{\bar P}}(M)=1$.
Conjugation therefore embeds $\term{def:projective-constituent}{\bar P}/M$ in $\term{def:outer-auto}{\Out(M)}$, so the
perfect quotient $\term{def:projective-constituent}{\bar P}/M$ is trivial.
In Lemma~\ref{lem:orbit-prereq} the kernel of the point action
modulo $\term{def:orbit-product}{N_O}$ embeds in $\term{def:outer-auto}{\Out(T)}^{\term{def:orbit-node}{O}}$, so it has trivial image
under every epimorphism onto a nonabelian simple group.

\begin{externalresult}[Odd order {\cite[p.~775]{FeitThompson}}]\label{ext:odd}
Every finite group of odd order is \term{def:soluble}{soluble}.
\end{externalresult}
A finite nonabelian simple group is perfect and nontrivial.
Consequently it has even order, and inversion pairs off the elements
other than the identity and the involutions. This supplies the
involution in the polynomial-order case of Lemma~\ref{lem:orbit-models}.
In the other cases the involution must also have a small automorphism
orbit, which is checked separately.

\Needspace{7\baselineskip}
\subsection{Simple groups and permutation degrees}\label{ext:degrees}

\begin{externalresult}[Classification {\cite[Ch.~1, \S\S2, 5]{Atlas}}]\label{ext:lie-list}
Every nonabelian finite simple group is $\term{def:alternating}{\A_d}$ for
$d\ge5$, a group of Lie type, one of the $26$ sporadic groups, or the Tits group
\({}^2F_4(2)'\).
\end{externalresult}
For Lemma~\ref{lem:orbit-model-count}, the table of Lie types has a
bounded number of rows per \term{def:lie-rank}{absolute rank} and
\term{def:lie-field}{field parameter}, including twists.
Coincident isomorphism types are counted only once.
The finitely many nonsimple small parameters are omitted.
Above rank eight the Lie types are classical, of natural dimension
$\term{def:lie-rank}{r}+1$, $2\term{def:lie-rank}{r}$ or $2\term{def:lie-rank}{r}+1$ at rank $\term{def:lie-rank}{r}$.

\begin{externalresult}[Group orders {\cite[Tables~1--4]{Byott}}]\label{ext:lie-order}
For a finite simple group $T$ of Lie type of \term{def:lie-rank}{absolute rank}
$\term{def:lie-rank}{r}$ and \term{def:lie-field}{field parameter} $\term{def:lie-field}{q}$,
$\log|T|\le C_1 \term{def:lie-rank}{r}^2\log \term{def:lie-field}{q}$ for an absolute $C_1$.
\end{externalresult}
A classical group is a quotient of a matrix group of dimension
$\le3\term{def:lie-rank}{r}$ over a field of size at most $\term{def:lie-field}{q}^2$. Counting matrices gives
$|T|\le \term{def:lie-field}{q}^{18\term{def:lie-rank}{r}^2}$. The exceptional rows of Table~3 are a fixed
list of polynomials in $\term{def:lie-field}{q}$ before division by the central factors.
We treat the Tits group separately throughout, as in
Theorem~\ref{ext:lie-list}.

\begin{externalresult}[Minimum permutation degree {\cite[\S3, Table~4]{GMPS}}]\label{ext:lie-degree}
For a finite simple group $T$ of Lie type of \term{def:lie-rank}{absolute rank}
$\term{def:lie-rank}{r}$ and \term{def:lie-field}{field parameter} $\term{def:lie-field}{q}$, the \term{def:degree}{least faithful
permutation degree} of $T$
is at least $\term{def:lie-field}{q}^{c\term{def:lie-rank}{r}}$ for an absolute $c>0$.
\end{externalresult}

We use the degrees in Guest, Morris, Praeger and Spiga
\cite[\S3, Table~4]{GMPS}. For the classical groups they trace
the table to Cooperstein \cite{Cooperstein} through
Kleidman and Liebeck \cite[Table~5.2.A]{KL}. They point out two
rows in the latter table that require correction, those for
$\mathrm{P}\Omega^+_{2m}(q)$ and $\mathrm{PSU}_{2m}(2)$.
For the corresponding minimum degrees see
\cite{Mazurov,MazUnit}. The exceptional types use the results of
Vasil'ev \cite{VasG,VasE,VasT}.
Here is how a single exponent works in all the rows.
First set aside finitely many small parameters.
The linear row gives $(\term{def:lie-field}{q}^{\term{def:lie-rank}{r}+1}-1)/(\term{def:lie-field}{q}-1)\ge \term{def:lie-field}{q}^{\term{def:lie-rank}{r}}$.
The generic $B,C$ entry is $(\term{def:lie-field}{q}^{2\term{def:lie-rank}{r}}-1)/(\term{def:lie-field}{q}-1)$.
For $D,{}^2D$ the entries are
$(\term{def:lie-field}{q}^{\term{def:lie-rank}{r}}\mp1)(\term{def:lie-field}{q}^{\term{def:lie-rank}{r}-1}\pm1)/(\term{def:lie-field}{q}-1)\ge \term{def:lie-field}{q}^{\term{def:lie-rank}{r}-1}$.
The separate rows at $\term{def:lie-field}{q}=2,3$ are at least $\term{def:lie-field}{q}^{\term{def:lie-rank}{r}-1}(\term{def:lie-field}{q}^{\term{def:lie-rank}{r}}-1)/2$.
In even characteristic use type $C$ for $B$. For unitary dimension $d=\term{def:lie-rank}{r}+1\ge5$,
the two numerator factors are at least $\term{def:lie-field}{q}^d/2,\term{def:lie-field}{q}^{d-1}/2$ and the
denominator is $\term{def:lie-field}{q}^2-1$. The separate even-dimensional row at $\term{def:lie-field}{q}=2$
gives $2^{d-1}(2^d-1)/3$. The unitary rows in dimensions three
and four and the exceptional Lie types have degree at least $\term{def:lie-field}{q}$ and
$\term{def:lie-rank}{r}\le8$. Thus $c=1/8$ works away from the omitted parameters.
Each omitted simple group has degree greater than one, so decreasing
$c$ once suffices. Lemma~\ref{lem:simple-action-degree} identifies
this degree with $\term{def:degree}{\mu(T)}$ in Lemma~\ref{lem:scale-rank}.

\begin{externalresult}[Generalized P\'alfy--Wolf bound {\cite[Theorem~1.8]{EMST}}]\label{ext:primitive-product}
If $H\le\term{def:symmetric}{\Sym_n}$ is \term{def:primitive}{primitive} with $\term{def:degree-action}{n}\ge2$ and
composition factors $T_i$ counted with multiplicity, then
$\prod_i\term{def:degree}{\mu(T_i)}<\term{def:degree-action}{n}^5$.
\end{externalresult}
This includes $\term{def:degree}{\mu(C_p)}=p$.
Every factor has degree at least two, so there are fewer than
$5\lb n$ factors.
In Lemma~\ref{lem:orbit-series} the local permutation image of the
block stabilizer is \term{def:primitive}{primitive}. Its normal subgroup $H_c$ contributes
a submultiset of the factors. One representative $H_c$ suffices at
each refinement because conjugate copies contribute to a single
direct power at each position of the series.

\begin{externalresult}[Outer automorphisms by degree {\cite[Lemma~7.7]{GMP}}]\label{ext:outer-degree}
If a nonabelian finite simple group $T$ has a nontrivial permutation
action of degree $\term{def:degree-action}{n}$, then $|\term{def:outer-auto}{\Out(T)}|\le3\lb \term{def:degree-action}{n}$.
\end{externalresult}
Lemma~\ref{lem:orbit-model-outer} takes
$\term{def:degree-action}{n}=\term{def:degree}{\mu(T)}\le \term{def:points}{k}$ by Lemma~\ref{lem:simple-section-degree}.
The constant three covers both alternatives in the source.
Lemma~\ref{lem:orbit-copy-count} uses the regular action with $n=|T|$
to count the cosets of $\Inn(T)$. For $\term{def:alternating}{\A_d}$
with $d\ge10$, Lemma~\ref{lem:orbit-models} obtains the automorphism
description separately from Proposition~\ref{prop:labels}.

\Needspace{7\baselineskip}
\subsection{Classical groups and their natural modules}\label{ext:classical}

Use $\term{def:classical-space}{V}=\term{def:classical-space}{\F}_{\term{def:classical-space}{q}}^{\term{def:classical-space}{r}}$, $\term{def:classical-group}{K}$, $\term{def:full-classical}{J}$ and $\term{def:classical-quotient}{T}$ from
\dref{def:classical-space} and \dref{def:classical-group}.
The parameter in the group name is $\term{def:classical-space}{q_0}=\sqrt {\term{def:classical-space}{q}}$ for unitary groups
and $\term{def:classical-space}{q_0}=\term{def:classical-space}{q}$ otherwise. In odd orthogonal dimension in characteristic
two we first pass to the symplectic space modulo the polar radical
\cite[Theorem~6.1]{OrbitCameron}. All dimensions below refer to the chosen
realization.

\begin{externalresult}[Witt decomposition {\cite[3.6, 3.7, 3.9]{OrbitCameron}}]\label{ext:classical-decomposition}
A nonsingular alternating, Hermitian or quadratic space over a finite
field splits into hyperbolic planes and an anisotropic summand of
dimension at most $0$, $1$ or $2$, respectively.
\end{externalresult}

The quadratic case here always has nonsingular polar form.
In Proposition~\ref{prop:orbit-classical}, $\term{def:classical-space}{r}\ge160$ leaves at least
$79$ hyperbolic pairs in the form cases, hence at least $15$ after
reserving $64$ for \dref{def:classical-copy}. The two paired blocks
in the linear case leave at least $32$ dimensions.

\begin{externalresult}[Simplicity {\cite[2.10, 4.10, 5.5, 6.3]{OrbitCameron}}]\label{ext:classical-matrices}
For $\term{def:classical-group}{\SL}_{\term{def:classical-space}{r}}(\term{def:classical-space}{q})$ with $\term{def:classical-space}{r}\ge3$, or any of the three form cases
with at least $64$ hyperbolic pairs, the projective image of $\term{def:classical-group}{K}$
is nonabelian simple.
\end{externalresult}

In Lemma~\ref{lem:constituent-normal} apply the linear case to
$\term{def:classical-copy}{\SL_{64}(p)}$ acting on its own $64$-space. A kernel with nontrivial
projective image would surject onto the simple quotient, leaving a
scalar quotient of a perfect group, hence a trivial action.

\begin{externalresult}[Isometry indices {\cite[5.1, 6.4--6.5]{OrbitCameron}}]\label{ext:classical-indices}
In the preceding ranges $\term{def:classical-group}{K}\trianglelefteq \term{def:full-classical}{J}$ with \term{def:soluble}{soluble quotient}
of order
\[
 [\term{def:full-classical}{J}:\term{def:classical-group}{K}]=
 \begin{cases}
 \term{def:classical-space}{q}-1 & \text{linear},\\
 1 & \text{symplectic},\\
 \term{def:classical-space}{q_0}+1 & \text{unitary},\\
 2\gcd(2,\term{def:classical-space}{q}-1) & \text{orthogonal}.
 \end{cases}
\]
\end{externalresult}

Use the determinant in the linear and unitary cases. In the orthogonal
case $\term{def:classical-group}{\Omega}=\term{def:full-classical}{J}'$ and $[\operatorname{SO}:\term{def:classical-group}{\Omega}]=2$.
Preserving the polar form gives $\det(g)^2=1$. In odd
characteristic swapping the two vectors of a hyperbolic pair
realizes determinant $-1$, so $[\term{def:full-classical}{J}:\operatorname{SO}]=\gcd(2,\term{def:classical-space}{q}-1)$.
This proves the quotient conditions in Lemmas~\ref{lem:classical-embedding}
and~\ref{lem:orbit-classical-reader}. Lemmas~\ref{lem:coset-prefix}
and~\ref{lem:cosets} use $[\term{def:full-classical}{J}:\term{def:classical-group}{K}]\le4(\term{def:classical-space}{q}+1)$ to bound the depth of
multiplication in $\term{def:full-classical}{J}/\term{def:classical-group}{K}$ and the number of corrected factors per position.
In Proposition~\ref{prop:orbit-classical}
the index power lands in $\term{def:classical-group}{K}$ by Lagrange's theorem. For the Singer map
\cite[\S2]{OrbitAS} one needs a generator of $\F_{\term{def:classical-space}{q}^m}^\times$.
Indeed a finite subgroup of a field's multiplicative group with
exponent $\term{def:exponent}{e}$ contains an element of order $\term{def:exponent}{e}$ by multiplying elements
of the maximal prime-power orders. It has at most $\term{def:exponent}{e}$ elements by
the root bound for $x^{\term{def:exponent}{e}}-1$, hence is cyclic.

\begin{externalresult}[Witt extension {\cite[Theorems~A, 2.5 and~3.4]{OrbitSW}}]\label{ext:classical-witt}
A bijective linear isometry between subspaces of a finite-dimensional
alternating, Hermitian or quadratic space $E$ extends to an isometry
of $E$ if it carries the intersection with the kernel of the ambient
pairing onto the corresponding intersection for the target.
\end{externalresult}

Witt's extension theorem for quadratic forms goes back to
\cite{Witt}. We use the formulation of Sprehn and Wahl
\cite[Theorem~3.4]{OrbitSW}, which also treats alternating
and Hermitian forms and explicitly accounts for the kernel
of the ambient pairing.

Here the isometry preserves the alternating or Hermitian pairing,
or the quadratic form itself. In Lemma~\ref{lem:orbit-isometry} the pairing on $E=W\oplus W^\vee$
has zero kernel by the dual cross-pairing. The two subspaces include
$W^\perp$ and may be degenerate. The required kernel intersections
are both zero. In characteristic two the map also preserves the
quadratic values, as required for quadratic isometries.

\paragraph{Matrix units.}\label{ext:matrix-units}
For Lemma~\ref{lem:orbit-lift-candidates} we verify absolute irreducibility. In the linear case the elementary unipotents
minus $I$ give all off-diagonal matrix units and $E_{ab}E_{ba}=E_{aa}$ for $a\ne b$.
In the form cases write the hyperbolic part as $X\oplus Y$ in paired
bases. The subgroup acting by $a\in\term{def:classical-group}{\SL}(X)$ and its contragredient
on $Y$ (conjugated for Hermitian forms) lies in $\term{def:classical-group}{K}$ by perfectness
as in Lemma~\ref{lem:classical-embedding}.
For $a=I+tE_{ij}$ write $D_{ij}(t)$ for this action minus $I$.
For distinct $i,j,l$ the product $D_{ij}(t)D_{jl}(1)$ acts by
$tE_{il}$ on $X$ and zero elsewhere. Reversing the order isolates
the other block. Conjugation by isometries interchanging one
hyperbolic pair at a time, with a sign in the alternating case,
gives $E_{ab}$ between distinct hyperbolic pairs. For $a,b$ in the same pair,
including $a=b$, take $c$ in another pair and use $E_{ac}E_{cb}=E_{ab}$.

Any $\term{def:classical-group}{K}$-invariant subspace after scalar extension with nonzero hyperbolic
projection thus contains $X\oplus Y$. Since $\term{def:full-classical}{J}$ normalizes $\term{def:classical-group}{K}$, the
same matrix units are available on every translate of $X\oplus Y$.
A subspace containing $X\oplus Y$ projects nontrivially onto every
such translate since the complementary space has dimension at most
two. Hence it contains all the translates. They span $\term{def:classical-space}{V}$ since for every
anisotropic-part vector $v$ and hyperbolic pair $e,f$ we can make
$e+v+tf$ singular by taking $t=-Q(v)$ in the quadratic
case or $t+t^{\term{def:classical-space}{q_0}}=-\langle v,v\rangle$ in the Hermitian case,
with $\langle e,f\rangle=1$. Theorem~\ref{ext:classical-witt}
then sends the line of $e$ to this line. Here the finite quadratic
extension has surjective trace, since $t+t^{\term{def:classical-space}{q_0}}$ cannot vanish on
all $\term{def:classical-space}{q_0^2}$ elements. A subspace projecting to zero on every translate
lies in the common kernel of the corresponding pairing rows, which
have full rank over $\term{def:classical-space}{\F_q}$ and after scalar extension.
In particular the center of $\term{def:classical-group}{K}$ consists of scalars.

\Needspace{14\baselineskip}
\begin{externalresult}[Classical outer orders {\cite[2, 3.2--3.6]{OrbitSteinberg}}]\label{ext:classical-automorphisms}
For $\term{def:classical-space}{r}\ge160$ put $a=[\term{def:classical-space}{\F_q}:\term{def:classical-space}{\F_p}]$. Then, with $\varepsilon=+1$ or $-1$ for plus or minus type,
\[
 \frac{|\term{def:outer-auto}{\Out(T)}|}{a}=
 \begin{cases}
  2\gcd(\term{def:classical-space}{r},\term{def:classical-space}{q}-1) & \text{linear},\\
  \gcd(2,\term{def:classical-space}{q}-1) & \text{symplectic},\\
  \gcd(\term{def:classical-space}{r},\term{def:classical-space}{q_0}+1) & \text{unitary},\\
  2 & \text{orthogonal, odd dimension},\\
  2\gcd(4,\term{def:classical-space}{q}^l-\varepsilon) & \text{orthogonal, }\term{def:classical-space}{r}=2l,\ \varepsilon=\pm1 .
 \end{cases}
\]
\end{externalresult}

\textit{Why the natural action suffices in Lemma~\ref{lem:orbit-copy-lift}.}
In Steinberg's notation the field part for the unitary case has order
$a$, and that for minus orthogonal type has order $2a$. In plus type
the extra factor two is a graph automorphism. The dimension excludes
triality and the exceptional graph action in symplectic dimension four.

A $\sigma$-semilinear similarity in a form case sends the pairing
value $b$ to $\lambda\sigma(b)$ for a fixed $\lambda\ne0$,
with the same rule for quadratic values when present.
Semilinear similarities normalize $\term{def:classical-group}{K}$ by the determinant or the defining form and, for orthogonal groups, by $\term{def:classical-group}{K}=\term{def:full-classical}{J}'$. A similarity of this kind
acting trivially on $\term{def:classical-quotient}{T}$ centralizes every unipotent in $\term{def:classical-group}{K}$, since
its scalar multiples have different eigenvalues unless the scalar
is one. Commuting with $tE_{il}$ for every $t$ in the calculation
above forces the field action to be trivial. It therefore commutes with the matrix units on all
translates constructed above, so absolute irreducibility forces a scalar. All $a$ field actions occur since twisting the
form preserves its type by finite-field form classification
\cite[3.6--3.9]{OrbitCameron}.

Modulo scalars and $\term{def:classical-quotient}{T}$, the linear similarities contribute
$\gcd(\term{def:classical-space}{r},\term{def:classical-space}{q}-1)$ in the linear case and $\gcd(\term{def:classical-space}{r},\term{def:classical-space}{q_0}+1)$ in the unitary
case by determinant and surjectivity of the field norm.
All nonzero multipliers occur for symplectic and even orthogonal forms
since scaling preserves their type. Their projective similarity group
therefore has order $|\term{def:full-classical}{J}|$, yielding the displayed factors by the
index formula and, for odd $\term{def:classical-space}{q}$ in dimension $2l$, the criterion
$-I\in\term{def:classical-group}{\Omega}^\varepsilon\iff \term{def:classical-space}{q}^l\equiv\varepsilon\bmod4$
\cite[6.5]{OrbitCameron}. In odd orthogonal dimension the multiplier
is a square by determinants, and $-I$ has determinant $-1$, giving
factor two. In the linear case inverse transpose doubles the count.
Equality on projective transvections would give equality on their
unique unipotent lifts. A semilinear conjugation cannot send every $E_{ij}$ with $i\ne j$
to $-E_{ji}$, since $E_{ij}E_{jl}\ne0$ for distinct indices whereas
$E_{ji}E_{lj}=0$. Thus the indicated actions exhaust $\term{def:aut}{\Aut(T)}$.

\begin{externalresult}[Class numbers {\cite[Corollary~1.2(3)]{FG}}]\label{ext:classical-classes}
An almost simple group with simple Chevalley socle of \term{def:lie-rank}{absolute rank} $\term{def:lie-rank}{s}$
and \term{def:lie-field}{field parameter} $\term{def:lie-field}{q_0}$ has at most $100\term{def:lie-field}{q}_{\term{def:lie-field}{0}}^{\term{def:lie-rank}{s}}$ conjugacy classes.
\end{externalresult}

In Lemma~\ref{lem:orbit-sequences} the socle of $\term{def:aut}{\Aut(T)}$ is
$\term{def:inner}{\Inn(T)}$ because its centralizer is trivial and $\term{def:classical-quotient}{T}$ is nonabelian
simple. The bound includes twisted classical types and all outer
automorphisms. Here $\term{def:lie-rank}{s}\le \term{def:classical-space}{r}$ and $\term{def:lie-field}{q_0}\le \term{def:classical-space}{q}$.

\Needspace{7\baselineskip}
\subsection{Diameter of alternating groups}\label{ext:diameter}

\begin{externalresult}[Polynomial diameter for alternating groups {\cite[Theorem~1]{BHKpoly}}]\label{ext:bhk}
There is an absolute constant $C>0$ such that for all $d\ge3$,
\[
  \term{def:diam}{\diam}(\term{def:alternating}{\A_d})\le d^C.
\]
\end{externalresult}
Buci\'c, He and Ku\v{c}er\'ak bound the diameter of the undirected Cayley graph
for every generating set. A path from the identity spells a word in
generators and their inverses. Conversely, every such word gives a
path. Since the same exponent works for every generating set, we
may take the maximum in \dref{def:diam} and round $C$ up to an integer.

The signed diameter is enough for our application.
In Lemma~\ref{lem:orbit-raw} a short signed word bounds the
change in a probability distribution under translation. The
words sampled from that distribution are positive. Thus the
inverse steps used to estimate the diameter add no letters to
the alphabet of the automaton.
\Needspace{7\baselineskip}
\subsection{Elementary facts used in applying the theorems}\label{ext:elementary}

\paragraph{Alternating groups.}\label{ext:alternating}
Every element of $\term{def:alternating}{\A_d}$ is a product of pairs of transpositions.
Identical transpositions cancel, a pair sharing one letter gives a three-cycle,
and a disjoint pair satisfies $(a\,b)(c\,d)=(a\,c\,b)(a\,c\,d)$ in right-to-left order.
Thus three-cycles generate $\term{def:alternating}{\A_d}$. For $\term{def:degree-action}{d}\ge5$ they form one conjugacy class
because a conjugating permutation can be made even by a transposition
on two unused points.

Let $1\ne g$ lie in a normal subgroup of $\term{def:alternating}{\A_d}$. Choose a triple
$B$ such that $B$ and $gB$ intersect but differ. For a cycle of length
at least three use two consecutive letters and any third letter other
than the next one. If all nontrivial cycles are transpositions, use
one such pair and a moved letter outside it. For a three-cycle $\tau$
on $B$, the commutator $\term{def:commutator}{g\tau g^{-1}\tau^{-1}}$ is nontrivial and
moves at most five letters.

The only possibilities up to naming letters are a three-cycle,
$(a\,b)(c\,d)$ and $(a\,b\,c\,d\,e)$. Commuting the five-cycle
with $(a\,b\,c)$ gives a nonidentity element moving at most four
letters. A double transposition inverts $(a\,b\,e)$ for a fixed
letter $e$ outside its \term{def:support}{support}, so their commutator is a three-cycle.
The subgroup therefore contains all three-cycles. This proves
simplicity and hence perfectness, including for the copy of $\term{def:alternating}{\A_5}$
in Lemma~\ref{lem:orbit-models}.

\paragraph{Scalar centralizers and matrix span.}\label{ext:span}

We give the forms of Schur's lemma and the density theorem used
here. Compare \cite[Corollary~2.3.10 and Theorem~3.2.2]{Etingof}.
For a finite-dimensional irreducible action over an algebraically
closed field, every commuting endomorphism is scalar since each
eigenspace is invariant and some eigenspace is nonzero. This is the form of Schur's lemma in
Lemmas~\ref{lem:constituent-normal}--\ref{lem:irr}. On a direct sum
of copies of a simple module, apply it to each block.

For Lemma~\ref{lem:scalar-recovery}, let $A$ be the unital algebra
spanned by the products after extending scalars to the algebraic
closure. For independent vectors $v_1,\ldots,v_j$ in the resulting
irreducible module $V$, put
\[
 W_j=\{(av_1,\ldots,av_j):a\in A\}\le V^j .
\]
We have $W_1=V$. If $W_{j-1}=V^{j-1}$ then the kernel of the
projection $W_j\to V^{j-1}$ onto the first $j-1$ entries is either the
whole last copy or zero, by irreducibility. In the latter case $W_j$
is the graph of an $A$-linear map $V^{j-1}\to V$, a sum of scalar
multiples of the coordinates. Taking $a=I$ contradicts independence.
Hence $W_j=V^j$. Taking a basis gives $A=\operatorname{End}(V)$.
The rank of the product span is unchanged under field extension.
This proves the matrix assertion in arbitrary characteristic.

\paragraph{A bound for the least common multiple.}\label{ext:primes}

This is the upper bound in Chebyshev's estimate \cite{Chebyshev}
for $\sum_{p^a\le s}\log p$, summed over primes $p$ and
integers $a\ge1$. We give the elementary proof for the bound
we use.
Write $L(s)=\lcm(1,\ldots,s)$ for $s\ge1$.
For an integer $m\ge1$, counting multiples of each
prime power in factorials gives
\[
 v_p\binom{2m}m
 =\sum_{i\ge1}\left(\left\lfloor\frac{2m}{p^i}\right\rfloor
            -2\left\lfloor\frac{m}{p^i}\right\rfloor\right).
\]
Each term is zero or one, and it is one for $m<p^i\le2m$.
Thus $L(2m)/L(m)$ divides $\binom{2m}m\le4^m$.
Iterating at powers of two and rounding $s$ up to the next power of
two gives $\log L(s)=O(s)$, as needed in
Lemma~\ref{lem:section-diameter} and for the outer power
$\term{def:orbit-outer-power}{D_{\rm out}}$.


\bigskip
\small
\begin{thebibliography}{99}
\addcontentsline{toc}{section}{References}
\setlength{\itemsep}{1pt}
\setlength{\parsep}{0pt}
\item[] For works on arXiv or Hexagon, locators refer to the
linked versions. For other works we use the pagination and numbering
of the cited edition.
\bibitem{OrbitAS}
S.~Aivazidis and E.~Sofos.
\newblock \href{https://doi.org/10.1007/s11139-014-9619-y}{On the distribution of the
density of maximal order elements in general linear groups}.
\newblock \emph{Ramanujan J.} \textbf{38} (2015), 35--59.
\href{https://arxiv.org/abs/1308.5701v2}{arXiv:1308.5701v2}.

\bibitem{OrbitAKLLR}
R.~Aleliunas, R.~M.~Karp, R.~J.~Lipton, L.~Lov\'asz and C.~Rackoff.
\newblock \href{https://doi.org/10.1109/SFCS.1979.34}{Random walks, universal
traversal sequences, and the complexity of maze problems}.
\newblock In \emph{20th Annual Symposium on Foundations of Computer Science},
218--223, 1979.

\bibitem{Two}
M.~Aschbacher and R.~M.~Guralnick.
\href{https://doi.org/10.1016/0021-8693(84)90183-2}{Some applications
of the first cohomology group}. \emph{J. Algebra} \textbf{90}
(1984), 446--460.

\bibitem{BB}
L.~Babai and R.~Beals.
\newblock \href{https://doi.org/10.1017/CBO9781107360228.004}{A polynomial-time theory of black box groups I}.
\newblock In \emph{Groups St Andrews 1997 in Bath, I}, London Math. Soc. Lecture Note Ser. 260, Cambridge University Press, 1999, pp.~30--64.

\bibitem{BLS}
L.~Babai, E.~M.~Luks and \'A.~Seress.
\newblock \href{https://doi.org/10.1137/S0097539794229417}{Fast management of permutation groups I}.
\emph{SIAM J. Comput.} \textbf{26} (1997), 1310--1342. \href{https://ix.cs.uoregon.edu/~luks/fast.pdf#page=22}{Definition~5.12}.

\bibitem{OrbitBPS}
R.~W.~Baddeley, C.~E.~Praeger and C.~Schneider.
\newblock \href{https://doi.org/10.1090/S0002-9947-07-04223-7}{Intransitive
Cartesian decompositions preserved by innately transitive permutation groups}.
\newblock \emph{Trans. Amer. Math. Soc.} \textbf{360} (2008), 743--764. \href{https://api.research-repository.uwa.edu.au/ws/portalfiles/portal/1469669/11339_PID11339.pdf}{Full text}.

\bibitem{BSdiam}
L.~Babai and \'A.~Seress.
\newblock \href{https://doi.org/10.1016/S0195-6698(05)80029-0}{On the diameter of permutation groups}.
\newblock \emph{European J. Combin.} \textbf{13} (1992), 231--243.

\bibitem{BGDigraphs}
J.~Bang-Jensen and G.~Gutin.
\newblock \href{https://doi.org/10.1007/978-1-84800-998-1}{\emph{Digraphs: Theory, Algorithms and Applications}}.
Second edition, Springer, 2009.

\bibitem{Barrington}
D.~A.~Barrington.
\href{https://doi.org/10.1016/0022-0000(89)90037-8}{Bounded-width
polynomial-size branching programs recognize exactly those languages in
$\mathrm{NC}^1$}.
\emph{J. Comput. System Sci.} \textbf{38} (1989), 150--164. \href{https://people.cs.umass.edu/~barring/publications/bwbp.pdf}{Full text}.

\bibitem{Bathie}
G.~Bathie.
\newblock Separating words with $O(n^{1/4+o(1)})$ states.
\newblock Preprint, December 8, 2026.
\href{https://arxiv.org/abs/2612.13417v1}{arXiv:2612.13417v1}.

\bibitem{BDKY}
I.~Benjamini, H.~Duminil-Copin, G.~Kozma and A.~Yadin.
\newblock \href{https://doi.org/10.1214/14-AOP934}{Disorder, entropy and harmonic functions}.
\newblock \emph{Ann. Probab.} \textbf{43} (2015), 2332--2373.
\href{https://arxiv.org/abs/1111.4853v2}{arXiv:1111.4853v2}.

\bibitem{OrbitBRR}
F.~Brenti, V.~Reiner and Y.~Roichman.
\newblock \href{https://doi.org/10.1016/j.jcta.2007.10.004}{Alternating
subgroups of Coxeter groups}.
\newblock \emph{J. Combin. Theory Ser. A} \textbf{115} (2008), 845--877. \href{https://arxiv.org/abs/math/0702177v1}{arXiv:math/0702177v1}.

\bibitem{BHKpoly}
M.~Buci\'c, F.~He and F.~Ku\v{c}er\'ak.
\newblock \href{https://hexagonmath.org/pdf/2612.04299v2}{Polynomial diameter bounds for alternating and symmetric groups}.
\newblock Hexagon 2612.04299v2, 20 December 2026.

\bibitem{BKSS}
A.~A.~Bulatov, O.~Karpova, A.~M.~Shur and K.~Startsev.
\newblock \href{https://doi.org/10.37236/6450}{Lower bounds on words separation: Are there short identities in transformation semigroups?}
\newblock \emph{Electronic Journal of Combinatorics} \textbf{24}(3) (2017), P3.35.
\href{https://arxiv.org/abs/1609.03199v1}{arXiv:1609.03199v1}.

\bibitem{Byott}
N.~P.~Byott.
\href{https://nyjm.albany.edu/j/2015/21-40v.pdf}{Solubility criteria
for Hopf--Galois structures}.
\emph{New York J. Math.} \textbf{21} (2015), 883--903.

\bibitem{OrbitCameron}
P.~J.~Cameron.
\newblock \href{https://cameroncounts.wordpress.com/wp-content/uploads/2013/12/cg.pdf}{\emph{Notes on Classical Groups}}.
\newblock Queen Mary and Westfield College, London, 2000.

\bibitem{CanonneTV}
C.~L.~Canonne.
\newblock \href{https://arxiv.org/abs/2202.07198v2}{A short note on an inequality between KL and TV}.
\newblock arXiv:2202.07198v2, 2023.

\bibitem{OrbitCW}
J.~L.~Carter and M.~N.~Wegman.
\newblock \href{https://doi.org/10.1016/0022-0000(79)90044-8}{Universal
classes of hash functions}.
\newblock \emph{J. Comput. System Sci.} \textbf{18} (1979), 143--154.

\bibitem{Chase}
Z.~Chase.
\newblock Separating words and trace reconstruction.
\newblock In \emph{STOC 2021}, ACM, 2021, pp.~21--31.
\href{https://doi.org/10.1145/3406325.3451118}{doi:10.1145/3406325.3451118}.
Theorem~1 in \emph{A new upper bound for separating words},
\href{https://arxiv.org/abs/2007.12097v3}{arXiv:2007.12097v3}.

\bibitem{Chebyshev}
P.~L.~Chebyshev.
\newblock \href{https://www.numdam.org/item/JMPA_1852_1_17__366_0/}{M\'emoire sur les nombres premiers}.
\newblock \emph{J. Math. Pures Appl.} \textbf{17} (1852), 366--390.

\bibitem{ChenUnitary}
Z.~Chen.
\newblock \href{https://arxiv.org/abs/2612.28531v1}{Positive almost laws in every fixed unitary dimension}.
\newblock Preprint, arXiv:2612.28531v1, 2026.

\bibitem{Clifford}
A.~H.~Clifford.
\newblock \href{https://doi.org/10.2307/1968599}{Representations induced in an invariant subgroup}.
\newblock \emph{Ann. of Math.} \textbf{38} (1937), 533--550.

\bibitem{Atlas}
J.~H.~Conway, R.~T.~Curtis, S.~P.~Norton, R.~A.~Parker and R.~A.~Wilson.
\href{https://ndlsearch.ndl.go.jp/en/books/R100000002-I000003134084}{\emph{Atlas of Finite Groups}}.
Clarendon Press, Oxford, 1985. ISBN 0-19-853199-0.

\bibitem{Lean}
L.~de Moura and S.~Ullrich.
\newblock \href{https://doi.org/10.1007/978-3-030-79876-5_37}{The Lean 4 theorem prover and programming language}.
\newblock In \emph{Automated Deduction (CADE 28)}, Lecture Notes in Computer Science 12699, Springer, 2021, pp.~625--635.

\bibitem{Cooperstein}
B.~N.~Cooperstein.
\newblock \href{https://doi.org/10.1007/BF02761072}{Minimal degree for a permutation representation of a classical group}.
\newblock \emph{Israel J. Math.} \textbf{30} (1978), 213--235.

\bibitem{RankLength}
E.~G.~delMas and J.~B.~Lewis.
\newblock \href{https://doi.org/10.1080/00927872.2021.1964515}{Reflection length in the general linear and affine groups}.
\newblock \emph{Comm. Algebra} \textbf{50} (2022), 668--686.
\href{https://arxiv.org/abs/1803.03070v1}{arXiv:1803.03070v1}.

\bibitem{DESW}
E.~D.~Demaine, S.~Eisenstat, J.~Shallit and D.~A.~Wilson.
\newblock \href{https://doi.org/10.1007/978-3-642-22600-7_12}{Remarks on separating words}.
\newblock In \emph{Descriptional Complexity of Formal Systems (DCFS 2011)}, Lecture Notes in Computer Science 6808, Springer, 2011, pp.~147--157.
\href{https://arxiv.org/abs/1103.4513v1}{arXiv:1103.4513v1}.

\bibitem{DM}
J.~D.~Dixon and B.~Mortimer.
\newblock \href{https://doi.org/10.1007/978-1-4612-0731-3}{\emph{Permutation Groups}}.
Graduate Texts in Mathematics 163, Springer, 1996.

\bibitem{EMST}
S.~Eberhard, E.~Maini, L.~Sabatini and G.~Tracey.
\href{https://arxiv.org/abs/2604.15303v3}{Diameter bounds for arbitrary
finite groups and applications}. Preprint, 2026.

\bibitem{Etingof}
P.~Etingof, O.~Golberg, S.~Hensel, T.~Liu, A.~Schwendner, D.~Vaintrob and E.~Yudovina.
\newblock \href{https://math.mit.edu/~etingof/representationtheorybook.pdf}{\emph{Introduction to Representation Theory}}.
\newblock Student Mathematical Library 59, American Mathematical Society, 2011.

\bibitem{FeitThompson}
W.~Feit and J.~G.~Thompson.
\href{https://msp.org/pjm/1963/13-3/pjm-v13-n3-p.pdf}{Solvability of groups of odd order}.
\href{https://doi.org/10.2140/pjm.1963.13.775}{\emph{Pacific J. Math.} \textbf{13} (1963), 775--1029}.

\bibitem{FG}
J.~Fulman and R.~Guralnick.
\newblock Bounds on the number and sizes of conjugacy classes in
finite Chevalley groups with applications to derangements.
\newblock \href{https://doi.org/10.1090/S0002-9947-2012-05427-4}{\emph{Trans. Amer. Math. Soc.} \textbf{364} (2012), 3023--3070}.
\newblock \href{https://arxiv.org/abs/0902.2238v1}{arXiv:0902.2238v1},
Corollary~1.2.

\bibitem{Garrett}
P.~Garrett.
\newblock \href{https://www-users.cse.umn.edu/~garrett/m/buildings/book.pdf}{\emph{Buildings and Classical Groups}}.
\newblock Chapman \& Hall, 1997. Chapter~8, online edition.

\bibitem{GK}
P.~Goral\v{c}\'ik and V.~Koubek.
\newblock On discerning words by automata.
\newblock In \emph{Automata, Languages and Programming (ICALP 1986)},
Lecture Notes in Computer Science 226, Springer, 1986, pp.~116--122.
\href{https://doi.org/10.1007/3-540-16761-7_61}{doi:10.1007/3-540-16761-7\_61}.

\bibitem{GQ}
J.~A.~Grochow and Y.~Qiao.
\newblock \href{https://arxiv.org/abs/1309.1776v2}{Algorithms for group isomorphism via group extensions and cohomology}.
\newblock \emph{SIAM J. Comput.} \textbf{46} (2017), 1153--1216.
\href{https://doi.org/10.1137/15M1009767}{Journal version}.

\bibitem{GMPS}
S.~Guest, J.~Morris, C.~E.~Praeger and P.~Spiga.
\newblock \href{https://doi.org/10.1090/S0002-9947-2015-06293-X}{On the maximum orders of
elements of finite almost simple groups and primitive permutation groups}.
\newblock \emph{Trans. Amer. Math. Soc.} \textbf{367} (2015), 7665--7694.
\href{https://arxiv.org/abs/1301.5166v1}{arXiv:1301.5166v1}.

\bibitem{GMP}
R.~M.~Guralnick, A.~Mar\'oti and L.~Pyber.
\href{https://doi.org/10.1016/j.aim.2017.02.012}{Normalizers of primitive permutation groups}.
\emph{Adv. Math.} \textbf{310} (2017), 1017--1063.
\href{https://arxiv.org/abs/1603.00187v2}{arXiv:1603.00187v2}.

\bibitem{HallSection}
J.~I.~Hall.
\newblock \href{https://doi.org/10.4007/annals.2006.163.445}{Periodic simple groups of finitary linear transformations}.
\newblock \emph{Ann. of Math.} (2) \textbf{163} (2006), 445--498.
\href{https://annals.math.princeton.edu/wp-content/uploads/annals-v163-n2-p03.pdf}{Full text}.

\bibitem{HallEuler}
P.~Hall.
\newblock \href{https://doi.org/10.1093/qmath/os-7.1.134}{The Eulerian functions of a group}.
\newblock \emph{Quart. J. Math. Oxford Ser.} \textbf{7} (1936), 134--151.

\bibitem{HelfgottGrowth}
H.~A.~Helfgott.
\newblock \href{https://doi.org/10.1017/9781108692397.014}{Growth in linear algebraic groups and permutation groups: Towards a unified perspective}.
\newblock In \emph{Groups St Andrews 2017 in Birmingham}, Cambridge University Press, 2019, pp.~300--345.
\href{https://arxiv.org/abs/1804.03049v4}{arXiv:1804.03049v4}.

\bibitem{HS}
H.~A.~Helfgott and \'A.~Seress.
\newblock \href{https://doi.org/10.4007/annals.2014.179.2.4}{On the diameter
of permutation groups}.
\newblock \emph{Ann. of Math.} \textbf{179} (2014), 611--658. \href{https://arxiv.org/abs/1109.3550v5}{arXiv:1109.3550v5}.

\bibitem{OrbitHS}
H.~V.~Henderson and S.~R.~Searle.
\newblock \href{https://doi.org/10.1137/1023004}{On deriving the inverse
of a sum of matrices}.
\newblock \emph{SIAM Rev.} \textbf{23} (1981), 53--60.

\bibitem{HorvathNehaniv}
G.~Horv\'ath and C.~L.~Nehaniv.
\newblock \href{https://doi.org/10.1016/j.jcss.2015.05.002}{Length of polynomials over finite groups}.
\newblock \emph{J. Comput. System Sci.} \textbf{81} (2015), 1614--1622.

\bibitem{HH}
W.~Howe, G.~Huffman, J.~Kohlmeyer and L.~Kruer.
\newblock A superlogarithmic lower bound for deterministic word separation.
\newblock Preprint, November 7, 2026.
\newblock \href{https://hexagonmath.org/pdf/2611.00314v1}{hexagon:2611.00314v1}.

\bibitem{JLNP}
S.~Jambor, M.~Leuner, A.~C.~Niemeyer and W.~Plesken.
\newblock \href{https://arxiv.org/abs/1306.0767v2}{Fast recognition of alternating groups of unknown degree}.
\newblock \emph{J. Algebra} \textbf{392} (2013), 315--335.
\href{https://doi.org/10.1016/j.jalgebra.2013.06.005}{Journal version}.

\bibitem{KS}
O.~Karpova and A.~M.~Shur.
\newblock \href{https://doi.org/10.25596/jalc-2021-067}{Words separation and positive identities in symmetric groups}.
\newblock \emph{J. Autom. Lang. Comb.} \textbf{26} (2021), 67--89.
\href{https://jalc.de/issues/2021/issue_26_1-2/abs-067.pdf}{Publisher's abstract}.

\bibitem{KT}
G.~Kozma and A.~Thom.
\newblock \href{https://arxiv.org/abs/1403.2324v3}{Divisibility and laws in finite simple groups}.
\newblock \emph{Math. Ann.} \textbf{364} (2016), 79--95.
\href{https://doi.org/10.1007/s00208-015-1201-4}{Journal version}.

\bibitem{KL}
P.~B.~Kleidman and M.~W.~Liebeck.
\newblock \href{https://doi.org/10.1017/CBO9780511629235}{\emph{The Subgroup Structure of the Finite Classical Groups}}.
\newblock London Math. Soc. Lecture Note Series 129, Cambridge University Press, 1990.

\bibitem{LS}
M.~W.~Liebeck and A.~Shalev.
\href{https://doi.org/10.2307/3062101}{Diameters of finite
simple groups, sharp bounds and applications}.
\emph{Ann. of Math.} \textbf{154} (2001), 383--406.

\bibitem{Ore}
M.~W.~Liebeck, E.~A.~O'Brien, A.~Shalev and P.~H.~Tiep.
\href{https://doi.org/10.4171/JEMS/220}{The Ore conjecture}.
\emph{J. Eur. Math. Soc.} \textbf{12} (2010), 939--1008.

\bibitem{Lifshitz}
N.~Lifshitz.
\href{https://arxiv.org/abs/2408.10127v2}{Completing the proof of the
Liebeck--Nikolov--Shalev conjecture}. arXiv:2408.10127v2, 2024.

\bibitem{Lubotzky}
A.~Lubotzky.
\newblock \href{https://arxiv.org/abs/1211.6575v1}{Images of word maps in finite simple groups}.
\newblock \emph{Glasg. Math. J.} \textbf{56} (2014), 465--469.
\href{https://doi.org/10.1017/S0017089513000396}{Journal version}.

\bibitem{MPV}
S.~W.~Margolis, J.-E.~Pin and M.~V.~Volkov.
\newblock \href{https://doi.org/10.1142/S0129054104002406}{Words guaranteeing minimum image}.
\emph{International Journal of Foundations of Computer Science} \textbf{15} (2004), 259--276.

\bibitem{Mathlib}
The mathlib Community.
\newblock \href{https://doi.org/10.1145/3372885.3373824}{The Lean mathematical library}.
\newblock In \emph{Certified Programs and Proofs (CPP 2020)}, ACM, 2020, pp.~367--381.

\bibitem{MR}
W.~D.~Maurer and J.~L.~Rhodes.
\newblock \href{https://doi.org/10.1090/S0002-9939-1965-0175971-0}{A property of finite simple non-abelian groups}.
\newblock \emph{Proc. Amer. Math. Soc.} \textbf{16} (1965), 552--554.

\bibitem{MazUnit}
V.~D.~Mazurov.
\newblock \href{https://doi.org/10.1007/BF02261693}{Minimal permutation representations of finite simple classical groups. Special linear, symplectic, and unitary groups}.
\newblock \emph{Algebra Logic} \textbf{32} (1993), 142--153.

\bibitem{MilneGT}
J.~S.~Milne.
\newblock \href{https://jmilne.org/math/CourseNotes/GT.pdf}{\emph{Group Theory}}.
\newblock Course notes, version 4.01, 2025.

\bibitem{NSS}
M.~Naor, L.~J.~Schulman and A.~Srinivasan.
\newblock \href{https://doi.org/10.1109/SFCS.1995.492475}{Splitters and near-optimal derandomization}.
In \emph{FOCS}, IEEE, 1995, pp.~182--191.

\bibitem{Nicol}
J.~Nicol.
\newblock \href{https://arxiv.org/abs/2608.30928v1}{Further remarks on separating words}.
\newblock Preprint, arXiv:2608.30928v1, 2026.

\bibitem{DLMF}
National Institute of Standards and Technology.
\newblock \href{https://dlmf.nist.gov/18.1#Px1}{\emph{Digital Library of Mathematical Functions}, Section~18.1(i)}.

\bibitem{PSMix}
Y.~Peres and P.~Sousi.
\newblock \href{https://doi.org/10.1007/s10959-013-0497-9}{Mixing times are hitting times of large sets}.
\newblock \emph{J. Theoret. Probab.} \textbf{28} (2015), 488--519.
\href{https://arxiv.org/abs/1108.0133v3}{arXiv:1108.0133v3}.

\bibitem{PSSSV}
R.~P\"oschel, M.~V.~Sapir, N.~W.~Sauer, M.~G.~Stone and M.~V.~Volkov.
\newblock \href{https://doi.org/10.1007/BF01236507}{Identities in full transformation semigroups}.
\newblock \emph{Algebra Universalis} \textbf{31} (1994), 580--588.

\bibitem{Robson89}
J.~M.~Robson.
\newblock Separating strings with small automata.
\newblock \emph{Information Processing Letters} \textbf{30}(4) (1989), 209--214.
\href{https://doi.org/10.1016/0020-0190(89)90215-9}{doi:10.1016/0020-0190(89)90215-9}.

\bibitem{Robson}
J.~M.~Robson.
\newblock \href{https://www.numdam.org/item/ITA_1996__30_1_81_0/}{Separating words with machines and groups}.
\newblock \emph{RAIRO Informatique th\'eorique et applications} \textbf{30}(1) (1996), 81--86.

\bibitem{Sabatini}
L.~Sabatini.
\newblock \href{https://doi.org/10.1112/blms.70201}{On stabilizers in finite permutation groups}.
\newblock \emph{Bull. London Math. Soc.} \textbf{58} (2026), e70201.
\href{https://arxiv.org/abs/2411.18534v4}{arXiv:2411.18534v4}.

\bibitem{SauerStone}
N.~Sauer and M.~G.~Stone.
\newblock \href{https://combinatorialpress.com/ars-articles/volume-031-ars-articles/composing-functions-to-reduce-image-size/}{Composing functions to reduce image size}.
\newblock \emph{Ars Combin.} \textbf{31} (1991), 171--176.

\bibitem{ST}
J.~Schneider and A.~Thom.
\href{https://doi.org/10.1002/mana.202300152}{Word maps with constants on
symmetric groups}. \emph{Math. Nachr.} \textbf{297} (2024), 165--173. \href{https://arxiv.org/abs/2206.11956v4}{arXiv:2206.11956v4}.

\bibitem{Scott}
L.~L.~Scott.
\newblock \href{https://doi.org/10.1090/pspum/037/604599}{Representations in characteristic $p$}.
\newblock In \emph{The Santa Cruz Conference on Finite Groups}, Proc. Sympos. Pure Math. \textbf{37}, Amer. Math. Soc., 1980, pp.~319--331.

\bibitem{Singer}
J.~Singer.
\newblock \href{https://doi.org/10.1090/S0002-9947-1938-1501951-4}{A theorem in finite projective geometry and some applications to number theory}.
\newblock \emph{Trans. Amer. Math. Soc.} \textbf{43} (1938), 377--385.

\bibitem{OrbitSW}
D.~Sprehn and N.~Wahl.
\newblock \href{https://arxiv.org/abs/1811.12219v3}{Forms over fields
and Witt's lemma}.
\newblock \href{https://doi.org/10.7146/math.scand.a-120488}{\emph{Math. Scand.} \textbf{126} (2020), 401--423}.

\bibitem{OrbitSteinberg}
R.~Steinberg.
\newblock \href{https://doi.org/10.4153/CJM-1960-054-6}{Automorphisms of finite linear groups}.
\newblock \emph{Canad. J. Math.} \textbf{12} (1960), 606--615.

\bibitem{Vadhan}
S.~P.~Vadhan.
\newblock \href{https://people.seas.harvard.edu/~salil/pseudorandomness/pseudorandomness-published-Dec12.pdf}{Pseudorandomness}.
\newblock \emph{Found. Trends Theor. Comput. Sci.} \textbf{7}(1--3)
(2011), 1--336. Online edition, December 2012.

\bibitem{VasG}
A.~V.~Vasil'ev.
\newblock \href{https://doi.org/10.1007/BF02366397}{Minimal permutation representations of finite simple exceptional groups of types $G_2$ and $F_4$}.
\newblock \emph{Algebra Logic} \textbf{35} (1996), 371--383.

\bibitem{VasE}
A.~V.~Vasil'ev.
\newblock \href{https://doi.org/10.1007/BF02671607}{Minimal permutation representations of finite simple exceptional groups of types $E_6$, $E_7$, and $E_8$}.
\newblock \emph{Algebra Logic} \textbf{36} (1997), 302--310.

\bibitem{VasT}
A.~V.~Vasil'ev.
\newblock \href{https://doi.org/10.1007/BF02684081}{Minimal permutation representations of finite simple exceptional twisted groups}.
\newblock \emph{Algebra Logic} \textbf{37} (1998), 9--20.

\bibitem{Mazurov}
A.~V.~Vasil'ev and V.~D.~Mazurov.
\newblock \href{https://doi.org/10.1007/BF00756348}{Minimal permutation representations of finite simple orthogonal groups}.
\newblock \emph{Algebra i Logika} \textbf{33} (1994), 603--627.
English translation, \emph{Algebra Logic} \textbf{33}, 337--350.

\bibitem{Wilson}
R.~A.~Wilson.
\href{https://doi.org/10.1007/978-1-84800-988-2}{\emph{The Finite Simple Groups}}.
Graduate Texts in Mathematics \textbf{251}, Springer, 2009.

\bibitem{Witt}
E.~Witt.
\newblock \href{https://doi.org/10.1515/crll.1937.176.31}{Theorie der quadratischen Formen in beliebigen K\"orpern}.
\newblock \emph{J. Reine Angew. Math.} \textbf{176} (1937), 31--44.

\bibitem{XR}
C.~Xu and K.~Regan.
\newblock An improved lower bound for separating words by permutation automata.
\newblock Preprint, October 8, 2026.
\newblock \href{https://arxiv.org/abs/2610.11098v1}{arXiv:2610.11098v1}.

\bibitem{XRSep}
C.~Xu and K.~Regan.
\newblock \href{https://arxiv.org/abs/2612.21244v1}{Superpolylogarithmic lower bound for the separating words problem}.
\newblock Preprint, arXiv:2612.21244v1, 2026.

\end{thebibliography}
\end{document}